\documentclass[11pt,a4paper]{article}
\usepackage[margin=1in]{geometry}
\usepackage{amsmath,amssymb,amsthm,mathtools,mathrsfs}
\usepackage{graphicx,booktabs,array,enumitem}
\usepackage[dvipsnames]{xcolor}
\usepackage[most]{tcolorbox}
\usepackage[numbers,sort&compress]{natbib}
\usepackage[hidelinks]{hyperref}
\hypersetup{pdftitle={Reaction machines: universality, memory and complexity of biomolecular computation},
  pdfauthor={Corentin Briat},bookmarksnumbered=true}
\definecolor{boxbrown}{HTML}{7B3F2E}

\theoremstyle{definition}
\newtheorem{theorem}{Theorem}
\newtheorem{definition}[theorem]{Definition}
\newtheorem{proposition}[theorem]{Proposition}
\newtheorem{corollary}[theorem]{Corollary}

\theoremstyle{plain}
\newtheorem{supptheorem}{Theorem}[section]
\newtheorem{suppproposition}[supptheorem]{Proposition}
\newtheorem{suppcorollary}[supptheorem]{Corollary}
\newtheorem{supplemma}[supptheorem]{Lemma}
\theoremstyle{definition}
\newtheorem{suppdefinition}[supptheorem]{Definition}

\theoremstyle{remark}
\newtheorem{suppremark}[supptheorem]{Remark}

\begin{document}
\begin{center}
{\Large\bfseries Reaction machines: universality, memory and complexity of biomolecular computation}\\\ \\
\Large Corentin Briat\\
\normalsize Correspondence: \texttt{corentin@briat.info}
\end{center}

\pdfbookmark[0]{Abstract}{main-abstract}
\section*{Abstract}

{
Cells continuously compute on signals from their environment. Which computations can
biochemical reaction networks perform, and at what cost? We introduce reaction machines,
a mathematical framework for studying computation in living cells. We prove a
universality theorem for mass-action networks with at most bimolecular reactions. For
any uniformly positive operator with fading memory and any prescribed accuracy, we
construct a network in which the input modulates a single synthesis reaction. After a
common transient, the deterministic concentration of one output species tracks the
target to that accuracy for every input satisfying prescribed bounds on magnitude and
rate of change. We quantify single-cell errors over finite observation intervals. We
identify mechanisms of persistent memory and limitations on what simpler networks can
compute. We quantify the costs of computation in molecules, reaction events, time,
energy and cells. These results lay the foundations for a theory of computability and
complexity in living cells.
}

\pdfbookmark[0]{Introduction}{main-introduction}
\section*{Introduction}

{Cells continuously respond to signals that vary in time: growth factor, cytokine, nutrient and
stress levels change over the life of a cell, and many signaling pathways encode information in the
amplitude, duration and frequency of their activity \cite{PurvisLahav2013,LevineLinElowitz2013}.
This information is processed by networks of biochemical reactions whose outputs are the levels
of molecular species, such as transcription factors, enzymes or second messengers, that
subsequent reactions can use. Such networks filter fast fluctuations \cite{ManganZaslaverAlon2003}, detect pulses and their
duration \cite{ManganAlon2003}, and integrate signals over time \cite{GilliesEtAl2017}, as in bacterial chemotaxis, which adapts perfectly to
constant stimuli by means of integral feedback \cite{YiHuangSimonDoyle2000}. Synthetic gene
networks have also been built \cite{BenzingerOvinnikovKhammash2022} that detect the falling edge of a
signal, reject short pulses and decode pulsatile inputs. Protein molecules and their
networks have long been viewed as computational elements \cite{Bray1995,TkacikBialek2016}, and
these computations are carried out by small numbers of molecules, so that the resulting
intrinsic noise limits their precision \cite{Elowitz2002,LestasVinnicombePaulsson2010}. Noise is also
exploited. It drives phenotypic switching and bet-hedging in bacterial populations
\cite{Balaban2004} and transient differentiation through an excitable circuit \cite{Suel2006},
among other functional roles in genetic circuits \cite{EldarElowitz2010,BriatKhammash2023}, and
it can be reprogrammed in a reaction network while its deterministic dynamics are preserved
\cite{PlesaZygalakisAndersonErban2018}.}

{Synthetic biology aims to engineer such computations in living cells. Early circuits
implemented switches and oscillators \cite{GardnerCantorCollins2000,ElowitzLeibler2000}, and
later work produced genetic logic designed by automated tools \cite{Nielsen2016}, analog
{
computation in living cells \cite{Daniel2013}, and feedback controllers.
Antithetic integral feedback can achieve robust perfect adaptation in noisy networks
}
\cite{BriatGuptaKhammash2016,Aoki2019,DelVecchioDyQian2016,Khammash2022}. The design of such
circuits is increasingly automated. Earlier methods evolve networks in silico toward a
specified function \cite{FrancoisHakim2004}, enumerate network topologies exhaustively to
determine which ones achieve a target behavior \cite{MaEtAl2009}, or search topologies and
parameters by optimization \cite{DasikaMaranas2008}. The recent GenAI-Net
\cite{FiloRossiFangKhammash2026} appends reactions taken from a library to a starting network
so as to minimize a loss. This
loss measures the distance between the response of the network and a target behavior, such as
a dose response, robust adaptation or an oscillation. For such a search to succeed, the library must contain a network that
approximates the prescribed response to the desired accuracy. Finding one such
network does not establish which structures are necessary for achieving this accuracy. These questions
concern the input-output behaviors that reaction networks can produce, that is, their
computational capabilities.}

{One formulation of chemical computation specifies the input by the
initial numbers or concentrations of molecules and asks which functions of
these quantities a reaction network can compute. Chemical implementations
of logic gates and of Turing machines go back to Hjelmfelt, Weinberger and Ross
\cite{Hjelmfelt1991}. Soloveichik and colleagues showed how a stochastic
reaction network can simulate a register machine with arbitrarily small
probability of error \cite{SoloveichikCookWinfree2008,CookSoloveichikWinfree2009}.
In stable computation, every reachable state must admit a sequence of
reactions after which the output is correct and no further reaction sequence
can change it. The predicates and functions of initial molecule counts that
can be computed in this sense are precisely the semilinear ones
\cite{AngluinAspnesEisenstatRuppert2007,ChenDotySoloveichik2014}.
Cummings, Doty and Soloveichik \cite{Cummings2016} showed that a larger
class of functions can be computed if the output need only settle to the
correct value with probability one.}

{For continuous concentrations, Chen et al.~\cite{ChenDotyReevesSoloveichik2023}
characterized the functions computed independently of the reaction rates
under their fairness conditions. These functions are piecewise linear with
rational coefficients. When each input and output is represented by the
difference of two concentrations, the functions are continuous. When each
is represented by a single concentration, continuity is required only
while the set of positive inputs remains fixed. Under mass-action kinetics,
networks with at most bimolecular reactions compute every computable real function
\cite{Fages2017}, building on the characterization of computability and complexity by
polynomial differential equations \cite{Bournez2007,BournezGracaPouly2017}.
Soloveichik, Seelig and Winfree \cite{SoloveichikSeeligWinfree2010} showed how
DNA strand displacement cascades can approximate the kinetics of a prescribed
reaction network. Qian and Winfree \cite{QianWinfree2011} built large digital
circuits using DNA strand displacement. Compilers now translate elementary
functions into reaction networks \cite{HemeryFagesSoliman2021}. However, such
compilations often produce networks too large for a cell and leave out
molecular noise, and the implementation of functions under biological
constraints in the stochastic setting has been raised as an open problem
\cite{BriatKhammash2023}.}

{A reaction network can also reproduce an entire trajectory.
For instance, Doty, Latifi and Soloveichik \cite{DotyLatifiSoloveichikCMSB}
showed how transcriptional networks with linear degradation can reproduce
trajectories of polynomial differential equations when all variables stay
between prescribed positive lower and upper bounds. Each variable is
represented by the ratio of two transcription factor concentrations.
Here we ask how a cell can compute a response to an external signal that
continues to vary during the computation.}

{Hemery and Fages studied how a deterministic reaction network
can stabilize an output concentration at a function of fixed input concentrations.
They related this property to Absolute Functional Robustness and studied
which algebraic functions such networks can compute
\cite{HemeryFages2022,HemeryFages2024}. Anderson and Joshi showed that
arithmetic can be performed at a speed independent of the input values \cite{AndersonJoshi2025}.
These results concern functions of the current input values, whereas many cellular responses
depend on the history of the input, as for a filter, a delay or an integral. Such maps from input signals to output signals are called operators.
A causal, time-invariant operator has fading memory if two inputs that remain
sufficiently close for sufficiently long give arbitrarily close current outputs,
irrespective of their earlier values \cite{BoydChua1985} (Box 1). Operators with fading
memory are the object of reservoir computing \cite{Jaeger2001,Maass2002}, in which a dynamical
system driven by the input, the reservoir, generates features of the input history, and a
trained readout combines them into the output. Forgetting the initial state alone
does not ensure that similar input histories give similar outputs. For bounded
input sequences, suitable families of discrete-time reservoirs with linear
readouts can approximate operators with fading memory
\cite{GrigoryevaOrtega2018,GononOrtega2020}. Physical
substrates have been used as reservoirs \cite{Tanaka2019}, including DNA networks
\cite{Goudarzi2013} and a self-organizing chemical reaction network whose state was measured
and combined by a trained linear map \cite{Baltussen2024}.}

{In a cell, the output of one network can modulate the reactions
of another. For instance, a transcription factor produced by one network
can change the expression of a gene in the next. The computation of the
output must then take place within the reaction network itself. Its
implementation is subject to biochemical constraints. We focus on elementary
reactions involving at most two reactant molecules, since a simultaneous
encounter of three or more molecules is unlikely. For instance, a complex
of three molecules can form through two successive binding reactions.
An external signal may act through a single receptor or promoter. When molecule numbers are small, fluctuations
can affect the accuracy of the computation. The number of reaction events
and the energy consumed also depend on how the network implements the
computation. To our knowledge, no
theory states which operators reaction networks can compute under these conditions, how
accurately they compute them, in a single cell or in a population of cells, and with which
resources.}

{Here, we develop such a theory for a class of reaction networks, called reaction machines,
whose rate constants are modulated by one or several input signals. We study them both through
their numbers of molecules, which evolve as a continuous-time Markov chain, and through their
concentrations, which obey the corresponding reaction-rate equations. An operator assigns a response to each admissible input. We say that a reaction
machine computes this operator with a prescribed accuracy and an exponentially
vanishing transient if its deterministic or mean output differs from the prescribed
response by at most the sum of the tolerance and an exponentially decaying term,
uniformly over the admissible inputs and initial conditions. For the universality
result, we consider mass-action networks with at most bimolecular reactions.
The input modulates a single synthesis reaction, and a single expression
reaction produces the output species. We also
study reporters produced solely by maturation.}

{Our results answer three questions about a signaling or gene regulatory module
that receives a time-varying signal, such as the growth factor, cytokine, nutrient and stress
levels named above, and produces a protein whose level controls another module. In computational terms,
such a module is a reaction machine that maps input signals to output signals, and the objects
it computes are causal operators. Table~\ref{tab:correspondence} pairs the biological notions
used below with their computational counterparts, which are defined in the Results.

The first
question concerns the input-output responses that the module can implement with realistic
reactions. We consider signals with prescribed bounds on their magnitude
and rate of change. Given a response with fading memory and values in a
fixed positive interval and a prescribed accuracy, we construct a network
using maturation or modification steps, binding reactions and enzymatic
degradation. Starting from the empty state, its deterministic output
approximates the response to this accuracy after a transient. For each fixed network and finite observation
interval, the concentration in a single cell converges in mean square to
the deterministic response as the volume increases.
{
A protein produced from an inducible gene may mature
or move through successive compartments. We model these steps by an acyclic network of
conversions and losses. With Poisson arrivals and an empty start,
the counts at each time are Poisson and their means follow the
deterministic equations exactly. For a fixed positive reporter exit rate, we characterize the responses that
these networks can approximate. A newly synthesized molecule can enter the
reporter state at most once. Hence, the mean time it spends there is at most
the reciprocal of the exit rate. This rate also limits how rapidly the
probability of finding the molecule in the reporter state can decrease.

The second question is whether a cell can
retain the effect of a pulse indefinitely. Under uniform forgetting, the mean
of any bounded readout loses this information. Sequestration removes one molecule of each of two species and preserves the
difference between their counts. In our construction, we add a weighted count
of the entry species to this difference and divide the sum by the volume.
From the empty state, the mean of this quantity equals the integrated signal. A related restriction concerns oscillations. Under constant input,
networks with only synthesis and first-order mass-action reactions cannot sustain
oscillations of the mean counts if all means remain bounded.

The third question concerns the cost of the computation, for which we define the
}
complexity measures SIZE, SPACE, TIME, REACTS, ENERGY and POPULATION and bound, for our
constructions, the numbers of species, reactions, molecules, reaction events and cells needed
to reach a given accuracy. Averaging over independent cells reduces variability
and leaves the bias unchanged. In one example, increasing the reaction rates
reduces the lag of the reporter and increases the number of reaction events
per unit time. Finally, we derive the consequences of these results for the
automated design of circuits. The proofs of the main theorems are given in the Supplemental Information.}

\begin{table}[!htbp]
  \centering

  \caption{Correspondence between biological and computational concepts. The operators are
  introduced in Box~1, and the computational terms are defined in the Results.}
  \label{tab:correspondence}
  \small
  \begin{tabular}{ll}
    \toprule
    \textbf{Biology} & \textbf{Computation} \\
    \midrule
    Signaling or gene regulatory module & Reaction machine \\
    Signal & Input \\
    Output protein & Output species \\
    Response to the signal history & Operator \\
    Dose response & Memoryless operator \\
    Filtering by gene expression & Operator with fading memory \\
    {Uniform loss of initial-state information} & {Uniform echo-state property in total variation} \\
    Integration of the signal & Accumulator \\
    Intrinsic noise/Low copy number & Stochastic semantics \\
    Large cell volume/High copy number & Deterministic semantics \\
    Molecular species and their interactions & SIZE \\
    Molecular load & SPACE \\
    Response time & TIME \\
    Number of reaction events & REACTS \\
    Energy consumption & ENERGY \\
    Number of independent cells for a reliable average & POPULATION \\
    \bottomrule
  \end{tabular}
\end{table}

\pdfbookmark[0]{Results}{main-results}
\section*{Results}

\subsection*{Reaction machines}

{
Consider a cell exposed to an inducer whose concentration $u(t)$ varies
over time. The inducer increases the rate of synthesis of a reporter
protein $\mathbf Y$. The protein also degrades, so its level at time $t$
depends on the previous exposure and on the amount present initially.
We take the inducer concentration as the input and the reporter level
as the output. Figure~2A illustrates how several intermediate species can
connect the input to the reporter in a more general machine.

\begin{definition}[Reaction machine]
\label{def:main:rm}
A \emph{reaction machine} is a tuple
$\mathcal M=(\mathbf X,\mathcal X,\mathcal U,\mathcal R,\phi,\mathcal X_0)$
with the following components (Definition~\ref{SI-def:rm}).
\begin{enumerate}
  \item[(i)] $\mathbf X=\{\mathbf X_1,\ldots,\mathbf X_n\}$ is a finite set of molecular species.
  \item[(ii)] $\mathcal X$ is the set of possible states $x$, each giving the level of every species.
  \item[(iii)] {$\mathcal U$ consists of right-continuous inputs
    $u:\mathbb T\to U$ with left limits, where $\mathbb T=\mathbb R_{\ge0}$
    and $U$ is a metric space with its Borel sets.}
  \item[(iv)] {$\mathcal R=\{\mathcal R_1,\ldots,\mathcal R_m\}$ contains $m$ reactions.
    Reaction $k$ consumes $\nu^-_{k,i}$ and produces $\nu^+_{k,i}$ molecules
    of $\mathbf X_i$. Its stoichiometric vector is $\nu_k=\nu_k^+-\nu_k^-$
    and its rate $\lambda_k(x,u(t))\ge0$ is a measurable function of the state and input value.}
  \item[(v)] $\phi(x)$ is the output measured in state $x$.
  \item[(vi)] {$\mathcal X_0$ is the nonempty set of admissible initial conditions.}
    These are concentration vectors in the deterministic model and probability
    distributions on count vectors in the stochastic model.
\end{enumerate}
\end{definition}

In the example, the only species in the machine is $\mathbf Y$. Its level
is both the state and the output, so $\phi(x)=x_Y$. The reactions are
$\emptyset\to\mathbf Y$ and $\mathbf Y\to\emptyset$. The input class
could consist of inducer pulses of different durations. The experiment
can start with no reporter or with an initial number of molecules that
varies across cells. The inducer acts through the synthesis rate throughout
the experiment.

\subsection*{Semantics of reaction machines}

For the reporter, we can follow the protein concentration or count the
synthesis and degradation events in one cell. We call these two descriptions
the deterministic and stochastic semantics of the machine.

\begin{definition}[Semantics]\label{def:main:sem}
Fix the input path $u$. For a random external input, assume independence
from the initial state and reaction clocks and condition on its path.
Each state space is invariant under its dynamics (Section~\ref{SI-si:det}).
\begin{enumerate}
  \item[(i)] In the \emph{deterministic semantics}, the concentration vector
  $c(t)$ is the unique global solution, for each $c_0\in\mathcal X_0$, of
  \begin{equation}\label{eq:main:ode}
    \dot c(t)=\sum_{k=1}^m \nu_k \lambda_k(c(t),u(t)), \qquad c(0)=c_0 .
  \end{equation}
  {Here $\lambda_k$ is the rate per unit volume. On each interval $[0,T]$,
  $c$ is the unique absolutely continuous solution for the given initial condition
  and input on that interval. The equation holds almost everywhere.}
  \item[(ii)] In the \emph{stochastic semantics}, the molecule counts $X(t)$ form a
  nonexplosive continuous-time Markov chain with initial law
  $\mu_0\in\mathcal X_0$. If $R_k(t)$ counts the firings of reaction $k$
  up to time $t$, then
  \begin{equation}\label{eq:main:counts}
    X(t)=X(0)+\sum_{k=1}^m \nu_k R_k(t).
  \end{equation}
  The \emph{propensity} $\lambda_k(x,u(t))$ is locally bounded in time
  for each state $x$. Given $X(t)=x$, the probability that reaction $k$
  fires in $[t,t+h)$ is $\lambda_k(x,u(t))h+o(h)$ as $h\downarrow0$
  for almost every $t$.
\end{enumerate}
The outputs are $\phi(c(t))$ and $\phi(X(t))$, respectively.
\end{definition}
For each reaction $k$, we obtain $R_k(t)$ by evaluating an independent
unit-rate Poisson process at the integral of its propensity from $0$ to $t$
(Section~\ref{SI-si:det})
\cite{AndersonKurtz2011}. We use stochastic simulation \cite{Gillespie1977}
with thinning for time-dependent synthesis rates (Section~\ref{SI-si:numerics}).

For a given input, the distribution $p(x,t)=\mathbb P(X(t)=x)$ of
molecule counts satisfies the \emph{chemical master equation} (CME)
at almost every $t$,
\[
  \dot p(x,t)=\sum_{k=1}^{m}\bigl[
  \lambda_k(x-\nu_k,u(t))p(x-\nu_k,t)-\lambda_k(x,u(t))p(x,t)\bigr].
\]
The two terms give the gain and loss of probability at $x$, starting
from $p(\cdot,0)=\mu_0$. The gain for reaction $k$ is zero if $x-\nu_k$ lies outside the
state space.

At constant input, a stationary distribution solves the CME with
$\dot p=0$. An irreducible, positive recurrent chain is ergodic.
From every initial state, its law converges in total variation to the
unique stationary distribution.

Expose one of two groups from the same population to a pulse. Once the
signals coincide, the two distributions obey the same CME but can still
differ. When does this difference vanish if the common signal varies
over time?

\subsection*{Mass-action reaction machines}

In the mass-action model of the reporter, doubling the volume at fixed
inducer concentration doubles the synthesis rate in molecules per unit time.

\begin{definition}[Mass-action reaction machines]
\label{def:main:ma}
  A reaction machine is a \emph{mass-action machine} with rate constants
  $\kappa_k : U \to \mathbb{R}_{\ge 0}$ and volume $\Omega > 0$ if
  \begin{enumerate}
    \item[(i)] in the deterministic semantics,
      \begin{equation}
      \label{eq:main:marate}
        \lambda_k(c, u)  =  \kappa_k(u) \prod_{i=1}^{n} c_i^{\nu_{k,i}^-} ,
      \end{equation}
    \item[(ii)] in the stochastic semantics,
      \begin{equation}
      \label{eq:main:prop}
        \lambda_k(x, u)  =  \Omega  \kappa_k(u) \prod_{i=1}^{n}
          \frac{x_i!}{(x_i - \nu_{k,i}^-)! \Omega^{\nu_{k,i}^-}} ,
      \end{equation}
      the product being zero when $x_i < \nu_{k,i}^-$ for some $i$.
  \end{enumerate}
\end{definition}

The order of reaction $k$ is the number $|\nu_k^-|=\sum_i\nu_{k,i}^-$
of molecules on the reactant side. In our mass-action constructions the
input acts through the rate coefficients $\kappa_k(u)$. Definition~\ref{def:main:rm}
also allows Hill or Michaelis--Menten kinetics for the internal species.

Table~\ref{SI-tab:main:massaction} illustrates equations~\eqref{eq:main:marate}
and~\eqref{eq:main:prop}. In the last row, two molecules of $\mathbf A$
bind to form a dimer. There are $x_A(x_A-1)$ ordered pairs of distinct
molecules, or half as many unordered pairs. With our convention each
unordered pair reacts at rate $2\kappa/\Omega$. Each firing removes two
free molecules of $\mathbf A$ and produces one dimer $\mathbf B$.

{
For mass action with locally bounded rate coefficients along a fixed
input, if $X(0)/\Omega$ converges in probability to $c_0$, then $X(t)/\Omega$
converges in probability to $c(t)$ uniformly on each finite interval
\cite{Kurtz1972} (Proposition~\ref{SI-prop:relation}).
A mean-square rate needs additional estimates, and a finite-interval bound
may grow with the observation time. If each reaction consumes at most one molecule
and $\mathbb E X(0)=\Omega c_0$, the mean concentration equals $c(t)$ at every
volume (Figure~2B). With two reactants, correlations can change the mean.
Some quantities remain exact, including differences preserved by annihilation
when their mean equations close (Lemma~\ref{SI-lem:exactmean}).
}
}%

\subsection*{Comparison with machines of computer science}

{
Each species in a stochastic reaction machine acts as a counter
(Box~2). Each firing changes the counts by fixed integer amounts.
A counter machine can select its next instruction by testing whether
a counter is zero \cite{Minsky1967}.

The program in Box~2 starts with its input stored in the counters.
In a cell, reactions compete to fire at random times, and an external
signal can change their rates throughout the experiment.

Can a reaction detect the absence of a species? Definition~\ref{def:main:rm}
allows $\emptyset\to\mathbf B$ to fire at rate $\alpha>0$ when $x_A=0$
and at rate zero when $x_A>0$. Under mass action, compare two admissible
states that differ only in the count of $\mathbf A$. By equation~\eqref{eq:main:prop},
increasing this count at fixed input and volume can only increase
a reaction rate or leave it unchanged. A single mass-action reaction therefore
has no direct zero test. Competing reactions can simulate the test with
a small probability of error \cite{SoloveichikCookWinfree2008}.

A counter machine can encode the ordered symbols of a tape or a stack
in integers \cite{Minsky1967}. The deterministic mass-action description
connects reaction machines to analog computation
\cite{BournezGracaPouly2017,Fages2017}. The rates of change are polynomial
in the concentrations, with coefficients that can depend on the input.
}

\subsection*{Operators}

{%
An \emph{operator} $F$ assigns an output signal $F(u)$ to each input
signal $u$ in a class $\mathcal U$. We write $F(u)(t)$ for the target
value at time $t$ (Figure~1A). Box~1 illustrates a delay, a low-pass
filter, a smooth threshold and an integral.

A reaction machine is \emph{causal}. If two signals agree through time
$t$, cells drawn from the same initial population have the same output
distribution at $t$ under either signal. The deterministic outputs also
agree for the same initial state. A centered moving average uses future
input values, so the two target values can already differ at $t$
(Box~1, panel~C). A single mean response cannot equal both values,
although it may lie within the prescribed tolerance of both.
Section~\ref{SI-si:modes} bounds the error from below.

We assess \emph{memory} by comparing
the outputs of two inputs that coincide over the recent past and differ before. The threshold
of Box~1 is memoryless, the filter gradually forgets old inputs, and
an integral retains the area of a past pulse indefinitely.

\emph{Positivity} matters because concentrations are nonnegative. A signed quantity
can be represented by a difference of two concentrations
\cite{OishiKlavins2011} or, when bounded below, by a known offset
that the observer subtracts.
}%

{
For the fading-memory approximation results, $\mathcal K$ consists of signals
$u:\mathbb R\to[0,u_{\max}]$ with a common Lipschitz bound. This means that
over any interval of duration $h$ the input can change by at most $Lh$,
with the same constant $L$ for all signals. The pulse experiments also use
ideal steps, which lie outside this approximation result.
}

{
\begin{definition}[Fading memory]
\label{def:main:fm}
Let $F$ be an operator on $\mathcal K$.
\begin{enumerate}
  \item[(i)] $F$ is \emph{causal} if $F(u_1)(t)=F(u_2)(t)$ whenever
    $u_1$ and $u_2$ agree on $(-\infty,t]$.
  \item[(ii)] $F$ is \emph{time invariant} if
    $F(u(\cdot+\tau))(t)=F(u)(t+\tau)$ for all $u\in\mathcal K$
    and $t,\tau\in\mathbb R$.
  \item[(iii)] $F$ has \emph{fading memory} if it is causal and time
    invariant and, for every output tolerance $\varepsilon>0$, there
    are a finite duration $T>0$ and an input tolerance $\delta>0$ such that
    \begin{equation}\label{eq:main:fm}
      \sup_{t-T\le s\le t}|u_1(s)-u_2(s)|\le\delta
      \quad\Longrightarrow\quad
      |F(u_1)(t)-F(u_2)(t)|\le\varepsilon
    \end{equation}
    for all $u_1,u_2\in\mathcal K$ and all $t\in\mathbb R$.
\end{enumerate}
\end{definition}
}

{
The same $T$ and $\delta$ work for all signals. Definition~\ref{SI-def:fadingmemory}
gives the equivalent weighted condition. The target may depend on $u$
before time zero. A machine started at time zero receives only $u|_{\mathbb T}$.
For $t\ge T$, inputs agreeing on $[0,t]$ give target values within $\varepsilon$.
An empty filter still needs time to fill. Starting in the remote past gives a
time-invariant response when the limit exists independently of the initial condition.

}

\subsection*{Computing an operator}

{%
{
A machine computes $F$ when its measured output follows $F(u)$ for every
input $u\in\mathcal U$ and every admissible start. Figure~2B compares the
deterministic response, the mean across cells and individual trajectories.
Write $\mathcal O(u)(t)$ for $\phi(c(t))$ in the deterministic semantics
and $\mathbb E[\phi(X(t))]$ in the \emph{mean semantics}, whenever the
expectation exists. For a reporter concentration target, the deterministic
output is $c_Y(t)$. In the stochastic model, $\phi(x)=x_Y$ gives the count
and $\phi_\Omega(x)=\phi(x)/\Omega$ gives the concentration. We then use
$\mathcal O(u)(t)=\mathbb E[\phi_\Omega(X(t))]$.
The machine \emph{computes $F$ on $\mathcal U$ with accuracy $\varepsilon$
and exponentially vanishing transient} if there are constants $\gamma,\eta>0$ with
}
\begin{equation}
\label{eq:main:acc}
  \bigl| \mathcal{O}(u)(t) - F(u)(t) \bigr|  \le  \varepsilon + \gamma  e^{-\eta t}
  \qquad \text{for all } u \in \mathcal{U} \text{, all initial conditions in }
  \mathcal{X}_0 \text{ and } t \ge 0 .
\end{equation}
{
The transient is at most $\gamma e^{-\eta t}$ for every admissible start.
For $\varepsilon>0$ the error is at most $2\varepsilon$ from time
$\eta^{-1}\log\max\{1,\gamma/\varepsilon\}$ onward (Figure~1B).
}

{
A reaction that senses the reporter in one cell responds to its fluctuating count.
For a scalar concentration target, assume the count has finite second moments.
A machine \emph{computes $F$ in mean square with accuracy $\varepsilon$ after time $T_0$} if
$\mathbb E[(\phi(X(t))/\Omega-F(u)(t))^2]^{1/2}\le\varepsilon$
for every $u\in\mathcal U$, initial law in $\mathcal X_0$ and $t\ge T_0$.
The mean-square error decomposes as
}
\begin{equation}
\label{eq:main:biasvar}
  \mathbb{E}\bigl[ ( \phi(X(t))/\Omega - F(u)(t) )^2 \bigr]
   =  \bigl( \mathbb{E}[\phi(X(t))]/\Omega - F(u)(t) \bigr)^2
     + \mathrm{Var}\bigl( \phi(X(t)) \bigr)/\Omega^2 ,
\end{equation}
{
the squared bias plus the variance (Figure~1C). For $N$ independent cells
with the same admissible initial law and a common fixed input, the average is
}
\[
  \bar Y_N(t)  =  \frac{1}{N} \sum_{i=1}^{N} \phi\bigl(X^{(i)}(t)\bigr),
\]
and its error obeys
\[
  \mathbb{E}\bigl[ ( \bar Y_N(t)/\Omega - F(u)(t) )^2 \bigr]
   =  \bigl( \mathbb{E}[\phi(X(t))]/\Omega - F(u)(t) \bigr)^2
     + \mathrm{Var}\bigl( \phi(X(t)) \bigr)/(N\Omega^2) .
\]
Averaging divides the variance by $N$ and leaves the deviation of the mean unchanged, and as
$N \to \infty$ the error tends to the squared deviation of the mean (Figure~1D).

}%

\begin{figure}[!htbp]
  \centering
  \includegraphics[width=\textwidth]{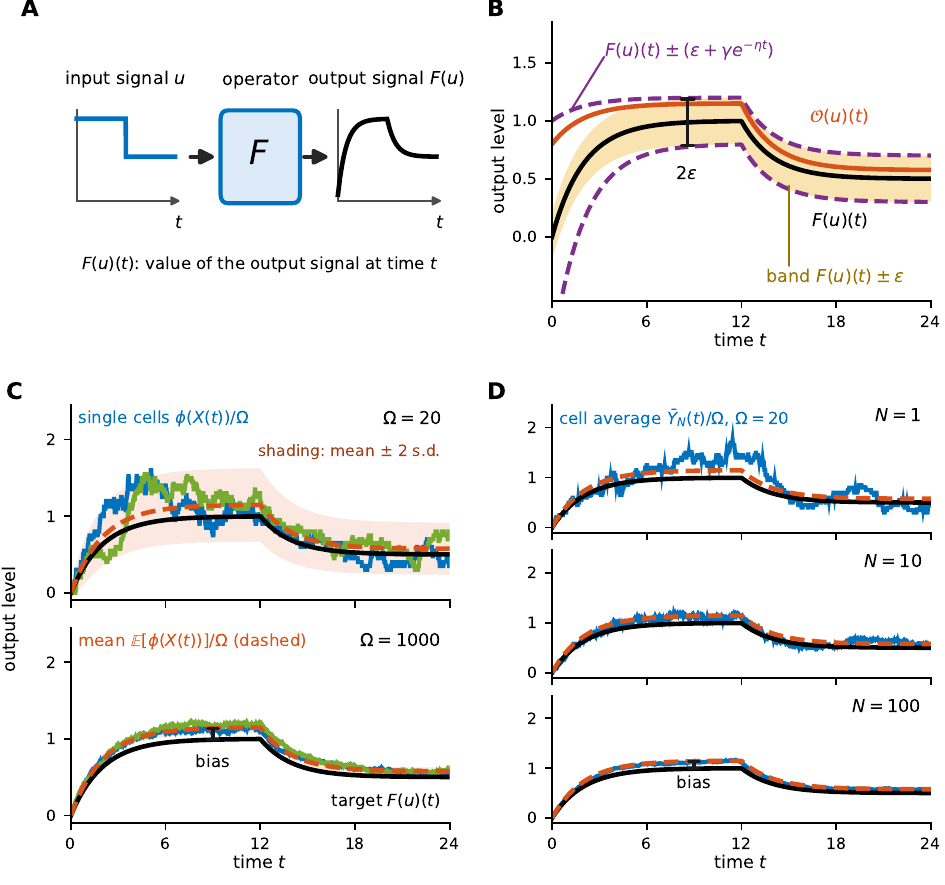}
  \caption{{Computing an operator. (A) $F$ maps an input signal $u$
to an output signal $F(u)$. (B) The machine starts away from the target.
Its error stays below $\varepsilon+\gamma e^{-\eta t}$ and enters the
band of half-width $\varepsilon$ in this example. (C) Individual cells
fluctuate around the mean (dashed). The fluctuations shrink with volume
$\Omega$. (D) Averaging $N$ independent cells divides the variance by
$N$ and leaves the bias unchanged. We illustrate this with an
immigration--death process whose gain differs from that of the target
filter. In (C) and (D) every cell starts empty.}}
  \label{fig:main:computing}
\end{figure}

\subsection*{Complexity notions for reaction machines}

{%
Computability theory asks which operators a machine can compute, and complexity theory asks
for the resources the computation consumes. For the machines of computer science the
classical resources are TIME, the number of elementary steps, SPACE, the number of
memory cells, and, for circuits, SIZE, the number of gates \cite{HartmanisStearns1965,Sipser2013,AroraBarak2009}, and Box~3 recapitulates
these notions and their adaptation to cells. A reaction machine computes continuously on a
signal, so its costs are functions of the horizon $T$ over which it runs and of the accuracy
$\varepsilon$ it must hold, rather than of an input size. We measure them on six axes. In
the following, $n_{\mathrm{s}}$ and $n_{\mathrm{r}}$ are the species and reaction
counts $n$ and $m$ of Definition~\ref{def:main:rm}. We take inputs in $\mathcal U$.
See Section~\ref{SI-sec:behaviors} (Definitions~\ref{SI-def:complexity}
and \ref{SI-def:population}). In the formulas below, the suprema over
inputs also include all admissible starting states or initial laws.
We convert deterministic reaction rates per unit volume to event rates
at volume $\Omega$.

SIZE is the pair $(n_{\mathrm{s}}, n_{\mathrm{r}})$. It is the analog of the size of a
circuit, the number of gates and wires that must be built \cite[Chapter~6]{AroraBarak2009},
and it counts the molecular species, such as genes, RNAs, proteins, enzymes and metabolites, and their interactions, that must be engineered or evolved.

SPACE is the largest total level of the state, the summed concentrations of a
deterministic machine and the expected number of molecules of a stochastic one,
\[
  \mathrm{SPACE}(T)  =  \sup_{u \in \mathcal{U}} \sup_{t \le T} \sum_i c_i(t)
  \qquad\text{and}\qquad
  \mathrm{SPACE}(T)  =  \sup_{u \in \mathcal{U}} \sup_{t \le T}
  \mathbb{E}\Bigl[ \sum_i X_i(t) \Bigr] .
\]
It is the analog of the memory of a sequential machine, the number of cells of tape it uses
\cite{HartmanisStearns1965,Sipser2013}, since a reaction machine stores its state in the
levels of its species. In the stochastic model, SPACE measures the largest expected number of molecules
present at any one time. In the deterministic model, it measures the largest sum
of concentrations.

TIME is the settling time of the computation at accuracy $\varepsilon$,
{
$\mathrm{TIME}(\varepsilon)$, the infimum of $T_0\ge0$ such that
$|\mathcal O(u)(t)-F(u)(t)|\le\varepsilon$ for all inputs, admissible starts
and $t\ge T_0$, with $\inf\emptyset=\infty$.
An error equal to $\varepsilon+\gamma e^{-\eta t}$, with $\gamma>0$,
satisfies \eqref{eq:main:acc} and exceeds $\varepsilon$ at every finite time.
For $\varepsilon>0$, a bound of the form \eqref{eq:main:acc} with
$\varepsilon/2$ in place of $\varepsilon$ guarantees a finite
$\mathrm{TIME}(\varepsilon)$.
Time complexity classically counts the steps of a sequential machine as a
}
function of the input size \cite{HartmanisStearns1965}. {Here the machine
processes a signal continuously. In the mean semantics, TIME concerns the mean
output. The output of an individual cell may still differ from the target
by more than $\varepsilon$.}

REACTS counts firing events over the observation window. For a fixed
input and start, write $J_k(t)=\Omega\lambda_k(c(t),u(t))$ in the
deterministic description and $J_k(t)=\mathbb E[\lambda_k(X(t),u(t))]$
in the stochastic description. Then
\[
 \mathrm{REACTS}(T)=\sup_u\int_0^T\sum_k J_k(t)\,dt .
\]
In a cell this is the largest expected number of firings.
Parallel reactions can increase the event count without changing
the settling time. Even at steady concentrations, production and
degradation can continue to consume resources.

Assigning a cost $e_k\ge0$ to each firing gives
\[
 \mathrm{POWER}_u(t)=\sum_{k:e_k>0} e_kJ_k(t),\qquad
 \mathrm{ENERGY}(T)=\sup_u\int_0^T\mathrm{POWER}_u(t)\,dt .
\]
The costs can represent fuel use, for instance the ATP required to
synthesize a protein \cite{LynchMarinov2015}. We define
$\mathrm{AVG\_POW}=\limsup_{T\to\infty}\mathrm{ENERGY}(T)/T$.
{For a fixed start and constant input, assume finite expected energy on every
finite interval. If expected firing rates converge to finite stationary values,
their cost-weighted sum gives the long-run average power for that input and start.}

{POPULATION measures how many cells a computation requires. Let
$\bar Y_N(t)$ be the average reporter count across $N$ independent cells
exposed to the same input. Averaging resembles both repeated runs of
a randomized computation \cite{Sipser2013} and replicate measurements
in an experiment. For a concentration target, the population
$\mathrm{POP}(\varepsilon,\delta;T_0)$ is the least $N$ such that}
$\mathbb{P}\bigl( | \bar Y_N(t)/\Omega - F(u)(t) | \le \varepsilon \bigr) \ge 1 - \delta$
{
for every input and admissible initial law at each $t\ge T_0$ separately.
If no such $N$ exists, we set $\mathrm{POP}(\varepsilon,\delta;T_0)=\infty$.
Definition~\ref{SI-def:population} also gives a mean-square criterion.
Proposition~\ref{prop:main:pop} bounds the required population.
}
Such averages are formed in a tissue, in a population of noisy intracellular oscillators
\cite{GuptaHeppKhammash2016}, in a bioreactor holding a cell population as in cybergenetics
\cite{Khammash2022,MiliasArgeitis2016,Zhao2018}, and in a microfluidic device
\cite{Uhlendorf2012,Lugagne2017}.
}%

\subsection*{{Problem statement}}

{
Given an operator $F$ on a signal class $\mathcal U$, we seek a machine
that achieves the accuracy in \eqref{eq:main:acc} in the specified semantics.
In the scalar construction the output is the concentration of one species
$\mathbf Y$. We model internal reactions by mass action and allow at most
two reactant molecules per event (Figure~2C). We use the following forms
}
\begin{equation}
\label{eq:main:grammar}
  \begin{gathered}
  \emptyset \to \mathbf{X}_1 , \quad
  \mathbf{X}_1 \to \emptyset , \quad
  \mathbf{X}_1 \to \mathbf{X}_2 , \quad
  \mathbf{X}_1 \to \mathbf{X}_1 + \mathbf{X}_2 , \quad
  {\mathbf{X}_1 + \mathbf{X}_1 \rightleftharpoons \mathbf{X}_2} , \\
  \mathbf{X}_1 + \mathbf{X}_2 \rightleftharpoons \mathbf{X}_3 , \quad
  \mathbf{X}_1 + \mathbf{X}_2 \to \emptyset , \quad
  \mathbf{X}_1 + \mathbf{X}_2 \to \mathbf{X}_1 + \mathbf{X}_3 ,
  \end{gathered}
\end{equation}
{
where $\mathbf X_1,\mathbf X_2,\mathbf X_3$ denote distinct species.
This \emph{admissible grammar} covers synthesis, degradation, conversion,
catalytic production, reversible dimerization and binding, annihilation and
catalyzed conversion. A protein can mature or bind another protein.
Each scalar input controls one \emph{entry reaction}
$\emptyset\to\mathbf X_{\mathrm{in}}$ with rate $f(u)$ per unit volume and propensity
$\Omega f(u)$. We take $f$ continuous and strictly increasing, of mass-action,
Michaelis--Menten or Hill type (Section~\ref{SI-sec:singleoutput}).
}
{
All other rate constants are independent of the input. Each species has at
most three synthesis reactions in total, counting basal, input-driven and
catalytic synthesis. Conversion and dissociation redistribute existing material.
In our construction one \emph{expression reaction} synthesizes each output.
In the monomolecular class a reporter may also arise solely by maturation.
We call machines obeying these rules admissible (see also \cite{BriatKhammash2023}).
}

\begin{figure}[!htbp]
  \centering
  \includegraphics[width=\textwidth]{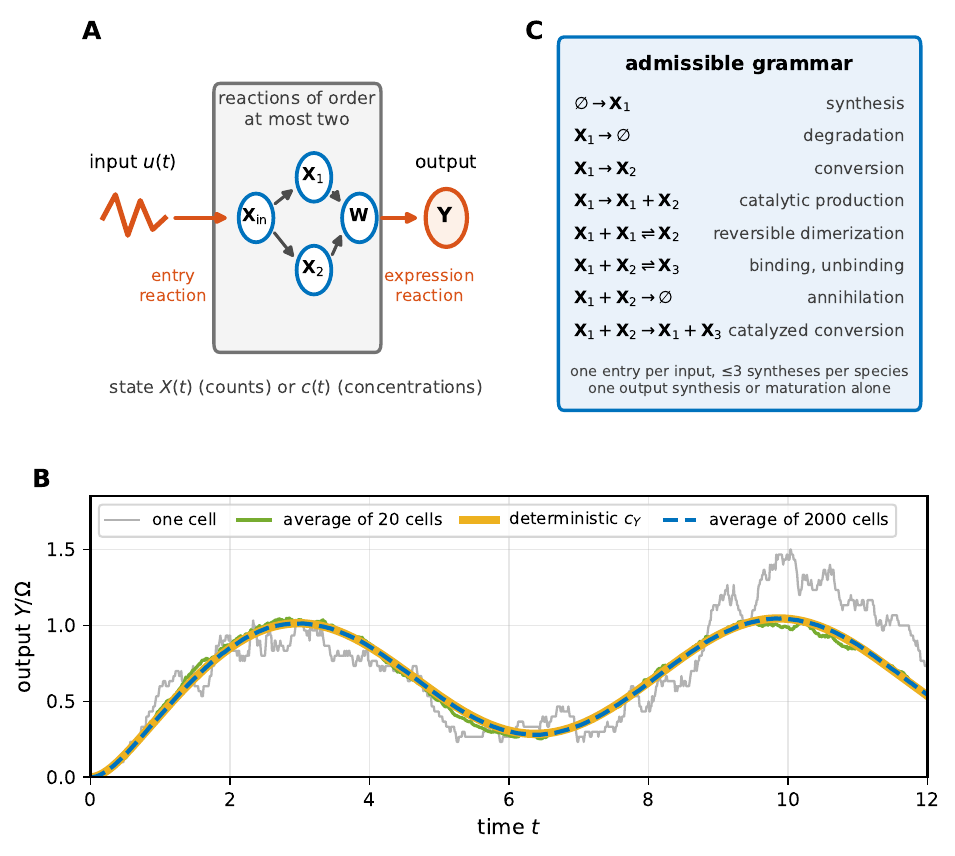}
  \caption{{Reaction machines. (A) A single input controls one entry reaction.
(B) A precursor $\mathbf X$ is synthesized, converted to $\mathbf Y$ or
degraded. The reporter $\mathbf Y$ also degrades. Starting empty at
$\Omega=30$, the four propensities in this order are $\Omega u(t)$, $2X$,
$X$ and $Y$, with $u(t)=1+0.8\sin(0.9t)$. The deterministic trace equals
the population mean because the rates are affine in the counts. One cell
and averages over 20 and 2000 cells illustrate sampling variability.
(C) Allowed reactions and synthesis limits.}}
  \label{fig:main:machines}
\end{figure}

\subsection*{Approximating uniformly positive responses with fading memory}

{
Can a single reporter follow a response that depends on several features
of the input history at once? We consider inputs in $\mathcal K$ and targets
with fading memory (Definition~\ref{def:main:fm}) \cite{BoydChua1985}.
A machine started empty at time zero receives only the restriction to
$\mathbb T$. The target values lie in $[F_{\min},F_{\max}]$ with $F_{\min}>0$.
}

The following result is proved in Section~\ref{SI-si:universality} of the Supplemental Information
(Theorem~\ref{SI-thm:singleoutput}).

\begin{theorem}[Universality under the admissible grammar]
\label{thm:main:univ}
  Assume that
  \begin{enumerate}
    \item[(i)] $F$ is an operator with fading memory on $\mathcal{K}$, with values in
      $[F_{\min}, F_{\max}]$ and $F_{\min} > 0$,
    \item[(ii)] $0 < \varepsilon < F_{\min}/2$,
    \item[(iii)] {$f$ is continuous, strictly increasing and of one of the three entry types above.}
  \end{enumerate}
  Then there are an admissible machine with output $\mathbf{Y}$ and constants
  $\gamma, \eta > 0$ such that, in the deterministic semantics and from the empty state,
  \begin{equation}
  \label{eq:main:univ}
    | c_Y(t) - F(u)(t) |  \le  \varepsilon + \gamma  e^{-\eta t}
    \qquad \text{for all } u \in \mathcal{K} \text{ and } t \ge 0 .
  \end{equation}
\end{theorem}

{
We choose the network and its rate constants once the target operator, the input
class and the accuracy are specified. The same network then works for every input
in this class. For example, after a time that is independent of the input, the
error remains below $2\varepsilon$ for all subsequent times.

The positive lower bound in Theorem~\ref{thm:main:univ} lets us construct
the readout using positive polynomials. A nonnegative target that reaches
zero also admits arbitrary absolute accuracy. Apply the theorem to
$F+\varepsilon/2$ with tolerance $\varepsilon/8$. By \eqref{eq:main:univ}, the absolute error $|c_Y(t)-F(u)(t)|$ is at most
$5\varepsilon/8+\gamma e^{-\eta t}$, where $\gamma$ and $\eta$ correspond to
the shifted target and the tolerance $\varepsilon/8$.
}

{
How closely does a single cell follow this deterministic response?
Section~\ref{SI-si:stochcompile} proves the following bounds.
}

\begin{proposition}[Stochastic semantics]
\label{prop:main:stoch}
{
Fix a machine and its rates as in the construction of Theorem~\ref{thm:main:univ}.
We allow reduced designs that omit binding complexes, enzymatic removal
or both. Start empty and let $Y(t)$ be the output count. For each $T>0$
there are constants $C(T),B(T)$ such that for all $u\in\mathcal K$ and $\Omega\ge1$,
}
  \begin{enumerate}
    \item[(a)] $\mathbb{E}\bigl[ \sup_{t \le T} | Y(t)/\Omega - c_Y(t) |^2 \bigr] \le
      C(T)^2/\Omega$,
    \item[(b)] {if the deterministic output satisfies \eqref{eq:main:univ}, then for $0\le t\le T$,}
      \begin{equation}
      \label{eq:main:ms}
        \mathbb{E}\bigl[ ( Y(t)/\Omega - F(u)(t) )^2 \bigr]^{1/2}
         \le  \varepsilon + \gamma  e^{-\eta t} + \frac{C(T)}{\sqrt{\Omega}} ,
      \end{equation}
    \item[(c)] {when the design omits both binding complexes and enzymatic
removal, $\mathbb E[Y(t)]/\Omega=c_Y(t)$ at all times and all positive volumes,}
    \item[(d)] {in both full and reduced designs,
$\sup_{0\le t\le T}|\mathbb E[Y(t)]/\Omega-c_Y(t)|\le B(T)/\Omega$.}
  \end{enumerate}
\end{proposition}

{
On a fixed observation interval, the mean concentration approaches
$c_Y$ with error at most of order $1/\Omega$. The root-mean-square
deviation of a single cell from $c_Y$ is at most of order $1/\sqrt{\Omega}$.
Increasing the volume leaves the error between $c_Y$ and the target
unchanged.

For the examples in Figure~3 the largest deterministic discrepancies
on the observation grid in $[1,4]$ were $0.00743$ for the quotient
and $0.02612$ for the cubic. At $\Omega=200$, variation across cells
accounted for most of the measured mean-square error
(Section~\ref{SI-si:num:single}).
}

\begin{figure}[!htbp]
  \centering
  \includegraphics[width=\textwidth]{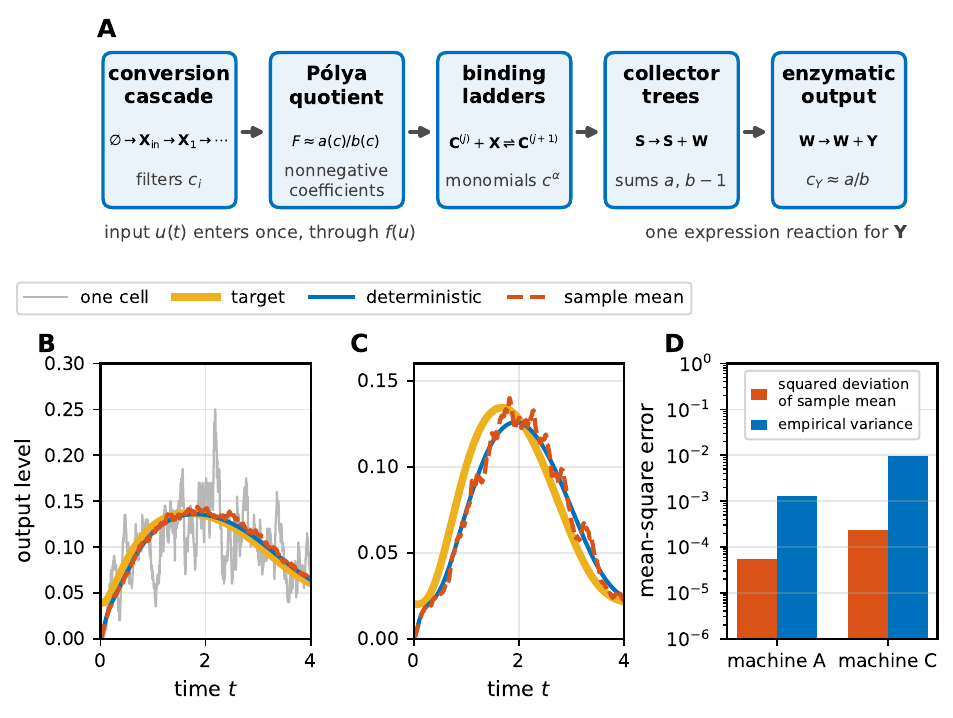}
  \caption{{Computing with a single reporter. (A) Five stages of
Theorem~\ref{thm:main:univ}. Write $c_{\mathrm{in}}$ and $c_1$ for the
concentrations in the isolated conversion cascade.
(B) Machine A approximates the quotient
$(0.04+c_{\mathrm{in}}^2+0.6c_1)/(1+2c_{\mathrm{in}})$ with six dynamic
species, one inert product and fifteen reactions.
(C) Machine C uses a trimer to approximate $0.02+8c_{\mathrm{in}}^2c_1$.
Both examples omit complex turnover. Means use 150 cells at $\Omega=200$.
(D) Mean-square error for machines A and C on the grid over $[1,4]$, split into the squared
deviation of the sample mean from the target and the variance across cells.}}
  \label{fig:main:universality}
\end{figure}

\subsection*{{Construction of the computing machine}}

{We build the admissible machine of Theorem~\ref{thm:main:univ} in five stages
(Figure~3A). We express time and concentration in fixed reference units
and use the corresponding dimensionless rate constants.}

\textbf{Stage 1, a cascade that remembers the input.} {Consider $m$ successive
conversions with positive conversion and degradation rates, as in protein maturation,}
\begin{equation}
\label{eq:main:cascade}
  \emptyset \xrightarrow{ f(u) } \mathbf{X}_{\mathrm{in}} \xrightarrow{ k_1 } \mathbf{X}_1
  \xrightarrow{ k_2 } \cdots \xrightarrow{ k_m } \mathbf{X}_m ,
  \qquad
  \mathbf{X}_i \xrightarrow{ \delta_i } \emptyset ,
\end{equation}
{
{where $i\in\{\mathrm{in},1,\ldots,m\}$. The exit rates are
$\mu_{\mathrm{in}}=\delta_{\mathrm{in}}+k_1$ and $\mu_i=\delta_i+k_{i+1}$
for $1\le i\le m$, with $k_{m+1}=0$. For the isolated cascade started empty,
$c_i(t)=\int_0^t K_i(t-s)f(u(s))ds$. With distinct exit rates the kernels
$K_i$ span the modes $e^{-\mu_i s}$. For an initially empty cascade, linear combinations of the concentrations give
exponentially weighted integrals of $f(u)$ over $[0,t]$, one for each distinct
exit rate. By choosing the number of stages and their exit rates, we can
approximate the target to any prescribed accuracy by a polynomial in the
corresponding integrals over the entire past. Omitting the input before time
zero adds an exponentially decaying term to the error bound
(Lemma~\ref{SI-lem:relaybank} and the proof of Theorem~\ref{SI-thm:singleoutput}).}
}

{
\textbf{Stage 2, a quotient of positive polynomials.}
Here $c$ denotes the isolated cascade concentrations. We approximate
the target on the reachable traces and extend the approximation to a
polynomial positive on the nonnegative orthant. A polynomial may be positive on the nonnegative orthant and still have negative
coefficients. Such coefficients cannot be used as reaction rate constants.
In Step 1 of the proof of Theorem~\ref{SI-thm:singleoutput}, we choose the
terms of highest degree so that the homogenized polynomial is strictly
positive on the entire standard simplex. P\'olya's theorem \cite{Polya1928} allows us to express
this polynomial as a quotient $a(c)/b(c)$ in which both polynomials have
nonnegative coefficients and $b(0)=1$. This lets synthesis
implement addition and enzymatic removal implement division.
}

{
\textbf{Stage 3, binding ladders for products.} Each monomial $c^\alpha = c_{i_1} \cdots
c_{i_d}$ of degree $d\ge2$ is represented by a ladder of reversible binding reactions with turnover,
}
\begin{equation}
\label{eq:main:ladder}
  \mathbf{X}_{i_1} + \mathbf{X}_{i_2}
  \underset{k_{\mathrm{off}}}{\overset{k_{\mathrm{on}}}{\rightleftharpoons}} \mathbf{C}^{(2)} , \qquad
  \mathbf{C}^{(j)} + \mathbf{X}_{i_{j+1}}
  \underset{k_{\mathrm{off}}}{\overset{k_{\mathrm{on}}}{\rightleftharpoons}} \mathbf{C}^{(j+1)} , \qquad
  \mathbf{C}^{(j)} \xrightarrow{ \delta_C } \emptyset ,
\end{equation}
{
whose top complex has concentration approximately
$(k_{\mathrm{on}}/k_{\mathrm{off}})^{d-1}c^\alpha$.
At fixed association and turnover rates, faster dissociation lowers the
upper bound on the concentration of cascade molecules held in complexes.
To compensate for the low concentration of the top complex, we multiply the
rate constant of the synthesis reaction it catalyzes by
$(k_{\mathrm{off}}/k_{\mathrm{on}})^{d-1}$.

\textbf{Stage 4, collector trees for weighted sums.}
A collector protein $\mathbf W_j$ is synthesized by at most three reactions
in total and degraded according to
}
\begin{equation}
\label{eq:main:tree}
  \dot c_{W_j}  =  \delta_w \Bigl( \beta_{j0} + \sum_{l \le 3} \beta_{jl}  s_l - c_{W_j} \Bigr) ,
\end{equation}
{
where the basal coefficient $\beta_{j0}$ and catalytic coefficients
$\beta_{jl}$ together have at most three nonzero entries.
The signals $s_l$ come from the cascade, rescaled complexes or earlier
collectors. By combining small sums in a tree, the roots $\mathbf W$ and
$\mathbf Z$ track $a(c)$ and $(\delta_f/\chi)(b(c)-1)$, respectively.
}

\textbf{Stage 5, an output stage with one expression reaction.} The output stage
\begin{equation}
\label{eq:main:output}
  \mathbf{W} \xrightarrow{ \delta_f } \mathbf{W} + \mathbf{Y} , \qquad
  \mathbf{Y} \xrightarrow{ \delta_f } \emptyset , \qquad
  \mathbf{Y} + \mathbf{Z} \xrightarrow{ \chi } \mathbf{Z} + \mathbf{Y}^\star , \qquad
  \mathbf{Y}^\star \xrightarrow{ \delta_\star } \emptyset ,
\end{equation}
gives $\dot c_Y = \delta_f c_W - c_Y ( \delta_f + \chi c_Z )$, so that {the output tracks the instantaneous equilibrium}
$\delta_f c_W / ( \delta_f + \chi c_Z ) \approx a(c)/b(c)$, with a single expression reaction and
an enzyme $\mathbf{Z}$ that degrades $\mathbf{Y}$ into an inert waste. Biologically,
$\mathbf{W}$ drives the expression of the output protein, and $\mathbf{Z}$ is an enzyme, such
as a protease, that inactivates it.

{
Once the polynomial approximation is fixed, we choose the dissociation
rate to limit sequestration and binding error, then the collector and
output rates to limit tracking error (Section~\ref{SI-si:universality}).
}

{
With several inputs, each $u^l$ drives a cascade through $f_l(u^l)$.
A complex can combine molecules from different cascades and serve
several reporters, each with one synthesis reaction. We can also integrate
a signed linear combination of the transformed inputs minus a nonnegative
constant, provided the integral stays bounded (Section~\ref{SI-si:mimoclass}).
}

{
\subsection*{When a cell loses the effect of a pulse}

{
We return to the general machines of Definition~\ref{def:main:rm}.
In Figure~\ref{SI-fig:memory}(a) the input controls a conversion. Expose one of two groups
from the same initial population to a pulse and then give both groups
the same signal. A persistent difference in mean outputs would indicate
memory of the pulse. Changing the initial law would test a different question.
}

\begin{definition}[Uniform forgetting]\label{def:main:esp}
Fix a set $E$ of count states that the reactions cannot leave. Every
admissible initial law must be supported on $E$. Assume nonexplosion from every $x\in E$ on every admissible
input segment. Write $P^u_{s,t}(x,\cdot)$ for the law at $t$ starting
from $x$ at $s$ under input $u$.
Total variation is the largest difference in probability assigned to the same event,
$\|\mu-\nu\|_{\mathrm{TV}}=\sup_A|\mu(A)-\nu(A)|$. The machine forgets
uniformly in total variation if
\[
 \delta(P^u_{s,t})=\sup_{x,y\in E}
 \|P^u_{s,t}(x,\cdot)-P^u_{s,t}(y,\cdot)\|_{\mathrm{TV}}
 \longrightarrow 0
\]
as $t-s$ grows, uniformly over signals and starting times.
\end{definition}

This is the uniform echo-state property in total variation. Consider, for instance, the reversible switch
$\mathbf X \rightleftharpoons \mathbf Z$ in Figure~\ref{SI-fig:memory}(a).
The total number of molecules $X(t)+Z(t)$ is conserved. Hence, two cells
with different initial totals remain distinguishable at all times, and the
total variation distance between their state distributions is equal to one.
We therefore restrict $E$ to the set of states with the same total number of
molecules, which is $20$ in this example.
The proof is in Theorems~\ref{SI-thm:expforget} and~\ref{SI-thm:fading}
and Corollary~\ref{SI-cor:tail}.
}
{
\begin{theorem}[Forgetting and pulse responses]\label{thm:main:forget}
Assume uniform forgetting in total variation.
\begin{enumerate}
\item[(a)] If two inputs agree from $t_0$ onward, their state laws at $t\ge t_0$
satisfy, for the shared transition kernel $P_{t_0,t}$,
\begin{equation}\label{eq:main:forget}
 \|\mu_t-\nu_t\|_{\mathrm{TV}}\le\delta(P_{t_0,t})\le Ce^{-a(t-t_0)}
\end{equation}
for some $C,a>0$ independent of the inputs and initial laws. The mean difference
for any bounded readout $g$ is at most $2\|g\|_\infty Ce^{-a(t-t_0)}$.
Only tail languages can be recognized (Box~2).
\item[(b)] On the full two-sided Lipschitz class $\mathcal K$, fix a reference
state in $E$. For each finite interval, assume that the final law from this
state depends continuously in total variation on the input segment in the
supremum norm. For bounded $g$, the mean at each fixed time $t$ converges
as the starting time tends to $-\infty$. The limit is independent of the initial law and
has fading memory. From any initial law on $E$ at time zero, the mean differs from
this limit by at most $2\|g\|_\infty Ce^{-at}$ for $t\ge0$.
\end{enumerate}
\end{theorem}

At fixed volume $\Omega$, the continuity assumption holds if the only
input-dependent propensity is a state-independent birth rate $\Omega f(u)$ with
continuous $f$. A switch with an abrupt activation threshold can forget
its initial state and still respond discontinuously to a small input change.
Theorem~\ref{SI-thm:fading} extends the argument to unbounded readouts such
as molecule counts when Wasserstein contraction, moment and input continuity
conditions hold.

\subsection*{Oscillations under constant input}

A machine is \emph{affine} if its mass-action reactions have order zero or one,
its first-order coefficients are fixed and its sources are bounded syntheses
with total rates $b_i(u)$ in molecules per unit time, including basal synthesis.
{Column $j$ of $A$ is the sum of $\kappa_k\nu_k$ over all first-order
reactions $k$ with reactant $\mathbf X_j$.}
{For finite initial mean counts, $m(t)=\mathbb E[X(t)]$ satisfies $\dot m=Am+b(u(t))$
almost everywhere. Source species have $b_i(u_0)>0$ for some input value $u_0$.}
Draw a link $j\to i$ if $i\ne j$ and $A_{ij}>0$. Let $\mathcal J$ index
exactly the source species and those reachable from them along these links.
For nonempty $\mathcal J$, let $\alpha$ be the largest real part of an eigenvalue
of the submatrix $A_{\mathcal J,\mathcal J}$ with rows and columns in $\mathcal J$.
The proof is in Theorem~\ref{SI-thm:affine}.
}
{
\begin{theorem}[Mean counts in affine machines]\label{thm:main:affine}
For an affine machine with finite initial mean counts,
\begin{enumerate}
\item[(a)] if $\mathcal J$ is nonempty and $\alpha<0$, for each $\alpha<\alpha'<0$
there is a constant $K(\alpha')$ such that two runs from the same initial law
with inputs agreeing on $[t-\tau,t]$, $0\le\tau\le t$, have mean vectors at
time $t$ differing in norm by at most $K(\alpha')e^{\alpha'\tau}$,
uniformly over the inputs, initial law, $t$ and $\tau$,
\item[(b)] if $\mathcal J$ is nonempty and $\alpha\ge0$, the norm of the mean vector
diverges under any constant input activating every source species,
\item[(c)] once the input is constant, a bounded mean vector converges.
\end{enumerate}
\end{theorem}

Under constant input, if all mean counts stay bounded, sustained oscillations
of a mean count require a reaction of order two under our grammar.
A signed difference of two growing mean counts can still oscillate.
Periodic forcing can sustain oscillations even in the stable first-order filter
$\dot m=-m+1+\sin t$. A separate limitation applies to integration of a positive constant.
The integral grows without bound, so a continuous readout on a compact state
space cannot track it at fixed accuracy (Proposition~\ref{SI-prop:unbounded}).
}

{
Figure~\ref{SI-fig:memory}(a) compares a reversible switch with an irreversible
latch. After the pulse, the state distributions of the two populations of reversible
switches converge to one another. For the irreversible latch, a unit pulse
lasting two time units induces switching with probability $1-e^{-2}$.
At zero baseline, no further switching occurs and the unexposed population
remains in its initial state. At a positive baseline, the probability of
switching eventually approaches one in both populations. The effect of the
pulse therefore vanishes.
Figures~\ref{SI-fig:main:boundary}A and \ref{SI-fig:main:boundary}B show a deterministic oscillator
encoded by differences of two pairs of concentrations. The total grows as
$e^t-1$ without annihilation. Adding annihilation to each pair leaves the
differences unchanged and keeps every individual concentration below $22$
for this drive (Section~\ref{SI-si:num:memory}).
}

{
\subsection*{A sequestration-based integrator is exact in mean}

\begin{definition}[Accumulator and balanced inputs]\label{def:main:acc}
For the transformed input $v=f(u)$, weight $\omega>0$ and offset $\rho\ge0$, define
\begin{equation}\label{eq:main:accu}
 I(u)(t)=\int_0^t(\omega v(s)-\rho)\,ds,\qquad t\ge0 .
\end{equation}
For $B>0$, balanced inputs form the class
$\mathcal K_B=\{u\in\mathcal K:\sup_{t\ge0}|I(u)(t)|\le B\}$.
\end{definition}
Two inputs that leave different accumulated values and then coincide preserve
that difference indefinitely. Let $I_j$ be given by \eqref{eq:main:accu} with
parameters $(\omega_j,\rho_j)$ and the same activation $f$ of a single input $u$
for all $j$. Suppose that one input keeps all these integrals bounded. Dividing
\eqref{eq:main:accu} by $\omega_j t$ and letting $t$ tend to infinity shows
that the time average of $f(u)$ converges to $\rho_j/\omega_j$ for every $j$.
Since the input is the same for all $j$, these ratios must coincide. Hence,
$I_j=(\omega_j/\omega_1)I_1$ for every input
(proof following Definition~\ref{SI-def:accumulator}).
One integral determines all the others.
}

\begin{figure}[!htbp]
  \centering
  \includegraphics[width=\textwidth]{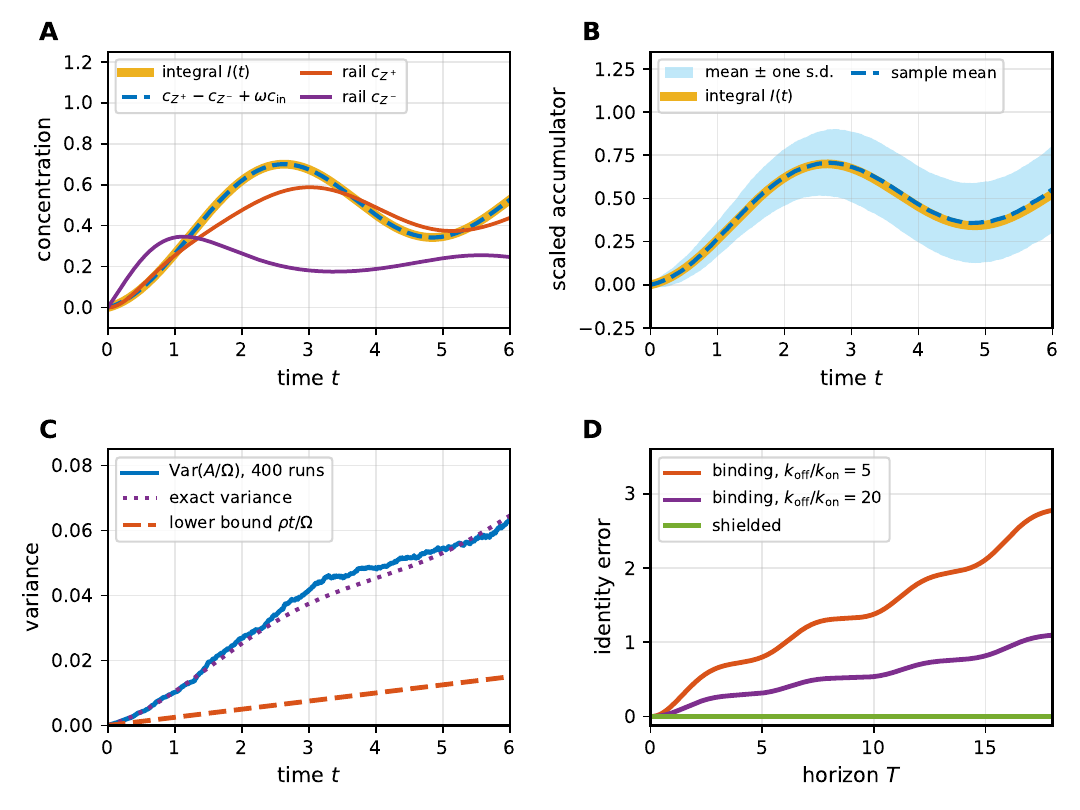}
  \caption{{A sequestration-based integrator driven through an entry species.} (A) Deterministic semantics under
  a balanced input: the rails stay bounded and $c_{Z^{+}} - c_{Z^{-}} + \omega c_{\mathrm{in}}$
  {equals $I(t)=I(u)(t)$ in \eqref{eq:main:identity}.} {In (B) and (C) we reconstruct
  $A/\Omega=(Z^+-Z^-+\omega X_{\mathrm{in}})/\Omega$ from the three molecule
  counts in each cell. (B) Sample mean of $A/\Omega$
  over $400$ cells at $\Omega=200$ with one sample standard deviation on either side, against $I(t)$.}
  {(C) Sample variance of $A/\Omega$, exact variance and lower bound
  $\rho t/\Omega$ from Theorem~\ref{thm:main:acc}(c) and
  Lemma~\ref{SI-lem:accumulator}(c). (D) Largest absolute difference between the two sides of
  \eqref{eq:main:identity} on the observation grid up to time $T$. We compare
  the entry species without binding (shielded) with two cases in which it
  forms a reversible dimer subject to degradation
  (Section~\ref{SI-si:num:beyond}).}}
  \label{fig:main:accumulators}
\end{figure}

{Oishi and Klavins \cite[Section~2.2]{OishiKlavins2011} represented a signed
integral by the difference between two molecular species, called rails.
Sequestration removes one molecule of each species and preserves their difference.
Here the input drives the integrator through an entry species.}
{
The accumulator adds a pair of rails to the cascade \eqref{eq:main:cascade},
\begin{equation}
\label{eq:main:rails}
  \mathbf{X}_{\mathrm{in}} \xrightarrow{ \omega \mu_{\mathrm{in}} } \mathbf{X}_{\mathrm{in}} + \mathbf{Z}^{+} ,
  \qquad
  \emptyset \xrightarrow{ \rho } \mathbf{Z}^{-} ,
  \qquad
  \mathbf{Z}^{+} + \mathbf{Z}^{-} \xrightarrow{ \kappa } \emptyset ,
\end{equation}
where $\mu_{\mathrm{in}} = \delta_{\mathrm{in}} + k_1$ is the exit rate of the entry species
(Figure~\ref{fig:main:accumulators}A). The entry species produces $\mathbf{Z}^{+}$ catalytically, at a rate
proportional to its own level, $\mathbf{Z}^{-}$ is synthesized at a constant rate, and
annihilation removes one molecule of each. In the deterministic semantics,
$\dot c_{\mathrm{in}} = v - \mu_{\mathrm{in}} c_{\mathrm{in}}$ and
$\tfrac{d}{dt}( c_{Z^{+}} - c_{Z^{-}} ) = \omega \mu_{\mathrm{in}} c_{\mathrm{in}} - \rho$, so that,
from the empty state,
\begin{equation}
\label{eq:main:identity}
  c_{Z^{+}}(t) - c_{Z^{-}}(t) + \omega  c_{\mathrm{in}}(t)  =  I(u)(t)
  \qquad \text{for all } t \ge 0 ,
\end{equation}
for $\mu_{\mathrm{in}},\kappa>0$. In the stochastic semantics, sequestration
preserves $A=Z^+-Z^-+\omega X_{\mathrm{in}}$. Its expected rate of change is $\Omega(\omega v-\rho)$,
so $\mathbb E[A(t)]=\Omega I(u)(t)$ at every volume (Lemma~\ref{SI-lem:accumulator}).
Both identities hold for all $u\in\mathcal K$, even if $I$ is unbounded.

The output must be a single species. On balanced inputs, this reporter
need only approximate the target for integral values in $[-B,B]$.
The construction of Theorem~\ref{thm:main:univ} uses binding reactions to sense
concentrations. Binding the entry species or either rail can change the free
concentrations in \eqref{eq:main:identity}. If a ladder binds the entry species with net withdrawal flux $\Phi_{\mathrm{bind}}$, the
left-hand side of \eqref{eq:main:identity} becomes
$I(u)(t) - \omega \int_0^t \Phi_{\mathrm{bind}}(s)  ds$, an error that can accumulate if bound material is lost. The construction therefore reads
these species through catalytic proxies,
\begin{equation}
\label{eq:main:proxy}
  \mathbf{Z}^{\pm} \xrightarrow{ \delta_p } \mathbf{Z}^{\pm} + \mathbf{P}^{\pm} ,
  \qquad
  \mathbf{X}_{\mathrm{in}} \xrightarrow{ \delta_p } \mathbf{X}_{\mathrm{in}} + \mathbf{P}_{\mathrm{in}} ,
  \qquad
  \mathbf{P}^{\pm}, \mathbf{P}_{\mathrm{in}} \xrightarrow{ \delta_p } \emptyset ,
\end{equation}
which preserve their sources. On balanced inputs each unloaded deterministic
proxy tracks its source within $L_P/\delta_p$, where $L_P$ bounds source derivatives.
The readout binds proxies and downstream species (Proposition~\ref{SI-prop:accumulator}).
}

{
For $t<0$, retain $u(t)$ and set $I(u)(t)=0$. Use the maximum norm for pairs
in Definition~\ref{def:main:fm}. Corollary~\ref{SI-cor:afterint} proves the following result.

\begin{theorem}[Fading memory after bounded integration]
\label{thm:main:acc}
  Assume that
  \begin{enumerate}
    \item[(i)] $I$ is given by \eqref{eq:main:accu} with an activation $f$ as in
      Theorem~\ref{thm:main:univ}, and $\mathcal K_B$ is nonempty,
    \item[(ii)] $F(u)(t)=H(u,I(u))(t)$ for $u\in\mathcal K_B$ and $t\ge0$,
      where $H$ has fading memory on the pairs $(u,I(u))$ and their time shifts,
      with values in $[F_{\min},F_{\max}]$, $F_{\min}>0$,
    \item[(iii)] $0<\varepsilon<F_{\min}/2$.
  \end{enumerate}
  Then there are an admissible machine with one entry $\emptyset\to\mathbf X_{\mathrm{in}}$,
  the pair \eqref{eq:main:rails} and output $\mathbf Y$, and constants $\gamma,\eta>0$ such that
  \begin{enumerate}
    \item[(a)] in the deterministic semantics and from the empty state,
      $| c_Y(t) - F(u)(t) | \le \varepsilon + \gamma e^{-\eta t}$ for all
      $u \in \mathcal{K}_B$ and $t \ge 0$,
    \item[(b)] in the stochastic semantics and from the empty state,
      $\mathbb E[A(t)]=\Omega I(u)(t)$ for all $u\in\mathcal K$, $t\ge0$
      and $\Omega>0$. For each $T>0$, the reporter satisfies \eqref{eq:main:ms}
      for $u\in\mathcal K_B$, $0\le t\le T$ and $\Omega\ge1$, with $C(T)$ for this machine,
    \item[(c)] from the empty state, for all $u\in\mathcal K$, $t\ge0$ and $\Omega>0$,
      \begin{equation}
      \label{eq:main:var}
        \mathrm{Var}(A(t)/\Omega)\ge\rho t/\Omega .
      \end{equation}
      For $\rho=0$ and $u\in\mathcal K_B$, $\mathrm{Var}(A(t)/\Omega)\le(2\omega+1)B/\Omega$.
  \end{enumerate}
\end{theorem}
}

{

Only $u$ is supplied externally. The entry species feeds both the integrator
and a chain chosen for $H$ and $\varepsilon$. Together with $I(u)(t)$, the
isolated chain's traces of $f(u)$ recover exponential traces of $I$ up to a
decaying transient. A sigmoid could combine $u$ with a recent average of $I$.

Within $H$ we can add or compose compatible fading-memory operators.
We approximate the whole target with one entry. With two inputs, reporters
can share both entries to detect high levels or a large accumulated difference
(Section~\ref{SI-si:mimoclass}).

In \eqref{eq:main:accu}, the activation $f$ may be a Hill function.
A constant error in the integrand gives an error in the integral that grows
linearly with time. If a filter still responds to an earlier pulse when
integration starts, its remaining response can leave a permanent offset in
the integral (see the discussion after Corollary~\ref{SI-cor:afterint}).

On balanced inputs the variance of $A/\Omega$ across cells grows linearly
up to a bounded remainder for $\rho>0$ and stays bounded for $\rho=0$
(Lemma~\ref{SI-lem:accumulator}, Figures~\ref{fig:main:accumulators}B and \ref{fig:main:accumulators}C).
Keeping the standard deviation below $\sigma$ through $T$ requires
$\Omega\ge\rho T/\sigma^2$. For $\rho>0$ at fixed volume, the variance
of the total rail count also grows asymptotically linearly
(Proposition~\ref{SI-prop:railsum}). The reporter bound holds on each fixed horizon.
Figure~\ref{fig:main:accumulators}D shows the effect of losing bound entry molecules.
}

\subsection*{{The monomolecular class}: Poisson marginals and shared input capacity}

{
When each incoming molecule moves independently through the network,
we can determine the full distribution of the reporter count at any given time.
}

\begin{definition}[Monomolecular machines]
\setlength{\emergencystretch}{1em}
\label{def:main:mono}
{
A \emph{monomolecular} machine has finitely many species, one entry
$\emptyset\to\mathbf X_{\mathrm{in}}$ at rate $\Omega f(u(t))$ with $f$ as in
Theorem~\ref{thm:main:univ}, conversions $\mathbf A\to\mathbf B$ and losses
$\mathbf A\to\nobreak\emptyset$ at constant per-molecule rates, and optional constitutive
births at constant rates proportional to $\Omega$. Conversions may form cycles.
Write $\delta_Y$ for the total exit rate from the reporter $\mathbf Y$,
including onward conversions.
}
\end{definition}

\begin{figure}[!htbp]
  \centering
  \includegraphics[width=\textwidth]{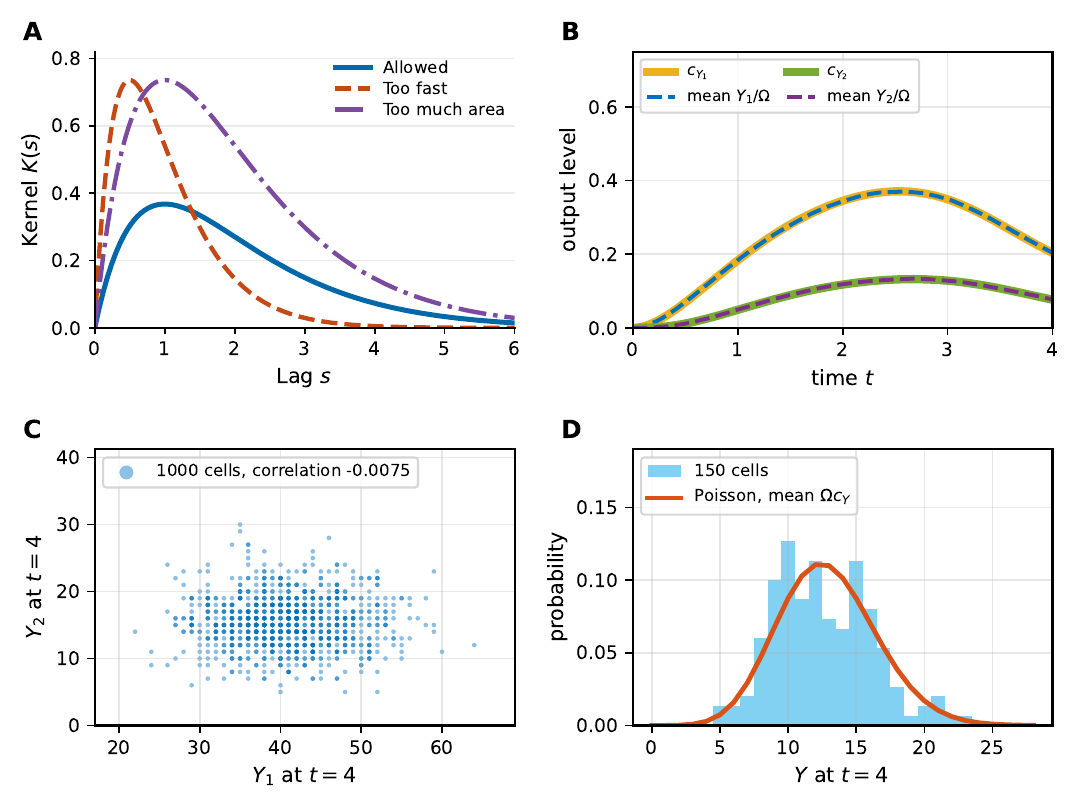}
  \caption{{Capacity and fluctuations of maturation reporters.
(A) At unit exit rate and without a return path, $se^{-s}$ is attainable,
$4se^{-2s}$ decays too fast and $2se^{-s}$ has twice the allowed area
(Figure~\ref{SI-fig:capacity}). (B) Two branches sharing one precursor.
Deterministic traces and means over 1000 cells at $\Omega=200$.
(C) Counts in those cells at $t=4$.
(D) A separate reporter with exit rate four and two maturation routes.
Counts in 150 cells at $t=4$ and $\Omega=200$ compared with the Poisson law.}}
  \label{fig:main:exact}
\end{figure}

{
Let $K(s)$ be the probability that a precursor occupies the reporter
state at age $s$. At exit rate $\delta>0$, a fraction $e^{-\delta h}$ of
those present stay for at least another time $h$. Later arrivals and
returns can raise occupancy. Each visit lasts $1/\delta$ on average,
so $\delta\int K$ equals the expected number of visits. Without a return
path this is the probability of ever reaching the reporter.
A nonnegative integrable kernel passes the \emph{capacity test} if it has
a right-continuous representative satisfying
\begin{equation}
\label{eq:main:capacity}
 K(s+h)\ge e^{-\delta h}K(s)\quad(s,h\ge0),
 \qquad \delta\int_0^\infty K(s)\,ds\le1 .
\end{equation}
For a smooth kernel the first test requires nonnegative arrival flux
$K'+\delta K$. The second can fail if molecules return. Figure~\ref{fig:main:exact}A
illustrates both restrictions. Corollary~\ref{SI-cor:exactsingle} proves the following result.
}

\clearpage
\begin{theorem}[{The monomolecular class}]
\label{thm:main:exact}
{
Fix a monomolecular machine and the input. Start with independent
Poisson counts, possibly all zero, independent of the input and reaction
clocks. Set $v=f(u)$ and $c(0)=\mathbb E X(0)/\Omega$. Then
}
  \begin{enumerate}
    \item[(a)] {at each fixed time $t$ and volume $\Omega$, the species counts are
      independent Poisson variables, $Y(t)$ has mean $\Omega c_Y(t)$, and for every
      deterministic target $g$,}
      \begin{equation}
      \label{eq:main:poisson}
        \mathbb{E}\bigl[ ( Y(t)/\Omega - g(t) )^2 \bigr]
         =  \bigl( c_Y(t) - g(t) \bigr)^2 + \frac{c_Y(t)}{\Omega} ,
      \end{equation}
{
    \item[(b)] $c_Y(t)=g_{\mathcal M}(t)+\int_0^t K(s)v(t-s)\,ds$. The input-independent
      baseline $g_{\mathcal M}(t)\ge0$ comes from initial molecules and constitutive births.
      The first inequality in \eqref{eq:main:capacity} holds at $\delta_Y$.
      Both hold if $\delta_Y>0$ and no conversion cycle contains $\mathbf Y$,
    \item[(c)] at fixed $\delta_Y>0$, machines without such a cycle approximate
      a kernel arbitrarily closely in integrated absolute error exactly when
      it passes the capacity test at $\delta_Y$.
}
  \end{enumerate}
\end{theorem}

{
Among precursors that reach a distinct reporter, the time to first
arrival has a phase-type distribution \cite{BriatKhammash2020Delays}
(Section~\ref{SI-si:exacttier}). Maturation branches approximate even
sharply timed arrivals. For a kernel passing the test and constant $g_0\ge0$,
we can approximate $g_0+\int_0^\infty K(s)v(t-s)\,ds$ by $\mathbb E[Y(t)/\Omega]$
from an empty start to arbitrary accuracy up to a decaying transient for all
$u\in\mathcal K$. With a common initial law, raising the input pointwise cannot
lower the mean. In the catalytic construction of Theorem~\ref{thm:main:univ},
for a prescribed input and empty start, the reporter count variance exceeds
its mean whenever that mean is positive (Proposition~\ref{SI-prop:volumelimit}(f)).
}

{
For $p$ inputs, retain the conversions, losses and constitutive births
of Definition~\ref{def:main:mono}. Use one entry per signal at rate $\Omega v^l$,
$v^l=f_l(u^l)$, and $q$ distinct reporters with total exit rates $\delta_k$.
Let $K_{kl}(s)$ be the probability that a molecule entering through
input $l$ occupies reporter $k$ at age $s$.
Use the same initial law for all inputs and $c(0)=\mathbb E X(0)/\Omega$.
Corollary~\ref{SI-cor:mimoexact} proves the following result.
}

\begin{proposition}[Shared input capacity]
\label{prop:main:mimoexact}
{
For this monomolecular machine, fix the inputs. Choose independent Poisson initial counts independently
of the reaction clocks. Then
}
  \begin{enumerate}
    \item[(a)] at each fixed time and volume the species counts are independent
      Poisson variables, and each $Y_k$ satisfies \eqref{eq:main:poisson},
    \item[(b)] $c_{Y_k}(t)=g_k(t)+\sum_l\int_0^t K_{kl}(s)v^l(t-s)\,ds$,
      with input-independent $g_k(t)\ge0$. Each $K_{kl}$ satisfies the
      first inequality in \eqref{eq:main:capacity} at $\delta_k$, and both
      if $\delta_k>0$ and no conversion cycle contains $\mathbf Y_k$,
    \item[(c)] if all $\delta_k>0$ and no nonempty conversion path leads
      from a reporter to itself or another reporter, then for each input $l$,
      \begin{equation}
      \label{eq:main:budget}
        \sum_{k=1}^{q} \delta_k \int_0^\infty K_{kl}(s)  ds  \le  1 ,
      \end{equation}
    \item[(d)] {at fixed positive exit rates, the capacity test for each $K_{kl}$ at
      $\delta_k$ and \eqref{eq:main:budget} for each input suffice for simultaneous
      approximation in integrated absolute error under the path restriction in (c).}
  \end{enumerate}
\end{proposition}

{
With mutually exclusive branches, the probabilities of reaching the
reporters sum to at most one. With sequential maturation both can equal
one. At any given time, a molecule can occupy at most one reporter state.
For fixed inputs and under the Poisson assumptions of
Proposition~\ref{prop:main:mimoexact}, independent routing separates the
molecules into independent Poisson populations according to the state they
occupy at that time. This applies to both mutually exclusive branches and
sequential maturation. In Figures~\ref{fig:main:exact}B and \ref{fig:main:exact}C the branch probabilities
are $15/26$ and $10/26$ and the sample correlation is $-0.0075$.
}

{
For the separate single reporter with $\delta_Y\int K=7/12$, the
mean-square error averaged over the grid in $[1,4]$ was $5.46\times10^{-4}$ against a predicted
$5.38\times10^{-4}$. At the final time the Fano factor, the variance of the reporter count divided by its mean, was $1.024$
(Figure~\ref{fig:main:exact}D{, Figure~\ref{SI-fig:singleoutput}} and Section~\ref{SI-si:num:single}).
}

\subsection*{The cost of computing}

{How many molecules and reaction events suffice for a prescribed
accuracy, and how long must we wait before using the output? We apply
the six complexity measures of Box~3 to the construction of
Theorem~\ref{thm:main:univ}.}

{
In Theorem~\ref{thm:main:univ}, the chain \eqref{eq:main:cascade} has $m$
conversions and $m+1$ species including the entry. Lemma~\ref{SI-lem:cascadelength}
gives a sufficient $m$ for error $\varepsilon/8$ with a polynomial in full-history traces.
It uses the target's memory window and input tolerance at accuracy
$\varepsilon/16$, the input range and rate of change, and the entry response.
Near saturation, the entry rate can be less sensitive to $u$ than for $f(u)=u$.
Let $\Gamma$ be the set of distinct monomials
in $a$ and $b$, with largest degree $d_{\max}$.
}

The following result is proved in Section~\ref{SI-si:resources} (Proposition~\ref{SI-prop:resources}).

\begin{proposition}[Costs of the construction]
\label{prop:main:costs}
{
Fix $k_{\mathrm{on}},\delta_C>0$. With $\chi=\delta_f$ and sufficiently large
$k_{\mathrm{off}}$, the machine in Theorem~\ref{thm:main:univ} can be chosen to satisfy
the bounds below from an empty start. Stochastic bounds use $\Omega\ge1$ and fixed $T>0$.
}
  \begin{enumerate}
    \item[(a)] {its $\mathrm{SIZE}$ is} at most $m + (d_{\max} + 2) |\Gamma| + 3$ species and
      $2m + (3 d_{\max} + 8) |\Gamma| + 6$ reactions,
    \item[(b)] {stochastic $\mathrm{SPACE}(T)\le\Omega S+C_S(T)$,
where $S$ bounds the total deterministic concentration,}
    \item[(c)] {deterministic $\mathrm{TIME}$ at accuracy $2\varepsilon$ is at most}
{
$\eta^{-1}\log\max\{1,\gamma/\varepsilon\}$, where $\gamma,\eta$ are the
constants of the exponential transient bound,
}
    \item[(d)] {at every time, the deterministic firing rate satisfies}
      \begin{equation}
      \label{eq:main:flux}
        \Omega \sum_k \kappa_k(u) \prod_i c_i^{{\nu_{k,i}^-}}
         \le  \Omega \bigl( \Phi_0 + \delta_w \Phi_1 + \delta_f \Phi_2 \bigr) ,
      \end{equation}
      {with $\Phi_i$ independent of $k_{\mathrm{off}},\delta_w,\delta_f$
for fixed bank, polynomial coefficients, tree, $k_{\mathrm{on}}$ and $\delta_C$.
Output decay alone contributes at least $\Omega\delta_f F_{\min}/4$
once $\gamma e^{-\eta t}\le F_{\min}/4$,}
    \item[(e)] {stochastic $\mathrm{REACTS}(T)\le
[\Omega(\Phi_0+\delta_w\Phi_1+\delta_f\Phi_2)+C_R(T)]T$.
The constants $C_S(T),C_R(T)$ can depend on all design rates.}
  \end{enumerate}
\end{proposition}

\begin{figure}[!htbp]
  \centering
  \includegraphics[width=\textwidth]{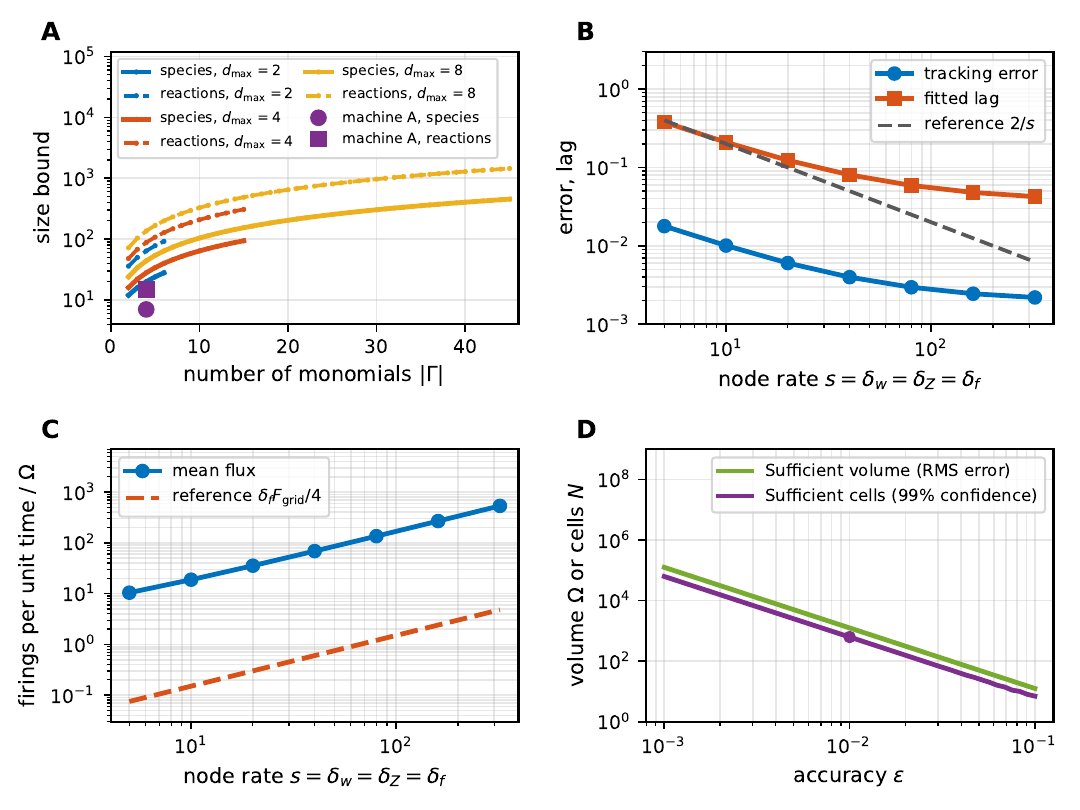}
  \caption{The cost of computing. {(A) Size bounds for one conversion.
Each curve stops at the maximum possible number of monomials for its
degree. Points for machine A in Figure~3B give its actual size.
(B) Maximum grid error and fitted lag for this example when its rates}
{
$\delta_w=\delta_Z=\delta_f=\chi=s$ increase together, with enzyme
synthesis coefficient $2s$ and fixed binding rates. The dashed line
shows $2/s$ for comparison. (C) Mean firing rate per unit
}
{volume and the reference}
{$\delta_f F_{\mathrm{grid}}/4$, using the minimum target on the observation grid.}
  (D) For the Poisson reporter, sufficient volume for single-cell root-mean-square
  error $\varepsilon$ and sufficient population at $\Omega=200$ for error at most
  $\varepsilon$ with confidence $0.99$ at each time (Proposition~\ref{prop:main:pop}).}
  \label{fig:main:costs}
\end{figure}

{
At most $\binom{m+1+d_{\max}}{m+1}$ monomials can appear (Figure~\ref{fig:main:costs}A).
SIZE depends on the degree $d_{\max}$ after conversion to nonnegative
coefficients \cite{PowersReznick2001}. Bounding $m$ leaves $d_{\max}$ unspecified,
so the target and tolerance alone do not give an explicit SIZE bound here.
For a fixed design and horizon, expected molecule and firing counts differ
from volume-scaled deterministic predictions by bounded amounts as volume grows.

For this design, $\Omega\ge\max\{1,C(T)^2/\varepsilon_{\mathrm{cell}}^2\}$
suffices to limit root-mean-square deviation from the deterministic
trace to $\varepsilon_{\mathrm{cell}}$ on $[0,T]$.
{For a monomolecular machine started empty, the exact volume threshold for meeting
the pointwise root-mean-square tolerance for all inputs and all $t\in[0,T]$ is
$\sup_{u,\,t\le T}c_Y(t)/\varepsilon_{\mathrm{cell}}^2$
(Theorem~\ref{thm:main:exact}).}
}
{
When several outputs use the same monomial, they can share its ladder.
Each output adds
}
{
up to two collector trees and one output stage (Proposition~\ref{SI-prop:mimogrammar}).
Machine A in Figure~3B omits complex turnover and waste degradation.
Raising the node rates from $5$ to $320$ reduces the fitted lag from $0.3785$
to $0.0425$ and raises the mean firing rate per unit volume from $10.43$ to
$535.23$ (Figures~\ref{fig:main:costs}B and \ref{fig:main:costs}C). The lag describes one signal. Settling time
covers all admissible inputs. For finite REACTS, ENERGY is at most REACTS
times the largest cost per firing.
}

{
{For a common input and initial law, averaging independent cells reduces the
variance while preserving the bias. The following bound applies separately at each observation time
(Section~\ref{SI-sec:behaviors}).}
}

{
\begin{proposition}[Population]\label{prop:main:pop}
For independent cells, suppose the absolute bias of $Y(t)/\Omega$ is at most
$\beta<\varepsilon$ and its variance at most $\sigma^2$ for all inputs, admissible
initial laws and $t\ge T_0$. For $0<\delta<1$,
\begin{equation}\label{eq:main:pop}
 \mathrm{POP}(\varepsilon,\delta;T_0)
 \le\max\left\{1,\left\lceil\frac{\sigma^2}{\delta(\varepsilon-\beta)^2}\right\rceil\right\}.
\end{equation}

\end{proposition}
Averaging $N$ independent cells reduces the variance to at most
$\sigma^2/N$, giving \eqref{eq:main:pop} by Chebyshev's inequality.
Measuring more cells cannot correct a lag in the mean reporter
concentration. The mean-square error of the population average is the sum of its variance
and the squared bias. Hence, if the absolute bias exceeds $\varepsilon$ at
any $t\ge T_0$, the mean-square error exceeds $\varepsilon^2$ at that time
for every population size.
For the machine of Theorem~\ref{thm:main:univ} started empty,
Section~\ref{SI-si:implementationpop} uses Proposition~\ref{prop:main:stoch}
to bound both bias and variance over a fixed observation window.
If the bias bound is below the requested tolerance, these estimates
give a sufficient number of cells at each observation time.
For this construction with positive degradation, the reaction rates
bound the variance at all times.
Extending the guarantee to all $t\ge T_0$ requires a separate bias bound.

For example, a reporter starts empty, receives molecules at rate $\Omega b(t)$
with $0\le b(t)\le1/8$, and loses each at unit rate. Independent survival of
Poisson arrivals gives a Poisson count with mean $\Omega g(t)$, where
$g(t)=\int_0^t e^{-(t-s)}b(s)ds\le1/8$. The concentration has zero bias for
this target and variance at most $1/(8\Omega)$. At $\Omega=200$, $625$ cells
suffice for accuracy $0.01$ with probability at least $0.99$ at each observation
time (Figure~\ref{fig:main:costs}D). This is an upper bound on the number required.
}

\subsection*{Consequences for automated circuit design}

{
Automated design methods search a library of reactions for a circuit
that meets a dynamic specification. GenAI-Net \cite{FiloRossiFangKhammash2026} uses a learned policy to add
reactions to a network. It evaluates dose responses and deterministic
adaptation using time-weighted tracking errors and scores oscillators
using autocorrelation. Here we bound two unweighted tracking losses
for positive fading-memory targets under the assumptions of
Theorem~\ref{thm:main:univ}. We consider the deterministic response
from the empty state (Figure~\ref{SI-fig:main:design}).
}

{
We integrate \eqref{eq:main:univ} and its square over $[0,T]$, using
$(\varepsilon+\gamma e^{-\eta t})^2\le 2\varepsilon^2+2\gamma^2 e^{-2\eta t}$.
}

\begin{corollary}[Attainable loss]
\label{cor:main:loss}
  Assume that the machine is the one of Theorem~\ref{thm:main:univ}. Then, for every input
  $u \in \mathcal{K}$ and every horizon $T > 0$,
  \begin{equation}
  \label{eq:main:loss}
    \int_0^T | c_Y(t) - F(u)(t) |  dt  \le  \varepsilon T + \frac{\gamma}{\eta} ,
    \qquad
    \int_0^T ( c_Y(t) - F(u)(t) )^2  dt  \le  2 \varepsilon^2 T + \frac{\gamma^2}{\eta} .
  \end{equation}
\end{corollary}

{
The upper limits of the losses per unit time as $T\to\infty$ are at most
$\varepsilon$ and $\varepsilon^2$, respectively. Indeed, expanding the
square before integrating gives exponentially decaying terms whose
integrals remain bounded. Since $\gamma$ and $\eta$ can depend on the
chosen machine, these bounds do not guarantee arbitrarily small losses
for fixed $T$ as $\varepsilon$ decreases. Figure~\ref{SI-fig:main:design}A gives a separate numerical
comparison for one input (Section~\ref{SI-si:num:single}).

Failure of a heuristic search alone does not establish infeasibility.
To rule out a representation problem, it suffices to exhibit a circuit
that meets the loss threshold for the specified inputs, initial conditions
and horizon, with a topology, rates and resource requirements allowed
by the search. A size bound alone does not suffice.
}

{
\subsection*{Interpreting reporter measurements}

To compute a ratio of constant inputs $u_1,u_2>0$, consider a reporter
produced at rate $u_1$ per unit volume and removed at rate $\theta u_2$
per molecule, where $\theta>0$. Control of removal by the second input
is allowed by Definition~\ref{def:main:rm} and lies outside the
single-entry grammar of Theorem~\ref{thm:main:univ}. The deterministic concentration tends to
$u_1/(\theta u_2)$. This ratio is also the stationary mean concentration
and, almost surely, the long-time average concentration in one cell
(Section~\ref{SI-si:antithetic}). A cell can average $2.5$ molecules even though every snapshot
shows a whole number.

In affine machines, a bounded mean vector converges under constant input
(Theorem~\ref{thm:main:affine}(c)). Periodic input can sustain oscillations.
For a prescribed input and independent Poisson initial counts,
monomolecular machines with the same positive mean reporter count
$\Omega c_Y(t)$ have the same coefficient of variation
$(\Omega c_Y(t))^{-1/2}$ (Theorem~\ref{thm:main:exact}(a)).
For a fixed monomolecular machine and initial distribution, increasing
the input pointwise cannot lower the mean reporter count when the entry
rate increases with the input. The mean can still rise and fall over time.
}

{
A short experiment can miss an error in integration. If sensing
withdraws an additional net flux $\Phi_{\mathrm{bind}}$ from the entry
species without compensation, the left-hand side of
\eqref{eq:main:identity} changes by
$-\omega\int_0^t\Phi_{\mathrm{bind}}(s) ds$.
The catalytic proxies in \eqref{eq:main:proxy} avoid this withdrawal.
}

\pdfbookmark[0]{Discussion}{main-discussion}
\section*{Discussion}

Cells process signals with networks of reactions whose outputs are the levels of molecular
species, and these networks are connected to one another as building blocks. We have asked
which input-output behaviors such a building block can implement within the constraints of
biochemistry, how accurately, and {with which resources}. For inputs with
prescribed bounds on magnitude and rate of change, mass-action networks with
at most bimolecular reactions can approximate any uniformly positive operator
with fading memory. For each target and accuracy, the same network, started
empty, achieves this accuracy in the deterministic concentration of one output
species after a transient common to all admissible inputs. For a fixed design and finite observation
interval, the root-mean-square deviation of the single-cell concentration
from this response is bounded by a constant times the inverse square root
of the volume
{
(Theorem~\ref{thm:main:univ} and Proposition~\ref{prop:main:stoch}).
Under uniform forgetting in total variation, a pulse leaves no permanent effect
on the mean of a bounded readout (Theorem~\ref{thm:main:forget}).
The sequestration-based integrator with its entry correction is exact in mean.
With positive offset on balanced inputs the variance of the corrected difference grows with time
(Theorem~\ref{thm:main:acc}).
}
{
With a Poisson start, independent acyclic routing yields Poisson counts
at each time. The reporter lifetime constrains both the shape and area
of the kernel (Theorem~\ref{thm:main:exact}). We bound the numbers of molecules
and reaction events in our constructions. When the bias is smaller than the
prescribed tolerance, a variance bound gives a sufficient number of independent
cells for a specified confidence at each observation time (Propositions~\ref{prop:main:costs} and \ref{prop:main:pop}).
}

{In the discrete models of stable computation
\cite{AngluinAspnesEisenstatRuppert2007,ChenDotySoloveichik2014}, the initial
molecule counts specify the input. In a reaction machine, the input signal
acts through the reaction rates throughout the computation.} Here the
output is a species that downstream reactions can sense, the
reactions obey the constraints of a biological implementation, and every computation has
explicit costs. In this setting, the analogue of Turing completeness would be online universality,
that is, the ability to compute every computable causal operator of the input.
{
 Under the conditions of Theorem~\ref{thm:main:forget}(b),
the mean response from the remote past has fading memory. The
deterministic construction approximates uniformly positive targets with fading memory on $\mathcal K$
using a single output species (Theorem~\ref{thm:main:univ}).
Sequestration-based integrators add a cumulative input signal with an
}
exact mean (Theorem~\ref{thm:main:acc}). Whether reaction machines reach every computable
causal operator, as mass-action networks reach every computable real function of their initial
values \cite{Fages2017}, is not addressed here.

The results also bear on reservoir computing. A trained readout combines
features of the input history supplied by the reservoir
{
\cite{Jaeger2001,Maass2002}. In our construction the conversion cascade
supplies such features through exponentially filtered signals. Given
measurements of these signals, an external observer could combine them
numerically. To make the result available to another reaction, the machine
must produce a molecular species. The binding ladders, collector trees
and enzymatic stage of Theorem~\ref{thm:main:univ} perform this computation.
Binding can temporarily remove molecules from the cascade and thereby
change the signals used in the computation. The approximation bound takes
this effect into account.}
Readouts computed from
measurements of reaction networks, for instance by flow cytometry or time-lapse microscopy, are
the subject of a separate study.

{
The results have four limits. First, the volume estimates in
Proposition~\ref{prop:main:stoch} apply on fixed time intervals.
They give no uniform guarantee over arbitrarily long observations.
Second, the size bounds of
}
Proposition~\ref{prop:main:costs} are upper bounds, and our results give no lower bound on the
size of a machine that computes a given operator. Third, maps from an initial condition to an
output, such as cell-fate decisions, lie outside the operator setting, since such a map does not act on a signal. Fourth, the level of a single species is
nonnegative. A difference of two levels can represent a signed quantity.
For a target bounded below, one species can also represent the target
plus a known offset, provided the observer subtracts this offset.

{
Theorem~\ref{thm:main:univ} establishes that reactions of order at most two
suffice for the approximation problem considered here. The minimum resources
required to achieve a given accuracy may depend on the molecularity of the
reactions. In our construction, for instance, allowing reactions of higher
molecularity can reduce the number of intermediate species.
}
{
A single binding reaction can then replace several successive steps in
the formation of a complex of three or more molecules.
For the same polynomials $a,b$, this removes the ladder-length factor
from the size bound while preserving the monomial count.
}
Allowing several catalysts in one production reaction gives a sufficient
condition for exact mean dynamics. Consider an isolated conversion cascade
started empty and a reporter $\mathbf W$ initially absent. Let
$\mathbf X_{i_1}+\cdots+\mathbf X_{i_d}\to
\mathbf X_{i_1}+\cdots+\mathbf X_{i_d}+\mathbf W$ be its only production
reaction, with $d\ge 2$, and let $\mathbf W$ degrade at a constant rate
per molecule. Then $\mathbb E[W(t)]/\Omega=c_W(t)$ at every volume
(Remark~\ref{SI-rem:multicat}). The reporter filters the monomial in the
cascade concentrations through its production and degradation dynamics.
Such productions lie outside the admissible grammar.

The constructions can be read biologically. The conversion cascade has the structure of
maturation and modification chains, in which a molecule passes through successive forms, each
with its own lifetime, so that each form holds a filtered copy of the input history.
{
The enzymatic stage of Theorem~\ref{thm:main:univ} removes the output while
preserving its catalyst. The sequestration-based integrator removes one molecule
from each rail. Both mechanisms lie outside the monomolecular class.
An example within it is a reporter reached by
}
{
maturation alone from a single entry reaction. From an empty start its
counts are Poisson at each time and every
}
volume. Whether natural circuits operate in these regimes is a question for experiment.

The results can be tested with synthetic circuits. The single entry reaction can be realized
by a light-responsive transcription factor, whose input is shaped in time by a computer, as in
the optogenetic circuits that detect pulses and decode dynamic signals in yeast
\cite{BenzingerOvinnikovKhammash2022}. The output is a fluorescent reporter, measured in single
{
cells by flow cytometry or time-lapse microscopy. To test the predictions
for molecule counts, one must calibrate fluorescence in molecules, account
for measurement noise and compare cells of the same volume at the same
time under a common input. Under the independent routing assumptions of
Theorem~\ref{thm:main:exact}, the count Fano factor is one whenever the mean
is positive. Catalytic synthesis can increase this ratio above one.
Enzymatic removal can also allow
}
{
responses that decrease with the input. For the sequestration-based integrator,
measuring both rails and the entry species gives the corrected difference
$A/\Omega$. Under a balanced input with $\rho>0$, its variance grows linearly
up to a bounded remainder (Lemma~\ref{SI-lem:accumulator}). Finally, the averaging of
}
Proposition~\ref{prop:main:pop} can be compared with the single-cell error by measuring the
same circuit in single cells and in the population mean.

Three directions follow. The bound on REACTS of Proposition~\ref{prop:main:costs}, weighted by
the fuel of each reaction, bounds the ENERGY that a computation consumes, and relating this bound to
the dissipation that a given accuracy requires would place the costs of biomolecular
computation on a thermodynamic footing. Molecular noise appears in our results as a cost, in
the variance of accumulators and in the copy-number floor of the {monomolecular class}, and whether it can
also serve as a resource, for instance for decisions that the deterministic semantics cannot make, is open \cite{BriatKhammash2023}. Finally,
Figure~\ref{fig:main:costs}D gives a sufficient number of independent cells
for a prescribed accuracy at each observation time. Lower bounds on the
number of cells would help determine which computations require a population
and how this number depends on the time available for computation.

{%
\pdfbookmark[0]{Notations}{main-notations}
\section*{Notations}

The sets of real, nonnegative real, integer and nonnegative integer numbers are denoted by
$\mathbb{R}$, $\mathbb{R}_{\ge 0}$, $\mathbb{Z}$ and $\mathbb{Z}_{\ge 0}$, and the corresponding
sets of vectors with $n$ entries by $\mathbb{R}^n$, $\mathbb{R}^n_{\ge 0}$, $\mathbb{Z}^n$ and
$\mathbb{Z}^n_{\ge 0}$. The number of elements of a finite set $\Gamma$ is denoted by
$|\Gamma|$, and $\lceil x \rceil$ is the smallest integer larger than or equal to $x$.
Molecular species are written in bold, as $\mathbf{X}_1, \ldots, \mathbf{X}_n$, and the output
species is $\mathbf{Y}$. The number of molecules of $\mathbf{X}_i$ at time $t$ is $X_i(t)$, and
$X(t) \in \mathbb{Z}^n_{\ge 0}$ is the vector of these numbers. In the deterministic semantics, the concentration of $\mathbf{X}_i$ is $c_i(t)$, that of $\mathbf{Y}$ is
$c_Y(t)$, and $c(t) \in \mathbb{R}^n_{\ge 0}$ is the vector of concentrations. The volume is
$\Omega > 0$, so that $X(t)/\Omega$ is a vector of concentrations. A reaction is written with
its rate constant above the arrow, as in
$\mathbf{X}_1 + \mathbf{X}_2 \xrightarrow{\kappa} \mathbf{X}_3$, and $\emptyset$ denotes the
absence of molecules, as in the synthesis $\emptyset\to\mathbf X_1$.
{Machine inputs in $\mathcal U$ are defined on $\mathbb T=[0,\infty)$.
For $u\in\mathcal K$ defined on $\mathbb R$, we write
$\mathcal O(u)(t)$ for $\mathcal O(u|_{\mathbb T})(t)$ when the machine
starts at time zero. The target $F(u)(t)$ can depend on the entire past.}
Probability, expectation and variance are denoted by $\mathbb P$, $\mathbb E$ and
$\mathrm{Var}$, the probability distribution of a random vector $Z$ by $\mathrm{Law}(Z)$, and
the total variation distance between two probability distributions $\mu$ and $\nu$ by
$\| \mu - \nu \|_{\mathrm{TV}} = \sup_A | \mu(A) - \nu(A) |$. A Poisson variable with mean
$\lambda$ takes the value $k \in \mathbb{Z}_{\ge 0}$ with probability
$e^{-\lambda}\lambda^k/k!$. {We write $\delta(P)$ for the contraction
coefficient of a transition kernel $P$. In the capacity test,
$\delta$, $\delta_Y$ and $\delta_k$ denote total exit rates including
conversions. Elsewhere $\delta$ denotes a tolerance or failure probability
and subscripted $\delta$ denotes a kinetic rate.}
}%

\pdfbookmark[0]{Declaration of interests}{main-declaration}
\section*{Declaration of interests}
The author declares no competing interests.

\section*{Declaration of generative AI and AI-assisted technologies in the manuscript preparation process}
During the preparation of this work, the author used Claude and Claude Code
(Anthropic), Codex (OpenAI), Undermind and Consensus to assist with literature
searches, the development and verification of mathematical arguments, the
preparation and revision of the manuscript, and the development and verification
of code for numerical simulations and figures. After using these tools, the
author reviewed and edited the content as needed and takes full responsibility
for the content of the published article.

\pdfbookmark[0]{References}{main-references}

\clearpage

\begin{tcolorbox}[enhanced, breakable, colback=white, colframe=boxbrown, arc=0pt,
  boxrule=0.8pt, before upper={\setlength{\parindent}{1.5em}}, fonttitle=\bfseries\sffamily\large, coltitle=black, colbacktitle=boxbrown!10!white,
  title={Box 1. Operators on Signals}]
{
A cell receives signals that vary in time, such as the concentration of a nutrient or of a
hormone, and responds by changing the levels of some of its molecules. We describe such a
response by a rule that maps the input signal, a function $u(t)$ of time, to an output signal.
Such a rule is called an ``operator'', and we write $F(u)(t)$ for the value of the output at
time $t$. Four examples illustrate this notion for inputs with a common bound. A ``delay'',
$F(u)(t) = u(t - \tau)$, reproduces the input after a time $\tau\geq 0$. A ``low-pass filter'',
$F(u)(t) = \int_0^\infty a e^{-as} u(t - s)  ds$, with $a>0$, averages the recent values of the input with
weights that decrease with their age, and suppresses fluctuations faster than the rate $a$. A
``smooth threshold'', $F(u)(t) = h(u(t))$ with $h$ a steep sigmoidal function such as a Hill
function with a large coefficient, gives a graded response near a given input level ($K$ in panel A). An
``integral'', $F(u)(t) = \int_0^t u(s)  ds$, for $t\geq 0$, accumulates the input from the time at which it
is switched on (Box 1 Figure, A). The delay and filter can depend on inputs before time zero. We plot the filter with zero initial output and show the delay from $t=\tau=2$. {Each has a biological face: maturation and transport
delay a signal, gene expression filters the activity of a transcription factor, cooperative
binding thresholds a dose, and integral feedback accumulates a deviation.}

{
These four operators are causal. Their outputs at time $t$ depend only
on input values up to $t$. Panel~C compares the low-pass filter with
a centered average over $[t-2,t+2]$. The two centered averages differ before the
signals separate because the averaging window extends beyond $t$.
The delay, filter and threshold are also time invariant. Shifting the entire
input history in time shifts the output by the same amount.
}

{
How much of the past matters for a cell's response? For a causal,
time-invariant operator with fading memory, two signals that stay
sufficiently close for long enough give current outputs as close as
desired, whatever happened earlier \cite{BoydChua1985}
(Definition~\ref{def:main:fm}). The delay, filter and smooth threshold
have fading memory.

The integral fails this test. In panel~B, one signal contains an extra
pulse after time zero. Once the pulse ends, the filter outputs approach
each other. The integrals remain separated by the area of the pulse.
In feedback, the integrated signal can instead be the error between a
reference and a measurement \cite{YiHuangSimonDoyle2000,BriatGuptaKhammash2016}.
}

A network ``computes'' an operator when its measured output follows $F(u)(t)$ at
all times, for every input of a given class and every admissible start. Two features of real networks enter this notion.
First, a network need not start in a state adapted to the input. Here we consider a deterministic network that starts with no molecules at all. Its output is therefore allowed a ``transient'', an initial error that
vanishes exponentially fast. Second, the network reproduces the operator only up to an
``accuracy'' $\varepsilon$. For a reporter concentration $c_Y(t)$, the error then obeys
$| c_Y(t) - F(u)(t) | \le \varepsilon + \gamma e^{-\eta t}$
{
with the same constants $\gamma,\eta>0$ for all such inputs. For $\varepsilon>0$, the transient is at most $\varepsilon$ and the total error at most $2\varepsilon$ from time
$\eta^{-1}\log\max\{1,\gamma/\varepsilon\}$ onward. The computation concerns
}
{
the whole output trajectory, as for a sensor that tracks a changing signal. Operators
}
with fading memory are treated in detail in \cite{BoydChua1985}, and their computation by
physical systems is reviewed in \cite{Tanaka2019}.
}

\medskip
\centerline{\includegraphics[width=\linewidth]{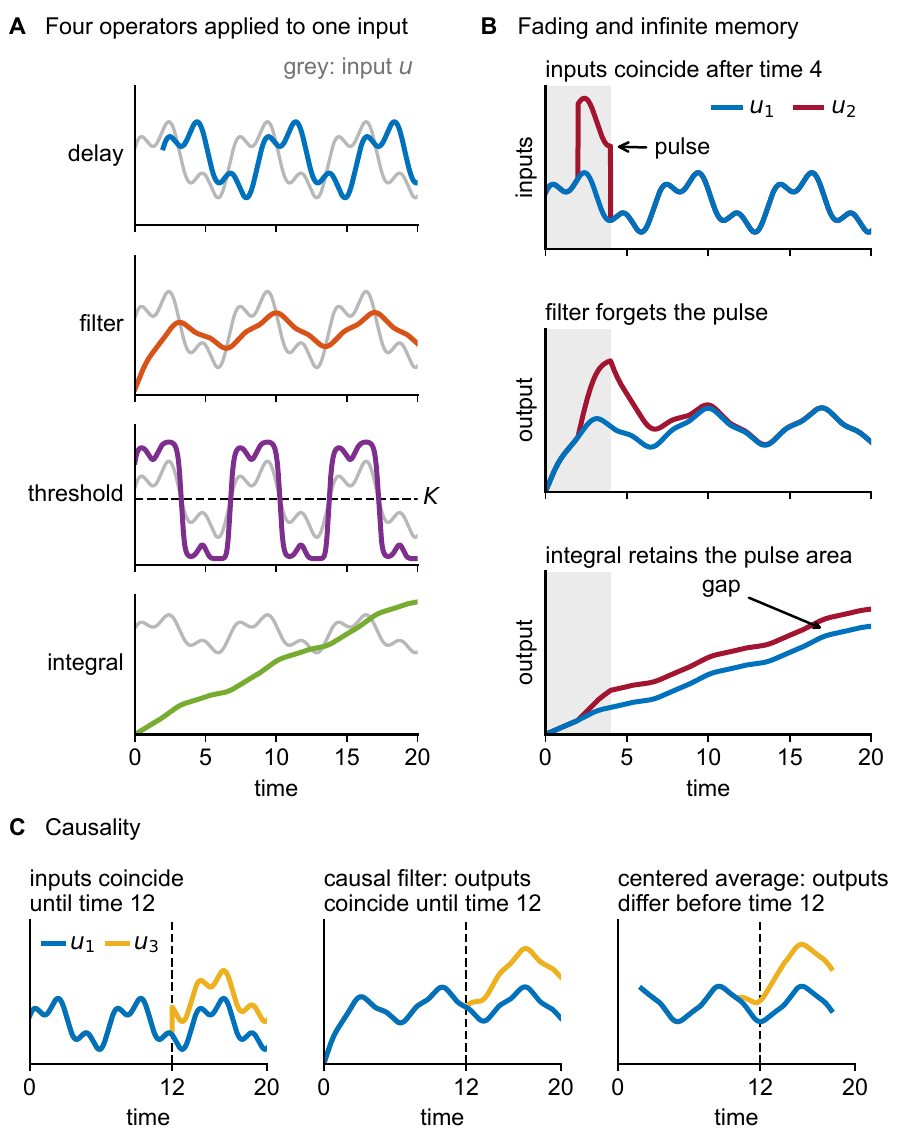}}
\end{tcolorbox}

\clearpage
\begin{tcolorbox}[enhanced, breakable, colback=white, colframe=boxbrown, arc=0pt,
  boxrule=0.8pt, before upper={\setlength{\parindent}{1.5em}}, fonttitle=\bfseries\sffamily\large, coltitle=black, colbacktitle=boxbrown!10!white,
  title={Box 2. Machines of Computer Science}]

Computer science describes computation with abstract ``machines''. A machine has a finite set
of ``control states'' and a finite list of instructions. At each step, an instruction
inspects the input or the stored information, possibly modifies the stored information, and
selects the next control state. The models differ in the way they store information
\cite{Minsky1967,Sipser2013}. A ``finite automaton'' stores nothing beyond its control state.
It reads its input one symbol at a time. In the example, a 1 changes the state and a 0 leaves
it unchanged (Box 2 Figure, A). A ``Turing machine'' adds a tape, an unbounded row of cells that each hold one symbol,
which it reads and writes through a head that moves by one cell at each step (Box 2 Figure,
B). It is the standard model of a computer and, according to the Church--Turing thesis, it
can perform every task that a mechanical procedure can perform \cite{Sipser2013,AroraBarak2009}.
A ``stack machine'' keeps symbols in stacks, from which only the last symbol added can be
read or removed, as from a pile of plates. A single stack is strictly weaker than a tape. Two stacks replace a tape. The first holds the symbols to the left of the head, with the
nearest one on top. The second holds, from the top down, the symbol under the head and those to
its right (Box 2 Figure, C). A ``counter machine'', also called a register machine, stores a few
nonnegative whole numbers in ``counters''. Its instructions are of three kinds only: add one
to a counter, subtract one from a counter, and test whether a counter is zero in order to
select the next instruction (Box 2 Figure, D).

Counter machines are the model closest to this work. A counter machine with only two counters
computes every function that a Turing machine computes, provided that the input and the
output are encoded, for instance by starting with the number $2^n$ in one counter and the
other counter empty, and ending with $2^{f(n)}$ for the function $f$ \cite{Minsky1967}. Even
this rudimentary storage therefore suffices for general computation, a property called
``Turing universality''. This encoding can be costly in time. For $f(n)=n+1$, the output is $2^{n+1}$. Since neither
counter initially exceeds $2^n$, at least $2^n$ increments are needed.

Panel D compares a counter program with a mass-action network.
The program halts when it finds $C_2=0$. In the network, each firing of
$\mathbf X_1+\mathbf X_2\to\mathbf X_3$ removes one molecule of each
reactant and produces one molecule of $\mathbf X_3$. When $\mathbf X_2$
is absent, the reaction cannot fire. No other reaction in the example signals that
$\mathbf X_2$ is absent. A general reaction machine can specify such a test directly
in a rate function.

{In the simulation of a counter program by Soloveichik and colleagues
\cite{SoloveichikCookWinfree2008}, a single molecule encodes the current
instruction. In a simple zero test, two reactions compete. One removes
a molecule of the counter species. The other selects the instruction
for a zero count. Only the second can fire at zero, but it can also fire
first when the count is positive. In a modified construction with an auxiliary clock, the authors fix the input
and a bound on the number of steps. They adjust the initial number of
molecules of an auxiliary species to make the probability of any error over these steps
arbitrarily small.}

{
The set of inputs an automaton accepts is its \emph{language}.
A reaction machine \emph{recognizes} a language if the probability of
being in a fixed set of accepting states tends to one for inputs in
the language and to zero for all others as time tends to infinity.
For each input, convergence must be uniform over admissible initial laws.
In a \emph{tail language}, two signals that agree from some time onward
either both belong to the language or both lie outside it.
Under uniform forgetting in total variation a machine recognizes
only tail languages (Theorem~\ref{thm:main:forget}).
}

\medskip
\centerline{\includegraphics[width=\linewidth]{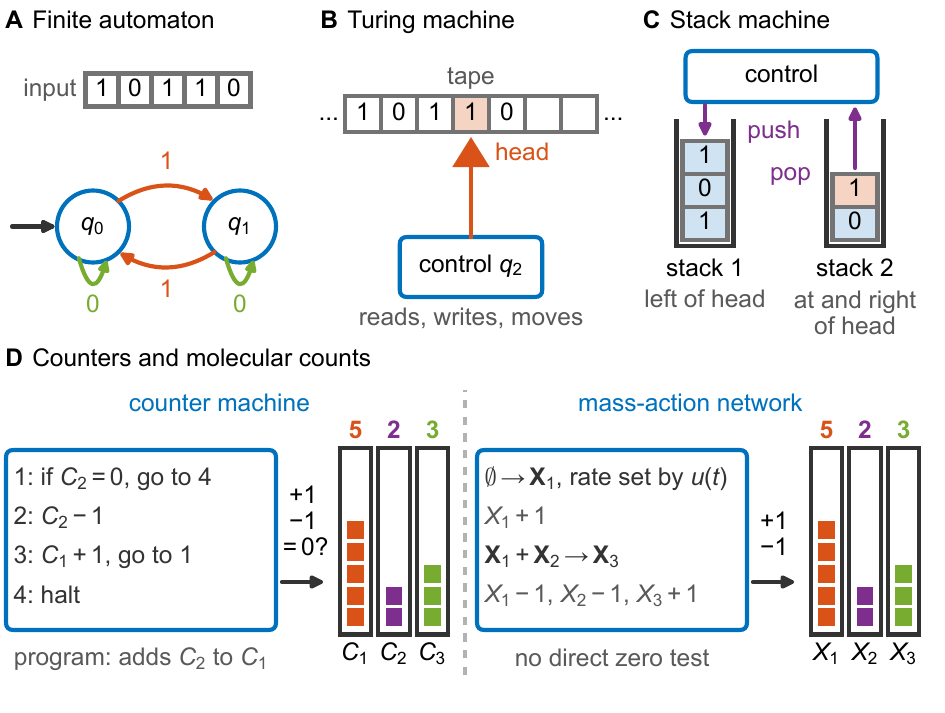}}
\end{tcolorbox}

\bigskip
\begin{tcolorbox}[enhanced, breakable, colback=white, colframe=boxbrown, arc=0pt,
  boxrule=0.8pt, before upper={\setlength{\parindent}{1.5em}}, fonttitle=\bfseries\sffamily\large, coltitle=black, colbacktitle=boxbrown!10!white,
  title={Box 3. Computational Complexity}]
Computability asks whether a task can be carried out by a given type of machine.
Computational complexity asks for the cost of such a task. The cost is counted in resources, and each
resource is expressed as a function of the size of the task, for instance the number of
digits of the numbers to be added or the number of items to be sorted. For the standard model
of a computer, the Turing machine, the two classical resources are TIME, the number of
elementary steps, and SPACE, the number of memory cells used \cite{HartmanisStearns1965,Sipser2013}. Adding two numbers of $n$ digits
by hand takes a TIME proportional to $n${. For comparison sorting of $n$ items,
the optimal worst-case number of comparisons is proportional to $n\log n$} \cite{CormenEtAl2022}. For a circuit of logical gates, the resources are its SIZE, the
number of gates, and its DEPTH, the longest chain of gates between an input and an output,
{which measures parallel computation time when each gate takes one step}
\cite[Chapter~6]{AroraBarak2009}.

Two kinds of statements are made about these resources. An ``upper bound'' is obtained by
exhibiting a procedure that solves the task within a given amount of a resource. A ``lower
bound'' states that no procedure, however clever, can do with less. Upper bounds require one
construction, whereas lower bounds require an argument covering every possible procedure, and
{they are often harder to obtain. Proving that P differs from NP, for example,
would rule out all polynomial-time algorithms for some problem in NP \cite{Cook1971}.} The tasks that can be solved within a given bound
form a ``complexity class'', and the resources are traditionally written in capital letters,
as in TIME$(n^2)$, the class of {yes-or-no problems that a deterministic Turing
machine can solve in at most a constant multiple of $n^2$ steps for all sufficiently large input
lengths $n$}
\cite{Sipser2013}.
Resources can often be traded against each other: a task may be solved faster with more
memory, or with more units working in parallel \cite{AroraBarak2009}.

The same questions apply to chemical reaction networks, where the resources are reactions and
molecules. For networks with discrete molecule numbers, the SIZE counts species and reactions,
{and the SPACE counts molecules. For tasks with a final answer, TIME can be the
expected time until the output stops changing.} For instance, {consider $n$
molecules of two types in initial proportions of $60\%$ and $40\%$. In a three-state model with
uniformly random pairwise interactions, all molecules adopt the initial majority type with high
probability within a constant multiple of $n\log n$ interactions
\cite{AngluinAspnesEisenstat2008}. Counting $n$ interactions as one unit of parallel time gives
a logarithmic upper bound.} {For polynomial differential equations, the length of
the trajectory can serve as a measure of TIME} \cite{BournezGracaPouly2017}.

Two features of cells require these notions to be adapted. First, {a cell can
compute continuously on a signal. Costs then depend on the observation period and the required
accuracy. TIME is the delay after which this accuracy is maintained for all admissible inputs
and starts.}
{
Second, single-cell precision depends on molecule numbers.
For a Poisson reporter with mean $N>0$, the coefficient of variation
is $1/\sqrt N$, giving $10\%$ at 100 copies. In addition,
}
reactions consume energy in different amounts{, for instance one ATP molecule for
a typical protein phosphorylation and about four ATP equivalents per amino acid added to a
protein \cite{LynchMarinov2015}.} {We model energy use as a weighted count of
reaction events. The main text considers SIZE, SPACE, TIME, REACTS, ENERGY and POPULATION. POWER
measures instantaneous power and AVG\_POW the upper limit of the average power over increasingly
long periods.}
\end{tcolorbox}

\clearpage
\pdfbookmark[0]{STAR Methods}{methods}
\section*{STAR$\star$Methods}

\subsection*{Key resources table}

\begin{center}
\begin{tabular}{>{\raggedright\arraybackslash}p{0.38\textwidth}
                >{\raggedright\arraybackslash}p{0.22\textwidth}
                >{\raggedright\arraybackslash}p{0.30\textwidth}}
  \toprule
  REAGENT or RESOURCE & SOURCE & IDENTIFIER \\
  \midrule
  \multicolumn{3}{l}{\emph{Software and algorithms}} \\
  Python 3.13 & Python Software Foundation & https://www.python.org \\
  NumPy 2.5 & NumPy developers & https://numpy.org \\
  SciPy 1.18 & SciPy developers & https://scipy.org \\
  Matplotlib 3.11 & Matplotlib developers & https://matplotlib.org \\
  Simulation and verification scripts & This paper & \leavevmode{Method~S1 (\texttt{Method\_S1.zip})} \\
  \bottomrule
\end{tabular}
\end{center}

\subsection*{Resource availability}

\paragraph{Lead contact.} Requests for further information should be directed to and will be
fulfilled by the lead contact, Corentin Briat (\texttt{corentin@briat.info}).

\paragraph{Materials availability.} This study did not generate new materials.

\paragraph{Data and code availability.} This study generated no experimental data.
Method~S1 contains the simulation and verification scripts, the software
versions and instructions for reproducing the figures. Any additional information
required to reanalyze the results reported in this paper is available from the lead contact
upon request.

\subsection*{Method details}

{
\paragraph{Theory.} Sections~\ref{SI-si:machines} and~\ref{SI-si:computation}
of the Supplemental Information define reaction machines, their deterministic
and stochastic semantics, computation and resource use. Sections~\ref{SI-si:machines}
to~\ref{SI-si:biomolecular} give the proofs. The main text derives Corollary~\ref{cor:main:loss}
directly. Section~\ref{SI-si:numerics} describes the numerical examples and
identifies departures from the constructions used in the proofs.
}

{
\paragraph{Deterministic simulation.} For fixed steps we used forward
Euler or fourth-order Runge--Kutta integration. For adaptive integration
we used Runge--Kutta methods or LSODA in SciPy's \texttt{solve\_ivp}
with relative tolerance at most $10^{-9}$. For the two reporters in
Figure~5B we computed the reference trajectories using a matrix exponential
and Gauss--Legendre quadrature (Section~\ref{SI-si:num:mimo}).
}

{
\paragraph{Stochastic simulation.} We sampled reaction events using
the Gillespie algorithm. For continuously varying birth rates we proposed
births at a bounding rate and accepted each with probability equal to
the actual rate at the proposed time divided by the bound.
Section~\ref{SI-si:numerics} describes how we treated input switches and
when we could simulate only the counts needed for a given measurement.
}

{
\paragraph{Box 1 figure.} We sampled
$u(t)=0.5+0.25\sin(0.9t)+0.12\sin(2.7t+1)$ every $0.005$ on $[0,20]$.
Panel A shows $u(t-2)$ from $t=2$, a low-pass filter of rate $0.5$,
the response $u^8/(K^8+u^8)$ with $K=0.5$ and the integral from time zero.
The grey input and the integral use separate vertical scales.
In all panels the initial filter output was zero. Each Euler step used the mean
of the input samples at the start and end of the step. We used the trapezoidal
rule for the integrals.
Panel B adds a pulse of height $0.8$ to $u$ on $[2,4)$.
Panel C compares $u$ with a copy raised by $0.35$ after time $12$.
The noncausal average uses the $801$ samples in $[t-2,t+2]$
(\texttt{p1\_figbox1.py}).
}

\subsection*{Quantification and statistical analysis}

{
To estimate a Monte Carlo standard error we used one value per
independent trajectory, computing any time average or paired difference
within that trajectory. We divided the sample standard deviation of
these values by the square root of the number of trajectories.
Section~\ref{SI-si:numerics} identifies standard errors obtained from
an exact variance. Reported numerical maxima refer to the stated time
grids. We used the trapezoidal rule for the integrated error in Figure~\ref{SI-fig:main:design}A.
The script \texttt{reproduce.py} runs the simulations and generates the
figures. The individual scripts specify the grids and random seeds.
}

\clearpage
\pdfbookmark[0]{Supplemental Information}{supplement}
\setlength{\emergencystretch}{3em}
\setcounter{figure}{0}
\setcounter{table}{0}
\setcounter{equation}{0}
\renewcommand{\thesection}{S\arabic{section}}
\renewcommand{\thesupptheorem}{S\arabic{section}.\arabic{supptheorem}}
\renewcommand{\thefigure}{S\arabic{figure}}
\renewcommand{\thetable}{S\arabic{table}}
\renewcommand{\theHfigure}{supp.\arabic{figure}}
\renewcommand{\theHtable}{supp.\arabic{table}}
\numberwithin{equation}{section}
\renewcommand{\theHequation}{supp.\arabic{section}.\arabic{equation}}
\thispagestyle{empty}
\noindent\textbf{Supplemental Information}

\bigskip
\noindent{\LARGE\bfseries Reaction machines: universality, memory}

\noindent{\LARGE\bfseries and complexity of biomolecular computation}

\bigskip
\noindent\textbf{Corentin Briat}

\newpage
\renewcommand{\contentsname}{Supplemental contents}
\tableofcontents
\newpage

\section{Short summary of the supplementary material}\label{SI-si:summary}

We describe here the structure of this supplement and the way its results are
connected. Section~\ref{SI-si:machines} defines the object of study, the reaction
machine, together with its two semantics and its outputs. Section~\ref{SI-si:computation}
{states when such a machine computes}: it collects the notions of
computation used throughout, the modes of convergence in which a statement of
computation can hold, the approximation of operators with fading memory by exponential traces of the input, and
{
the sequestration-based integrator used in Section~\ref{SI-si:biomolecular}.
Section~\ref{SI-si:memory} establishes conditions under which a cell loses
the effect of an input pulse. Section~\ref{SI-si:antithetic} shows how two measurements give the same
function of constant inputs, the average across a stationary population
and the time average in one cell.
}

Sections~\ref{SI-si:machines} to \ref{SI-si:antithetic} place no restriction on the reactions
beyond those stated. Section~\ref{SI-si:biomolecular} imposes the restriction that matters
for implementation: every reaction is elementary and at most bimolecular, each input
{
enters through one reaction of its own and the universal construction has
one synthesis reaction for its output. The main results are proved there.}
For nonnegative inputs with prescribed bounds on their magnitude and rate of
change, we show that the deterministic concentration of one output species,
starting from the empty state, can approximate to arbitrary accuracy, after
a transient, the response of any operator with fading memory whose values lie
in a fixed positive interval. We extend the construction to certain operators
without fading memory on the balanced input class and to several inputs and
outputs. We also give conditions for exact computation in mean and quantify
the resources consumed and the attainable accuracy.
Section~\ref{SI-si:numerics} illustrates selected results numerically and specifies
any differences between the simulated networks and those used in the proofs.

\section{Reaction machines and their semantics}\label{SI-si:machines}

{This section defines the object studied throughout the supplement and fixes the
notation. A reaction machine is a chemical reaction network whose rate functions are
modulated by an external input. We first specify the state space, the input class, the output map and the set
of initial conditions of the machine. We then describe how the input acts on
the reactions and introduce the deterministic and stochastic semantics. Mass-action kinetics and the volume refine the rate functions,
the two semantics are related in Section~\ref{SI-si:relation}, and the output processes are
defined last, since every notion of computation in Section~\ref{SI-si:computation} is
stated in terms of them.}

\subsection{Definition of a reaction machine}

\begin{suppdefinition}[Reaction machine]\label{SI-def:rm}
{Time runs over the set $\mathbb{T} = \mathbb{R}_{\ge 0}$. A \emph{reaction machine} (RM) is a tuple
$\mathcal{M} = (\mathbf{X}, \mathcal{X}, \mathcal{U}, \mathcal{R}, \phi, \mathcal{X}_0)$, where
\begin{enumerate}
  \item[(i)] $\mathbf{X} = \{ \mathbf{X}_1, \ldots, \mathbf{X}_n \}$ is a finite set of
    \textbf{species},
  \item[(ii)] $\mathcal{X}$ is the \textbf{state space}, the set in which the state $x$
    of the machine, the vector of the levels of the $n$ species, takes its values,
  \item[(iii)] $\mathcal{U}$ is the \textbf{input class}, the set of admissible
    \textbf{input signals}, c\`adl\`ag functions $u : \mathbb{T} \to U$, where $U$ is a
{
metric space with its Borel sets,
}
  \item[(iv)] $\mathcal{R} = \{ \mathcal{R}_1, \ldots, \mathcal{R}_m \}$ is a finite set
    of \textbf{reactions}, where reaction $\mathcal{R}_k$ consumes
    $\nu_{k,i}^- \in \mathbb{Z}_{\ge 0}$ and produces $\nu_{k,i}^+ \in \mathbb{Z}_{\ge 0}$
    molecules of species $\mathbf{X}_i$, has the \textbf{stoichiometry vector}
    $\nu_k = \nu_k^+ - \nu_k^- \in \mathbb{Z}^n$ and a measurable \textbf{rate function}
    $\lambda_k(x, u) \ge 0$ of the state $x$ and the input value $u \in U$,
  \item[(v)] $\phi$ is the \textbf{output map}, which assigns to every state $x$ the
    measured quantity $\phi(x)$,
  \item[(vi)] $\mathcal{X}_0$ is the nonempty set of admissible \textbf{initial conditions}.
\end{enumerate}}
\end{suppdefinition}

{Each species is a counter of its quantity, an integer count in the stochastic
semantics and a nonnegative concentration in the deterministic one, both defined below.
An RM is therefore a reaction network equipped with a state space, a class of input
signals, an output map and a set of initial conditions. The input signal is produced
outside the machine, which fixes only the class $\mathcal{U}$ of signals it accepts, and
it may be deterministic or stochastic. Firing
reaction $\mathcal{R}_k$ changes the state from $x$ to $x + \nu_k$. The output map is the
quantity that an experiment or a further pathway measures on the state, and the output
processes of the two semantics are defined in Section~\ref{SI-si:outputs}. In the scalar
construction of the main text, the output is the concentration of one species $\mathbf Y$,
given by $c_Y$ in the deterministic semantics and $\phi_\Omega(x)=x_Y/\Omega$ in the
stochastic semantics at volume $\Omega$.}

{%
\begin{suppremark}
  The input $u(t)$ is not encoded in the initial state. It acts on the machine
  continuously, through the rate functions $\lambda_k$. An input acting at the species
  level, as an externally driven species that the network does not consume, is the same
  mechanism: the driven species is a catalyst whose level multiplies the rate constants of
  its reactions, which makes those rate constants input-dependent.
  {In the discrete models of chemical computation
  \cite{SI-CookSoloveichikWinfree2009,SI-SoloveichikCookWinfree2008,SI-ChenDotySoloveichik2014,SI-Cummings2016},
  the input is a vector $(x_1,\ldots,x_k)\in\mathbb Z_{\geq 0}^k$ of initial
  molecule counts of designated input species $\mathbf X_1,\ldots,\mathbf X_k$.
  The network then evolves autonomously. The output can remain constant
  while other molecule counts continue to change.}

  Hemery and Fages \cite{SI-HemeryFages2022,SI-HemeryFages2024} also let the
  environment set input concentrations. Their deterministic formulation
  of online analog computation asks which functions of fixed inputs
  an output concentration can approach from a range of initial conditions.
  They study errors for varying inputs separately. Section~\ref{SI-si:antithetic}
  compares this setting with two stochastic measurements.
  Stochastic reaction networks driven
  by input processes have been {analyzed} from the point of view of moments, filtering and
  inference \cite{SI-Cinquemani2019,SI-Bowsher2013,SI-Zechner2016,SI-Ham2022}, but not, to our
  knowledge, from the point of view of computability.
\end{suppremark}

Because the propensities at time $t$ depend only on the current value $u(t)$ and the
machine has no look-ahead, we make the causal dependence on the input explicit. We write
\[
  \mathbf{u}_t  =  \bigl(u(s)\bigr)_{0 \leq s \leq t}
\]
for the \textbf{input history} up to time $t$, i.e., the restriction of the input
trajectory to the interval $[0, t]$. The machine at time $t$ depends on $\mathbf{u}_t$
but not on future values $u(s)$ for $s > t$. We use bold $\mathbf{u}$ for the full
semi-infinite trajectory $(u(s))_{s \in \mathbb{T}}$, an element of $\mathcal{U}$, when the time
horizon is left implicit.
}%

{%
\subsection{Semantics}\label{SI-si:det}

A semantics assigns a behavior to a machine. The same RM can be run deterministically or
stochastically, on state spaces that the reactions cannot leave.

\begin{suppdefinition}[Semantics of a reaction machine]\label{SI-def:machinesem}
  Let $\mathcal{M} = (\mathbf{X}, \mathcal{X}, \mathcal{U}, \mathcal{R}, \phi, \mathcal{X}_0)$
{
be an RM. Fix the input path $u\in\mathcal U$. For a random external input,
condition on its path and assume independence from the initial state and reaction clocks.
For each admissible initial condition and each $T>0$, we require a unique
absolutely continuous solution on $[0,T]$ in the deterministic semantics.
We require nonexplosion in the stochastic semantics. Along the input, assume measurable rates bounded on finite
time intervals at each fixed count state. Differential equations hold almost everywhere.
}
  \begin{enumerate}
    \item[(i)] The \textbf{deterministic semantics} of $\mathcal{M}$ runs on the
      \textbf{state space} $\mathcal{X} = \mathscr{C} \subseteq \mathbb{R}_{\ge 0}^n$, in
      which every trajectory that starts in $\mathscr{C}$ remains in $\mathscr{C}$, and
      $\mathcal{X}_0 \subseteq \mathscr{C}$ is a set of concentration vectors. For each
      initial condition $c_0 \in \mathcal{X}_0$, the
      \textbf{trajectory} is the unique solution
      $c^{c_0,\mathbf{u}} : \mathbb{T} \to \mathscr{C}$ of
      \[
        \dot{c}^{c_0,\mathbf{u}}(t)  =
        \sum_{k=1}^{m} \nu_k  \lambda_k \bigl(c^{c_0,\mathbf{u}}(t),  u(t)\bigr),
        \qquad c^{c_0,\mathbf{u}}(0)  =  c_0 .
      \]
    \item[(ii)] The \textbf{stochastic semantics} of $\mathcal{M}$ runs on the
      \textbf{state space} $\mathcal{X} = \mathscr{X} \subseteq \mathbb{Z}_{\ge 0}^n$ with
      $x + \nu_k \in \mathscr{X}$ whenever $x \in \mathscr{X}$, $u \in U$ and
      $\lambda_k(x, u) > 0$, and $\mathcal{X}_0$ is a set of probability laws on
      $\mathscr{X}$. For each initial law $\mu_0 \in \mathcal{X}_0$, the
      \textbf{trajectory} $X^{X_0,\mathbf{u}}$ is the continuous-time Markov chain on
      $\mathscr{X}$ given by the random time-change representation
      \cite{SI-AndersonKurtz2011}
      \[
        X^{X_0,\mathbf{u}}(t)  =  X_0 + \sum_{k=1}^{m} \nu_k
        N_k \Bigl( \int_0^t \lambda_k \bigl( X^{X_0,\mathbf{u}}(s), u(s) \bigr)  ds \Bigr),
      \]
      where $X_0$ is distributed as $\mu_0$ and $N_1, \ldots, N_m$ are independent
      unit-rate Poisson processes, independent of $X_0$.
  \end{enumerate}
  A machine run under the deterministic semantics is a \textbf{deterministic machine},
  also called a deterministic RM, and a machine run under the stochastic semantics is a
  \textbf{stochastic machine}, or stochastic RM. A fixed initial vector of counts $x$ is the law
  $\delta_x$ concentrated on $x$. The two semantics of an RM share its species, input
  class, reactions and measured quantity. The state space and the type of initial
  conditions differ, and the output map may take a different form in each case.
\end{suppdefinition}

In the deterministic semantics, the trajectory is entirely determined by the initial
condition $c_0$ and the input history $\mathbf{u}_t$ up to each time $t$: there is no
randomness and no dependence on future inputs, and $\lambda_k(c, u)$ is the flux of
$\mathcal{R}_k$ per unit volume.

In the stochastic semantics, the rate $\lambda_k$ is called the \textbf{propensity} of
$\mathcal{R}_k$: given the state $x$ and the input value $u$, reaction $\mathcal{R}_k$
{
fires in $[t,t+dt)$ with probability $\lambda_k(x,u)dt+o(dt)$ at almost every $t$. The evolution of
}
the probability distribution $p(x, t) = \mathbb{P}(X^{X_0,\mathbf{u}}(t) = x)$ is governed
by the \textbf{master equation}
\[
  \frac{d}{dt} p(x, t)  =  \sum_{k=1}^{m} \Bigl[
    \lambda_k\bigl(x - \nu_k,  u(t)\bigr)  p(x - \nu_k,  t)
     -
    \lambda_k\bigl(x,  u(t)\bigr)  p(x,  t)
  \Bigr],
\]
where terms with $x - \nu_k \notin \mathscr{X}$ are set to zero, and the initial
condition is $p(\cdot, 0) = \mu_0$. The trajectory is defined on a probability space
$(\Xi, \mathcal{F}, \mathbb{P})$, where the symbol $\Omega$ is reserved throughout this
supplement for the volume introduced below, and the superscripts of
$X^{X_0,\mathbf{u}}$ make explicit the dependence on the initial state $X_0$ and the
input trajectory $\mathbf{u}$. Individual sample paths are piecewise constant and
{
right-continuous. Given the input path the process is Markov. While the state is $x$,
write $\Lambda(x,u)=\sum_k\lambda_k(x,u)$. The probability of no firing from $t$ to $t+h$
solves the survival equation with hazard $\Lambda(x,u(t+h))$ and initial value one, hence equals
\[
 \exp\left(-\int_t^{t+h}\Lambda(x,u(s))\,ds\right).
\]
At a finite firing time $s$ the probability of channel $k$ is
$\lambda_k(x,u(s))/\Lambda(x,u(s))$ almost surely, by dividing its event density
by the total density where positive. A finite total integrated hazard leaves a positive
probability of no further firing. If the total propensity remains constant
and positive, the waiting time is exponential with that rate \cite{SI-Gillespie1977}.
If it remains zero, no further reaction fires. For a rigorous
}
measure-theoretic treatment of CTMCs arising from reaction networks, including their
representation via Poisson processes, see Anderson and Kurtz \cite{SI-AndersonKurtz2011}.
}%

{%
\begin{suppremark}[Reaction Machines and stochastic Petri nets]
  The reactions of an RM are indexed individually. For instance, the reactions
  $\varnothing \to \mathbf Y$ and $\mathbf X \to \mathbf X+\mathbf Y$ both increase
  the number of molecules of $\mathbf Y$ by one and leave all other counts unchanged.
  Only the second reaction requires the presence of $\mathbf X$.

  Two reactions may even have the same reactants and products and differ in their
  propensities. As discussed by Diaz, Vittadello and Stumpf \cite{SI-Diaz2026}, a
  stochastic Petri net can represent such reactions by distinct transitions.
  A CRN defined as a set of ordered pairs of complexes contains the corresponding
  pair only once.

  In the master equation, the propensities of all reactions with the same jump
  vector $\nu$ enter through their sum $\sum_{k : \nu_k = \nu} \lambda_k(x,u)$.
  When several of these reactions can fire, the observed jump alone does not
  identify which reaction fired. This distinction matters for \textbf{ENERGY}
  in Definition~\ref{SI-def:complexity}, where each firing is weighted by the energy
  cost of the corresponding reaction.
\end{suppremark}
}%

{%
\subsection{Mass-action kinetics}

Mass-action kinetics ties the rate functions of the two semantics to the molecules each
reaction consumes, through one set of rate constants and the volume.

\begin{suppdefinition}[Mass-action kinetics]\label{SI-def:massaction}
  An RM is a \textbf{mass-action machine} with measurable \textbf{rate constants}
  $\kappa_k : U \to \mathbb{R}_{\ge 0}$ and \textbf{volume} $\Omega > 0$ if
  \begin{enumerate}
    \item[(i)] in the deterministic semantics,
      \[
        \lambda_k(c, u)  =  \kappa_k(u) \prod_{i=1}^{n} c_i^{\nu_{k,i}^-} ,
      \]
    \item[(ii)] in the stochastic semantics,
      \[
        \lambda_k(x, u)  =  \Omega  \kappa_k(u) \prod_{i=1}^{n}
        \frac{x_i!}{(x_i - \nu_{k,i}^-)!  \Omega^{\nu_{k,i}^-}} ,
      \]
      the product being zero when $x_i < \nu_{k,i}^-$ for some $i$.
  \end{enumerate}
  The stochastic semantics of a mass-action machine with volume $\Omega$ is its
  \textbf{stochastic semantics at volume} $\Omega$.
\end{suppdefinition}

The \textbf{order} of reaction $\mathcal{R}_k$ is the number
$| \nu_k^- | = \sum_{i} \nu_{k,i}^-$ of molecules it consumes. A mass-action machine is
specified by its rate constants and its volume, and each semantics derives its own rate
function from them. In item (ii), the factorial ratio for each species counts the
ordered selections of the molecules consumed by the reaction. For instance, for
$2\mathbf X \to \mathbf Y$, this factor is $x_X(x_X-1)$, where $x_X$ is the
number of molecules of $\mathbf X$. The powers of $\Omega$ give the rate constants
the same meaning in both semantics.
}%

\begin{table}[!htbp]
  \centering

  \caption{Mass-action rates at volume $\Omega$. In each row $\kappa$ is the rate coefficient,
  $c_A,c_B$ are concentrations and $x_A,x_B$ are molecule counts.}
  \label{SI-tab:main:massaction}
  \small
  \begin{tabular}{@{}lcc@{}}
    \toprule
    Reaction & Deterministic rate per unit volume & Stochastic propensity \\
    \midrule
    $\emptyset\to\mathbf A$ & $\kappa$ & $\Omega\kappa$ \\
    $\mathbf A\to\emptyset$ & $\kappa c_A$ & $\kappa x_A$ \\
    $\mathbf A+\mathbf B\to\mathbf C$ & $\kappa c_A c_B$ & $\kappa x_A x_B/\Omega$ \\
    $2\mathbf A\to\mathbf B$ & $\kappa c_A^2$ & $\kappa x_A(x_A-1)/\Omega$ \\
    \bottomrule
  \end{tabular}
\end{table}

\subsection{Relation between the two semantics}\label{SI-si:relation}

The two semantics are defined independently. They are related by the classical scaling of
mass-action kinetics \cite{SI-AndersonKurtz2011}.

\begin{suppdefinition}[Volume-scaled family]\label{SI-def:volumefamily}
  {Let $\mathcal{M}$ be a deterministic mass-action machine with rate constants
  $\kappa_k$ and initial conditions {$\mathcal{X}_0$}
  (Definition~\ref{SI-def:massaction}(i)), and let $\Omega > 0$. The \textbf{stochastic RM
  at volume} $\Omega$, written $\mathcal{M}_\Omega$, is the stochastic machine with the
  species, input {class}, reactions and rate constants of $\mathcal{M}$, the propensities
  of Definition~\ref{SI-def:massaction}(ii) at volume $\Omega$, and {an initial set of
  probability laws on $\mathbb{Z}_{\ge 0}^n$ that may depend on $\Omega$, its initial
  state $X_\Omega(0)$ being distributed as one of these laws. Unless a result specifies
  the initial set of $\mathcal{M}_\Omega$, this set is a singleton.} The family $\{ \mathcal{M}_\Omega \}_{\Omega > 0}$ is the
  \textbf{volume-scaled family} of $\mathcal{M}$, and a statement holds \textbf{at every
  volume} if it holds for $\mathcal{M}_\Omega$ for every $\Omega > 0$.}
\end{suppdefinition}

The state of $\mathcal{M}_\Omega$ is written $X_\Omega(t)$, and $X_\Omega(t)/\Omega$ is its
vector of concentrations. The following result relates the two semantics. Item (a) is the law
of large numbers of Kurtz \cite{SI-AndersonKurtz2011}, and item (b) is proved in
Lemma~\ref{SI-lem:exactmean}.

\begin{suppproposition}[Relation between the two semantics]\label{SI-prop:relation}
  Assume that $t \mapsto \kappa_k(u(t))$ is bounded on bounded intervals. Then
  \begin{enumerate}
    \item[(a)] if $T > 0$ is such that $c^{c_0,\mathbf{u}}$ is defined on $[0, T]$ and
      $X_\Omega(0)/\Omega \to c_0$ {in probability, with $c_0 \in \mathcal{X}_0$}, then
      $\sup_{t \le T} | X_\Omega(t)/\Omega - c^{c_0,\mathbf{u}}(t) | \to 0$ in probability as
      $\Omega \to \infty$,
    \item[(b)] if every reaction has order at most one and
      $\mathbb{E}[X_\Omega(0)] = \Omega c_0$ {with $c_0 \in \mathcal{X}_0$}, then
      $\mathbb{E}[X_\Omega(t)]/\Omega = c^{c_0,\mathbf{u}}(t)$ for all $t \ge 0$ and all
      $\Omega > 0$.
  \end{enumerate}
\end{suppproposition}
{
\begin{proof}
For (a), write $Z=X_\Omega/\Omega$ and $c=c^{c_0,\mathbf u}$. We first compare the two
trajectories while $Z$ remains in a bounded region. Let
\[
 b=1+\sup_{0\le t\le T}|c(t)|,\qquad
 \tau=\inf\{t\ge0:|Z(t)|\ge b\},
\]
where $|\cdot|$ denotes the Euclidean norm and $\inf\varnothing=\infty$.

Let $f(t,z)$ denote the deterministic drift and $f_\Omega(t,z)$ the drift of $Z$.
In Definition~\ref{SI-def:massaction}(ii), each factor corresponding to $r$ molecules
of species $\mathbf X_i$ takes the form
\[
 \prod_{j=0}^{r-1}\left(z_i-\frac{j}{\Omega}\right)=z_i^r+O(1/\Omega)
\]
for $z_i=x_i/\Omega$. The estimate is uniform for $|z|\le b$ since the product is a
polynomial of fixed degree. As the rate constants are bounded on $[0,T]$, we have
\[
 |f_\Omega(t,z)-f(t,z)|\le\frac{C}{\Omega}
\]
on this region for $\Omega\ge1$. Moreover, $f(t,\cdot)$ is Lipschitz there with a
constant $L$ independent of $t$.

Compensating the reaction counts in Definition~\ref{SI-def:machinesem} gives
\[
 Z(t\wedge\tau)=Z(0)+\int_0^{t\wedge\tau} f_\Omega(s,Z(s)) ds+M_\Omega(t).
\]
Before exit, the total propensity is bounded by $C_1\Omega$. Hence, $M_\Omega$ is a
square-integrable martingale. Since two distinct reaction channels almost surely never fire simultaneously
and their compensators are continuous, their compensated counts have zero
quadratic covariation. Hence, the second moment of the martingale is obtained
by summing the contributions of the individual reaction channels.
Since reaction $k$ changes $Z$ by $\nu_k/\Omega$,
Doob's inequality and the martingale isometry give
\[
 \begin{aligned}
 \mathbb E\sup_{t\le T}|M_\Omega(t)|^2
 &\le 4\sum_k\frac{|\nu_k|^2}{\Omega^2}
 \mathbb E\int_0^{T\wedge\tau}\lambda_k(X_\Omega(s),u(s)) ds\\
 &\le\frac{C_2T}{\Omega},
 \end{aligned}
\]
where the constants are independent of $\Omega$.

Subtracting the integral equation for $c$ at the same stopped time and applying
Gronwall's inequality yields
\[
 \begin{aligned}
 D_\Omega
 &:=\sup_{t\le T\wedge\tau}|Z(t)-c(t)|\\
 &\le e^{LT}\left(|Z(0)-c_0|+\frac{CT}{\Omega}
 +\sup_{t\le T}|M_\Omega(t)|\right).
 \end{aligned}
\]

The initial discrepancy tends to zero in probability by assumption, and the martingale
maximum tends to zero in mean square. Hence, $D_\Omega$ tends to zero in probability.

On $\{\tau\le T\}$, we have $|Z(\tau)-c(\tau)|\ge1$, so
\[
 \mathbb P(\tau\le T)\le\mathbb P(D_\Omega\ge1)\to0.
\]
On $\{\tau>T\}$, the comparison holds throughout $[0,T]$, which proves (a).

For (b), fix $\Omega>0$ and $T>0$. Let
\[
 V(x)=1+\sum_i x_i,\qquad
 \tau_n=\inf\{t\ge0:V(X_\Omega(t))\ge n\}.
\]
Since every propensity is affine in the counts with coefficients bounded on $[0,T]$,
the drift of $V$ is bounded above by $CV$, where $C$ may depend on $\Omega$ and $T$.

Before $\tau_n$ the counts are bounded. Hence, compensating the stopped reaction counts
and taking expectations gives, for $0\le t\le T$,
\[
 m_n(t)\le\mathbb E[V(X_\Omega(0))]+C\int_0^t m_n(s) ds,
\]
where $m_n(t)=\mathbb E[V(X_\Omega(t\wedge\tau_n))]$.

By Gronwall's inequality,
\[
 m_n(t)\le\left(1+\Omega\sum_i c_{0,i}\right)e^{CT},
\]
independently of $n$.

By nonexplosion, $\tau_n$ tends to infinity almost surely. Fatou's lemma therefore
gives the same bound for $\mathbb E[V(X_\Omega(t))]$ on $[0,T]$. Each coordinate has a
locally bounded first moment. Since the drift is affine, Lemma~\ref{SI-lem:exactmean}
applies to the space of all linear functionals and proves (b).
\end{proof}

Convergence in probability alone gives no mean-square rate. An estimate
$\mathbb E\sup_{t\le T}|Z(t)-c(t)|^2\le C(T)/\Omega$ also controls rare large errors.
Even this estimate allows growth with $T$. For pure immigration at rate $\Omega$
from zero, the centered concentration is a martingale with variance $t/\Omega$.
Doob's inequality gives $C(T)=4T$, yet $\sup_{t\ge0}\mathbb E|Z(t)-c(t)|^2$ is infinite.
}

\subsection{Outputs}\label{SI-si:outputs}

\begin{suppdefinition}[Output process]\label{SI-def:outputmap}
  {Let $\mathcal{M}$ be an RM whose output map $\phi$ is measurable from
  $\mathscr{X}$ (stochastic) or $\mathscr{C}$ (deterministic) to a measurable
  \textbf{output space} $\mathscr{Y}$. The \textbf{output process} of $\mathcal{M}$
  under the input $\mathbf{u}$ is $\phi(X^{X_0,\mathbf{u}}(t))$ in the stochastic
  semantics and $\phi(c^{c_0,\mathbf{u}}(t))$ in the deterministic semantics.}
\end{suppdefinition}

This gives the RM an input-output structure as a \textbf{process transducer}: it maps
the pair formed by {an initial condition} and $\mathbf{u}$ to an output process defined over
the same time axis {$\mathbb{T}$}.

In the stochastic case, $\phi(X^{X_0,\mathbf{u}}(t))$ is a stochastic process. In the
deterministic case, $\phi(c^{c_0,\mathbf{u}}(t))$ is a deterministic signal. The output map
$\phi$ is part of the specification of the computation performed by $\mathcal{M}$,
analogously to the choice of output tape or register in a classical machine model.

Three classes of output maps are used in this supplement, each in a specific place.
Linear readouts $\phi(x) = \theta^{\top} x$, $\theta \in \mathbb{R}^n$, are those of
Lemma~\ref{SI-lem:exactmean} and Proposition~\ref{SI-prop:lti}.
The indicator $\phi(x) = \mathbf{1}[x \in A]$ of an acceptance set $A \subseteq \mathscr{X}$ is
used in the proof of Corollary~\ref{SI-cor:tail} for the recognition of process languages.
{In Section~\ref{SI-si:biomolecular} each output is read from a single species.
The count readout is $\phi(x)=x_i$. For concentration targets we use
$\phi_\Omega(x)=\phi(x)/\Omega$ in the stochastic model and $c_i$ in the
deterministic model. In the construction based on Lemma~\ref{SI-lem:fmapprox},
the network performs the polynomial approximation internally.}

\section{Computation of operators}\label{SI-si:computation}

{
A reaction machine may compute a value at steady state under a constant input.
For a time-varying input, we may also wish to specify how the output evolves over time.
We first define computation at the level of outputs and then consider the response of a
machine to every input in a given class. We study modes of convergence, exactness in mean,
the approximation of operators with fading memory and the computation of integrals.
We conclude with the case of several inputs and outputs.
}

\subsection{Output-level notions of computation}

{We first define computation at the level of outputs, as a relationship between the
pair formed by an initial condition and $\mathbf{u}$ and the output process. Throughout
this section, initial conditions run over the machine's set $\mathcal{X}_0$: we write
$c_0 \in \mathcal{X}_0$ in the deterministic semantics and $\mu_0 \in \mathcal{X}_0$ in
the stochastic semantics, the initial state $X_0$ being distributed as $\mu_0$.} Section~\ref{SI-sec:behaviors}
then defines computation at the level of behaviors, which is the central notion of the
framework.

{For steady-state and almost-sure asymptotic computation, we take the output
space $\mathscr{Y}$ to be a metric space equipped with its Borel $\sigma$-algebra.
For these two definitions, we also assume that the constant signal $t\mapsto u$
belongs to $\mathcal U$ for every $u\in U$.}

\begin{suppdefinition}[Steady-state computation]\label{SI-def:steady}
  Let $\mathcal{M}$ be an RM with output map $\phi$ and output space $\mathscr{Y}$. For a
  constant input $u(t) = u$, suppose $\mathcal{M}$ admits a stationary distribution $\pi_u$
  (in the stochastic case) or a stable fixed point $c^*(u)$ (in the deterministic case). We
  say $\mathcal{M}$ \textbf{computes} a function $F : U \to \mathscr{Y}$ at steady state if
  \[
    \mathbb{P}_{\pi_u} \bigl(\phi(X) = F(u)\bigr) = 1
    \quad \text{(stochastic)},
    \qquad
    \phi(c^*(u)) = F(u)
    \quad \text{(deterministic)},
  \]
  for every $u \in U$.
\end{suppdefinition}

{The definition refers to the specified stationary distribution or stable fixed
point for each constant input. For instance, if a switch has two stable fixed points
at the same input, the value of the output may depend on which fixed point is
specified. In the stochastic case, the output equals $F(u)$ with probability one
under the specified stationary distribution. Equality of the mean output to $F(u)$
alone does not suffice.}

\begin{suppdefinition}[Almost-sure asymptotic computation]\label{SI-def:asymptoticcomputation}
  Let $\mathcal{M}$ be an RM with output map $\phi$. $\mathcal{M}$ \textbf{almost-surely
  computes} $F : U \to \mathscr{Y}$ if, for every constant input $u(t) = u$,
  \begin{enumerate}
    \item[(i)] in the stochastic semantics,
      $\phi\bigl(X^{X_0, \mathbf{u}}(t)\bigr) \to F(u)$ almost surely as $t \to \infty$, for
      every initial law {$\mu_0 \in \mathcal{X}_0$},
    \item[(ii)] in the deterministic semantics, $\phi(c^{c_0,\mathbf{u}}(t)) \to F(u)$ as
      $t \to \infty$, for every {$c_0 \in \mathcal{X}_0$}.
  \end{enumerate}
\end{suppdefinition}

{For each constant input, the output must converge to the same value $F(u)$
from every admissible initial condition. For instance, suppose that the output is
the number of molecules of a reporter. Since this count is integer-valued, two
distinct values differ by at least one. Hence, with probability one, the count
reaches $F(u)$ in finite time and remains there. The time at which this occurs
may vary from cell to cell.}

\begin{suppdefinition}[Computation of a target process]\label{SI-def:behavioral}
  {Let $y^*$ be a deterministic or stochastic target process with values in
  $\mathscr{Y}$, and let $d$ be a metric on $\mathscr{Y}$. For each admissible
  initial law, the output and the target are defined on a common probability space
  with a specified joint law. We assume that their distance is jointly measurable
  in time and the random outcome.}
  We say $\mathcal{M}${, with output map $\phi$,}
  \textbf{$\epsilon$-computes} $y^*$ {from $\mathbf{u}$ if, for every initial law
  $\mu_0 \in \mathcal{X}_0$,}
  \[
    \limsup_{T \to \infty} \frac{1}{T} \int_0^T d\bigl(\phi(X^{X_0,\mathbf{u}}(t)),  y^*(t)\bigr)  dt
     \leq  \epsilon
    \quad \text{almost surely}.
  \]
  We say $\mathcal{M}$ \textbf{exactly computes} $y^*$ if the above holds with
  $\epsilon = 0$.
\end{suppdefinition}

{For instance, let the target be zero and the output be the number of molecules
of a reporter. Suppose that the single molecule present initially degrades at time
$\tau$ and that no new molecules are produced. For $T\geq\tau$, the time-averaged
absolute error is $\tau/T$. It tends to zero even though the output differs from
the target before $\tau$.}

\begin{suppdefinition}[Distributional computation]\label{SI-def:distributional}
  $\mathcal{M}$ \textbf{distributionally computes} a target process $y^*$ {from
  $\mathbf{u}$ if, for every initial law $\mu_0 \in \mathcal{X}_0$,} the law of $(\phi(X^{X_0,\mathbf{u}}(t)))_{{t \in \mathbb{T}}}$ equals the law
  of $(y^*(t))_{{t \in \mathbb{T}}}$ as stochastic processes, that is, if all finite-dimensional
  distributions agree:
  \[
    \bigl(\phi(X^{X_0,\mathbf{u}}(t_1)), \ldots, \phi(X^{X_0,\mathbf{u}}(t_k))\bigr)
     \overset{d}{=}
    \bigl(y^*(t_1), \ldots, y^*(t_k)\bigr)
  \]
  for all $k \geq 1$ and all $0 \leq t_1 < \cdots < t_k$.
\end{suppdefinition}

{Suppose that the only admissible initial law assigns equal probabilities to
the presence and absence of a reporter. Let $B$ be the indicator of its initial
presence and suppose that the output remains equal to $B$. The machine
distributionally computes the target $y^*(t)=1-B$ since both processes are constant
in time and take each of the values zero and one with equal probability. However,
the absolute error equals one at all times.}

\begin{suppremark}
  These four notions are not linearly ordered in general.
{
Distributional computation specifies the law of the output. It does not imply
exact computation in the sense of Definition~\ref{SI-def:behavioral}, since the
time-averaged error depends on the joint law of the output and the target.
Conversely, in the degradation example following Definition~\ref{SI-def:behavioral},
the machine exactly computes the zero target. It does not compute this target
distributionally, since its output is one at time zero. For constant inputs,
almost-sure convergence to $F(u)$ implies steady-state computation under a stationary
law if that law is an admissible start. Indeed the output law is then constant in
time and converges to the point mass at $F(u)$. Uniqueness of a stationary law
alone does not ensure this.
Consider the pure birth process with transition $x\to x+1$ at rate $x$. The
stationary balance equations
\[
  x\pi(x)=(x-1)\pi(x-1),\qquad x\geq 1,
\]
give $\pi(x)=0$ for every $x\geq 1$. Hence, $\delta_0$ is the unique stationary
law. Let $\delta_1$ be the only admissible initial law and let
$\phi(x)=\mathbf{1}[x>0]$. The output then remains one for every constant input,
whereas it is zero under $\delta_0$. The machine therefore computes $F(u)=1$
almost surely in the sense of Definition~\ref{SI-def:asymptoticcomputation} and
fails to compute it at steady state.
Distributional computation requires the same output law for
every admissible start.
}
\end{suppremark}

\subsection{Computation of \texorpdfstring{{behaviors}}{behaviors}}
\label{SI-sec:behaviors}

Definitions~\ref{SI-def:steady}--\ref{SI-def:distributional} ask whether a particular
\emph{output} is achieved: a value at steady state, or a given target signal. For a
machine that runs continuously and receives an input it does not choose, the relevant
question is different. One asks whether a \emph{behavior} is achieved, that is, whether
the machine responds correctly to \emph{every} input in a class. A low-pass filter, an
integrator or a differential operator is not an output but a rule that maps each input
signal to an output signal.
{Definition~\ref{SI-def:behavioral} concerns the computation of a single target
process. We now consider computation over a class of inputs.}

\paragraph{Behaviors.}
Following the behavioral approach of Willems \cite{SI-Willems1991,SI-Willems2007}, a
\textbf{behavior} is a set $\mathcal{B}$ of pairs of input and output trajectories
$(\mathbf{u}, \mathbf{y})$. A deterministic RM with {output map} $\phi$, {input class}
$\mathcal{U}$ and {initial set $\mathcal{X}_0$} has the \textbf{external behavior}
\[
  \mathcal{B}(\mathcal{M})  =  \bigl\{ \bigl(\mathbf{u},  \phi(c^{c_0,\mathbf{u}}(\cdot))\bigr) :
  \mathbf{u} \in \mathcal{U}, c_0 \in {\mathcal{X}_0} \bigr\}.
\]
{For each initial law $\mu_0 \in \mathcal{X}_0$ and each input trajectory
$\mathbf{u} \in \mathcal{U}$, a stochastic RM determines the law of the output process.} A behavior need not be the graph of an operator: it can be
a \emph{specification}, such as ``the output oscillates with a period in $[a,b]$'',
``the output adapts perfectly to step inputs'', or ``the output eventually exceeds a
threshold if and only if the input does''.

\begin{suppdefinition}[Semantics of an RM as an operator]
\label{SI-def:semantics}
  Let $\mathcal{M}$ be an RM with {output map} $\phi$.
  \begin{enumerate}
    \item[(i)] For a deterministic RM {and an initial condition $c_0 \in \mathcal{X}_0$},
      its \textbf{deterministic semantics} is the operator
      $\mathcal{O}^{{c_0}}(\mathbf{u})(t) = \phi(c^{c_0,\mathbf{u}}(t))$.
    \item[(ii)] For a stochastic RM {and an initial law $\mu_0 \in \mathcal{X}_0$},
      {suppose that the output is real-valued or vector-valued and that
      \[
        \mathbb E\left[\left\|\phi\left(X^{X_0,\mathbf{u}}(t)\right)\right\|\right]<\infty
      \]
      for every $\mathbf{u}\in\mathcal{U}$ and $t\geq 0$. The \textbf{mean semantics} is the operator}
      $\mathcal{O}_{\mathbb{E}}^{{\mu_0}}(\mathbf{u})(t) = \mathbb{E}\bigl[\phi(X^{X_0,\mathbf{u}}(t))\bigr]${, with
      $X_0$ distributed as $\mu_0$}.
    \item[(iii)] For a stochastic RM {and an initial law $\mu_0 \in \mathcal{X}_0$}, its
      \textbf{law semantics} maps $\mathbf{u}$ to the law of the process
      $\bigl(\phi(X^{X_0,\mathbf{u}}(t))\bigr)_{{t \in \mathbb{T}}}$.
  \end{enumerate}
  {The index is dropped when the initial condition is clear from the context.}
\end{suppdefinition}
{
These operators start at time zero. For a two-sided input on a shift-invariant class,
one may instead start at $s<t$ with a fixed admissible law $\mu$ and take
$\lim_{s\to-\infty}\mathbb E_{s,\mu}[\phi(X(t))]$ when the readout is integrable
and the finite limit exists independently of that law. This defines the mean response
from the remote past. It is causal because each finite run uses only the input through
$t$, and time-invariant because shifting the input shifts both endpoints of the run
by the same amount in the original time coordinates. The limit requires justification
for each application.
}

Section~\ref{SI-si:det} gives the operational semantics of an RM, its dynamics, and
Definition~\ref{SI-def:semantics} gives its denotational semantics, the operator it defines
with its readout. The phrase deterministic semantics refers to both, as the semantics of a
program refers both to its execution and to the function it computes.

{In Definitions~\ref{SI-def:operator}, \ref{SI-def:finitetime} and \ref{SI-def:transient},
$\mathcal{O}_s$ denotes either the deterministic operator or the mean operator of
Definition~\ref{SI-def:semantics}. We take $\mathscr{Y}$ to be a common metric space for
the values of the resulting signal and the target signal. For instance, when the
output is a molecular count, its mean may take any nonnegative real value.
Definition~\ref{SI-def:distributional} addresses distributional computation.}

\begin{suppdefinition}[Computable operator]
\label{SI-def:operator}
  Let $\mathcal{U}$ be a class of inputs{, for a machine its input class}, $d$ a metric on $\mathscr{Y}$, and $F$ an operator
  that maps each
  $\mathbf{u} \in \mathcal{U}$ to a signal $F(\mathbf{u}) : {\mathbb{T}} \to \mathscr{Y}$. An RM
  computes $F$ on $\mathcal{U}$, in a given semantics $\mathcal{O}_s$,
  \begin{enumerate}
    \item[(i)] \textbf{exactly} if $\mathcal{O}_s(\mathbf{u})(t) = F(\mathbf{u})(t)$ for all
      $\mathbf{u} \in \mathcal{U}${, every initial condition in $\mathcal{X}_0$,} and
      all $t \ge 0$,
    \item[(ii)] \textbf{asymptotically} if {$\sup_{\mathbf{u} \in \mathcal{U}}
      \sup_{\mu_0 \in \mathcal{X}_0}
      d\bigl(\mathcal{O}_s^{\mu_0}(\mathbf{u})(t), F(\mathbf{u})(t)\bigr) \to 0$ as
      $t \to \infty$ for a stochastic RM, with the supremum over $c_0 \in \mathcal{X}_0$
      and the semantics $\mathcal{O}^{c_0}$ for a deterministic one,}
    \item[(iii)] \textbf{with accuracy} $\varepsilon$ if {$\limsup_{t \to \infty}
      \sup_{\mathbf{u} \in \mathcal{U}} \sup_{\mu_0 \in \mathcal{X}_0}
      d\bigl(\mathcal{O}_s^{\mu_0}(\mathbf{u})(t), F(\mathbf{u})(t)\bigr) \le \varepsilon$,
      with the same replacement for a deterministic RM.}
  \end{enumerate}
  The operator $F$ is \textbf{computable} by a class of RMs if, for every $\varepsilon > 0$,
  some machine of the class computes it with accuracy $\varepsilon$.
\end{suppdefinition}

\paragraph{Finite-time computation.}
{For example, an error of $\varepsilon+ae^{-kt}$, with $a,k>0$, satisfies the
accuracy criterion of Definition~\ref{SI-def:operator}(iii), although it exceeds
$\varepsilon$ at every finite time. In a cell, the computation may have to meet a
prescribed tolerance before the stimulus ends. We therefore specify both the
tolerance and the time by which it must be met.}

\begin{suppdefinition}[Finite-time computation]
\label{SI-def:finitetime}
  Let $\varepsilon > 0$ and $T_0 \ge 0$.
  \begin{enumerate}
    \item[(i)] An RM computes the operator $F$ on $\mathcal{U}$, in the semantics
      $\mathcal{O}_s$, \textbf{within time} $T_0$ and \textbf{with accuracy} $\varepsilon$,
      {from its set of initial conditions $\mathcal{X}_0$}, if
      \[
        \sup_{\mathbf{u} \in \mathcal{U}} \sup_{t \ge T_0}
        d\bigl(\mathcal{O}_s(\mathbf{u})(t),  F(\mathbf{u})(t)\bigr)  \le  \varepsilon
        \qquad \text{{for every initial law or initial condition in that set}} .
      \]
    \item[(ii)] The \textbf{settling time} $T_{\mathcal{M}}(\varepsilon) =
T_{\mathcal M}(\varepsilon;\mathcal U)$ is the infimum of such $T_0$,
with $\inf\emptyset=\infty$.
\item[(iii)] For a finite horizon take $0\le T_0\le T_1$ and the supremum
over $[T_0,T_1]$.
  \end{enumerate}
\end{suppdefinition}

{The same time $T_0$ must suffice for every admissible input and initial
condition. In the mean semantics, the accuracy requirement applies to the mean
output. Individual cells may still deviate from the target by more than
$\varepsilon$. We next specify the probability with which a single cell must
compute the target to the prescribed accuracy.}

\begin{suppdefinition}[Finite-time computation by a single stochastic machine]
\label{SI-def:finitetimesingle}
  Let $\varepsilon > 0$, $\delta \in (0, 1)$ and $T_0 \ge 0$.
  \begin{enumerate}
    \item[(i)] A stochastic RM computes $F$ on $\mathcal{U}$ \textbf{within time} $T_0$
      \textbf{with accuracy} $\varepsilon$ \textbf{and confidence} $1 - \delta$ if
      \[
        \mathbb{P}\Bigl( d\bigl(\phi(X^{X_0,\mathbf{u}}(t)),  F(\mathbf{u})(t)\bigr) \le \varepsilon \Bigr)
         \ge  1 - \delta
        \qquad \text{for all } \mathbf{u} \in \mathcal{U}, {\mu_0 \in \mathcal{X}_0}, t \ge T_0 .
      \]
    \item[(ii)] {For $0\leq T_0\leq T_1$, the machine computes $F$
      with accuracy $\varepsilon$ and uniform confidence $1-\delta$ on $[T_0,T_1]$
      if, for every input $\mathbf{u}\in\mathcal{U}$ and initial law
      $\mu_0\in\mathcal{X}_0$,
      \[
        \mathbb P\left(
        \sup_{T_0\leq t\leq T_1}
        d\left(\phi(X^{X_0,\mathbf{u}}(t)),F(\mathbf{u})(t)\right)
        \leq\varepsilon
        \right)\geq 1-\delta,
      \]
      where we assume that the event is measurable.}
  \end{enumerate}
\end{suppdefinition}

{
In Definition~\ref{SI-def:finitetimesingle}(i), the probability bound applies separately
at each time. In item (ii), a single realization must meet the prescribed accuracy
throughout the interval with probability at least $1-\delta$.

For Definition~\ref{SI-def:finitetime}, let $e(t)$ be the supremum of the error at time
$t$ over all admissible inputs and initial conditions. Since
\[
  \limsup_{t\to\infty}e(t)=\inf_{T\geq 0}\sup_{t\geq T}e(t),
\]
the upper limit is at most $\varepsilon$ if and only if, for every
$\varepsilon'>\varepsilon$, there exists a finite $T$ such that
$e(t)\leq\varepsilon'$ for all $t\geq T$. Hence, computation with accuracy
$\varepsilon$ in Definition~\ref{SI-def:operator}(iii) is equivalent to finite
settling time for every $\varepsilon'>\varepsilon$. Taking $\varepsilon=0$
gives the corresponding equivalence for asymptotic computation. An explicit
bound on the settling time then tells us how long the computation may take.

The following result relates computation in the mean semantics to computation
by a single cell or a population.
}

{
\begin{suppproposition}[From mean to single cells and populations]\label{SI-prop:samples}
Let $\varepsilon>0$, $0<\delta<1$ and $0\le\beta<\varepsilon$.
For every fixed input, admissible initial law and $t\ge T_0$, suppose the real readout
$Y=\phi(X(t))$ satisfies
$|\mathbb EY-F(\mathbf u)(t)|\le\beta$ and $\mathrm{Var}(Y)\le\sigma^2$.
For $N$ independent copies, the average $\bar Y$ is within $\varepsilon$ of the target
with probability at least $1-\delta$ at each such time if
\[
 N\ge \max\left\{1,\left\lceil\frac{\sigma^2}{\delta(\varepsilon-\beta)^2}\right\rceil\right\}.
\]
In particular one cell suffices if $\sigma^2\le\delta(\varepsilon-\beta)^2$.
\end{suppproposition}
\begin{proof}
Fix an admissible input $\mathbf u$, an initial law $\mu_0$ and a time $t\geq T_0$.
Let $Y_1,\ldots,Y_N$ be independent copies of $Y$ and let $\bar Y$ be their average.
Then
\[
  \mathbb E\bar Y=\mathbb EY,\qquad
  \mathrm{Var}(\bar Y)=\frac{\mathrm{Var}(Y)}{N}\leq\frac{\sigma^2}{N}.
\]
By the triangle inequality and the bias bound,
\[
  |\bar Y-F(\mathbf u)(t)|\leq|\bar Y-\mathbb EY|+\beta.
\]
Since $\beta<\varepsilon$, Chebyshev's inequality gives
\[
  \begin{aligned}
    &\mathbb P(|\bar Y-F(\mathbf u)(t)|>\varepsilon)\\
    &\quad\leq\mathbb P(|\bar Y-\mathbb EY|>\varepsilon-\beta)\\
    &\quad\leq\frac{\sigma^2}{N(\varepsilon-\beta)^2}\leq\delta,
  \end{aligned}
\]
where the last inequality follows from the stated bound on $N$. Taking $N=1$
gives the single-cell condition.
\end{proof}
Averaging independent cells reduces the variance and leaves the bias unchanged.
The probability bound applies separately at each time, as in
Definition~\ref{SI-def:finitetimesingle}(i). It does not imply uniform confidence
over an interval as in Definition~\ref{SI-def:finitetimesingle}(ii).
}

\begin{suppdefinition}[SIZE, SPACE, TIME, REACTS and ENERGY]
\label{SI-def:complexity}
  Let $\mathcal{M}$ be an RM with $n$ species and $m$ reactions, {input class} $\mathcal{U}$ and
  {initial set $\mathcal{X}_0$}, and let $T > 0$.
  \begin{enumerate}
    \item[(i)] The \textbf{SIZE} of $\mathcal{M}$ is the pair $\mathrm{SIZE}(\mathcal{M}) = ( n, m )$.
      Under mass-action kinetics, its \textbf{molecularity} is $\max_k | {\nu_k^-} |$.
    \item[(ii)] The \textbf{SPACE} of a stochastic RM on $[0, T]$ is
      \[
        \mathrm{SPACE}_{\mathcal{M}}(T)  =  \sup_{\mathbf{u} \in \mathcal{U},  {\mu_0 \in \mathcal{X}_0}}
        \sup_{t \le T} \mathbb{E} \bigl[ \mathbf{1}^\top X^{X_0,\mathbf{u}}(t) \bigr] ,
      \]
      the largest expected number of molecules present, and that of a deterministic RM is
      $\sup_{\mathbf{u} \in \mathcal{U},  c_0 \in {\mathcal{X}_0}} \sup_{t \le T} \mathbf{1}^\top c^{c_0,\mathbf{u}}(t)$,
      the largest total concentration.
    \item[(iii)] The \textbf{TIME} of a computation with accuracy $\varepsilon$ is the settling
      time $T_{\mathcal{M}}(\varepsilon)$ of Definition~\ref{SI-def:finitetime}.
    \item[(iv)] Let $R_k(t)$ be the number of firings of $\mathcal{R}_k$ on $[0, t]$. The
      \textbf{REACTS} of a stochastic RM on $[0, T]$ is
      \[
        \mathrm{REACTS}_{\mathcal{M}}(T)  =  \sup_{\mathbf{u} \in \mathcal{U},  {\mu_0 \in \mathcal{X}_0}}
        \mathbb{E} \Bigl[ \sum_{k=1}^{m} R_k(T) \Bigr] ,
      \]
      and that of a deterministic RM read at volume $\Omega$ is
      \[
        \mathrm{REACTS}_{\mathcal{M}}(T)  =  \Omega \sup_{\mathbf{u} \in \mathcal{U},  c_0 \in {\mathcal{X}_0}}
        \int_0^T \sum_{k=1}^{m} \lambda_k \bigl( c^{c_0,\mathbf{u}}(t), u(t) \bigr)  dt .
      \]
      The \textbf{AVG\_REACTS} is
      $\mathrm{AVG\_REACTS}_{\mathcal{M}} = \limsup_{T \to \infty} \mathrm{REACTS}_{\mathcal{M}}(T) / T$.
    \item[(v)] Given an energy cost $e_k \ge 0$ for each firing of $\mathcal{R}_k$, the
      \textbf{POWER} of a stochastic RM at time $t$ under the input $\mathbf{u}$ from $X_0$ is
      $\mathrm{POWER}^{X_0,\mathbf{u}}_{\mathcal{M}}(t) = \sum_{k=1}^{m} e_k \mathbb{E} \bigl[ \lambda_k \bigl( X^{X_0,\mathbf{u}}(t), u(t) \bigr) \bigr]$,
      its \textbf{ENERGY} on $[0, T]$ is
      \[
        \mathrm{ENERGY}_{\mathcal{M}}(T)  =  \sup_{\mathbf{u} \in \mathcal{U},  {\mu_0 \in \mathcal{X}_0}}
        \mathbb{E} \Bigl[ \sum_{k=1}^{m} e_k R_k(T) \Bigr]
         =  \sup_{\mathbf{u} \in \mathcal{U},  {\mu_0 \in \mathcal{X}_0}}
        \int_0^T \mathrm{POWER}^{X_0,\mathbf{u}}_{\mathcal{M}}(t)  dt ,
      \]
      {where both expressions may take the value $+\infty$ and reactions of zero cost
      are omitted from the sums for POWER and ENERGY,}
      and its \textbf{AVG\_POW} is
      $\mathrm{AVG\_POW}_{\mathcal{M}} = \limsup_{T \to \infty} \mathrm{ENERGY}_{\mathcal{M}}(T) / T$.
{
      For a deterministic machine at volume $\Omega$, use
$\mathrm{POWER}(t)=\Omega\sum_k e_k\lambda_k(c(t),u(t))$ and take the
same supremum of the integrated power over inputs and deterministic starts.
In either description, setting every $e_k=1$ gives REACTS from ENERGY.
}
  \end{enumerate}
\end{suppdefinition}

{
Fix an input and an initial law. Let $\tau_n$ be the first time at which either
the total number of firings or the integral of the total propensity reaches $n$.
Each compensated reaction count stopped at $\tau_n$ is a bounded martingale. Hence,
\[
  \mathbb E[R_k(T\wedge\tau_n)]
  =\mathbb E\left[\int_0^{T\wedge\tau_n}\lambda_k(X(t),u(t)) dt\right].
\]
By nonexplosion and boundedness of the rates on finite intervals at each fixed
state, $\tau_n$ tends to infinity almost surely. Monotone convergence and
Tonelli's theorem give
\[
  \mathbb E[R_k(T)]=\int_0^T\mathbb E[\lambda_k(X(t),u(t))] dt.
\]
Multiplying by the respective costs, summing over reactions and taking the
supremum over inputs and initial laws gives the equality in item (v).
Unit costs give the corresponding formula for REACTS.
}

\begin{suppdefinition}[Population]
\label{SI-def:population}
  {Let $\mathcal M$ be a stochastic RM with real readout $\phi$ and target
  $F$ on $\mathcal U$. For reporter concentrations, substitute $\phi_\Omega(x)=x_Y/\Omega$
  for $\phi$ throughout this definition.
  Fix $\varepsilon>0$, $\delta\in(0,1)$ and $T_0\ge0$. For each input $\mathbf u$,
  initial law $\mu_0\in\mathcal X_0$ and $N\ge1$, take $N$ independent runs
  $X^{(r)}$ with this input and initial law. Put
  $\bar\phi_N(t)=N^{-1}\sum_{r=1}^N\phi(X^{(r)}(t))$. The
  \textbf{POPULATION} of $\mathcal M$ for $F$ is}
  \[
    \begin{aligned}
    \mathrm{POP}_{\mathcal{M}}(\varepsilon, \delta; T_0)  =  \min \Bigl\{ N \ge 1 : &
      \mathbb{P} \bigl( | \bar\phi_N(t) - F(\mathbf{u})(t) | \le \varepsilon \bigr) \ge 1 - \delta
      \\
      & \text{for all } \mathbf{u} \in \mathcal{U}, {\mu_0 \in \mathcal{X}_0}, t \ge T_0 \Bigr\} ,
    \end{aligned}
  \]
  and its \textbf{mean-square POPULATION} is
  \[
    \begin{aligned}
    \mathrm{POP}^{2}_{\mathcal{M}}(\varepsilon; T_0)  =  \min \Bigl\{ N \ge 1 : &
      \mathbb{E} \bigl[ ( \bar\phi_N(t) - F(\mathbf{u})(t) )^2 \bigr] \le \varepsilon^2
      \\
      & \text{for all } \mathbf{u} \in \mathcal{U}, {\mu_0 \in \mathcal{X}_0}, t \ge T_0 \Bigr\} ,
    \end{aligned}
  \]
  with $\min \emptyset = \infty$.
\end{suppdefinition}

{
The sufficient size in Proposition~\ref{SI-prop:samples} bounds
$\mathrm{POP}_{\mathcal M}(\varepsilon,\delta;T_0)$ from above.
Fix an admissible input $\mathbf u$, an initial law $\mu_0\in\mathcal X_0$ and a time $t\ge T_0$.
Let $Y=\phi(X(t))$ and $\bar Y=\bar\phi_N(t)$. Suppose that $\mathbb E[Y^2]<\infty$.
By independence, $\mathrm{Var}(\bar Y)=\mathrm{Var}(Y)/N$.
Since $\mathbb E[\bar Y-\mathbb EY]=0$, the cross term vanishes when we expand
the square about $\mathbb EY$. Hence,
\[
 \mathbb E[(\bar Y-F(\mathbf u)(t))^2]
 =(\mathbb EY-F(\mathbf u)(t))^2+\mathrm{Var}(Y)/N.
\]
Only the variance decreases with population size. If the absolute bias exceeds
$\varepsilon$ for even one admissible input, start and time $t\ge T_0$,
$\mathrm{POP}^2_{\mathcal M}(\varepsilon;T_0)=\infty$.
}

{\begin{suppremark}[Heterogeneous initial conditions]
\label{SI-rem:heterogeneous}
Definition~\ref{SI-def:population} draws the $N$ initial conditions from one admissible law.
Consider instead independent cells whose initial conditions are drawn from distinct laws
$\mu_0^{(1)}, \ldots, \mu_0^{(N)}$. If every $\mu_0^{(r)}$ lies in $\mathcal{X}_0$, the
{
proof of Proposition~\ref{SI-prop:samples} still applies. Each bias has magnitude
at most $\beta$, hence so does their average, and the independent variances sum
to at most $N\sigma^2$. For other starts both bounds must be checked again.
Forgetting can reduce an initial discrepancy after a transient, which may change
the available error margin.
}
\end{suppremark}}

\begin{suppdefinition}[Satisfaction of a behavioral specification]
  {Let $\mathcal S$ be a set of pairs of input and output trajectories.
  In (ii), let $0\leq\delta<1$ and assume that the event in (ii) is measurable
  for every admissible input and initial law.}
  \begin{enumerate}
    \item[(i)] A deterministic RM \textbf{implements} $\mathcal{S}$ on $\mathcal{U}$ if
      $\mathcal{B}(\mathcal{M}) \subseteq \mathcal{S}$.
    \item[(ii)] A stochastic RM implements $\mathcal{S}$ with confidence $1 - \delta$ if
      $\mathbb{P}\bigl((\mathbf{u}, \phi(X^{X_0,\mathbf{u}}(\cdot))) \in \mathcal{S}\bigr) \ge 1 - \delta$
      for every $\mathbf{u} \in \mathcal{U}$ and {$\mu_0 \in \mathcal{X}_0$}.
  \end{enumerate}
\end{suppdefinition}

{For example, $\mathcal S$ may require that the time average of the output
converge to a prescribed value for each constant input. For $\delta=0$, this
convergence must hold almost surely for each admissible initial law.}

\subsection{Modes of convergence}\label{SI-si:modes}
We next introduce four notions of computation. The first specifies the decay of
the initial transient, and the second measures the root-mean-square error in
a single cell at each time. The third concerns exactness at every volume and
convergence as the volume increases. The fourth concerns exactness of the
output distribution at each time.

\begin{suppdefinition}[Computation with an exponentially vanishing transient]
\label{SI-def:transient}
  An RM computes $F$ on $\mathcal{U}$, in a semantics $\mathcal{O}_s$, \textbf{with
  accuracy} $\varepsilon$ \textbf{and exponentially vanishing transient} if there are
  constants $\gamma, \eta > 0$ such that
  \[
    d \bigl( \mathcal{O}_s ( \mathbf{u} )(t),  F ( \mathbf{u} )(t) \bigr)
     \le  \varepsilon + \gamma  e^{ - \eta t }
    \qquad \text{for all } \mathbf{u} \in \mathcal{U}, t \ge 0 ,
  \]
  {for every initial condition in $\mathcal{X}_0$}.
\end{suppdefinition}

{
For any $\varepsilon'>0$, accuracy $\varepsilon+\varepsilon'$ holds after
$\eta^{-1}\log\max\{1,\gamma/\varepsilon'\}$ by direct substitution.
}

\begin{suppdefinition}[Computation in mean square]
\label{SI-def:meansquare}
  A stochastic RM computes $F$ on $\mathcal{U}$ \textbf{in mean square with accuracy}
  $\varepsilon$ \textbf{within time} $T_0$, from {$\mathcal{X}_0$}, if
  \[
    \sup_{\mathbf{u} \in \mathcal{U}} \sup_{t \ge T_0}
    \mathbb{E} \Bigl[ d \bigl( \phi ( X^{X_0, \mathbf{u}}(t) ),
      F(\mathbf{u})(t) \bigr)^2 \Bigr]^{1/2}  \le  \varepsilon
    \qquad \text{for every } {\mu_0 \in \mathcal{X}_0} .
  \]
\end{suppdefinition}

{
Suppose that the machine computes $F$ in mean square with accuracy $\varepsilon$
within time $T_0$. Fix an admissible input, an initial law and a time $t\geq T_0$.
Let $D_t=d(\phi(X(t)),F(\mathbf u)(t))$. For $\varepsilon>0$ and
$0<\delta<1$, Markov's inequality gives
\[
  \mathbb P\left(D_t>\frac{\varepsilon}{\sqrt{\delta}}\right)
  \leq\frac{\delta\mathbb E[D_t^2]}{\varepsilon^2}
  \leq\delta.
\]
Hence, at each time $t\geq T_0$, the machine achieves accuracy
$\varepsilon/\sqrt{\delta}$ with confidence $1-\delta$ in the sense of
Definition~\ref{SI-def:finitetimesingle}(i). The simultaneous guarantee in
Definition~\ref{SI-def:finitetimesingle}(ii) requires a separate argument.} On a fixed observation interval, we can apply Markov's inequality at each time
to the bound in Proposition~\ref{SI-prop:volumelimit}(b).
Proposition~\ref{SI-prop:samples} gives a corresponding estimate for the average
over independent cells.

{
Causality limits the accuracy attainable at a given time. Let $u_1,u_2$
be admissible inputs that agree on $[0,t]$. From the same initial state,
the deterministic outputs at $t$ coincide by uniqueness on this interval.
For the same initial law, the stochastic outputs at $t$ have the same
distribution since the inputs give identical propensities at each state
through time $t$ (Section~\ref{SI-si:det}).

Let $y_i=F(u_i)(t)$ and $\Delta=d(y_1,y_2)$. Write $z$ for the common
deterministic output or the common mean output when it exists.
The triangle inequality gives
\[
 \Delta\le d(y_1,z)+d(z,y_2)
 \le 2\max_{i=1,2}d(z,y_i).
\]
Thus the larger error is at least $\Delta/2$. For a single cell, let
$Z$ have the common output law. Taking expectations in the first
inequality with $z=Z$ and using
$\mathbb E[d(Z,y_i)]\le(\mathbb E[d(Z,y_i)^2])^{1/2}$ gives the same
lower bound on the larger root mean square error.

At this time Definition~\ref{SI-def:transient} therefore requires
$\varepsilon+\gamma e^{-\eta t}\ge\Delta/2$. The transient can absorb
a discrepancy at one time. If pairs agreeing up to the observation
time have target values separated by a fixed $\Delta_0>0$ or more
at arbitrarily late times, the supremum error at those times is at least
$\Delta_0/2$. Taking the upper limit in Definition~\ref{SI-def:operator}(iii)
gives $\varepsilon\ge\Delta_0/2$. For a time-invariant target on a
shift-invariant class of two-sided inputs, a single pair agreeing on
$(-\infty,t]$ with such a gap at $t$ suffices. Delaying both inputs
by $T-t$ preserves their agreement through $T$ and the gap at $T$
for every $T>t$.
}

\begin{suppdefinition}[Computation in the volume-scaled semantics]
\label{SI-def:volume}
  Let $\{ \mathcal{M}_\Omega \}_{\Omega > 0}$ be the volume-scaled family of a
  deterministic mass-action RM (Definition~\ref{SI-def:volumefamily}). The family computes $F$ on
  $\mathcal{U}$
  \begin{enumerate}
    \item[(i)] \textbf{exactly at every volume}, in a given semantics, if every
      $\mathcal{M}_\Omega$ computes $F$ exactly in that semantics,
{
    \item[(ii)] \textbf{in the volume limit} if, for each fixed input and specified start,
\[
 D_{\Omega,T}=\sup_{0\le t\le T}d(Y_\Omega(t),F(\mathbf u)(t))
 \xrightarrow[\Omega\to\infty]{\mathbb P}0
\]
for every finite $T$, with $Y_\Omega$ the readout in concentration units,
    \item[(iii)] \textbf{with root-mean-square rate} $r(\Omega)\to0$ if
$(\mathbb E[D_{\Omega,T}^2])^{1/2}\leq C(T)r(\Omega)$.
Uniformity over inputs or starts is stated separately. If the limit is the deterministic
trace $c_Y$, approximation of a different target still incurs the error of $c_Y$,
including any initial transient.
}
  \end{enumerate}
\end{suppdefinition}

\begin{suppdefinition}[Exactness in marginal law]
\label{SI-def:marginallaw}
  A stochastic RM computes a family of laws $\{ \mu_{\mathbf{u}, t}^{{\mu_0}} \}${,
  indexed by its initial laws,} \textbf{exactly in marginal law} if, for every
  $\mathbf{u} \in \mathcal{U}${,} every $t$ {and every $\mu_0 \in \mathcal{X}_0$},
  the law of $\phi ( X^{X_0, \mathbf{u}}(t) )${, with $X_0$ distributed as $\mu_0$,}
  equals $\mu_{\mathbf{u}, t}^{{\mu_0}}$.
\end{suppdefinition}

{
Specifying one-time marginals leaves temporal correlations undetermined.
For example, a fair binary variable held fixed and a stationary symmetric
two-state chain with positive switching rate have the same marginals
and different two-time laws. Definition~\ref{SI-def:distributional} fixes
the entire process law for a given input across all admissible starts.
Likewise, a condition at stationarity (Definition~\ref{SI-def:steady}) alone
gives no uniform convergence from the allowed starts
(Definition~\ref{SI-def:operator}). Specifications can also be written in
temporal logics used for biochemical models \cite{SI-Calzone2006}.
}

\subsection{Exactness in mean}

This subsection gives a sufficient condition under which the mean output of a
stochastic machine with nonlinear reactions coincides with the deterministic output.

\begin{supplemma}[Exactness in mean for closed linear observables]
\label{SI-lem:exactmean}
  Assume that
  \begin{enumerate}
    \item[(i)] $\mathcal{M}$ is a deterministic RM with mass-action kinetics and
      $\mathcal{M}_\Omega$ its stochastic RM at volume $\Omega$
      (Definition~\ref{SI-def:volumefamily}),
\item[(ii)] first moments and the rate coefficients along the input are locally bounded in time,
    \item[(iii)] $V$ is a subspace of linear functionals $c \mapsto \theta^\top c$ such that
      every reaction of order two or more satisfies $\theta^\top \nu_k = 0$ for all
      $\theta \in V$,
    \item[(iv)] For each $\theta\in V$, there exist functions $\theta':U\to V$ and
$\beta_\theta:U\to\mathbb R$, locally integrable along the input, such that
\[
  \sum_k(\theta^\top\nu_k)\lambda_k(c,u)=\theta'(u)^\top c+\beta_\theta(u)
\]
for all $u\in U$ and $c\in\mathbb R_{\geq0}^n$, where $\lambda_k$ denotes
the deterministic mass-action rate.
    \item[(v)] $\mathbb{E}[X_\Omega(0)] = \Omega c_0$ {with $c_0 \in \mathcal{X}_0$}.
  \end{enumerate}
  Then $\mathbb{E}[\theta^\top X_\Omega(t)]/\Omega = \theta^\top c^{c_0,\mathbf{u}}(t)$ for all
  $\theta \in V$, $t \ge 0$ and $\Omega > 0$.
\end{supplemma}

\begin{proof}
  Reactions of order at most one have propensities
  $\lambda_k(X_\Omega, u) = \Omega  \lambda_k(X_\Omega/\Omega, u)$ in $\mathcal{M}_\Omega$
{
(Section~\ref{SI-si:relation}). Discard channels with zero projected
jump before taking expectations. By (ii) and (iii) each remaining channel has
integrable intensity in expectation on finite intervals, so its compensated count
is a martingale.
Fix $\theta\in V$ and let $K_\theta=\{k:\theta^\top\nu_k\neq0\}$.
Write $R_k(t)$ for the number of firings of reaction $k$ by time $t$. Then
\[
  \theta^\top X_\Omega(t)=\theta^\top X_\Omega(0)
  +\sum_{k\in K_\theta}(\theta^\top\nu_k)R_k(t).
\]
By (iii), only reactions of order zero or one contribute to the projected drift.
Hence, at a count state $x$, the drift of $\theta^\top X_\Omega/\Omega$
equals the left-hand side of (iv) evaluated at $c=x/\Omega$. Taking
expectations and using (iv), we obtain
\[
  m_\theta(t)=m_\theta(0)+
  \int_0^t\left[m_{\theta'(u(s))}(s)+\beta_\theta(u(s))\right]ds,
\]
where $m_\theta(t)=\mathbb E[\theta^\top X_\Omega(t)]/\Omega$.
Differentiating gives, almost everywhere,
\[
 \frac{d}{dt}m_\theta(t)=m_{\theta'(u(t))}(t)+\beta_\theta(u(t)).
\]
In a basis of $V$ this is a linear system with locally integrable coefficients.
By (iv) the projections of the deterministic trajectory solve the same system,
with identical initial values by (v). Uniqueness gives the claim.
}
\end{proof}

{
Annihilation preserves the difference of two rails. The lemma also requires closure
of its drift. A nonlinear sensing term can violate condition (iv).
}

Let $\dot x = A x + B u$, $y = C x$ be a linear system with $x \in \mathbb{R}^n$. Write
$A = P - N$, where $P$ contains the diagonal and the nonnegative off-diagonal entries of $A$
and $N \ge 0$ the magnitudes of its negative off-diagonal entries, and write $B = B^+ - B^-$
with $B^\pm \ge 0$. The \textbf{dual-rail RM} of $(A, B)$ has species $\mathbf{X}_i^{\pm}$ and
reactions
\[
  \mathbf{X}_j^{\pm} \xrightarrow{P_{ij}} \mathbf{X}_j^{\pm} + \mathbf{X}_i^{\pm} (i \ne j), \quad
  \mathbf{X}_j^{\mp} \xrightarrow{N_{ij}} \mathbf{X}_j^{\mp} + \mathbf{X}_i^{\pm}, \quad
  \mathbf{X}_i^{\pm} \xrightarrow{|P_{ii}|} \emptyset \text{ or } 2\mathbf{X}_i^{\pm}, \quad
  \emptyset \xrightarrow{(B^{\pm} u)_i} \mathbf{X}_i^{\pm},
\]
the second-to-last reaction being chosen according to the sign of $P_{ii}$, optionally
complemented by annihilations $\mathbf{X}_i^{+} + \mathbf{X}_i^{-} \xrightarrow{\kappa_i} \emptyset$.
{This construction allows the input to drive several birth reactions.
The output is a linear combination of differences between rail concentrations.}

\begin{suppproposition}[Linear time-invariant systems]
\label{SI-prop:lti}
  Assume that
  \begin{enumerate}
    \item[(i)] the input $u \in \mathbb{R}^m_{\ge 0}$ is nonnegative and locally bounded,
    \item[(ii)] the RM is the dual-rail RM of $(A, B)$, with or without annihilations,
    \item[(iii)] {its deterministic initial set is
      $\mathcal X_0=\{(x(0)^+,x(0)^-)\}$, where
      $x_i(0)^\pm=\max\{\pm x_i(0),0\}$, so that}
      $c^{\pm}(0) = x(0)^{\pm}$ in the deterministic semantics, and {the initial set of}
      its stochastic RM $\mathcal{M}_\Omega$ {is the set of} initial law{s} with
      finite first moments and $\mathbb{E}[X^{\pm}_\Omega(0)] = \Omega  x(0)^{\pm}$.
  \end{enumerate}
  Then
  \begin{enumerate}
    \item[(a)] the RM computes $u \mapsto y$ exactly in the deterministic semantics, with
      readout $\phi = C(c^{+} - c^{-})$,
    \item[(b)] $\mathcal{M}_\Omega$ computes $u \mapsto y$ exactly in the mean semantics at
      every volume $\Omega > 0$, {with readout $C(X_\Omega^+-X_\Omega^-)/\Omega$,
      where $X_\Omega^+$ and $X_\Omega^-$ are the vectors of rail counts.}
  \end{enumerate}
\end{suppproposition}

\begin{proof}
  Set $\kappa_i = 0$ when the $i$th annihilation is absent. Under mass action, the rails obey
  \[
    \dot c_i^{\pm}  =  \sum_{j \ne i} P_{ij}  c_j^{\pm} + P_{ii}  c_i^{\pm}
      + \sum_{j} N_{ij}  c_j^{\mp} + ( B^{\pm} u )_i - \kappa_i  c_i^{+} c_i^{-} ,
  \]
  since $N$ has a zero diagonal. Let $d = c^{+} - c^{-}$. Subtracting the two equations, the
  annihilation terms cancel and
  $\dot d = ( P - N ) d + ( B^{+} - B^{-} ) u = A d + B u$, with
  $d(0) = x(0)^{+} - x(0)^{-} = x(0)$. Write the rail equations as
  $\dot c = L c + \beta(t) - a(c)$, where $L$ is the matrix of the linear terms, which is
  Metzler, $\beta(t) \ge 0$ collects the inputs and $a(c) \ge 0$ the annihilation terms. Let
  $s$ solve $\dot s = L s + \beta(t)$ from $s(0) = c(0)$. As long as $c$ exists,
  $v = s - c$ satisfies $\dot v = L v + a(c)$ with $v(0) = 0$ and $a(c) \ge 0$, and since
  $e^{L t}$ is a nonnegative matrix for $L$ Metzler, $v \ge 0$. The nonnegative orthant is
  forward invariant under mass action, so $0 \le c \le s$, the
  solution exists for all $t \ge 0$, and by uniqueness for the linear equation, $d = x$
  and $\phi = C d = y$.

{
Let $S$ count all rail molecules. Only channels increasing $S$ enter the upper
bound on its drift. Each adds one molecule, and their combined intensity is at most
$\ell S+\Omega b|u(t)|_1$, with $\ell$ the largest column sum of the entrywise
positive part of $L$ and $b$ the largest column sum of $B^++B^-$. Let $\tau_k$
be the first time $S$ exceeds $k$. Dynkin's
}
  formula and Gronwall's lemma give
  $\mathbb{E}[ S(t \wedge \tau_k) ] \le \bigl( \mathbb{E}[ S(0) ] + \Omega b \int_0^t | u(r) |_1  dr \bigr) e^{\ell t}$.
{
On $\{\tau_k\leq t\}$, the stopped count is at least $k+1$, including when
$S(0)>k$. Hence
\[
  \mathbb P(\tau_k\leq t)
  \leq\frac{\mathbb E[S(t\wedge\tau_k)]}{k+1}
  \longrightarrow 0
  \quad\text{as }k\to\infty.
\]
Rates are bounded on finite count sets
over finite intervals, excluding explosion there. Letting $k$ increase rules out
explosion altogether and Fatou's lemma yields locally bounded first moments.
Let $V$ be spanned by the functionals
}
  $\theta_i^\top c = c_i^{+} - c_i^{-}$, $i = 1, \ldots, n$. The only reactions of order two
  are the annihilations, whose stoichiometric vectors $\nu = - e_k^{+} - e_k^{-}$, with $e_k^{\pm}$ the unit vector of
  $\mathbf{X}_k^{\pm}$, satisfy
  $\theta_i^\top \nu = 0$ for every $i$ and $k$, which is condition {(iii)} of
  Lemma~\ref{SI-lem:exactmean}. The drift of $\theta_i^\top c$ is
  $( A d + B u )_i = \sum_j A_{ij}  \theta_j^\top c + ( B u )_i$, which is condition {(iv)}.
  The lemma gives $\mathbb{E}[ X^{+}_{i,\Omega}(t) - X^{-}_{i,\Omega}(t) ] / \Omega = d_i(t) = x_i(t)$,
  and the mean readout equals $C x(t) = y(t)$ for all $t \ge 0$ and $\Omega > 0$.
\end{proof}

{
The difference can remain bounded while both rails grow. Without annihilation,
the vector $q=c^++c^-$ satisfies $\dot q=(P+N)q+(B^++B^-)u$.
A Hurwitz matrix $P+N$ suffices for
bounded rails under bounded forcing, by exponential decay of its semigroup.
Section~\ref{SI-si:num:lti} gives a numerical example with annihilation.
A state readout cannot in general reproduce direct feedthrough $Du$ at an arbitrary
input jump, since the state has no instantaneous response. For $L$-Lipschitz inputs,
a filter $\tau\dot z=u-z$ gives
$|D(z-u)|\le\|D\|(|z(0)-u(0)|e^{-t/\tau}+L\tau)$ by variation of constants.
This permits uniform approximation after a transient for bounded initial errors.
Dual rails provide a synthetic encoding of signed quantities.
}
Natural circuits carry signed quantities through rate inhibition, through dedicated
{
sequestration pairs, as in the feedback controller of Section~\ref{SI-sec:antithetic}, and
}
through push-pull modification cycles on conserved totals, where conservation bounds the
rails by construction at the {cost} of a saturating range. The present construction belongs
to the synthetic, measurement-based setting.

{
Oishi and Klavins \cite[Section~2.2]{OishiKlavins2011} realize a signed
integral using two molecular species removed in pairs. In part (b) below
the two production rates are prescribed externally.
}
\begin{suppcorollary}[Low-pass filtering and integration]
\label{SI-cor:filterint}
{
Assume that the inputs are nonnegative and locally bounded. Then
}
  \begin{enumerate}
  \item[(a)] Let $a > 0$ and $b \ge 0$. The first-order low-pass filter $\dot y = -a y + b u$,
  $y(0) \ge 0$, is computed exactly in the deterministic semantics by the RM
  \[
    \emptyset \xrightarrow{  b u  } \mathbf{Y} , \qquad \mathbf{Y} \xrightarrow{  a  } \emptyset ,
  \]
  with readout $c_Y$ and initial {set $\mathcal{X}_0 = \{ y(0) \}$, so that}
  $c_Y(0) = y(0)$, and exactly in the mean semantics
  of its stochastic RM $\mathcal{M}_\Omega$ at every volume $\Omega > 0$, with readout
  $x_Y / \Omega$ and {initial set made of the} initial law{s} with
  $\mathbb{E}[ Y_\Omega(0) ] = \Omega  y(0)$.
  \item[(b)] Let the input $u = ( u^{+}, u^{-} )$ have two nonnegative coordinates and let
  $\kappa > 0$. The signed integrator
  $y(t) = y(0) + \int_0^t ( u^{+}(s) - u^{-}(s) )  ds$ is computed exactly in the
{
  deterministic semantics by the sequestration-based integrator
}
  \[
    \emptyset \xrightarrow{  u^{+}  } \mathbf{Z}_1 , \qquad
    \emptyset \xrightarrow{  u^{-}  } \mathbf{Z}_2 , \qquad
    \mathbf{Z}_1 + \mathbf{Z}_2 \xrightarrow{  \kappa  } \emptyset ,
  \]
  with readout $c_{Z_1} - c_{Z_2}$ and {initial set $\mathcal{X}_0$ made of the initial
  conditions} with
  $c_{Z_1}(0) - c_{Z_2}(0) = y(0)$, and exactly in the mean semantics of
  $\mathcal{M}_\Omega$ at every volume $\Omega > 0$, with readout
  $( x_{Z_1} - x_{Z_2} ) / \Omega$ and {initial set made of the} initial law{s} with
  {finite means and $\mathbb{E}[ Z_{1,\Omega}(0) ] - \mathbb{E}[ Z_{2,\Omega}(0) ] = \Omega  y(0)$}.
  \end{enumerate}
\end{suppcorollary}

\begin{proof}
  (a) Under mass action, the deterministic machine obeys
  $\dot c_Y = b u(t) - a c_Y$, which is the filter equation, and $c_Y(0) = y(0)$. This
  linear equation has a unique solution, so $c_Y = y$. In $\mathcal{M}_\Omega$, the count
  $Y_\Omega(t)$ is at most $Y_\Omega(0)$ plus the number of births on $[0, t]$, whose mean
  is $\Omega b \int_0^t u(s)  ds$, so the first moment is finite and locally bounded in
  time. {There are almost surely finitely many births on each finite interval.
  The number of deaths is bounded by the initial count plus the number of births,
  so the machine is nonexplosive.} Both reactions have order at most one, so condition {(iii)} of
  Lemma~\ref{SI-lem:exactmean} holds for $V$ spanned by $c \mapsto c_Y$, and the drift
  $b u - a c_Y$ has the form required by condition {(iv)}. The lemma gives
  $\mathbb{E}[ Y_\Omega(t) ] / \Omega = c_Y(t) = y(t)$ for all $t \ge 0$ and $\Omega > 0$.

  (b) Under mass action, the deterministic machine obeys
  $\dot c_{Z_1} = u^{+}(t) - \kappa c_{Z_1} c_{Z_2}$ and
  $\dot c_{Z_2} = u^{-}(t) - \kappa c_{Z_1} c_{Z_2}$. The solution stays nonnegative and
  satisfies $c_{Z_1}(t) \le c_{Z_1}(0) + \int_0^t u^{+}(s)  ds$ and
  $c_{Z_2}(t) \le c_{Z_2}(0) + \int_0^t u^{-}(s)  ds$, so it exists for all
  $t \ge 0$. The difference $d = c_{Z_1} - c_{Z_2}$ obeys $\dot d = u^{+}(t) - u^{-}(t)$
  with $d(0) = y(0)$, hence $d = y$. In $\mathcal{M}_\Omega$, each count
  $Z_{i,\Omega}(t)$ is at most its initial value plus its number of births on
  $[0, t]$, so the first moments are finite and locally bounded in time.
  {On $[0,t]$, the two birth counts have means $\Omega\int_0^t u^+(s)ds$ and
  $\Omega\int_0^t u^-(s)ds$. Both counts are therefore finite almost surely.
  Each annihilation removes two molecules, so only finitely many annihilations
  can occur on this interval.} Let $V$ be
  spanned by $\theta = e_{Z_1} - e_{Z_2}$, where $e_{Z_i}$ is the unit vector of
  $\mathbf{Z}_i$. The only reaction of order two is the annihilation, whose
  stoichiometric vector $\nu = - e_{Z_1} - e_{Z_2}$ satisfies $\theta^\top \nu = 0$, which
  is condition {(iii)} of Lemma~\ref{SI-lem:exactmean}. The drift of $\theta^\top c$ is
  $u^{+} - u^{-}$, of the form $\theta'^\top c + \beta_\theta(u)$ with $\theta' = 0 \in V$,
{
which is condition (iv). For each initial law take $c_0$ equal to its vector
of means divided by $\Omega$, which has the prescribed difference. The lemma gives
}
  $\mathbb{E}[ Z_{1,\Omega}(t) - Z_{2,\Omega}(t) ] / \Omega = d(t) = y(t)$ for all
  $t \ge 0$ and $\Omega > 0$.
\end{proof}

{
When both production rates vanish, the difference between the two counts remains
constant in each cell because annihilation removes one molecule from each rail.
When the two rates are equal and positive, the mean difference remains constant,
but individual births change the difference in a single cell.
From a common start, two drives with different accumulated net inputs followed by
the same future retain their separation in the deterministic and mean outputs.
}

\subsection{Operators with fading memory}

{We now define fading memory for bounded inputs. In Lemma~\ref{SI-lem:fmapprox}
we show how to approximate operators with this property, including nonlinear
operators, when the inputs have a common Lipschitz bound.}

\begin{suppdefinition}[Fading memory]
\label{SI-def:fadingmemory}
  Let $\mathcal{K}$ be a class of inputs $u : \mathbb{R} \to [0, u_{\max}]$, invariant under
  the shifts $(S_\tau u)(s) = u(s + \tau)$, $\tau \in \mathbb{R}$, and let $F$ map each
  $u \in \mathcal{K}$ to a function $F(u) : \mathbb{R} \to \mathbb{R}$. The operator $F$
  \begin{enumerate}
    \item[(i)] is \textbf{causal} if $F(u_1)(t) = F(u_2)(t)$ whenever $u_1$ and $u_2$ agree
      on $(-\infty, t]$,
    \item[(ii)] is \textbf{time-invariant} if $F(S_\tau u)(t) = F(u)(t + \tau)$ for all
      $u \in \mathcal{K}$ and $t, \tau \in \mathbb{R}$,
    \item[(iii)] has \textbf{fading memory} if it is causal and time-invariant and there is a
      decreasing weight $w : \mathbb{R}_{\ge 0} \to (0, 1]$ with $w(s) \to 0$ such that for
      every $\varepsilon > 0$ there is $\delta > 0$ with
      \[
        \sup_{s \ge 0} | u_1 ( t - s ) - u_2 ( t - s ) |  w(s)  \le  \delta
        \quad \Longrightarrow \quad
        | F ( u_1 )(t) - F ( u_2 )(t) |  \le  \varepsilon ,
      \]
      for all $u_1, u_2 \in \mathcal{K}$ and all $t$ \cite{SI-BoydChua1985},
    \item[(iv)] for a vector input $u = ( u^1, \ldots, u^p )$ taking values in
      $[0, u_{\max}]^p$, is causal, time-invariant or of fading memory by the same
      definitions, with the weighted deviation read as
      $\sup_{s \ge 0} \max_{1 \le l \le p} | u_1^l ( t - s ) - u_2^l ( t - s ) |  w(s)$, and,
      with several outputs, has fading memory when each of its components does.
  \end{enumerate}
\end{suppdefinition}

{
For the bounded inputs in Definition~\ref{SI-def:fadingmemory}, item (iii)
is equivalent to the condition on recent inputs in the main text.
Keep causality and time invariance fixed. For every $\varepsilon>0$,
the latter condition requires a finite $T>0$ and a $\delta>0$ such that,
for all $u_1,u_2\in\mathcal K$ and $t\in\mathbb R$,
\[
 \sup_{0\le s\le T}|u_1(t-s)-u_2(t-s)|\le\delta
 \quad\Longrightarrow\quad
 |F(u_1)(t)-F(u_2)(t)|\le\varepsilon .
\]
\begin{proof}
Fix $\varepsilon>0$ and let $\eta>0$ be the weighted input tolerance
in item (iii). Choose $T>0$ with $u_{\max}w(T)\le\eta$ and set
$\delta=\eta$. If the inputs differ by at most $\delta$ over the last
$T$ time units, then for $0\le s\le T$ the weighted difference is at
most $\eta$ since $w(s)\le1$. For $s>T$, the same bound follows from
$|u_1(t-s)-u_2(t-s)|\le u_{\max}$ and $w(s)\le w(T)$.
Item (iii) now gives the output bound.

Conversely, fix any decreasing positive weight $w\le1$ tending to
zero. For each $\varepsilon>0$, take $T,\delta$ from the condition on
recent inputs and set $\eta=\delta w(T)>0$. If the weighted supremum is
at most $\eta$, then for $0\le s\le T$ the input difference is at most
$\eta/w(s)\le\delta$. This gives the required output bound in item (iii).
Both arguments hold for vector inputs with the maximum over components
as in item (iv).
For bounded signed inputs, replace $u_{\max}$ in the choice of $T$ by a common
upper bound on the absolute difference between two admissible values of each
input component.
\end{proof}
}

\begin{supplemma}[Approximation by exponential traces]
\label{SI-lem:fmapprox}
  Assume that
  \begin{enumerate}
    \item[(i)] $\mathcal{K}$ is the set of inputs $u : \mathbb{R} \to [0, u_{\max}]$ that are
      Lipschitz with constant $L$,
    \item[(ii)] $F$ is a causal, time-invariant operator with fading memory on $\mathcal{K}$
      (Definition~\ref{SI-def:fadingmemory}).
  \end{enumerate}
  For $n \ge 1$, let $L_n(u, t) = \int_0^\infty e^{-n r}  u(t - r)  dr$. Then, for every
  $\varepsilon > 0$, there are distinct positive integers $n_1, \ldots, n_m$ and a polynomial
  $p$ such that
  \[
    \bigl| p\bigl( L_{n_1}(u, t), \ldots, L_{n_m}(u, t) \bigr) - F(u)(t) \bigr|
       \le  \varepsilon
    \qquad \text{for all } u \in \mathcal{K} \text{ and } t \in \mathbb{R} .
  \]
\end{supplemma}

\begin{proof}
  We follow the argument of Boyd and Chua \cite{SI-BoydChua1985} and proceed in four steps.
  We use the shifts $S_\tau$ of Definition~\ref{SI-def:fadingmemory}. The class
  $\mathcal{K}$ is invariant under shifts, since a shift preserves the range
  $[0, u_{\max}]$ and the Lipschitz constant $L$. We write $\eta$ for the constant that
  Definition~\ref{SI-def:fadingmemory} associates with a tolerance.

  \emph{Step 1: the set of pasts is a compact metric space.} Let $\mathcal{P}$ be the set of
  functions $v : (-\infty, 0] \to [0, u_{\max}]$ that are Lipschitz with constant $L$. Every
  $v \in \mathcal{P}$ is the restriction of an element of $\mathcal{K}$, for instance of its
  extension by the constant $v(0)$ on $(0, \infty)$, and conversely the restriction of every
  $u \in \mathcal{K}$ to $(-\infty, 0]$ lies in $\mathcal{P}$. We equip $\mathcal{P}$ with
  the metric
  \[
    d(v_1, v_2)  =  \sum_{k=1}^{\infty} 2^{-k} \min\Bigl( 1, \sup_{-k \le s \le 0}
      | v_1(s) - v_2(s) | \Bigr) ,
  \]
  whose convergent sequences are the sequences that converge uniformly on every compact
  subset of $(-\infty, 0]$. Let $(v_j)$ be a sequence in $\mathcal{P}$. On each interval
  $[-k, 0]$, the functions $v_j$ are uniformly bounded by $u_{\max}$ and equicontinuous with
  constant $L$, so the Arzel\`a--Ascoli theorem gives a subsequence that converges uniformly
  on $[-k, 0]$. Extracting successively for $k = 1, 2, \ldots$ and taking the diagonal
  subsequence gives a subsequence that converges uniformly on every $[-k, 0]$ to a function
  $v$. The limit takes values in $[0, u_{\max}]$ and satisfies
  $|v(s) - v(s')| \le L |s - s'|$, as a pointwise limit of functions with these properties,
  so $v \in \mathcal{P}$ and $d(v_j, v) \to 0$ along the subsequence. Hence $(\mathcal{P}, d)$
  is sequentially compact, and therefore compact, being a metric space.

  \emph{Step 2: the output at time zero is a continuous function on $\mathcal{P}$.} Let
  $u_1, u_2 \in \mathcal{K}$ agree on $(-\infty, 0]$. The weighted deviation of
  Definition~\ref{SI-def:fadingmemory} at $t = 0$ vanishes, so
  $|F(u_1)(0) - F(u_2)(0)| \le \varepsilon'$ for every $\varepsilon' > 0$, and
  $F(u_1)(0) = F(u_2)(0)$. The function $\hat F(v) = F(u)(0)$, where $u \in \mathcal{K}$ is
  any input whose restriction to $(-\infty, 0]$ is $v$, is therefore well defined on
  $\mathcal{P}$. Let $\varepsilon' > 0$ and let $\eta > 0$ be the associated constant of
  Definition~\ref{SI-def:fadingmemory}. Since $w(s) \to 0$, there is $R > 0$ with
  $u_{\max}  w(R) \le \eta$. Let $v_1, v_2 \in \mathcal{P}$ satisfy
  $\sup_{-R \le s \le 0} |v_1(s) - v_2(s)| \le \eta$. For $0 \le s \le R$,
  $|v_1(-s) - v_2(-s)|  w(s) \le \eta$, since $w \le 1$. For $s > R$,
  $|v_1(-s) - v_2(-s)|  w(s) \le u_{\max}  w(R) \le \eta$, since both functions take values
  in $[0, u_{\max}]$ and $w$ is decreasing. Hence the weighted deviation is at most $\eta$
  and $|\hat F(v_1) - \hat F(v_2)| \le \varepsilon'$. Choose an integer $k\ge R$ and set $\tilde\eta=\min(\eta,1/2)$.
If $d(v_1,v_2)\le 2^{-k}\tilde\eta$, the $k$th term in the definition of $d$ gives
\[
  \min\left(1,\sup_{-k\le s\le0}|v_1(s)-v_2(s)|\right)\le\tilde\eta<1.
\]
Hence, the two inputs differ by at most $\eta$ on $[-R,0]$, which proves
the uniform continuity of $\hat F$ on $(\mathcal P,d)$.

  \emph{Step 3: the exponential functionals separate points.} For $n = 1, 2, \ldots$, let
  \[
    L_n(v)  =  \int_0^\infty e^{-n r}  v(-r)  dr , \qquad v \in \mathcal{P} ,
  \]
  which takes values in $[0, u_{\max}/n]$. Each $L_n$ is continuous on $(\mathcal{P}, d)$,
  since for every $R > 0$
  \[
    | L_n(v_1) - L_n(v_2) |  \le  \frac{1}{n} \sup_{-R \le s \le 0} | v_1(s) - v_2(s) |
       +  \frac{u_{\max}}{n}  e^{-n R} ,
  \]
  and both terms are made small by taking $R$ large first and then $v_2$ close to $v_1$.
  Let $v_1, v_2 \in \mathcal{P}$ satisfy $L_n(v_1) = L_n(v_2)$ for every $n \ge 1$, and set
  $g = v_1 - v_2$. The substitution $x = e^{-r}$ gives
  \[
    0  =  L_{a+1}(v_1) - L_{a+1}(v_2)  =  \int_0^1 x^{a}  h(x)  dx ,
    \qquad h(x) = g(\log x) , \qquad a = 0, 1, 2, \ldots .
  \]
  The function $h$ is bounded and continuous on $(0, 1]$. Since every polynomial has zero
  integral against $h$, the Weierstrass approximation theorem gives
  $\int_0^1 q(x)  h(x)  dx = 0$ for every continuous $q$ on $[0, 1]$.
  {Set $q(0)=0$ and $q(x)=xh(x)$ for $0<x\leq1$. Since $h$ is bounded,
  $q$ is continuous at zero. We thus obtain
  \[
    \int_0^1 xh(x)^2 dx=0.
  \]
  The integrand is nonnegative and continuous on $(0,1]$, so $h$ vanishes there.
  Hence $v_1=v_2$.}

  \emph{Step 4: polynomial approximation.} Let $\mathcal{A}$ be the set of functions on
  $\mathcal{P}$ of the form $q(L_{n_1}, \ldots, L_{n_m})$, with $m \ge 1$, distinct positive
  integers $n_1, \ldots, n_m$ and $q$ a real polynomial. It is a subalgebra of the
  continuous functions on $\mathcal{P}$ that contains the constants and, by Step 3,
  separates points. By Step 1 and the Stone--Weierstrass theorem, $\mathcal{A}$ is dense in
  the continuous functions on $\mathcal{P}$ for the supremum norm. By Step 2, there are
  integers $n_1, \ldots, n_m$ and a polynomial $p$ such that
  \[
    \bigl| p\bigl( L_{n_1}(v), \ldots, L_{n_m}(v) \bigr) - \hat F(v) \bigr|
       \le  \varepsilon \qquad \text{for every } v \in \mathcal{P} .
  \]
  For $u \in \mathcal{K}$ and {$t \in \mathbb{R}$}, let $v_t$ be the
  restriction of $S_t u$ to $(-\infty, 0]$. By time invariance,
  $F(u)(t) = F(S_t u)(0) = \hat F(v_t)$, and
  $L_{n_i}(v_t) = L_{n_i}(u, t)$. Hence
  \[
    \Bigl| p\bigl( L_{n_1}(v_t), \ldots, L_{n_m}(v_t) \bigr) - F(u)(t) \Bigr|
       \le  \varepsilon \qquad \text{for every } u \in \mathcal{K} \text{ and } t \in \mathbb{R} .
  \]
\end{proof}

{
Lemma~\ref{SI-lem:fmapprox} supplies a polynomial approximation in ideal traces.
Section~\ref{SI-si:biomolecular} addresses the separate task of approximating positive
targets with a single output species using traces of the transformed input.
An integral that retains a nonzero difference indefinitely lies outside this
fading-memory argument, as discussed in
}
{
Section~\ref{SI-si:memory}. For $u\in\mathcal K$, a machine started at zero
time receives only the restriction to $[0,\infty)$, while the target $F(u)(t)$
uses the full history. Two extensions of the same restriction have weighted
distance at most $u_{\max}w(t)$ at time $t\ge0$. Thus their target values
approach one another uniformly by Definition~\ref{SI-def:fadingmemory}.
}

\begin{supplemma}[Memory window for an exponentially decaying weight]
\label{SI-lem:window}
{%
Assume that
\begin{enumerate}
  \item[(i)] $F$ has fading memory on $\mathcal{K}$ (Definition~\ref{SI-def:fadingmemory}) with a weight
satisfying $w(s)\le C_we^{-as}$ for some $C_w,a>0$,
  \item[(ii)] $\varepsilon>0$ and $\delta(\varepsilon)>0$ is a weighted input tolerance
    for this $w$ and output tolerance $\varepsilon$ in Definition~\ref{SI-def:fadingmemory}.
\end{enumerate}
Set
\[
  \tau(\varepsilon)=a^{-1}\log\max\{1,C_w u_{\max}/\delta(\varepsilon)\}.
\]
Then $| F(u_1)(t) - F(u_2)(t) | \le \varepsilon$ for all $u_1, u_2 \in \mathcal{K}$ and all $t$ such
that $u_1$ and $u_2$ agree on $[t - \tau(\varepsilon), t]$.
}%
\end{supplemma}

\begin{proof}
{
Let $u_1, u_2 \in \mathcal{K}$ agree on $[t - \tau, t]$ with $\tau = \tau(\varepsilon)$, that is,
$u_1(t - s) = u_2(t - s)$ for $0 \le s \le \tau$. Then
\[
  \sup_{s \ge 0} | u_1(t - s) - u_2(t - s) |  w(s)
   =  \sup_{s \ge \tau} | u_1(t - s) - u_2(t - s) |  w(s) ,
\]
since the terms with $0 \le s < \tau$ vanish. Both inputs take values in $[0, u_{\max}]$, so
$| u_1(t - s) - u_2(t - s) | \le u_{\max}$, and $w$ is decreasing, so
$w(s) \le w(\tau) \le C_w e^{-a \tau}$ for $s \ge \tau$. Hence the weighted deviation is at most
$u_{\max} C_w e^{-a \tau}\le\delta(\varepsilon)$ by the choice of $\tau$. The
fading-memory condition of Definition~\ref{SI-def:fadingmemory} then gives
$| F(u_1)(t) - F(u_2)(t) | \le \varepsilon$.
}%
\end{proof}

{
For any admissible weight, every $\tau$ with
$u_{\max}w(\tau)\le\delta(\varepsilon)$ suffices. The resulting window
need not be minimal. Even for an exponentially decaying weight, its length
depends on how $\delta(\varepsilon)$ varies with $\varepsilon$.

Exponential decay of $w$ alone gives no exponential bound on the output
difference. Such a bound follows if $F$ is Lipschitz in the weighted
supremum norm for the same $w$. Suppose there is a constant $L_F>0$
such that for all $u_1,u_2\in\mathcal K$ and $t\in\mathbb R$,
\[
 |F(u_1)(t)-F(u_2)(t)|
 \le L_F\sup_{s\ge0}|u_1(t-s)-u_2(t-s)|w(s).
\]
If the inputs agree on $[t-T,t]$ for $T\ge0$, the weighted supremum
is at most $u_{\max}w(T)$ by the proof above. Under assumption (i),
the output difference is therefore at most $L_F C_w u_{\max}e^{-aT}$.

On the class of $1$-Lipschitz inputs taking values in $[0,1]$, consider
\[
  F(u)(t)=\int_0^\infty\frac{u(t-s)}{(1+s)^2}ds.
\]
If two inputs differ by at most $\delta$ over the last $T$ time units,
splitting the integral at $T$ bounds the output difference by $\delta+1/(1+T)$.
Hence $F$ has fading memory even for $w(s)=e^{-s}$, by the equivalence
following Definition~\ref{SI-def:fadingmemory}.

Now let $u_1$ be zero and let $u_2$ equal one up to time $-1$, decrease
linearly to zero at time zero and remain zero thereafter. The inputs agree
on $[0,T]$, yet
\[
  F(u_2)(T)-F(u_1)(T)
  \geq\int_{T+1}^\infty(1+s)^{-2}ds
  =\frac{1}{T+2}.
\]
}%

\subsection{Computation beyond fading memory}

{
\begin{suppdefinition}[One accumulator and balanced inputs]\label{SI-def:accumulator}
For the bounded Lipschitz inputs of Lemma~\ref{SI-lem:fmapprox}, write $v=f(u)$
for a continuous strictly increasing activation $f:[0,u_{\max}]\to[0,\infty)$,
including the identity. Given $\omega>0$, $\rho\ge0$ and $B>0$, set
\[
 I(u)(t)=\int_0^t(\omega v(s)-\rho)\,ds,\quad t\ge0,\qquad
 \mathcal K_B=\{u\in\mathcal K:\sup_{t\ge0}|I(u)(t)|\le B\}.
\]
\end{suppdefinition}
Two histories with distinct accumulated values retain their separation if their
subsequent inputs agree. For a fixed activation $v=f(u)$, a single input
supplies at most one independent bounded integral of this form. Indeed, if the
same input satisfies $|I_j(u)(t)|\leq B$ for each pair $(\omega_j,\rho_j)$,
then for $t>0$,
\[
  \left|\frac{1}{t}\int_0^t v(s)ds-\frac{\rho_j}{\omega_j}\right|
  =\frac{|I_j(u)(t)|}{\omega_j t}
  \leq\frac{B}{\omega_j t}.
\]
The ratios therefore equal a common value in the closed interval $f([0,u_{\max}])$.
Conversely the corresponding constant input balances all pairs. In this case
$I_j=(\omega_j/\omega_1)I_1$ for every input, so one integral suffices.
Individual random counts need not be proportional.

\begin{supplemma}[Sequestration-based integration with an entry species]\label{SI-lem:accumulator}
Start empty and use the following reactions with $\mu=\mu_{\mathrm{in}}>0$ and $\kappa>0$,
writing $X=X_{\mathrm{in}}$ for the entry count.
\[
 \emptyset\xrightarrow{v}\mathbf X,\quad
 \mathbf X\xrightarrow{\mu}\emptyset,\quad
 \mathbf X\xrightarrow{\omega\mu}\mathbf X+\mathbf Z^+,\quad
 \emptyset\xrightarrow{\rho}\mathbf Z^-,\quad
 \mathbf Z^++\mathbf Z^-\xrightarrow{\kappa}\emptyset .
\]
We may replace all or part of the degradation of $\mathbf X$ by conversion
into species other than the two rails, provided that the total exit rate
of $\mathbf X$ remains $\mu$ per molecule. Other reactions must leave these counts
and rates unchanged. With the notation of Definition~\ref{SI-def:accumulator},
for every prescribed input $u\in\mathcal K$, $t\ge0$ and $\Omega>0$,
\[
 \text{(a)}\quad c_{Z^+}-c_{Z^-}+\omega c_{\mathrm{in}}=I(u)(t),\qquad\text{(b)}\quad
 A=Z^+-Z^-+\omega X,\qquad \mathbb E A(t)=\Omega I(u)(t).
\]
(c) At any volume $\Omega>0$, $A-\Omega I$ is a square-integrable martingale on
finite intervals and
\[
 \Omega\,\mathrm{Var}(A(t)/\Omega)
 =2(1+\omega)\rho t+(2\omega+1)I(u)(t)-(\omega^2+\omega)c_{\mathrm{in}}(t).
\]
\end{supplemma}
\begin{proof}
The entry satisfies $\dot c_{\mathrm{in}}=v-\mu c_{\mathrm{in}}$.
Annihilation cancels from the rail difference, whose derivative is
$\omega\mu c_{\mathrm{in}}-\rho$. Adding $\omega\dot c_{\mathrm{in}}$
and integrating proves the deterministic claim. On finite intervals the entry
and negative rail are bounded by their cumulative sources and the positive rail
by its cumulative feed, which also ensures global deterministic existence.

On $[0,T]$ the entry arrivals have Poisson count $H$ of mean $\Omega\int_0^T v$.
Production of $Z^+$ leaves $X$ unchanged. Hence the entry path is independent of
the Poisson clock driving this reaction. Conditional on the entry path, the
number of $Z^+$ births on $[0,T]$ is Poisson with mean
\[
  \omega\mu\int_0^T X(s)ds\leq\omega\mu TH,
\]
since the entry starts empty and has $H$ arrivals. The number of $Z^-$ births
is Poisson with mean $\Omega\rho T$.
Exits and annihilations cannot exceed the corresponding births. This excludes
explosion of the module and bounds all finite-horizon moments.
The first moment equation gives $\mathbb EX=\Omega c_{\mathrm{in}}$.
The jumps of $A$, in the order of the reactions displayed in the statement,
are $\omega,-\omega,1,-1,0$. The corresponding intensities are
\[
  \Omega v,\quad \mu X,\quad \omega\mu X,\quad \Omega\rho,\quad
  \kappa Z^+Z^-/\Omega,
\]
where we have grouped all exits from the entry species. Hence, the drift of $A$ is
\[
  \omega\Omega v-\omega\mu X+\omega\mu X-\Omega\rho=\Omega(\omega v-\rho).
\]
Since the machine starts empty, compensating the reaction counts shows that
$A-\Omega I$ is a square-integrable martingale with zero initial value.
In particular,
\[
  \mathbb E[A(t)]=\Omega I(u)(t).
\]
The sum of the squared jumps weighted by their respective intensities is
\[
  \begin{aligned}
    &\omega^2\Omega v+\omega^2\mu X+\omega\mu X+\Omega\rho\\
    &\qquad=\omega^2\Omega v+(\omega^2+\omega)\mu X+\Omega\rho.
  \end{aligned}
\]
Applying the martingale isometry and using $\mathbb E[X(t)]=\Omega c_{\mathrm{in}}(t)$,
we obtain
\[
 \frac{\mathrm{Var}(A(t))}{\Omega}
 =\omega^2\int_0^t v(s)\,ds+(\omega^2+\omega)\mu\int_0^t c_{\mathrm{in}}(s)\,ds+\rho t .
\]
Substitute $\mu\int_0^t c_{\mathrm{in}}=\int_0^t v-c_{\mathrm{in}}(t)$ and
$\omega\int_0^t v=I(u)(t)+\rho t$.
\end{proof}
The identities hold without balance. For every $u\in\mathcal K$,
$c_{\mathrm{in}}\le f(u_{\max})/\mu$. On $\mathcal K_B$, the additional
bound $|I(u)(t)|\le B$ gives the interval $[-B,B]$ used to approximate
functions of the integral with one reporter in Proposition~\ref{SI-prop:accumulator}.
On this class the variance of $A/\Omega$ grows linearly up to a bounded remainder for $\rho>0$ and
stays bounded for $\rho=0$. The result applies to each pair sharing the same
entry in Definition~\ref{SI-def:accext}. It concerns the corrected difference
$A$, a different observable from the total $Z^++Z^-$.
}

\subsection{Several inputs and several outputs}

{
Lemma~\ref{SI-lem:accumulator} treats a single input. With several inputs,
one sequestration-based integrator can accumulate a signed combination
of their transformed values.
}

\begin{suppdefinition}[Accumulator coordinates for several inputs]
\label{SI-def:mimoacc}
  Let the input be $u = ( u^1, \ldots, u^p )$ with each coordinate in $\mathcal{K}$,
  and write $v^l = f_l ( u^l )$ for the transformed coordinates, where each
{
  $f_l : [0, u_{\max}] \to [0, \infty)$ is continuous and strictly increasing (the activation
}
  function of input $l$, Section~\ref{SI-si:biomolecular}), and set
  $f_{\max} = \max_l f_l ( u_{\max} )$. Fix a weight matrix
  $( \omega_{jl} )_{j \le J,  l \le p}$ with entries of either sign and offsets
  $\rho_1, \ldots, \rho_J \ge 0$. The \textbf{accumulator coordinates} are
  \[
    I_j(u)(t)  =  \int_0^t \Bigl( \sum_{l=1}^{p} \omega_{jl}  v^l(s) - \rho_j \Bigr)  ds ,
\qquad t\ge0,\quad j=1,\ldots,J,
  \]
{
and for $B>0$ the \textbf{balanced family} is
}
{
  $\mathcal K_B=\{u\in\mathcal K^p:\sup_{t\ge0}\max_j|I_j(u)(t)|\le B\}$.
}
\end{suppdefinition}

{
Write $W=(\omega_{jl})$ and $\rho=(\rho_j)$. The balanced family is
nonempty exactly when $W\bar v=\rho$ for some $\bar v$ in
$\prod_l f_l([0,u_{\max}])$. For $u\in\mathcal K_B$ and $t>0$, the average
$\bar v_t=\frac{1}{t}\int_0^t v(s)ds$ lies in this compact box and satisfies
\[
  \|W\bar v_t-\rho\|_\infty
  =\frac{\|I(u)(t)\|_\infty}{t}
  \leq\frac{B}{t}.
\]
Hence a subsequence of these averages converges as $t$ tends to infinity,
and its limit solves $W\bar v=\rho$. Conversely a constant
input attaining $\bar v$ gives $I=0$. In this case
$I(t)=W\int_0^t(v(s)-\bar v)\,ds$, so there are at most
$\mathrm{rank}(W)$ independent integrals. If the difference between two
signals is periodic with zero mean over a period, its integral returns to
zero after each period and is therefore bounded. The difference itself
need not converge to zero.
}

\begin{supplemma}[Sequestration-based integration of several inputs]
\label{SI-lem:accumulatormimo}
  Assume that
  \begin{enumerate}
    \item[(i)] $v^l$, $\omega_{jl}$, $\rho_j$ and $I_j$ are as in
{
Definition~\ref{SI-def:mimoacc}, $\mu_{\mathrm{in}},\kappa_j>0$, and no other reactions
change the entry or rail counts or the specified rates,
}
    \item[(ii)] the machine contains, for each input $l$, an entry species
      $\emptyset \xrightarrow{  v^l  } \mathbf{X}_{l,\mathrm{in}}$,
      $\mathbf{X}_{l,\mathrm{in}} \xrightarrow{  \mu_{\mathrm{in}}  } \emptyset$, and, for each $j$,
{
      one pair of rails
}
      \[
        \begin{gathered}
        \mathbf{X}_{l,\mathrm{in}} \xrightarrow{  \omega_{jl} \mu_{\mathrm{in}}  } \mathbf{X}_{l,\mathrm{in}} + \mathbf{Z}_j^{+}
        \quad ( \omega_{jl} > 0 ) , \quad
        \mathbf{X}_{l,\mathrm{in}} \xrightarrow{  | \omega_{jl} | \mu_{\mathrm{in}}  } \mathbf{X}_{l,\mathrm{in}} + \mathbf{Z}_j^{-}
        \quad ( \omega_{jl} < 0 ) , \\
        \emptyset \xrightarrow{  \rho_j  } \mathbf{Z}_j^{-} , \quad
        \mathbf{Z}_j^{+} + \mathbf{Z}_j^{-} \xrightarrow{  \kappa_j  } \emptyset ,
        \end{gathered}
      \]
{
and starts empty in both semantics. For each nonzero weight $\omega_{jl}$,
include the catalytic reaction selected by its sign. For each pair of rails
$j$, include the annihilation reaction once and the birth reaction at rate
$\rho_j$ once if $\rho_j>0$. Each entry species may also be converted into species outside the set of
entry and rail species, provided that its total exit rate remains
$\mu_{\mathrm{in}}$ per molecule.
}
  \end{enumerate}
  Write $\iota_j = c_{Z_j^{+}} - c_{Z_j^{-}} + \sum_l \omega_{jl}  c_{l,\mathrm{in}}$. Then
  \begin{enumerate}
    \item[(a)] in the deterministic semantics, $\iota_j(t) = I_j(u)(t)$ for every
      $u \in \mathcal{K}^p$, every $t \ge 0$ and every choice of $\mu_{\mathrm{in}}$ and $\kappa_j$,
    \item[(b)] in the stochastic semantics at volume $\Omega$,
      $\mathbb{E} [ Z_j^{+} - Z_j^{-} + \sum_l \omega_{jl} X_{l,\mathrm{in}} ] = \Omega  I_j(u)(t)$
      at every time and every volume.
  \end{enumerate}
\end{supplemma}

\begin{proof}
  (a) and (b). From the empty state $\dot c_{l,\mathrm{in}} = v^l - \mu_{\mathrm{in}} c_{l,\mathrm{in}}$, and the
  difference $d_j = c_{Z_j^{+}} - c_{Z_j^{-}}$ obeys
  $\dot d_j = \sum_l \omega_{jl} \mu_{\mathrm{in}} c_{l,\mathrm{in}} - \rho_j$, because the annihilation removes
  one molecule from each rail and the positive and negative feeds enter $d_j$ with
  their signs. Hence
  $\frac{d}{dt} ( d_j + \sum_l \omega_{jl} c_{l,\mathrm{in}} ) = \sum_l \omega_{jl} v^l - \rho_j$,
  and integration gives the identity. For the stochastic RM at volume $\Omega$, let $V$ be
  spanned by the functionals $c \mapsto c_{l,\mathrm{in}}$ and
{
$c\mapsto c_{Z_j^+}-c_{Z_j^-}$. The module is autonomous given the input.
Its annihilations preserve $V$ and its projected drifts close by the displayed
equations. The finite-horizon birth bounds of Lemma~\ref{SI-lem:accumulator}
apply after summing the finitely many feeds into each rail, with absolute weights.
Thus Lemma~\ref{SI-lem:exactmean} applied to the module gives (b).
}
\end{proof}

{
One pair of rails can therefore serve several input channels.
Proposition~\ref{SI-prop:mimogrammar} allows different entry exit rates
and includes the correction for any intermediate summing species.
}

\section{Memory and ergodicity}\label{SI-si:memory}

{
\subsection{Forgetting, ergodicity and the memory of a machine}\label{SI-si:forgetting}

\paragraph{What the experiment compares.}
Hold the initial law fixed and compare two inputs that coincide from $t_0$ onward.
We say that a real readout $g$ retains \emph{persistent input memory} in mean
if such a pair exists with
\[
 \limsup_{t\to\infty}|\mathbb E g(X^u(t))-\mathbb E g(X^v(t))|>0 .
\]
The expectations must exist. Changing only the initial law tests retention of
initial conditions. Neither test counts how many molecules the cell stores.

\paragraph{Setting.}
Fix a nonempty forward invariant count space $E$ containing all admissible starts
and a complete metric $d$ inducing its discrete topology. Fix $o\in E$.
All comparisons use this same space and metric. Let $P^u_{s,t}$ be the transition
kernel from Section~\ref{SI-si:det} for a prescribed input. Require nonexplosion from every $x\in E$ on every allowed input restriction.
We allow all starting
times in the time domain. The kernel uses only the input segment from $s$ to $t$,
satisfies $P^u_{s,t}=P^u_{s,r}P^u_{r,t}$ for $s\le r\le t$, and obeys
$P^{S_hu}_{s,t}=P^u_{s+h,t+h}$ since rates have no other time dependence.
When using the remote past, take two-sided inputs in a shift-invariant class
$\mathcal K$ as in Definition~\ref{SI-def:fadingmemory} and allow runs on every finite
restriction. Write $\mu P$ for the law after applying a kernel $P$.

For laws with finite first moment $M(\mu)=\sum_x d(x,o)\mu(x)$, put
\[
 W_d(\mu,\nu)=\inf\{\mathbb E d(X,Y): X\sim\mu,\ Y\sim\nu\},
\]
the Wasserstein distance of order one. The infimum is over joint laws.
A Lipschitz readout is integrable since $|g(x)|\le |g(o)|+L_g d(x,o)$.
Taking expectations in $|g(X)-g(Y)|\le L_g d(X,Y)$ and then the infimum gives
$|\mu g-\nu g|\le L_gW_d(\mu,\nu)$, where $\mu g$ denotes the mean.

For $d(x,y)=\mathbf 1_{\{x\ne y\}}$, $W_d$ equals total variation
$\|\mu-\nu\|_{\mathrm{TV}}=\sup_A|\mu(A)-\nu(A)|$.
Indeed every coupling has mismatch probability at least this supremum.
Matching the common masses $\min(\mu(x),\nu(x))$ and coupling the disjoint
remainders attains it, since the supremum is attained on $\{\mu>\nu\}$.
Here all laws have moment at most one and every bounded $g$ has
$L_g\le 2\|g\|_\infty$. With the count metric $d(x,y)=|x-y|_1$,
individual counts are Lipschitz but a uniform moment estimate is needed.
}
{
\begin{suppdefinition}[Uniform forgetting in a fixed metric]\label{SI-def:esp}
Suppose $P^u_{s,t}$ maps laws of finite first moment to such laws.
Define
\[
 D_d(P)=\sup_{x\ne y\in E}
 \frac{W_d(P(x,\cdot),P(y,\cdot))}{d(x,y)},\qquad
 q(h)=\sup_{u,s}D_d(P^u_{s,s+h})
\]
with value zero for the empty pair set. Uniform forgetting means that $q$
is bounded on compact time intervals and $q(h)\to0$ as $h\to\infty$.
For the discrete metric $D_d(P)$ is the Dobrushin coefficient $\delta(P)$
and this is the uniform echo-state property in total variation.
\end{suppdefinition}

\begin{suppremark}[Terminology]\label{SI-rem:terminology}
For an unbounded metric the coefficient controls separation relative to
initial distance. This need not bound the absolute separation uniformly over
all starting pairs. We compare laws, without requiring sample paths driven
by a particular set of reaction clocks to converge to each other.
\end{suppremark}

\begin{supptheorem}[Exponential forgetting and bounded moments]\label{SI-thm:expforget}
Under Definition~\ref{SI-def:esp} with uniform forgetting, there exist $C\ge1$
and $a>0$ such that, for all finite-moment laws,
\[
 W_d(\mu P^u_{s,t},\nu P^u_{s,t})\le q(t-s)W_d(\mu,\nu),
 \qquad q(h)\le Ce^{-ah}.
\]
Assume in addition that for each finite $H>0$,
\[
 B_H=\sup_{u,s,\,0\le h\le H} M(\delta_oP^u_{s,s+h})<\infty ,
\]
where $\delta_o$ is unit mass at $o$. Then $B=\sup_{H>0}B_H<\infty$ and
$M(\mu P^u_{s,t})\le B+Ce^{-a(t-s)}M(\mu)$.
\end{supptheorem}
\begin{proof}
Condition on any coupling of the starts. For each pair of distinct initial states, choose a coupling of the two transition
laws whose expected distance is within $\epsilon$ of their Wasserstein distance.
For identical initial states, use the same final state in both runs. Since $E$
is countable, we need to make this choice for only countably many pairs.
Write $P=P^u_{s,t}$ and let $(X,Y)$ have the chosen joint law of the starts,
with marginals $\mu$ and $\nu$. Averaging the conditional costs gives
\[
  W_d(\mu P,\nu P)\leq q(t-s)\mathbb E[d(X,Y)]+\epsilon.
\]
Taking the infimum over all such joint laws and letting $\epsilon$ tend to
zero proves the first inequality. Applying it to successive kernels gives
$q(h+k)\le q(h)q(k)$. Choose $H>0$ with $q(H)\le1/2$ and let
$K=\max\{1,\sup_{0\le r\le H}q(r)\}$. For $h=nH+r$ with $0\le r<H$,
$q(h)\le K2^{-n}\le 2K e^{-h\log(2)/H}$.

For any transition kernel $P$ over $H$ time units, the triangle inequality gives
\[
  M(\nu P)\leq W_d(\nu P,\delta_oP)+M(\delta_oP)
  \leq\tfrac12 M(\nu)+B_H.
\]
Start at $o$ and let $m_j$ be the moment after $r+jH$ time units.
Since $m_0\leq B_H$ and
\[
  m_{j+1}\leq\tfrac12 m_j+B_H,
\]
induction gives $m_j\leq 2B_H$. Every duration has this form for some
$0\leq r<H$ and integer $j\geq0$, so $B\leq2B_H$. Finally, for $P=P^u_{s,t}$,
\[
  M(\mu P)\leq W_d(\mu P,\delta_oP)+M(\delta_oP)
  \leq Ce^{-a(t-s)}M(\mu)+B.
\]
\end{proof}

A sufficient drift condition for the moment assumptions is a finite function
$V\ge 1+d(\cdot,o)$ with $V(x)\le K_0(1+d(x,o))$ and
$\mathcal L^z V(x)\le b+cV(x)$ for all input values $z$, where $b,c\ge0$ and
$\mathcal L^z V(x)=\sum_k\lambda_k(x,z)[V(x+\nu_k)-V(x)]$ over active channels.
Stop at the first exit from increasing finite sets exhausting $E$.
On each set the rates are locally bounded along the path and only finitely many
exit destinations are possible. Dynkin's formula up to exit and Gronwall bound
the stopped expectation from $x$ at duration $h\le H$ by $(V(x)+bH)e^{cH}$.
Nonexplosion and Fatou give this bound without stopping. Averaging over the
start proves preservation of finite moments, and taking $x=o$ gives $B_H$.
This condition controls moments. Contraction is a separate hypothesis.
}
{
\begin{supptheorem}[The response from the remote past]\label{SI-thm:fading}
Assume both hypotheses of Theorem~\ref{SI-thm:expforget} on two-sided inputs.
Then there is a unique family $\pi_t^u$ of laws with uniformly bounded first
moments satisfying $\pi_s^uP^u_{s,t}=\pi_t^u$ for all $s\le t$.
For an $L_g$-Lipschitz readout, $F_g(u)(t)=\pi_t^u g$ is causal and time-invariant,
and for every finite-moment start
\[
 |\mu P^u_{s,t}g-F_g(u)(t)|
 \le L_gCe^{-a(t-s)}(M(\mu)+B).
\]
Suppose also that, for each $H>0$, the map from an admissible segment
$u|_{[-H,0]}$ to $\delta_o P^u_{-H,0}$ is uniformly continuous from the
supremum distance to $W_d$. Then $F_g$ has fading memory in the sense of
Definition~\ref{SI-def:fadingmemory}.
\end{supptheorem}

\begin{proof}
For $R'\ge R>0$, compare starts at $o$ at times $t-R'$ and $t-R$.
At $t-R$, the second law is $\delta_o$. Its Wasserstein distance from
the first law equals the first moment of that law about $o$, which is at most
$B$. The two runs then evolve under the same transition kernel for $R$ time
units. By Theorem~\ref{SI-thm:expforget}, the distance between their laws at
time $t$ is at most $BCe^{-aR}$. Thus the final laws are Cauchy uniformly in $u,t$.

For completeness, the finite-moment laws are complete under $W_d$.
The triangle inequality follows by joining two couplings conditionally on their
common variable and taking infima. Distance zero gives equal masses at each
point, since each point has a ball containing only itself. In a Cauchy sequence
select a subsequence whose consecutive laws admit couplings of expected
distance at most $2^{-j}$ on step $j$. Realize these successively by the
conditional laws of the second variable given the first on the countable space.
The sum of distances has finite expectation, hence is finite almost surely.
Completeness of $E$ gives a limit variable. Its expected distance from term $j$
is bounded by the tail sum, so it has finite first moment and the subsequence
converges in $W_d$. The Cauchy property gives convergence of the full sequence.

Taking integer $R$ and then arbitrary $R$ by the comparison above thus defines
$\pi_t^u$ with moment at most $B$. Propagating a limit from $s$ to $t$ is
continuous by Theorem~\ref{SI-thm:expforget}, so the kernel identity gives
consistency. Any other consistent family with moment bound $B'$ differs
at time $t$ by at most $Ce^{-aR}(B+B')$ for every $R$, hence coincides.
By consistency and Theorem~\ref{SI-thm:expforget},
\[
  |\mu P^u_{s,t}g-F_g(u)(t)|
  \leq L_gCe^{-a(t-s)}W_d(\mu,\pi_s^u).
\]
The triangle inequality gives $W_d(\mu,\pi_s^u)\leq M(\mu)+B$.
For the discrete metric, $W_d(\mu,\pi_s^u)\leq 1$ and we may take
$L_g=2\|g\|_\infty$. Setting $s=0$ gives the bound in Theorem~\ref{thm:main:forget}(b) of the main text.
The finite runs
use only past values and translate with their endpoints. Passing to the limit
gives causality and $\pi_t^{S_hu}=\pi_{t+h}^u$.

Let $\omega_H(r)$ be the supremum of the distances between the two laws from
$o$ at the end of length-$H$ segments differing by at most $r$ in supremum norm.
By shift invariance, translating $[t-H,t]$ to $[-H,0]$ preserves the supremum
distance between the input segments and the two final laws from $o$.
Thus the same modulus applies at every $t$.
It tends to zero as $r\downarrow0$ by hypothesis. For a positive decreasing
weight $w$ tending to zero, a weighted history discrepancy at most $\delta$
implies discrepancy at most $\delta/w(H)$ throughout the last $H$ units.
For each input, we compare the law at time $t$ with that of a machine started
at $o$ at time $t-H$. By Theorem~\ref{SI-thm:expforget}, each of these two
distances is at most $BCe^{-aH}$. Applying the triangle inequality and using
the definition of $\omega_H$ gives
\[
 |F_g(u)(t)-F_g(v)(t)|
 \le L_g\left(2BCe^{-aH}+\omega_H(\delta/w(H))\right).
\]
Choose $H$ large and then $\delta>0$ small to meet any tolerance.
\end{proof}

Continuity at every segment suffices when the set of segments is compact.
For the full class of bounded $L$-Lipschitz inputs in Lemma~\ref{SI-lem:fmapprox},
the restrictions form a closed, uniformly bounded and equicontinuous set
(each admissible segment extends by constants). Arzel\`a--Ascoli gives compactness.
For a constant input, translation invariance makes $\pi_t^u$ stationary.
The reset estimate controls the approach of the mean to this stationary value.

\paragraph{Checking input continuity in total variation.}
Here $d(x,y)=\mathbf 1_{\{x\ne y\}}$. Suppose
$\sum_k|\lambda_k(x,z)-\lambda_k(x,z')|\le L|z-z'|$ uniformly in $x$.
Start both chains at $o$ at time $s$.
Until two chains first separate, couple each channel at the minimum of its
two intensities and use separate clocks for the residual rates. These sum to
at most $L|u(r)-v(r)|$. After separation run the chains independently.
The coupling preserves the rates of each chain. The indicator of a first
separation by time $t$ counts at most one event. Its intensity before
separation is bounded by the sum of the residual rates and is zero afterwards.
Taking expectations gives a separation probability of at most
\[
  L\int_s^t |u(r)-v(r)|dr.
\]
Thus $\omega_H(r)\le LHr$.
For a single state-independent input propensity $\Omega f(u)$ and otherwise
input-independent rates, the same proof gives
$\omega_H(r)\le H\Omega\sup_{|z-z'|\le r}|f(z)-f(z')|$ at fixed volume.
This verifies continuity for continuous $f$ on a compact input interval.
It does not establish contraction.

For an example where continuity fails, take a two-state switch with on-rate
$\mathbf 1_{\{u>0\}}$ and off-rate one. Differences in on-probability satisfy
$\dot D=-(1+\mathbf 1_{\{u>0\}})D$, giving uniform forgetting.
The stationary on-probability jumps from zero to $1/2$ between zero and any
positive constant input. Thus forgetting alone cannot ensure fading memory.
}

{For recognition, assume that at least one initial law is admissible.}
A set $\mathcal{L} \subseteq \mathcal{U}$ of inputs, called a \textbf{process language}, is
\textbf{recognized} by the machine with acceptance set $A \subseteq \mathscr{X}$ if
$\mathbb{P}(X^{X_0,\mathbf{u}}(t) \in A)$ tends to one as $t \to \infty$ for
$\mathbf{u} \in \mathcal{L}$ and to zero for $\mathbf{u} \in \mathcal{U} \setminus \mathcal{L}${,
uniformly over the initial laws $\mu_0 \in \mathcal{X}_0$}.
It is a \textbf{tail language} if two inputs of $\mathcal{U}$ that coincide after some finite
time are both in $\mathcal{L}$ or both outside it.

{
\begin{suppcorollary}[Pulse experiments and tail languages]\label{SI-cor:tail}
Assume uniform forgetting. At time zero both runs start from the same
law with finite first moment.
If $u,v$ agree after $t_0$, write $\mu,\nu$ for their laws at $t_0$ and
$P$ for the common kernel from $t_0$ to $t\ge t_0$. Then
\[
 |\mu Pg-\nu Pg|\le L_gCe^{-a(t-t_0)}W_d(\mu,\nu)
\]
for every Lipschitz $g$. Thus such a readout cannot retain persistent input memory.
Under uniform forgetting in total variation, even for different initial laws,
the distance of the two state laws at $t$ is at most
$\delta(P)\|\mu-\nu\|_{\mathrm{TV}}\le\delta(P)$, and every recognized
process language is a tail language.
\end{suppcorollary}
\begin{proof}
By Definition~\ref{SI-def:esp}, $\mu$ and $\nu$ have finite first moments.
Applying Theorem~\ref{SI-thm:expforget} to the common kernel $P$ and using the
Lipschitz bound gives the first inequality. For the discrete metric, every
initial law has finite first moment and the contraction bound holds for any
two initial laws. For every acceptance set $A$,
\[
  \begin{aligned}
    |\mu P(A)-\nu P(A)|
    &\leq\|\mu P-\nu P\|_{\mathrm{TV}}\\
    &\leq\delta(P)\|\mu-\nu\|_{\mathrm{TV}}\\
    &\leq\delta(P)\longrightarrow0.
  \end{aligned}
\]
If exactly one input belonged to a recognized language, starting both runs
from the same admissible law would make the left-hand side tend to one.
Hence membership is the same for both inputs.
\end{proof}

A single irreversible transition $\mathbf S_0\to\mathbf S_1$ with rate $u(t)$
per molecule illustrates retention. From one molecule in $\mathbf S_0$ the
probability of being in $\mathbf S_1$ is $1-\exp(-\int_0^t u(r)\,dr)$ by
the survival formula. A positive pulse followed by zero thus remains
distinguishable from no pulse. For a pulse of finite positive area, the
probability of switching remains strictly between zero and one after the pulse.
The fraction of cells that switch therefore retains information about the pulse,
although the probability of accepting the pulse with $\mathbf S_1$ as the
accepting state never reaches one.

\subsection{Finite-state tests and their limitations}
}
\begin{suppdefinition}[Reachable set]
\label{SI-def:reachable}
  A state $y \in \mathscr{X}$ is \textbf{reachable} if there are $m \ge 0$, reactions
  $k_1, \ldots, k_m${,} values $u_1, \ldots, u_m \in U$ {and a state $x^{(0)}$
  in the support of some law $\mu_0 \in \mathcal{X}_0$} such that the states
  {$x^{(j)} = x^{(j-1)} + \nu_{k_j}$} satisfy
  \begin{enumerate}
    \item[(i)] $\lambda_{k_j}(x^{(j-1)}, u_j) > 0$ for $j = 1, \ldots, m$,
    \item[(ii)] $x^{(m)} = y$.
  \end{enumerate}
  The \textbf{reachable set} $\mathscr{X}_{\mathrm{r}}$ is the set of reachable states.
\end{suppdefinition}
{
The graph construction permits arbitrary sequences of input values.
If the input class restricts how the signal can vary, the graph may therefore
contain states that no admissible input can reach.
It contains all states reached with positive probability, by nonexplosion and
the firing law. Appending a positive-rate edge preserves reachability, so this
set is forward invariant. If arbitrary piecewise constant signals are allowed,
each finite path has positive probability by assigning a positive duration to
each value and asking for exactly the prescribed jump in each interval.

\begin{suppproposition}[A finite-state Doeblin condition]\label{SI-prop:doeblin}
Let $E=\mathscr X_{\mathrm r}$ be finite and nonempty. Suppose that
\[
  \sum_k\lambda_k(x,z)\leq R
\]
for every $x\in E$ and $z\in U$. Assume that there exist a state $x_*\in E$
and a constant $\ell>0$ such that each state has a fixed path to $x_*$
along which every reaction $k$ satisfies $\lambda_k(x,z)\geq\ell$ at its
source state $x$ for every $z\in U$.
For $D=|E|-1$ and $T>0$,
\[
 P^u_{s,s+T}(x,x_*)\ge \alpha_T=e^{-RT}
 \min_{0\le j\le D}\frac{(\ell T)^j}{j!},\qquad
 \delta(P^u_{s,s+T})\le 1-\alpha_T.
\]
Consequently the machine forgets uniformly in total variation on $E$.
\end{suppproposition}
\begin{proof}
Delete loops from the path. If its length is $j$, the density for these $j$
firings at specified ordered times and no others is bounded below by
$e^{-RT}\ell^j$ by the integrated survival law. The ordered simplex has volume
$T^j/j!$, including the no-firing case $j=0$. Every row thus shares mass
at least $\alpha_T$ at $x_*$. The common-mass formula gives the claimed
coefficient. Iterating over $n$ full blocks bounds the coefficient by
$(1-\alpha_T)^n$ since any remaining interval has coefficient at most one.
\end{proof}
This is sufficient. Failure of this particular path test alone does not prove
retention.
}
{
\begin{suppdefinition}[Generator and spectral gap]\label{SI-def:gap}
For a constant admissible input on finite $E$ with at least two states, let
$Q$ be the row generator, so $P_t=e^{tQ}$. Its gap $\gamma$ is the smallest
$-\mathrm{Re}\,\lambda$ among eigenvalues after removing one occurrence
of zero, counting algebraic multiplicities.
\end{suppdefinition}

\begin{suppproposition}[Spectral lower bound on forgetting]\label{SI-prop:gap}
For every $t\ge0$, $\delta(P_t)\ge e^{-\gamma t}$.
For $0<\epsilon<1$ and $\gamma>0$, uniform total variation forgetting
to tolerance $\epsilon$ over a class containing this constant input takes at
least $\gamma^{-1}\log(1/\epsilon)$. If $\gamma=0$, this tolerance cannot
be attained uniformly.
\end{suppproposition}
\begin{proof}
A stochastic matrix contracts the supremum norm, so the spectrum of $Q$
has nonpositive real parts and a Jordan block at zero of size above one
is impossible, since it would give polynomial growth of $P_t$.
Choose a nonconstant complex right eigenvector $z$ for an eigenvalue
with real part $-\gamma$. For a repeated zero this is possible by the
preceding observation and $Q\mathbf1=0$.
Set $D(z)=\max_{x,y}|z_x-z_y|>0$.
For any two rows of $P_t$, couple their endpoints with mismatch probability
equal to their total variation distance. The absolute difference of the two
expectations of $z$ is at most $D(z)$ times this probability. Hence
$e^{-\gamma t}D(z)=D(P_tz)\le\delta(P_t)D(z)$.
Dividing by $D(z)$ gives $\delta(P_t)\geq e^{-\gamma t}$. If $\gamma=0$, then
$\delta(P_t)=1$ for every $t$ since total variation is at most one.
If $\gamma>0$, the condition $\delta(P_t)\leq\epsilon$ requires
\[
  t\geq\gamma^{-1}\log(1/\epsilon).
\]
Any uniform bound over the input class must hold for this constant input in particular.
\end{proof}

The gap gives no finite upper bound on forgetting time independent of dimension. In a chain
$0\to1\to\cdots\to n$ with unit rates and absorbing $n$, the triangular
generator has gap one for every $n$. From zero the absorption time is the
sum of $n$ independent unit exponentials. The distance to the law started at
$n$ is $\mathbb P(\mathrm{Poisson}(t)<n)$. At $t=n/2$ this is at least
$1-2/n$ by Chebyshev's inequality. A long transient can thus occur at fixed gap.
These are estimates over state pairs. A given input and readout may fail to
excite or detect the corresponding differences.

\subsection{Affine machines and constant inputs}
}
{
\begin{suppdefinition}[Affine machine]\label{SI-def:affinemachine}
An affine machine has mass-action reactions of order zero or one and
input-independent first-order coefficients. All sources are syntheses
$\emptyset\to\mathbf X_i$ with bounded measurable total propensities $b_i(u)\ge0$,
including basal sources. Here $b$ is in counts per unit time, so a
concentration flux is multiplied by $\Omega$. Put
$A_{ij}=\sum_{k:\nu_k^-=e_j}\kappa_k\nu_{k,i}$.
Here $e_j$ is the $j$th coordinate vector. Off-diagonal entries are nonnegative since a reaction consuming $j$ cannot
remove another species. Thus $A$ is Metzler.
Let $\mathcal J$ index exactly the source species ($b_i(u_0)>0$ for some $u_0\in U$)
and those reachable from them via $j\to i$ with $i\ne j$ and $A_{ij}>0$.
For $\mathcal J\ne\emptyset$, put $M=A_{\mathcal J,\mathcal J}$ and let
$\alpha$ be the largest real part of its eigenvalues.
\end{suppdefinition}
}
{
\begin{supptheorem}[Memory of affine machines]\label{SI-thm:affine}
Assume $\mathbb E|X(0)|_1<\infty$ in count units. Then
\begin{enumerate}
\item[(a)] The mean count vector satisfies $\dot m=Am+b(u(t))$ almost everywhere.
\item[(b)] For nonempty $\mathcal J$ and $\alpha<0$, each $\alpha<\alpha'<0$
admits a constant $K(\alpha')$ independent of the inputs, initial law, $t$ and $\tau$.
Two runs from the same initial law with inputs agreeing on $[t-\tau,t]$,
$0\le\tau\le t$, have mean vectors at time $t$ differing in norm by at most
$K(\alpha')e^{\alpha'\tau}$.
\item[(c)] If $\mathcal J$ is nonempty, $\alpha\ge0$ and a constant admissible input
activates every source species, the mean vector diverges in norm under that input.
\item[(d)] Under any constant input, if the full mean vector stays bounded
then it converges. The same holds after an input becomes constant.
\end{enumerate}
\end{supptheorem}
\begin{proof}
(a) The total positive drift of the count sum is bounded by a constant
times one plus that sum, by bounded sources and linear propensities.
Stopping when the sum reaches or exceeds $n$, Gronwall and Fatou give
locally bounded first moments as in Proposition~\ref{SI-prop:lti}.
The expected total intensity is locally integrable, so compensating each
channel and taking expectations gives (a).

(b) The two runs have the same initial mean. Since $A_{\mathcal J^c,\mathcal J}=0$
and $b_{\mathcal J^c}=0$, their means on $\mathcal J^c$ coincide at all times.
Hence, the term $A_{\mathcal J,\mathcal J^c}m_{\mathcal J^c}$ cancels on
subtraction, even if $m_{\mathcal J^c}$ is unbounded. The remaining forcing
term is the difference between the two source terms. It vanishes on
$[t-\tau,t]$. For fixed $\alpha'$, Jordan form gives $\|e^{Mh}\|\le K_0 e^{\alpha'h}$ for
$h\ge0$, since polynomial factors times $e^{(\alpha-\alpha')h}$ are bounded. Variation of constants bounds the difference on $\mathcal J$ by
\[
 2K_0\sup_{u_0\in U}\|b(u_0)\|\int_0^{t-\tau} e^{\alpha'(t-r)}\,dr
 \le 2K_0\sup_{u_0\in U}\|b(u_0)\|e^{\alpha'\tau}/|\alpha'|
\]
using Euclidean norms.

(c) Choose $k$ large enough that $M+kI$ is nonnegative with positive diagonal.
By Perron--Frobenius its spectral radius is an eigenvalue with a nonzero
nonnegative left eigenvector $w$. Shifting back gives $w^\top M=\alpha w^\top$
because no eigenvalue has real part above the spectral radius before shifting.
The exponential $e^{Mh}=e^{-kh}e^{(M+kI)h}$ is nonnegative, and for $h>0$
its product with the active source vector $b_{\mathcal J}$ is strictly positive by the
power series and reachability. Thus $e^{\alpha h}w^\top b_{\mathcal J}>0$.
The other coordinates contribute nonnegative forcing, so
$(w^\top m_{\mathcal J})'\ge\alpha w^\top m_{\mathcal J}+w^\top b_{\mathcal J}\ge w^\top b_{\mathcal J}>0$.
This proves divergence of the norm.

(d) Reset the origin of time at the start of constant forcing. Append a constant
coordinate and set
\[
 z=(m^\top,1)^\top,\qquad
 H=\begin{pmatrix} A& b\\0&0\end{pmatrix},\qquad z(t)=e^{Ht}z(0).
\]
Draw a link $j\to i$ when $i\ne j$ and $H_{ij}>0$. In particular, the
constant coordinate has a link to each species with $b_i>0$. Retain the
coordinates with $z_j(0)>0$ and all coordinates reachable from them.
All other coordinates stay zero since they start at zero and receive no
contribution from the retained coordinates. On this restriction
$z(1)$ is strictly positive by the same shifted power series.
If $z$ is bounded then the entire restricted semigroup is bounded.
Indeed each unit vector is dominated by a fixed multiple of $z(1)$ and the
semigroup preserves entrywise inequalities. Every column at time $h$ is thus
bounded by a multiple of $z(1+h)$.
All eigenvalues now have nonpositive real part and those on the imaginary
axis are semisimple by Jordan form. For a sufficiently large $k>0$ the
restricted $H+kI$ is nonnegative and has spectral radius at most $k$,
since this radius is a real eigenvalue and the restricted $H$ has spectral
abscissa at most zero. An eigenvalue $i\omega$ of $H$ with $\omega\ne0$
would give $|k+i\omega|>k$, a contradiction. Only constant and decaying
terms remain in the exponential, proving convergence.
\end{proof}

For periodic forcing, $\dot m=-m+1+\sin t$ tends to the periodic response
$1+(\sin t-\cos t)/2$ in the sense that their difference decays exponentially.
Also, a bounded difference of two growing mean counts need not converge.
Section~\ref{SI-si:num:memory} illustrates this distinction.
The same linear equations hold in the deterministic semantics with sources
in concentration units.
}
\begin{suppproposition}[Unbounded values need an unbounded readout]
\label{SI-prop:unbounded}
  Let $F$ be an operator on $\mathcal{U}$ with real values and $d(a, b) = | a - b |$, and
  assume that
  \begin{enumerate}
    \item[(i)] $\limsup_{t \to \infty} | F(\mathbf{u})(t) | = \infty$ for some
      $\mathbf{u} \in \mathcal{U}$,
    \item[(ii)] there is a compact set $\mathfrak{K}$ such that, {for every initial condition in
      $\mathcal{X}_0$} and every input in $\mathcal{U}$, the state lies
      in $\mathfrak{K}$ at all times, almost surely in the stochastic semantics,
    \item[(iii)] the readout $\phi$ is continuous on $\mathfrak{K}$.
  \end{enumerate}
  Then, for every $\varepsilon > 0$, $\delta \in (0, 1)$ and $T_0 \ge 0$,
  \begin{enumerate}
    \item[(a)] the RM does not compute $F$ with accuracy $\varepsilon$ in the deterministic
      semantics (Definition~\ref{SI-def:operator}(iii)),
    \item[(b)] the RM does not compute $F$ with accuracy $\varepsilon$ in the mean
      semantics,
    \item[(c)] the stochastic RM does not compute $F$ within time $T_0$ with accuracy
      $\varepsilon$ and confidence $1 - \delta$ (Definition~\ref{SI-def:finitetimesingle}{(i)}).
  \end{enumerate}
\end{suppproposition}

The integrator $F(\mathbf{u})(t) = \int_0^t u(s)  ds$ satisfies (i) on every class
{
containing a constant input $u\equiv c>0$. A conserved positive weighted
sum bounded uniformly at initialization suffices for (ii).
}

\begin{proof}
  {Fix an input $\mathbf u$ as in (i) and an admissible initial condition.}
  The set $\mathfrak{K}$ is compact and $\phi$ is continuous on it, so $\phi$ is bounded
  on $\mathfrak{K}$ by
  $\phi_{\max} = \max_{\mathfrak{K}} | \phi |$. In the deterministic semantics,
  $| \mathcal{O}(\mathbf{u})(t) | \le \phi_{\max}$, in the mean semantics,
  $| \mathcal{O}_{\mathbb{E}}(\mathbf{u})(t) | \le \mathbb{E} | \phi(X(t)) | \le \phi_{\max}$,
  and for a single machine $| \phi(X(t)) | \le \phi_{\max}$ almost surely.
  {For either the deterministic or the mean operator $\mathcal O_s$, we have
  \[
    |\mathcal O_s(\mathbf u)(t)-F(\mathbf u)(t)|\geq |F(\mathbf u)(t)|-\phi_{\max}.
  \]
  The supremum in Definition~\ref{SI-def:operator}(iii) is at least this large at every $t$.
  Its limit superior is therefore infinite by (i), which proves (a) and (b).} For (c),
  choose $t \ge T_0$ with
  $| F(\mathbf{u})(t) | > \phi_{\max} + \varepsilon$. Then
  $\mathbb{P}( | \phi(X(t)) - F(\mathbf{u})(t) | \le \varepsilon ) = 0 < 1 - \delta$.
\end{proof}

{Fix a nonnegative input $u$ and a finite time $t$.} A population of
independent latches $\mathbf{S}_0 \to \mathbf{S}_1$ with rate constant $u(t)$, each started in
$\mathbf{S}_0$, has a fraction $p_N(t)$ of latches in $\mathbf{S}_1$. Each latch is in
$\mathbf{S}_1$ at time $t$ with probability $1 - \exp( - \int_0^t u(s)  ds )$, so by the strong
law of large numbers $p_N(t)$ converges almost surely, as $N \to \infty$, to this probability,
and $\int_0^t u(s)  ds = - \log ( 1 - \lim_N p_N(t) )$.
{The map $p\mapsto-\log(1-p)$ has no continuous real-valued
extension to $p=1$. For finite $N$ and positive cumulative input, all $N$
latches have switched by time $t$ with probability
$(1-\exp(-\int_0^t u(s) ds))^N>0$. On this event the logarithmic estimate
is undefined as a real number.}

{
\begin{suppremark}[Initial states in a deterministic toggle]\label{SI-rem:bistable}
Consider mutual repression as in the genetic toggle \cite{SI-GardnerCantorCollins2000},
in the dimensionless example
\[
 \dot x=3/(1+y^2)-x,\qquad \dot y=3/(1+x^2)-y .
\]
Nonnegative solutions remain nonnegative and bounded by their initial values
or three, whichever is larger, by scalar comparison. The vector field is smooth,
so solutions are unique and global. Put $a=(3+\sqrt5)/2$ and $b=(3-\sqrt5)/2$.
Since $a+b=3$ and $ab=1$, both $(a,b)$ and $(b,a)$ are equilibria.
At either point the Jacobian has trace $-2$ and determinant
$1-36ab/[(1+a^2)(1+b^2)]^2=5/9>0$, so both are locally asymptotically stable.
The readout $x$ distinguishes these starts forever. No input pulse was applied
from a common start. This calculation establishes neither input memory nor a
switching time for a stochastic toggle.
\end{suppremark}
}

{
\section{Computing a function of constant inputs}\label{SI-si:antithetic}

\subsection{A ratio of two signals}

Suppose one signal drives production of a reporter and another drives
its removal. Which measurement of the reporter gives the ratio of the
two signals independently of the initial count?

For a deterministic network, Hemery and Fages
\cite{SI-HemeryFages2024} define \emph{Absolute Functional Robustness} (AFR)
in terms of a stable partial equilibrium for each fixed input $u$ in the domain.
This point must lie in an open subset of the validity domain.
At that point the output stays at $F(u)$ even if other
concentrations vary. For each fixed input, their stabilization criterion
requires that the admissible initial concentrations form a full-dimensional
set and that the output converge to $F(u)$ from every point of that set.
We can check both properties directly in this example.

Hold the external concentrations $u_1,u_2>0$ fixed. The reporter $\mathbf Y$
is produced at rate $u_1$ per unit volume and removed at rate $\theta u_2$
per molecule, where $\theta>0$. Since the second input affects removal,
this example uses the general reaction machine of Definition~\ref{SI-def:rm}
and lies outside the grammar of Section~\ref{SI-si:biomolecular}.
The reporter concentration obeys
\[
 \dot y=u_1-\theta u_2 y,\qquad
 y(t)=F(u)+(y(0)-F(u))e^{-\theta u_2 t},\qquad
 F(u)=\frac{u_1}{\theta u_2}.
\]
For each positive input pair the equilibrium lies in the interior of
$(0,\infty)^2\times[0,\infty)$ in $(u_1,u_2,y)$ coordinates. It is stable
and attracts every nonnegative initial concentration.

At fixed volume $\Omega$, the count $Y$ increases at rate $\Omega u_1$
and decreases at rate $\theta u_2 Y$. Births are finite on bounded
intervals and deaths cannot exceed births plus the initial count.
The chain is irreducible on the nonnegative integers. Detailed balance gives
$\pi(n)\Omega u_1=\pi(n+1)\theta u_2(n+1)$. Iterating this relation gives
\[
 \pi(n)=\pi(0)\frac{[\Omega F(u)]^n}{n!}.
\]
Normalization gives $\pi(0)=e^{-\Omega F(u)}$. Thus the stationary law
is Poisson with mean $\Omega F(u)$, and the irreducible chain is positive
recurrent. The stationary
mean of $Y/\Omega$ is $F(u)$, and the ergodic theorem gives the same
limit almost surely for the time average of $Y/\Omega$ from every
initial count. The stationary variance of $Y/\Omega$ is $F(u)/\Omega$.
The deterministic and stochastic measurements therefore give the same
function even though snapshots of one cell can differ.

\subsection{A balance of reaction counts}\label{SI-sec:antithetic}

The example uses no feedback. To see why the same ratio can arise
in other machines, track a quantity that changes by one unit at a time.
}
{
\begin{suppdefinition}[Unit changes of a state variable]\label{SI-def:antithetic}
At fixed volume let $D=D(x)$ be integer valued on the state space.
At state $x$ and input $u$, jumps increasing $D$ by one have total rate
$\mu(u)$ and jumps decreasing it by one have total rate $\theta h(x,u)$,
where $\theta>0$ and $\mu,h$ are finite and nonnegative. All other jumps
preserve $D$. Write $D(t)=D(X(t))$.
\end{suppdefinition}

In the reporter example $D=Y$, $\mu(u)=\Omega u_1$ and $h(x,u)=u_2 x_Y$.
Another realization is the antithetic integral feedback controller of
Briat, Gupta and Khammash \cite{SI-BriatGuptaKhammash2016}. Here
$D=Z_1-Z_2$ is the difference of two controller counts, with events and
rates given by
\[
\begin{array}{lll}
\text{Reference} & \emptyset\longrightarrow\mathbf Z_1 & \mu(u)\\
\text{Sensing} & \emptyset\longrightarrow\mathbf Z_2 & \theta h(x,u)\\
\text{Sequestration} & \mathbf Z_1+\mathbf Z_2\longrightarrow\emptyset
       & \eta x_{Z_1}x_{Z_2}
\end{array}
\]
The sensed quantity $h$ depends on the controlled network and possibly
the input, with no direct dependence on the controller counts.
The sensing event leaves the measured species unchanged.
For instance, $h(x,u)=x_Y$ gives
$\mathbf Y\to\mathbf Y+\mathbf Z_2$ at rate $\theta x_Y$.
The controller acts through $\mathbf Z_1$, for example by catalyzing
production of $\mathbf Y$ or of an upstream species that affects the measurement.
All other reactions, including actuation, leave both controller counts unchanged.
Here $\eta>0$ and sequestration preserves $D$.
In the sequestration-based integrator of Corollary~\ref{SI-cor:filterint}(b),
both production rates are prescribed by the input. Oishi and Klavins
\cite[Section~2.2]{OishiKlavins2011} described this dual-rail implementation
of integration. Lemma~\ref{SI-lem:accumulator} accounts for molecules still
in the entry stage.

The formulas use the general propensities of Section~\ref{SI-si:machines}.
A prescribed input dependence need not be polynomial. Realizability under
the additional restrictions of Section~\ref{SI-si:biomolecular} is a separate question.
}
{
\begin{suppproposition}[Stationary mean and single-cell time average]\label{SI-prop:antithetic}
Fix a constant input $u$. Suppose a machine satisfying
Definition~\ref{SI-def:antithetic} is a nonexplosive continuous-time Markov
chain on a countable state space.
Let $C$ be a closed positive recurrent communicating class with stationary law
$\pi_u$ supported on $C$. Then $h(\cdot,u)$ is integrable under $\pi_u$ and
\begin{enumerate}
\item[(a)] $\displaystyle\mathbb E_{\pi_u}h(X,u)=\frac{\mu(u)}{\theta}$,
\item[(b)] for every initial state in $C$,
$\displaystyle\lim_{T\to\infty}\frac1T\int_0^T h(X(t),u)\,dt
=\frac{\mu(u)}{\theta}$ almost surely.
\end{enumerate}
\end{suppproposition}

\begin{proof}
(a) Start in stationarity. Each jump of $D$ connects consecutive integers.
For an integer $j$ let $U_j$ count jumps from $j$ to $j+1$ and $V_j$
the reverse jumps during $(0,T]$. Then
\[
 U_j-V_j=\mathbf 1_{\{D(T)>j\}}-\mathbf 1_{\{D(0)>j\}} .
\]
For either count, stop the chain when it first leaves a finite set,
including the jump that takes it out of the set. Before exit the rates
are bounded, so the compensated count is a martingale. Thus the expected
stopped count equals the expected integral of its intensity up to the
stopping time or $T$, whichever comes first. The level is evaluated
immediately before each jump. Take an increasing sequence of finite sets
whose union is the state space. By nonexplosion, each path visits only
finitely many states on $[0,T]$ almost surely. Monotone convergence
therefore gives the same equality for each unstopped count, allowing
infinite expectations.

At level $j$ the upward rate is $\mu(u)$. By stationarity,
\[
 \mathbb E U_j=T\mu(u)\pi_u(D=j)<\infty.
\]
Since $V_j\le U_j+1$, the downward count is also integrable. Taking
expectations in the crossing identity gives $\mathbb E U_j=\mathbb E V_j$
because the two endpoint indicators have the same mean. Applying the count
formula to downward jumps from $j+1$ and dividing by $T>0$ gives
\[
 \mu(u)\,\pi_u(D=j)
 =\theta\,\mathbb E_{\pi_u}
       \bigl[h(X,u)\mathbf 1_{\{D=j+1\}}\bigr].
\]
Summing over $j\in\mathbb Z$ by nonnegativity gives
$\theta\mathbb E_{\pi_u}h(X,u)=\mu(u)<\infty$.
No moment of $D$ was assumed.

(b) The restriction to $C$ is irreducible and positive recurrent.
The ergodic theorem for nonexplosive countable-state continuous-time Markov
chains therefore gives almost-sure convergence of the time average of the
integrable observable $h(\cdot,u)$ to its stationary mean from every state
in $C$. Part (a) identifies that mean.
\end{proof}

One can change parameters of other reactions without changing either
average, provided the rates of upward and downward jumps retain the
specified form with the same $\mu,\theta,h$ and the recurrence and
nonexplosion hypotheses continue to hold.
}
{
\begin{suppcorollary}[Computation of a ratio]\label{SI-cor:rational}
Consider one machine with output $\phi(x)=x_Y$, $\mu(u)=a(u)$ and
$h(x,u)=b(u)x_Y$. For each constant input $u$ with $b(u)>0$ and
each class $C$ satisfying Proposition~\ref{SI-prop:antithetic},
\[
 \mathbb E_{\pi_u}Y=\frac{a(u)}{\theta b(u)},\qquad
 \lim_{T\to\infty}\frac1T\int_0^T Y(t)\,dt
 =\frac{a(u)}{\theta b(u)}\quad\text{almost surely from every state in }C.
\]
\end{suppcorollary}
\begin{proof}
For this fixed input, divide both conclusions of Proposition~\ref{SI-prop:antithetic}
by the constant $b(u)$.
\end{proof}
The factor $b(u)$ enters the downward jump rate. The readout is always $Y$.
Different eligible classes may have different stationary laws, yet all
give the same mean. The time average has the stated limit for any initial
law supported on their union, by conditioning on the initial state.
Consider a class of constant inputs with $b(u)>0$. Suppose that, for each
such input, every admissible initial law is supported on the union of the
closed positive recurrent classes for that input. The machine then implements
the time-average specification with confidence one in the sense of
Section~\ref{SI-sec:behaviors}. This gives no uniform time to reach a
prescribed accuracy.
For a concentration readout divide both values by $\Omega$.
If $a,b$ are polynomials defining admissible rates, the mean count is a
rational function on this domain.

For example, take $\Omega=1$, $u_1=5$, $u_2=2$ and $\theta=1$ in the
reporter example. The long-time average is $5/2$, yet $|Y(t)-5/2|\ge1/2$
at every time. Thus neither a point mass at the target in stationarity
(Definition~\ref{SI-def:steady}) nor zero time-averaged absolute error
(Definition~\ref{SI-def:behavioral}) follows. The stochastic statements
concern averages and do not establish deterministic AFR.

\begin{suppremark}[Nonlinear sensing]
With $h=x_Y(x_Y-1)$ the same argument fixes
$\mathbb E_{\pi_u}[Y(Y-1)]=\mu(u)/\theta$.
This finite factorial moment implies a finite second moment since
$y^2\le 2y(y-1)+1$ for nonnegative integers $y$. Writing $m=\mathbb E_{\pi_u}Y$
gives $\mathrm{Var}_{\pi_u}(Y)+m^2-m=\mu(u)/\theta$.
The balance alone no longer determines $m$. A finite-horizon volume limit
also gives no justification for interchanging the large-volume and
long-time limits.
\end{suppremark}
}
{
\subsection{Limits of the balance for varying inputs}\label{SI-si:movingreference}

For a constant input, the proof of Corollary~\ref{SI-cor:rational} divides
by $b(u)$. When $b(u(t))>0$ varies with time, the difference between
the downward and upward jump rates, divided by $\theta$, is
\[
 b(u(t))\left(Y(t)-\frac{a(u(t))}{\theta b(u(t))}\right).
\]
This is a weighted signed error. Positive and negative errors can cancel.
The balance alone gives no bound on instantaneous error or lag.

The time average of the signed error can be nonzero even when that of the
weighted signed error is zero. For example, hold $Y=1$ fixed and
let $D$ be the difference of two pure birth processes with rates $2$ and
$b(t)Y$, with $\theta=1$ and $b$ alternating between $1$ and $3$ on
successive unit intervals. Over each pair of successive unit intervals, the integrated
intensity of the second process is $1+3=4$. Hence,
\[
  \int_0^T b(s)\,ds=2T+O(1).
\]
Applying the strong law of large numbers for Poisson processes at the
respective integrated intensities $2T$ and $\int_0^T b(s)\,ds$ shows that
both counts divided by $T$ converge almost surely to $2$. Hence,
$D(T)/T\to0$. The weighted error $b(t)-2$ averages to zero, whereas
the time average of the signed error is
\[
  \frac12\left[\left(1-\frac21\right)+\left(1-\frac23\right)\right]=-\frac13.
\] Even if the input is held constant, the first count increases
at rate $2$ and can never decrease. Hence the machine has no positive
recurrent class. The example illustrates the limits of the varying-input
balance alone.
}

\section{Biomolecular reaction machines}\label{SI-si:biomolecular}

{
This section asks which responses can be approximated by the concentration
of a single species when the internal reactions have order at most two.
We specify which rates can depend on the input and how many synthesis
reactions can feed one species.
}

\subsection{Compilation of an operator into a single-species readout}
\label{SI-sec:singleoutput}

{
We use the bounded Lipschitz class $\mathcal K$ of Lemma~\ref{SI-lem:fmapprox}.
Fix a time unit $t_{\mathrm{ref}}$ and a concentration unit $c_{\mathrm{ref}}$
in molecules per unit volume. For $r$ internal reactant molecules we multiply the rate coefficient
by $t_{\mathrm{ref}}c_{\mathrm{ref}}^{r-1}$ to make it dimensionless.
For volume $V$ we have $\Omega=Vc_{\mathrm{ref}}$.
Theorem~\ref{SI-thm:singleoutput} bounds the deterministic error from an empty
start for positive fading-memory targets bounded away from zero.
Proposition~\ref{SI-prop:volumelimit} gives stochastic bounds on finite horizons.
Corollary~\ref{SI-cor:exactsingle} treats monomolecular routing and
Proposition~\ref{SI-prop:resources} bounds resource use.
}

\paragraph{The admissible grammar.}
All machines of this subsection are built from elementary mass-action reactions of
order zero, one and two, drawn from the following grammar, {the names $\mathbf{A}$,
$\mathbf{B}$ and $\mathbf{C}$ denoting distinct species}:
\[
  \emptyset \to \mathbf{A} , \quad
  \mathbf{A} \to \emptyset , \quad
  \mathbf{A} \to \mathbf{B} , \quad
  \mathbf{A} \to \mathbf{A} + \mathbf{B} , \quad
  {\mathbf{A} + \mathbf{A} \rightleftharpoons \mathbf{B}} , \quad
  \mathbf{A} + \mathbf{B} \to \mathbf{C} , \quad
  \mathbf{A} + \mathbf{B} \to \emptyset ,
\]
together with unbinding $\mathbf{C} \to \mathbf{A} + \mathbf{B}$ and catalyzed conversion with a preserved enzyme,
{
$\mathbf A+\mathbf B\to\mathbf A+\mathbf C$.
The grammar excludes synthesis catalyzed jointly by two molecules and
direct removal $\mathbf Y+\mathbf Z\to\mathbf Z$. We form a complex
before it catalyzes synthesis, and use conversion into a waste species
when an enzyme inactivates the output.

Each input modulates just one birth reaction. All other rate constants
are independent of the input. For a species $\mathbf B$ count as synthesis
each birth $\emptyset\to\mathbf B$ (including a basal source) and each
catalytic production $\mathbf A\to\mathbf A+\mathbf B$. At most three
such reactions may feed $\mathbf B$ in total. Binding, dissociation,
maturation and other conversions do not count as synthesis. They still
count as reactions in the size and firing costs. Each output in the
universal construction has one synthesis reaction. In the monomolecular
class we also allow a reporter formed solely by conversion, with no direct
synthesis of the measured form.
}

\paragraph{The bank: one input channel and a conversion chain.}
The input drives one birth reaction, whose product feeds a monomolecular chain of
conversions with degradation at every stage:
\begin{equation}
\label{SI-eq:sochain}
  \begin{gathered}
  \emptyset  \xrightarrow{ f(u(t)) }  \mathbf{X}_{\mathrm{in}} ,
  \qquad
  \mathbf{X}_{\mathrm{in}}  \xrightarrow{ k_1 }  \mathbf{X}_1 ,
  \qquad
  \mathbf{X}_{i-1}  \xrightarrow{ k_i }  \mathbf{X}_i \quad (2 \le i \le m) ,
  \\
  \mathbf{X}_i  \xrightarrow{ \delta_i }  \emptyset \quad ( i \in \{ \mathrm{in}, 1, \ldots, m \} ) ,
  \end{gathered}
\end{equation}
with exit rates $\mu_{\mathrm{in}} = \delta_{\mathrm{in}} + k_1$ and $\mu_i = \delta_i + k_{i+1}$ for
$1 \le i \le m$, where $k_{m+1} = 0$. The activation function
{
$f:[0,u_{\max}]\to[0,\infty)$ is continuous and strictly increasing.
The allowed choices are $f(u)=u$, $f(u)=v_{\max}u/(u_{1/2}+u)$ and
$f(u)=v_{\max}u^h/(u_{1/2}^h+u^h)$ with positive parameters. Take $m\ge1$,
$k_1,\ldots,k_m>0$ and positive degradation rates throughout the chain.
For the isolated chain with empty start,
$\dot c_{\mathrm{in}}=f(u)-\mu_{\mathrm{in}}c_{\mathrm{in}}$ and
$\dot c_i=k_ic_{i-1}-\mu_i c_i$ with $c_0=c_{\mathrm{in}}$ in this indexing.
Variation of constants gives $c_i(t)=\int_0^t K_i(t-s) f(u(s))\,ds$ with kernels
}
$K_{\mathrm{in}} = e^{-\mu_{\mathrm{in}} \cdot}$ and
$K_i = k_1 \cdots k_i  e^{-\mu_{\mathrm{in}} \cdot} \ast e^{-\mu_1 \cdot} \ast \cdots \ast
e^{-\mu_i \cdot}$, and $c_i \in [0, \rho_i]$ with
$\rho_{\mathrm{in}} = f_{\max} / \mu_{\mathrm{in}}$,
$\rho_i = f_{\max}  k_1 \cdots k_i / ( \mu_{\mathrm{in}} \mu_1 \cdots \mu_i )$ and
$f_{\max} = f(u_{\max})$.

\subsection{The conversion-chain bank}

\begin{supplemma}[The conversion-chain bank]
\label{SI-lem:relaybank}
  Let the RM be the bank \eqref{SI-eq:sochain} at volume $\Omega$
  (Definition~\ref{SI-def:volumefamily}), with {every initial law in $\mathcal{X}_0$ a
  product of independent Poisson laws, the empty start being the mean-zero case}.
  Then
  \begin{enumerate}
    \item[(a)] {for a prescribed input and at each fixed time $t$,} the counts
      $X_{\mathrm{in}}(t), X_1(t), \ldots, X_m(t)$
      are independent, and $X_i(t)$ is Poisson with mean $\Omega {\tilde c_i(t)}$ for
      $i \in \{ \mathrm{in}, 1, \ldots, m \}${, where the $\tilde c_i$ solve the
      trace equations with initial conditions $\tilde c_i(0) = \mathbb{E}[X_i(0)]/\Omega$,
      so that $\tilde c_i = c_i$ for the empty start},
    \item[(b)] if the exit rates $\mu_{\mathrm{in}}, \mu_1, \ldots, \mu_m$ are pairwise
      distinct, the linear span of the kernels $K_{\mathrm{in}}, K_1, \ldots, K_m$ equals
      the span of $e^{-\mu_{\mathrm{in}} t}, e^{-\mu_1 t}, \ldots, e^{-\mu_m t}$,
    \item[(c)] {for these distinct rates, polynomials in the full-past chain
traces $\ell_i(u,t)=\int_0^\infty K_i(s) f(u(t-s))\,ds$ give the same algebra
as polynomials in the corresponding exponential traces of $f(u)$.
Allowing the chain length and rates to vary gives uniform approximation
of every real fading-memory operator on $\mathcal K$.}
  \end{enumerate}
\end{supplemma}

\begin{proof}
  (a) The input channel produces molecules at the inhomogeneous Poisson rate
  $\Omega f(u(s))$. {After birth, each molecule moves independently because
  conversions and losses act on one molecule at a time.} It performs a
  continuous-time Markov chain on the compartments $\mathrm{in}, 1, \ldots, m$ with an
  absorbing degraded state. At a fixed time $t$, each molecule born at time $s$ occupies
  compartment $i$ with some probability $p_i(s, t)$, these events being independent
  across molecules, so by the marking theorem for Poisson processes the compartment
  {counts from arrivals after time zero} are independent Poisson variables with means
{
$\Omega\int_0^t f(u(s))p_i(s,t)\,ds$. Write $M$ for the matrix of
the homogeneous chain equations. The vector of transient-state probabilities
of one molecule entering at $s$ is $e^{M(t-s)}e_{\mathrm{in}}$ by the forward
equations. Its convolution with the birth intensity thus gives $\Omega c(t)$.
Independent routing of the initial Poisson populations adds independent
Poisson counts with mean vector $e^{Mt}\mathbb E X(0)$. The combined means
are $\Omega\tilde c(t)$. For a random input independent of the initial state
and reaction clocks, (a) holds conditionally on the input path.
The same marking argument covers any finite routing
network of conversions and deaths with independent Poisson birth streams
\cite{SI-JahnkeHuisinga2007}.
}

  (b) The Laplace transform of $K_i$ is
  $k_1 \cdots k_i / \bigl( (s + \mu_{\mathrm{in}}) \prod_{j \le i} (s + \mu_j) \bigr)$, whose
  partial-fraction expansion over pairwise distinct poles writes $K_i$ as a linear
  combination of $e^{-\mu_{\mathrm{in}} t}, e^{-\mu_1 t}, \ldots, e^{-\mu_i t}$ with a nonzero
  coefficient on $e^{-\mu_i t}$. {The matrix expressing the kernels
$K_{\mathrm{in}},K_1,\ldots,K_m$ in terms of the exponential functions is
therefore lower triangular with nonzero diagonal entries. Solving this
triangular system successively expresses each exponential function as a
linear combination of the kernels up to the corresponding stage. Hence,
the two spans coincide.

(c) Convolution over the entire past preserves the finite change of basis.
To obtain any prescribed finite set of positive exponential rates, include them
as exit rates, adjoining a distinct rate if only one was requested. For example,
use half of each nonterminal exit rate for conversion and half for degradation.
The last exit is degradation. For continuous strictly increasing $f$, composition
with $f$ maps the compact set of pasts in Lemma~\ref{SI-lem:fmapprox} continuously
and injectively onto its image in the topology of uniform convergence on
compact intervals. Its inverse there is continuous by compactness. The target
at time zero is thus continuous on the transformed pasts. The separation
argument of Lemma~\ref{SI-lem:fmapprox} uses only boundedness and continuity
of these pasts, so the integer exponential traces separate them. Polynomial
density and time invariance give the claim. The following estimate makes the
choice of rates and length explicit.
}
\end{proof}
{
\begin{supplemma}[A sufficient number of conversions]\label{SI-lem:cascadelength}
Let $F$ have fading memory on the bounded Lipschitz class $\mathcal K$ of Lemma~\ref{SI-lem:fmapprox}, and let $f$ be continuous and strictly increasing.
Fix a desired trace-polynomial error $\tau>0$. For the target $F$ let
$\delta>0$ be an input tolerance at output tolerance $\tau/2$ in
Definition~\ref{SI-def:fadingmemory}. Take $R\ge0$ with $u_{\max}w(R)\le\delta$,
put $a_0=e^{-R}$, and let $L_u$ be the common Lipschitz bound of the inputs.
Use $m\ge1$ conversions and $m+1$ species with exit rates
$\mu_i=m+1-i$, $0\le i\le m$, where $i=0$ denotes the entry.
Set all degradation rates to one and $k_{i+1}=m-i$ for $i<m$.
Define
\[
 B_m=\frac{3}{2(m+2)}+\frac{1}{2\sqrt{m+3}}.
\]
A polynomial in the full-past traces approximates $F$ uniformly within $\tau$
if either of the following applicable tests holds.
\begin{enumerate}
\item[(i)] For $f(u)=u$, it suffices that $4(L_u+u_{\max})B_m/a_0\le\delta$.
\item[(ii)] For general $f$, write $\omega_g(r)=\sup_{|x-y|\le r}|g(x)-g(y)|$
on the compact domain of $g=f$ or $f^{-1}$, using the range of $f$ for the latter.
Choose $\xi>0$ and $0<h_0\le a_0/2$ with
$\omega_{f^{-1}}(2\xi)\le\delta$ and $\omega_f(2L_u h_0/a_0)\le\xi/2$.
It suffices that $(f_{\max}-f(0))B_m/h_0\le\xi/2$.
\end{enumerate}
Such choices exist by uniform continuity and $B_m\to0$.
\end{supplemma}
\begin{proof}
With $z=e^{-s}$ the kernels are
$K_i(s)=\binom mi z^{m+1-i}(1-z)^i$.
Indeed $K_0=e^{-(m+1)s}$, and differentiating for $i\ge1$ gives
$K_i'=(m+1-i)K_{i-1}-(m+1-i)K_i$ and $K_i(0)=0$.
Consequently $(m+1)\ell_i(u,t)=\mathbb E f(u(t+\log Z))$ for
$Z$ of density $(m+1)\binom mj z^j(1-z)^{m-j}$ on $(0,1)$, with $j=m-i$.
This follows by substituting $ds=-dz/z$.

For any lag $s\in[0,R]$ put $x=e^{-s}$ and take $j$ nearest to $mx$.
Integrating the density using
$\int_0^1 z^p(1-z)^q\,dz=p!q!/(p+q+1)!$ for nonnegative integers gives
$\mathbb E Z=(j+1)/(m+2)$ and
$\mathrm{Var}(Z)=(j+1)(m-j+1)/[(m+2)^2(m+3)]\le1/[4(m+3)]$.
Thus $\mathbb E|Z-x|\le|\mathbb E Z-x|+\sqrt{\mathrm{Var}(Z)}\le B_m$
since $|j-mx|\le1/2$ and $|1-2x|\le1$.

For identity activation, on $Z\ge a_0/2$ the logarithm has Lipschitz
constant $2/a_0$ between $x$ and $Z$. The complementary event has
probability at most $2B_m/a_0$ by Markov's inequality. The normalized
trace differs from $u(t-s)$ by at most $2(L_u+u_{\max})B_m/a_0$.
In (ii), on $|Z-x|\le h_0$ the transformed input differs from its value at
$t-s$ by at most $\xi/2$. The remaining contribution to the expected
absolute difference is at most $(f_{\max}-f(0))B_m/h_0$.
Thus the normalized trace differs from $f(u(t-s))$ by at most $\xi$.
Fix $s\in[0,R]$ and let $i=m-j$, where $j$ is chosen as above.
For two pasts with identical traces, the normalized trace of index $i$
has the same value for both pasts. By the triangle inequality, the
corresponding input values at time $t-s$ differ in case (i) by at most
\[
  \frac{4(L_u+u_{\max})B_m}{a_0}\leq\delta.
\]
In case (ii), their transformed values differ by at most $2\xi$.
Applying the modulus of continuity of $f^{-1}$ gives
\[
  |u_1(t-s)-u_2(t-s)|\leq\omega_{f^{-1}}(2\xi)\leq\delta.
\]
Since $s$ was arbitrary, the two inputs differ by at most $\delta$ over
the last $R$ time units. Older discrepancies weighted by $w$ are at
most $u_{\max}w(R)$. Hence the target values differ by at most $\tau/2$.

Two pasts with the same traces may still give different values of the target.
We first approximate the target by a continuous function of the traces and then
approximate this function by a polynomial. Let $T$ be the
continuous vector of traces on the compact space of pasts from
Lemma~\ref{SI-lem:fmapprox}, and $H$ the target there at time zero.
For each $y$ in the trace image fix a past $p_y$ with $T(p_y)=y$.
The compact set $\{p:|H(p)-H(p_y)|\ge3\tau/4\}$ has a closed image under
$T$ that misses $y$. Its relative complement is a neighborhood of $y$.
Take a finite subcover by these neighborhoods and average the corresponding
$H(p_y)$ using continuous weights positive only where the respective inequalities
$|H(p)-H(p_y)|<3\tau/4$ hold. Explicitly, take distance to each neighborhood's
complement in the image (one for an empty complement), divided by the sum
of these distances. This continuous function of the traces has error at most
$3\tau/4$. By Stone--Weierstrass it admits a polynomial approximant within
$\tau/4$ on the compact image. Time invariance transfers the estimate to all $t$.
\end{proof}
The test gives a sufficient length for representing the input history.
It gives neither a minimum length nor a degree bound for the polynomial.
}

\paragraph{Complexes, collectors and the output stage.}
Let $a$ and $b$ be polynomials in the chain traces with nonnegative coefficients,
$a(c) = \sum_\alpha a_\alpha c^\alpha$ and $b(c) = \sum_\beta b_\beta c^\beta$ with
{
$b_0=1$. For a prescribed pair we approximate $a/b$ with the following
three layers. This description also covers simpler choices than those
needed in the general existence proof. First, for each distinct monomial
of degree $|\alpha|\ge2$ in either polynomial, fix an order
}
$\mathbf{X}_{i_1}, \ldots, \mathbf{X}_{i_{|\alpha|}}$ of its factors, counted with multiplicity, and introduce
the ladder $\mathbf{C}_\alpha^{(2)}, \ldots, \mathbf{C}_\alpha^{(|\alpha|)}$ of reversible bindings with
turnover,
\begin{equation}
\label{SI-eq:socompile}
  \mathbf{X}_{i_1} + \mathbf{X}_{i_2}  \underset{k_{\mathrm{off}}}{\overset{k_{\mathrm{on}}}{\rightleftharpoons}}  \mathbf{C}_\alpha^{(2)} ,
  \qquad
  \mathbf{C}_\alpha^{(j)} + \mathbf{X}_{i_{j+1}}  \underset{k_{\mathrm{off}}}{\overset{k_{\mathrm{on}}}{\rightleftharpoons}}  \mathbf{C}_\alpha^{(j+1)} ,
  \qquad
  \mathbf{C}_\alpha^{(j)}  \xrightarrow{ \delta_C }  \emptyset ,
\end{equation}
{
where $k_{\mathrm{on}},k_{\mathrm{off}},\delta_C>0$.
Use the same ladder for a term shared by both polynomials. Its top
$\mathbf C_\alpha=\mathbf C_\alpha^{(|\alpha|)}$ supplies a signal rescaled
by $(k_{\mathrm{off}}/k_{\mathrm{on}})^{|\alpha|-1}$ through the catalytic
rates in the next layer.

Second, collect the terms of $a$ and $b-1$ separately. Split each nonempty
list recursively into two lists differing in length by at most one until a
single term remains. At an internal node sum the two child signals with unit
weights. A term on a leaf edge has its polynomial coefficient as weight
and uses a free species for degree one or a rescaled complex for higher
degrees. A constant contributes a basal source. A one-term list feeds a
single root directly. In general a node $\mathbf W_j$ has a decay reaction
at rate $\delta_w$ per molecule and, for each incoming term of weight $\beta$,
one synthesis reaction. The latter is $\emptyset\to\mathbf W_j$ at flux
$\delta_w\beta$ for a constant or
$\mathbf S\to\mathbf S+\mathbf W_j$ at rate $\delta_w\beta$ per catalyst,
including the rescaling above when applicable. One may combine three terms
in a node. A basal source, if present, occupies one of the three places.
Omit zero coefficients. The two roots are $\mathbf W$ and $\mathbf Z$.
Multiply only the synthesis rates entering the latter root by
$\delta_f/\chi$ with $\delta_f,\chi>0$, so its target is
$(\delta_f/\chi)(b-1)$. If $b=1$, omit the denominator branch and its
enzymatic conversion, setting $c_Z=0$. Third, use the output stage
}
\begin{equation}
\label{SI-eq:sooutput}
  \mathbf{W}  \xrightarrow{ \delta_f }  \mathbf{W} + \mathbf{Y} ,
  \qquad
  \mathbf{Y}  \xrightarrow{ \delta_f }  \emptyset ,
  \qquad
  \mathbf{Y} + \mathbf{Z}  \xrightarrow{ \chi }  \mathbf{Z} + \mathbf{Y}^\star ,
  \qquad
  \mathbf{Y}^\star  \xrightarrow{ \delta_\star }  \emptyset ,
\end{equation}
with rate constants $\delta_f$, $\delta_f$, $\chi$ and $\delta_\star$.
A single reaction produces $\mathbf Y$. Each molecule of $\mathbf Y$ can decay
or be converted into $\mathbf Y^\star$ by $\mathbf Z$. The conversion has
propensity $\chi YZ/\Omega$ and leaves $\mathbf Z$ unchanged. Since
$\mathbf Y^\star$ is a reactant only in its own degradation reaction, we may
choose any degradation rate $\delta_\star>0$ per molecule.
{For fixed root levels the
equilibrium output is $\delta_f c_W/(\delta_f+\chi c_Z)$. Step 6 below
controls the error for moving root levels. The algebraic ingredient is
P\'olya's theorem
}
\cite{SI-Polya1928}: a form that is strictly positive on the standard simplex has, after
multiplication by a sufficiently high power of the sum of its variables, positive
coefficients only. Quantitative bounds on the required power are available
\cite{SI-PowersReznick2001}.

\subsection{Universality under the admissible grammar}\label{SI-si:universality}

\begin{supptheorem}[Single-species readout under the admissible grammar]
\label{SI-thm:singleoutput}
  Assume that
  \begin{enumerate}
    \item[(i)] $F$ is a causal, time-invariant fading-memory operator on $\mathcal{K}$
      with values in $[F_{\min}, F_{\max}]$ for some $F_{\min} > 0$,
    \item[(ii)] $0 < \varepsilon < F_{\min}/2$,
    \item[(iii)] $f$ is an activation function of the bank \eqref{SI-eq:sochain}.
  \end{enumerate}
  Then there exist a chain length $m$, pairwise distinct exit rates, polynomials $a, b$
  with nonnegative coefficients and $b(0) = 1$, rate constants $k_{\mathrm{on}}$,
  $k_{\mathrm{off}}$, $\delta_C$, $\delta_w$, $\chi$ and $\delta_f$, and constants
  $\gamma,\eta>0$ such that the machine comprising \eqref{SI-eq:sochain},
\eqref{SI-eq:socompile}, the collector trees and \eqref{SI-eq:sooutput}, started
empty with $\mathcal X_0=\{0\}$,
  \begin{enumerate}
    \item[(a)] {uses only the admissible reactions, has one entry,
at most three synthesis reactions per species and one for the output,}
    \item[(b)] satisfies, in the deterministic semantics,
      \[
        | c_Y(t) - F(u)(t) |  \le  \varepsilon + \gamma  e^{-\eta t}
        \qquad \text{for all } u \in \mathcal{K} \text{ and } t \ge 0 ,
      \]
      where $c_Y$ is the concentration of the output species.
  \end{enumerate}
\end{supptheorem}

In the vocabulary of Definition~\ref{SI-def:transient}, the machine computes $F$ in the
deterministic semantics with accuracy $\varepsilon$ and exponentially vanishing
transient, from the empty initial state.

\begin{proof}
{
  \emph{Step 0. Choosing the chain.}
Apply Lemma~\ref{SI-lem:cascadelength} with $\tau=\varepsilon/8$, or choose
a finite list of distinct integer rates by Lemma~\ref{SI-lem:relaybank}(c).
The resulting full-past traces $\ell(u,t)$ admit a polynomial $p_0$ with
$|p_0(\ell(u,t))-F(u)(t)|\le\varepsilon/8$ uniformly in $u,t$.
Their compact image $\mathfrak T$ lies in
$\mathfrak B=\prod_{i=0}^m[0,\rho_i]$ by the nonnegative kernel integrals.
Index zero denotes the entry throughout the proof.
}

  \emph{Step 1: a polynomial approximant that is positive on the whole orthant.} Let
  $T_0=\max\{1,2\sum_i\rho_i\}$ and $\boldsymbol{\Delta}=\{c\ge0:\sum_i c_i\le T_0\}$, so
  that $\mathfrak{B} \subset \boldsymbol{\Delta}$ and $\sum_i c_i \le T_0 / 2$ on
  $\mathfrak{B}$. The function $h = \max( \min( p_0, F_{\max} + 1 ), F_{\min}/4 )$ is
{
  continuous on $\boldsymbol{\Delta}$. Clipping to this interval cannot increase
the error relative to any target value in $[F_{\min},F_{\max}]$.
By the Stone--Weierstrass theorem there is a
}
  polynomial $p$ with $| p - h | \le \min( \varepsilon/8, F_{\min}/8 )$ on
{
  $\boldsymbol{\Delta}$, so that $| p(\ell(u,t))-F(u)(t) | \le \varepsilon/4$ for all inputs and times and
}
  $p \ge F_{\min}/8$ on $\boldsymbol{\Delta}$. Let $D = \deg p$, write
  $\sigma(c) = \sum_i c_i / T_0$, and bound every monomial by
  $c^\alpha\le(T_0\sigma)^{|\alpha|}$, which gives a constant $\Lambda>0$ with
  $| p(c) | \le \Lambda  \sigma(c)^D$ whenever $\sigma(c) \ge 1$. Choose an integer $d$
  with $2d > D$ and set
  \[
    q(c)  =  p(c) + 2 \Lambda  \sigma(c)^{2d} ,
  \]
  after enlarging $d$ so that $2 \Lambda  2^{-2d} \le \varepsilon/8$. On $\mathfrak{T}$ we then
{
  have $| q(\ell(u,t))-F(u)(t) | \le 3\varepsilon/8$ and $q \ge F_{\min}/8$. On $\boldsymbol{\Delta}$ we
}
  have $q \ge p \ge F_{\min}/8$, and for $\sigma(c) \ge 1$ we have
  $q \ge 2 \Lambda \sigma^{2d} - \Lambda \sigma^{D} \ge \Lambda \sigma^{2d} > 0$. Hence $q$ is
  strictly positive on the closed positive orthant. Its homogenization
  $Q(c,w)=w^{2d}q(c/w)$, extended polynomially to $w=0$, is strictly positive on the simplex
  $\{ (c, w) \ge 0, \sum_i c_i + w = 1 \}$: for $w > 0$ because $q > 0$ on the orthant,
  and for $w = 0$ because the top-degree form of $q$ is $2 \Lambda \sigma^{2d}$, which is
  positive whenever $c \ne 0$.

  \emph{Step 2: P\'olya representation.} By P\'olya's theorem \cite{SI-Polya1928} applied
  to $Q$ in the variables $(c_{\mathrm{in}},c_1,\ldots,c_m,w)$, there is an integer $N\ge0$ such that
  $( \sum_i c_i + w )^N Q(c, w)$ has nonnegative coefficients. Setting $w = 1$ shows
  that
  \[
    b(c) = \Bigl( 1 + \sum_i c_i \Bigr)^{N} ,
    \qquad
    a(c) = b(c)  q(c)
  \]
  are polynomials with nonnegative coefficients, $b(0) = 1$, and $a/b = q$. Note that
{
  $b\ge1$ on the positive orthant. The construction in Steps 0--2 uses
one input reaction. The binding and dissociation channels add no synthesis
reactions. The two collector trees respect the three-synthesis limit by
construction, and only $\mathbf W$ synthesizes $\mathbf Y$. This proves (a).

Fix $k_{\mathrm{on}}>0$ and $\delta_C>0$. For any fixed positive
rates, the mass-action field is locally Lipschitz in the state, with continuous
input and nonnegative inward flux on each coordinate face. There is thus a
unique nonnegative solution up to its maximal existence time. All estimates
below apply on compact intervals within this time. The bounds at the end
exclude finite-time blowup.
}

  \emph{Step 3: a priori bounds and sequestration.} The collectors and the output
  stage touch the bank and the complexes only catalytically: a production
  $\mathbf{S} \to \mathbf{S} + \mathbf{W}_j$ leaves $\mathbf{S}$ unchanged, and the enzymatic reaction removes only $\mathbf{Y}$.
  The only back-action on the bank is the sequestration by the ladders of
  \eqref{SI-eq:socompile}. The chain \eqref{SI-eq:sochain} obeys
  $\dot c = M c + f(u)  e_{\mathrm{in}}$ in the deterministic semantics, where $M$ is the
  matrix of its rates, which is Metzler and Hurwitz, with $e_{\mathrm{in}}$ the unit vector of the
  entry species $\mathbf{X}_{\mathrm{in}}$,
{
  so $\pi^\top=\mathbf1^\top\int_0^\infty e^{Ms}\,ds$ is finite and
strictly positive. Indeed adding a large multiple of the identity to $M$
makes it nonnegative, so its exponential is entrywise nonnegative after
undoing the scalar shift. Since $\pi^\top M=-\mathbf1^\top$, we have
$\pi^\top M\le-\mu_\pi\pi^\top$ for $\mu_\pi=1/\max_i\pi_i$.
Assign to each complex the sum of
}
  the weights of its constituents. Binding and unbinding then conserve the weighted
  mass $\sigma_\pi = \sum_i \pi_i \tilde c_i + \sum_{\alpha, j} \pi_{\alpha j}
  c_{C_\alpha^{(j)}}$, where $\tilde c$ denotes the free traces of the full machine, and
  turnover removes it at rate $\delta_C$ on the bound part, so that
  $\dot \sigma_\pi \le \pi_{\mathrm{in}} f_{\max} - \min( \mu_\pi, \delta_C )  \sigma_\pi$ and
  all free and complex concentrations are bounded by a constant $R_*$ that depends on
{
  neither $k_{\mathrm{on}}$ nor $k_{\mathrm{off}}$. Enlarge $R_*$ to at
least one. At the top of a ladder of degree $d$ the influx is at most
$k_{\mathrm{on}} R_*^2$ and the loss coefficient is at least
$k_{\mathrm{off}}$. Integration from zero bounds the concentration by
$R_*^2 k_{\mathrm{on}}/k_{\mathrm{off}}$. At level $j<d$, the additional
return flux from level $j+1$ is at most $(d-j)R_*^2 k_{\mathrm{on}}$
by downward induction. The same comparison gives
$c_{C_\alpha^{(j)}}\le(d-j+1)R_*^2 k_{\mathrm{on}}/k_{\mathrm{off}}$.
Let $b_i$ be the concentration of copies of $\mathbf X_i$ held in
}
  complexes, so that $b_i \le C_1 k_{\mathrm{on}} / k_{\mathrm{off}}$, and let $b$ be the vector of the
  $b_i$. Binding and unbinding conserve $\tilde c + b$, conversion and degradation act on
  the free part only, and turnover removes the bound part at rate $\delta_C$, so
  $\frac{d}{dt} ( \tilde c + b ) = M \tilde c + f(u)  e_{\mathrm{in}} - \delta_C b$. The difference
  $e = \tilde c + b - c$ therefore obeys $\dot e = M e - ( M + \delta_C I ) b$ with $e(0) = 0$,
{
  and $\|e^{Mt}\|_\infty\le K_M e^{-\mu_\pi t}$. Indeed, differentiating
$\pi^\top e^{Mt}$ gives a componentwise bound by $-\mu_\pi\pi^\top e^{Mt}$.
Positivity and equivalence of the weighted one-norm and maximum norm give
the estimate. Therefore, using maximum norms,
}
  $| e | \le ( K_M / \mu_\pi ) ( \| M \| + \delta_C ) \sup | b |$. Hence
  \[
    | \tilde c_i(t) - c_i(t) |  \le  | e(t) | + | b(t) |  \le  C_2  k_{\mathrm{on}} / k_{\mathrm{off}}
    \qquad \text{uniformly in } t \text{ and } u .
  \]
{
  For fixed $f_{\max}$, $\delta_C$, chain, polynomials and trees,
  $R_*,C_1,C_2,C_3,C_4$ are independent of $k_{\mathrm{on}}$ and
  $k_{\mathrm{off}}$. Since $\sum_i c_i\le T_0/2$ on $\mathfrak B$, the
}
  free traces lie in $\boldsymbol{\Delta}$ once $( m + 1 ) C_2  k_{\mathrm{on}} / k_{\mathrm{off}} \le T_0 / 2$.

{
  \emph{Step 4. Tracking by a ladder.} For a monomial of degree $d\ge2$
put $\kappa=k_{\mathrm{on}}/k_{\mathrm{off}}$, $R=R_*$,
$y_1=\tilde c_{i_1}$ and $y_j=\kappa^{1-j}c_{C_\alpha^{(j)}}$ for
$2\le j\le d$. Dividing each complex balance by $\kappa^{j-1}$ gives
\[
 \dot y_j=k_{\mathrm{off}}(y_{j-1}\tilde c_{i_j}-y_j)
   + k_{\mathrm{on}}(y_{j+1}-y_j\tilde c_{i_{j+1}})-\delta_C y_j ,
\]
where the second bracket is absent at $j=d$. This also covers a repeated
first factor under the mass-action convention of Section~\ref{SI-si:machines}.
Let $y_j^*=\prod_{l\le j}\tilde c_{i_l}$, so
}
  that $y^*_{j+1} = y^*_j  \tilde c_{i_{j+1}}$ and $y^*_d = \tilde c^\alpha$, and let
  $z_j = y_j - y^*_j$, with $z_1 = 0$. Substituting $y = z + y^*$, the terms in $y^*$ of
  both brackets cancel, and
  \[
    \dot z_j  =  - \bigl( k_{\mathrm{off}} + k_{\mathrm{on}} \tilde c_{i_{j+1}} + \delta_C \bigr) z_j
      + k_{\mathrm{off}}  \tilde c_{i_j} z_{j-1} + k_{\mathrm{on}} z_{j+1} + h_j ,
    \qquad h_j = - \delta_C  y^*_j - \dot y^*_j ,
  \]
  for $2 \le j \le d$, the terms with index $j+1$ being absent at $j = d$. For a vector $v=(v_2,\ldots,v_d)$, define the weighted maximum norm
\[
  \|v\|_w=\max_{2\leq j\leq d}(2R)^{-j}|v_j|.
\]
In the weighted coordinates, the diagonal entries of the system matrix
are at most $-k_{\mathrm{off}}$, the subdiagonal entries are at most
\[
  \frac{k_{\mathrm{off}}R}{2R}=\frac{k_{\mathrm{off}}}{2},
\]
and the superdiagonal entries are at most $2Rk_{\mathrm{on}}$. Hence, the
sum of the diagonal entry and the absolute values of the off-diagonal
entries in each row is at most
\[
  -\frac{k_{\mathrm{off}}}{2}+2Rk_{\mathrm{on}}\leq-\frac{k_{\mathrm{off}}}{4},
\]
provided that $\kappa\leq1/(8R)$.

The weighted absolute values of the components of $z$ and their maximum
are locally absolutely continuous. Wherever all these functions are
differentiable, the derivative of the maximum equals that of any component
attaining it. Applying the preceding row estimate to such a component gives
\[
  \frac{d}{dt}\|z(t)\|_w
  \leq-\frac{k_{\mathrm{off}}}{4}\|z(t)\|_w+\|h(t)\|_w
\]
almost everywhere. Since the machine starts empty, $z(0)=0$. Multiplying
the inequality by $e^{k_{\mathrm{off}}t/4}$ and integrating yields
\[
  \begin{aligned}
    \|z(t)\|_w
    &\leq\int_0^t e^{-k_{\mathrm{off}}(t-s)/4}\|h(s)\|_w\,ds\\
    &\leq\frac{4}{k_{\mathrm{off}}}\sup_{0\leq s\leq t}\|h(s)\|_w.
  \end{aligned}
\]

  To bound $h$, we need a bound on the derivatives of the free traces.
To this aim, we express the net association fluxes in terms of the errors $z_j$. The net association flux of a
{
  step $\mathbf{C}_\alpha^{(j)} + \mathbf{X}_{i_{j+1}} \rightleftharpoons \mathbf{C}_\alpha^{(j+1)}$, $j \ge 1$, with $\mathbf C_\alpha^{(1)}=\mathbf X_{i_1}$, is
}
  $k_{\mathrm{on}} c_{C_\alpha^{(j)}} \tilde c_{i_{j+1}} - k_{\mathrm{off}} c_{C_\alpha^{(j+1)}}
  = k_{\mathrm{on}} \kappa^{j-1} ( z_j \tilde c_{i_{j+1}} - z_{j+1} )$, the terms in $y^*$ cancelling
  again. The equation of each free trace is its chain equation, whose right-hand side is
{
  bounded in maximum norm by $A_0=\|M\|_\infty R+f_{\max}$, minus the net
association fluxes with stoichiometric multiplicity. A homodimer consumes two
copies of its free species per forward event. With $\kappa\le1$ and
$|z_j|\le(2R)^j\|z\|_w$, this gives
}
  $| \dot{\tilde c}_i | \le A_0 + A_1 k_{\mathrm{on}} \| z \|_w$, where here and below $\| z \|_w$ denotes
  the maximum over all ladders and $A_1, A_2, A_3$ depend only on the degrees, the
  number of ladders and $R$. Since $| y^*_j | \le R^j$ and
  $| \dot y^*_j | \le j R^{j-1} \max_i | \dot{\tilde c}_i |$, we have
  $\| h \|_w \le A_2 \delta_C + A_3 \max_i | \dot{\tilde c}_i |$. Writing
  $Z(t) = \sup_{s \le t} \| z(s) \|_w$, which is finite by continuity, these bounds combine
  into
  \[
    Z(t)  \le  \frac{4}{k_{\mathrm{off}}} \bigl( A_2 \delta_C + A_3 A_0 \bigr)
      + 4 A_1 A_3  \kappa  Z(t) ,
  \]
  so that $Z(t) \le 8 ( A_2 \delta_C + A_3 A_0 ) / k_{\mathrm{off}}$ for all $t$ once
  $\kappa \le 1 / ( 8 A_1 A_3 )$. {Hence} $| \dot{\tilde c}_i | \le L_0$ with
{
  $L_0=A_0+8A_1(A_2\delta_C+A_3 A_0)$ since $\kappa\le1$.
  For each monomial of degree $d=|\alpha|\ge2$ in $a$ or $b$,
  the weighted norm bound gives
  \[
   \left|\kappa^{1-d}c_{C_\alpha}(t)-\tilde c^\alpha(t)\right|
   =|z_d(t)|\le(2R)^d Z(t)
   \le\frac{8(2R)^d(A_2\delta_C+A_3 A_0)}{k_{\mathrm{off}}}.
  \]
  Let $C_3$ be the largest numerator over the finitely many ladders.
  We have $|y_d|\le R^d+C_3/k_{\mathrm{off}}$ and
  $\dot y_d=k_{\mathrm{off}}(\tilde c_{i_d}z_{d-1}-z_d)-\delta_C y_d$.
  Since $k_{\mathrm{off}}Z(t)$ is uniformly bounded, a common $L\ge L_0$
  bounds the absolute values of the derivatives of all free traces and rescaled top
  concentrations for all inputs, times and sufficiently large $k_{\mathrm{off}}$.
}

  \emph{Step 5: collector trees.} Each node obeys
  $\dot c_{W_j} = \delta_w ( \beta_{j 0} + \sum_{l \le 3} \beta_{j l}  s_l - c_{W_j} )$,
{
  where $\beta_{j0}$ and the $\beta_{jl}$ together have at most three nonzero
entries. The inputs $s_l$ are free traces, complexes scaled by
$(k_{\mathrm{off}}/k_{\mathrm{on}})^{|\alpha|-1}$ or lower nodes.
Call the free traces and the
}
  scaled top complexes leaf signals. For each node define its target recursively by
  $\sigma_j = \beta_{j0} + \sum_{l \le 3} \beta_{jl}  \sigma_l$, where $\sigma_l = s_l$ when $s_l$ is
  a leaf signal and $\sigma_l$ is the target of the lower node otherwise. Each target is a
  constant plus a nonnegative combination of leaf signals, and we write $\lambda_j$ for the
  sum of the coefficients of that combination, so that $| \dot \sigma_j | \le \lambda_j L$ by
  Step 4. The error $e_j = c_{W_j} - \sigma_j$ satisfies
  \[
    \dot e_j  =  - \delta_w e_j + \delta_w {\textstyle\sum_l'}  \beta_{jl}  e_l - \dot \sigma_j ,
    \qquad e_j(0) = - \sigma_j(0) ,
  \]
  where $\sum'$ runs over the inputs that are lower nodes, and $\sigma_j(0)$ is a constant,
  since every leaf signal vanishes at $t = 0$. Let
  $\mu_{\min} = \min ( \mu_{\mathrm{in}}, \mu_1, \ldots, \mu_m )$ and assume
  $\delta_w \ge 2 \mu_{\min}$. We show, by induction on the height of the node, that
  \[
    | e_j(t) |  \le  E_j + E_j'  e^{- \mu_{\min} t} ,
    \qquad
    E_j = \frac{\lambda_j L}{\delta_w} + {\textstyle\sum_l'}  \beta_{jl} E_l ,
    \qquad
    E_j' = | \sigma_j(0) | + 2 {\textstyle\sum_l'}  \beta_{jl} E_l' .
  \]
  If all inputs of the node are leaf signals, the sums are empty. In general, the
  Duhamel formula and the induction hypothesis give
  \[
    | e_j(t) |  \le  e^{- \delta_w t} | \sigma_j(0) |
      + {\textstyle\sum_l'}  \beta_{jl} \Bigl( E_l + E_l'  \delta_w \int_0^t e^{- \delta_w ( t - s )}
        e^{- \mu_{\min} s}  ds \Bigr) + \frac{\lambda_j L}{\delta_w} ,
  \]
  and the claim follows from $e^{- \delta_w t} \le e^{- \mu_{\min} t}$ and
  $\delta_w \int_0^t e^{- \delta_w ( t - s )} e^{- \mu_{\min} s}  ds
  \le \delta_w e^{- \mu_{\min} t} / ( \delta_w - \mu_{\min} ) \le 2 e^{- \mu_{\min} t}$. Unrolling
  the recursion at the root $\mathbf{W}$ gives $E_W = ( L / \delta_w ) \sum_j \pi_j \lambda_j$, where
  $\pi_j$ is the product of the weights $\beta$ along the path from node $j$ to the root.
  For every depth $k$, the target of the root is a constant plus
  $\sum_{j \text{ at depth } k} \pi_j \sigma_j$ plus a nonnegative combination of leaf signals,
  so $\sum_{j \text{ at depth } k} \pi_j \lambda_j \le \lambda_W$, and summing over the depths
  gives $E_W \le d_T \lambda_W L / \delta_w$, where
{
  $d_T \le \lceil \log_2 | \Gamma | \rceil + 1$ is the maximum number of collector nodes along a path in either tree (one for a single node) and $\Gamma$ the set of
}
  monomials of $a$ and $b$. Writing $a(c) = \sum_\alpha a_\alpha c^\alpha$, the target of the root
  is $\sigma_W = \sum_\alpha a_\alpha s_\alpha$, where $s_0 = 1$, $s_\alpha = \tilde c_i$ when
  $c^\alpha = c_i$, and $s_\alpha$ is the scaled top complex of the ladder of $c^\alpha$ when
  $| \alpha | \ge 2$, so Step 4 gives
{
  $|\sigma_W-a(\tilde c)|\le\lambda_W C_3/k_{\mathrm{off}}$.
  Hence
  \[
    |c_W(t)-a(\tilde c(t))|\le
    C_4\left(\frac{d_T L}{\delta_w}+\frac{1}{k_{\mathrm{off}}}\right)
    +C_4'e^{-\mu_{\min}t},
  \]
}
{
  initially with $C_4=\lambda_W\max(1,C_3)$ and $C_4'=E_W'$.
Since only the synthesis rates at the denominator root were multiplied
by $\delta_f/\chi$, the scaled variable $\zeta=(\chi/\delta_f)c_Z$
obeys the unscaled equation with target $b(\tilde c)-1$ up to the same
two sources of error. Apply the recursion to that tree and take the
larger of the two constants for each of $C_4,C_4'$. A missing tree has
zero error. Each node is uniformly bounded in time and input by the
bound on its target and its error.
}

{
  \emph{Step 6. Output and total error.}
Put $r=c_W/(1+\zeta)$. For fixed upstream rates and $\delta_w$, both
$c_W,\zeta$ and their derivatives are bounded independently of
$\delta_f,\chi$ by the node equations. Since $1+\zeta\ge1$,
$|\dot r|\le|\dot c_W|+c_W|\dot\zeta|\le L_q$ for such a uniform $L_q$.
The difference $c_Y-r$ starts at zero and satisfies
\[
 (c_Y-r)'=-\delta_f(1+\zeta)(c_Y-r)-\dot r,
 \qquad |c_Y(t)-r(t)|\le L_q/\delta_f
\]
by integration for every $t\ge0$. In particular $c_Y$ is bounded, and
$c_{Y^\star}\le\chi\sup c_Y\sup c_Z/\delta_\star$ by scalar comparison.
Together with the upstream bounds this proves global existence.
}
  Writing $\zeta = ( \chi / \delta_f ) c_Z$ and using $b \ge 1$ and
  $1 + \zeta \ge 1$,
  \[
    \Bigl| \frac{ c_W }{ 1 + \zeta } - \frac{ a( \tilde c ) }{ b( \tilde c ) } \Bigr|
     \le  | c_W - a( \tilde c ) |
      + \sup_{\boldsymbol{\Delta}} a \cdot | \zeta - ( b( \tilde c ) - 1 ) | ,
  \]
{
  which Step 5 bounds. Write $A_*=\sup_{\boldsymbol\Delta} a$ and let
$L_q'$ be a Lipschitz constant of $q$ there in maximum norm.
Step 3 gives $|q(\tilde c)-q(c)|\le L_q'C_2\kappa$.
The discrepancy between the isolated chain from zero and the full-past
chain is at most $f_{\max}\max_i\int_t^\infty K_i(s)\,ds$ in that norm.
By the distinct-pole expansion this is at most $H e^{-\mu_{\min}t}$
for a finite $H$, uniformly over inputs. The triangle inequality through
$r$, $q(\tilde c)$, $q(c)$ and $q(\ell)$ gives
\[
 |c_Y(t)-F(u)(t)|\le
 \frac{3\varepsilon}{8}+C\left(\kappa+\frac{1}{k_{\mathrm{off}}}
 +\frac{d_T L}{\delta_w}\right)+\frac{L_q}{\delta_f}
 +\gamma e^{-\mu_{\min}t},
\]
where $C=(1+A_*)C_4+L_q'C_2$ and
$\gamma=1+(1+A_*)C_4'+L_q'H$.
At fixed $k_{\mathrm{on}}$ and $\delta_C$, choose $k_{\mathrm{off}}$ large
enough for Steps 3 and 4 and for both $C\kappa$ and $C/k_{\mathrm{off}}$
to be at most $\varepsilon/8$.
Next choose $\delta_w\ge2\mu_{\min}$ with
$Cd_TL/\delta_w\le\varepsilon/8$. Only now fix $L_q$ and choose
$\delta_f\ge\max\{2\mu_{\min},8L_q/\varepsilon\}$, for instance with
$\chi=\delta_f$. The nondecaying terms sum to at most $7\varepsilon/8$,
which proves (b) with $\eta=\mu_{\min}$.
}
\end{proof}

\subsection{The compilation in the stochastic semantics}\label{SI-si:stochcompile}

\begin{suppproposition}[Single-species readout in the stochastic semantics]
\label{SI-prop:volumelimit}
{
Fix the network and rates of Theorem~\ref{SI-thm:singleoutput}, and start
both descriptions empty. Write $x=X_\Omega/\Omega$ for the concentration
vector, $c$ for the deterministic solution and $Y$ for the output count.
We also allow the same architecture with prescribed polynomials $a,b$
as in Section~\ref{SI-si:universality}, including reduced designs that omit
binding complexes, enzymatic removal or both. For each $T>0$ there are finite
constants $C_T,B_T$ independent of $u\in\mathcal K$ and $\Omega\ge1$.
\begin{enumerate}
\item[(a)] The entire state satisfies
$\mathbb E\sup_{0\le t\le T}|x(t)-c(t)|^2\le C_T^2/\Omega$,
with Euclidean norm. In particular, $\sup_{0\le t\le T}|Y(t)/\Omega-c_Y(t)|$
converges to zero in $L^2$ and in probability as $\Omega\to\infty$.
\item[(b)] If $c_Y$ satisfies the deterministic target bound of
Theorem~\ref{SI-thm:singleoutput}, then for $0\le t\le T$,
\[
\left(\mathbb E|Y(t)/\Omega-F(u)(t)|^2\right)^{1/2}
\le\varepsilon+\gamma e^{-\eta t}+C_T/\sqrt\Omega .
\]
\item[(c)] When both binding complexes and enzymatic removal are absent, all means satisfy
$\mathbb E x(t)=c(t)$ for every $t\ge0$ and $\Omega>0$.
\item[(d)] For both full and reduced designs,
\[
 \sup_{0\le t\le T}|\mathbb E x(t)-c(t)|\le B_T/\Omega .
\]
\item[(e)] For a random input independent of the driving reaction clocks
with paths in $\mathcal K$ almost surely, (a)--(d) hold conditionally on
the input path, with the same constants.
\item[(f)] For fixed input, at any $t>0$ and $\Omega>0$ with
$\mathbb E Y(t)>0$, the output satisfies
$\mathrm{Var}(Y(t))>\mathbb E Y(t)$. This uses the catalytic output
reaction $\mathbf W\to\mathbf W+\mathbf Y$ and the empty start.
\end{enumerate}
}
\end{suppproposition}

\begin{proof}
{
(a) Write $\lambda_k=\Omega\beta_k^\Omega(x,u)$ and let
$G^\Omega=\sum_k\nu_k\beta_k^\Omega$, with deterministic counterparts
$\beta_k,G$. By the scaling of Definition~\ref{SI-def:volumefamily}, the only
difference between the rates per unit volume is for two identical reactants,
where $\kappa_k x_i^2$ becomes $\kappa_k x_i(x_i-1/\Omega)$.
Constants denoted by $C$ below may depend on the design and $T$.

\emph{Control of large counts.}
Each count-increasing reaction adds one molecule. These are births,
dissociations and catalytic syntheses, with combined intensity at most
$\Omega A+B|X_\Omega|_1$ for fixed $A,B\ge0$. Thus $|c|_1$ satisfies
$\frac{d}{dt}|c|_1\le A+B|c|_1$ and all deterministic paths stay in a common
bounded set up to $T$. The number $U(t)$ of count-increasing events bounds
$\sup_{s\le t}|X_\Omega(s)|_1$. Stop when $U$ reaches $n$, writing $U_n$
for the stopped count. Before stopping all rates are bounded for fixed $n,\Omega$.
For $p=1,\ldots,4$, the increment of $(1+U)^p$ is bounded by
$C_p(1+U)^{p-1}$. Hence
\[
 \frac{d}{dt}\mathbb E(1+U_n)^p\le C_p\left(
 \Omega\mathbb E(1+U_n)^{p-1}+\mathbb E(1+U_n)^p\right)
\]
almost everywhere. Induction and Gronwall's inequality give
$\mathbb E(1+U_n(T))^p\le C(1+\Omega)^p$ uniformly in $n$.
The probability of reaching $n$ tends to zero by the first moment bound.
Infinitely many other events with bounded $U$ are excluded by the bounded
rates there. This proves nonexplosion for every positive volume. Passing
to the limit gives $\mathbb E\sup_{t\le T}|x(t)|^4\le C$ for $\Omega\ge1$.

\emph{Path error.}
The compensated reaction counts \cite{SI-AndersonKurtz2011} give
$x(t)=\int_0^t G^\Omega(x(s),u(s))\,ds+M(t)$ with martingale jumps
$\nu_k/\Omega$. The moment bound ensures integrable intensities.
Let $e=x-c$ and $\tau=\inf\{t:|e(t)|\ge1\}$. Before $\tau$,
$G$ has a common Lipschitz constant $K$ on the relevant bounded set,
$|G^\Omega-G|\le C/\Omega$ and the total intensity is at most $C\Omega$.
The stopped jump count $N$ up to $T$ is dominated by a Poisson count
of mean $C\Omega T$ by thinning, including any jump causing the stop.
The sum of squared jumps of $M$ up to $T\wedge\tau$ is bounded by
$N\max_k|\nu_k|^2/\Omega^2$. Applying the Burkholder--Davis--Gundy
inequality coordinatewise gives, for $p=2,4$,
\[
 \mathbb E\sup_{t\le T}|M(t\wedge\tau)|^p
 \le C\Omega^{-p}\mathbb E N^{p/2}\le C\Omega^{-p/2}.
\]
Subtract the deterministic integral equation at the same stopped times.
Gronwall's inequality bounds the stopped supremum of $|e|$ by
$e^{KT}(CT/\Omega+\sup_{t\le T}|M(t\wedge\tau)|)$.
On the event $\{\tau\le T\}$, the stopped supremum is at least one. Hence,
its fourth moment gives $\mathbb P(\tau\le T)\le C/\Omega^2$.
On the event $\{\tau>T\}$, the stopped and unstopped errors coincide.
Applying the Cauchy--Schwarz inequality on $\{\tau\le T\}$ gives
\[
 \mathbb E\sup_{t\le T}|e(t)|^2
 \le\mathbb E\sup_{t\le T}|e(t\wedge\tau)|^2+
 \left(\mathbb E\sup_{t\le T}|e(t)|^4\right)^{1/2}
 \mathbb P(\tau\le T)^{1/2}\le C/\Omega .
\]

(b) Apply the triangle inequality in $L^2$ to (a) and the deterministic
target estimate. (c) For affine rates the first moments solve the
deterministic system exactly, by the integrated drift equation and uniqueness.

(d) Set $r(t)=\mathbb E x(t)-c(t)$. For each bimolecular reaction $k$
let $i_k,j_k$ be its reactant indices, possibly equal. Expanding each
product about $c(t)$ gives the exact equation almost everywhere
\[
 \dot r=D_xG(c,u)r+
 \sum_{k:\,|\nu_k^-|_1=2}\nu_k\kappa_k(u)
 \left(\mathbb E[e_{i_k}e_{j_k}]
 -\mathbf1_{\{i_k=j_k\}}\frac{\mathbb E x_{i_k}}{\Omega}\right).
\]
The first term inside parentheses is bounded in absolute value by
$\mathbb E|e|^2\le C/\Omega$ by (a). The second has the same bound
by the first moment estimate. The Jacobian is uniformly bounded on
the deterministic paths. Gronwall's inequality with $r(0)=0$ proves (d).

(e) Conditioning on the external input leaves the driving clocks unchanged.

(f) Let $X_E$ consist of all counts except $Y,Y^\star$. Its evolution
does not depend on the output reactions, which leave all upstream
counts unchanged. Condition on the full upstream path through $t$.
Births of $Y$ then form a Poisson process of intensity $\delta_f W(s)$.
Each molecule independently survives from $s$ to $t$ with probability
$\exp[-\delta_f(t-s)-(\chi/\Omega)\int_s^t Z(v)\,dv]$, taking $Z=0$
if the enzyme is absent. Independent marking gives a conditional Poisson
law with parameter
\[
 L_t=\delta_f\int_0^t W(s)
 \exp\left[-\delta_f(t-s)-\frac{\chi}{\Omega}\int_s^t Z(v)\,dv\right]ds .
\]
The moment bounds ensure square integrability. Thus
$\mathrm{Var}(Y(t))=\mathbb E Y(t)+\mathrm{Var}(L_t)$.
With positive probability no upstream event occurs by $t$, since the
integrated rate at the empty state is finite. Then $L_t=0$.
When $\mathbb E L_t>0$ the parameter cannot be constant, proving strictness.
}
\end{proof}

{
The deterministic approximation can retain an error from sequestration
at fixed rates. Part (d) controls the additional displacement of the
mean caused by finite volume. Part (f) concerns a different observable,
the spread of counts at one time for a common prescribed input.
}

\subsection{\texorpdfstring{{The monomolecular class}}{The monomolecular class}}\label{SI-si:exacttier}

{
Fix the total reporter exit rate $\delta>0$. Write
$e_\delta(s)=\mathbf 1_{\{s\ge0\}}\exp(-\delta s)$.
A nonnegative kernel $K\in L^1([0,\infty))$ passes the \emph{capacity test}
if it has a right-continuous representative satisfying
\begin{equation}\label{SI-eq:capacitytest}
 K(s+h)\ge e^{-\delta h}K(s)\quad(s,h\ge0),
 \qquad \delta\int_0^\infty K(s)\,ds\le1 .
\end{equation}
The first inequality counts molecules still present after an additional
time $h$. Without a return path the second bounds the probability
of ever reaching the reporter.

\paragraph{Arrival times.}
The test is equivalent to $K=e_\delta*\psi$ for a nonnegative measure
$\psi$ on $[0,\infty)$ of mass at most one. Indeed,
$H(s)=e^{\delta s}K(s)$ is nondecreasing for $s\ge0$. Set $H=0$
at negative lags and take $\psi(dr)=e^{-\delta r}\,dH(r)$ using
the Lebesgue--Stieltjes measure of $H$. Then
\[
 K(s)=\int_{[0,s]}e^{-\delta(s-r)}\,\psi(dr),\qquad
 \psi([0,\infty))=\delta\int_0^\infty K(s)\,ds ,
\]
the second identity by Tonelli's theorem. Conversely this integral
defines a right-continuous representative satisfying the test.
In particular $\psi$ measures arrivals, including any mass $K(0)$
at zero. With $K$ extended by zero to negative lags, this is the
meaning of $DK+\delta K=\psi$ in the sense of measures. For smooth
positive-lag kernels the arrival density there is $K'+\delta K$.
The representation also gives $K(s)\le1$.
}

\begin{suppcorollary}[{Monomolecular routing, kernel capacity and Poisson counts}]
\label{SI-cor:exactsingle}
  Assume that
  \begin{enumerate}
{
    \item[(i)] the machine has one entry $\emptyset\to\mathbf X_{\mathrm{in}}$
      at rate $\Omega f(u(t))$ with $f$ as in \eqref{SI-eq:sochain},
      a finite network of conversions $\mathbf A\to\mathbf B$ and losses
      $\mathbf A\to\emptyset$ at constant per-molecule rates, and optional
      constitutive births at constant rates proportional to $\Omega$.
      Conversions may form cycles. Let $\delta_Y\ge0$ be the total exit
      rate from the reporter $\mathbf Y$, including any onward conversions,
}
    \item[(ii)] {every initial law in $\mathcal{X}_0$ is a product of independent
      Poisson laws, the empty start being the mean-zero case}.
  \end{enumerate}
{
Fix the input and an initial law chosen independently of the input
and reaction clocks. Set $v=f(u)$ and $c(0)=\mathbb E X(0)/\Omega$.
For each such choice the following statements hold.
}
  \begin{enumerate}
    \item[(a)] \emph{Exactness in marginal law} (Definition~\ref{SI-def:marginallaw}): at
      {each fixed time $t$ and volume $\Omega$, the species counts are independent and}
      Poisson, $Y(t)$ is Poisson with mean $\Omega  c_Y(t)$, with $c_Y$ the solution of
      the deterministic trace equations of the machine {started from the initial
      means $\mathbb{E}[X(0)]/\Omega$}. {For the count readout $\phi(x)=x_Y$,}
      the machine computes the Poisson
      family $\mathrm{Poi} ( \Omega c_Y(t) )$ exactly in marginal law, and, for every
      deterministic reference signal $g$ and at every volume,
      \[
        \mathbb{E} \Bigl[ \bigl( Y(t)/\Omega - g(t) \bigr)^2 \Bigr]
         =  \bigl( c_Y(t) - g(t) \bigr)^2 + \frac{ c_Y(t) }{ \Omega } ,
      \]
    \item[(b)] \emph{Approximation.} For every kernel $K$ passing the capacity
test at $\delta=\delta_Y>0$ and every $\zeta>0$,
an acyclic machine started empty with this exit rate has impulse response
$K_{\mathcal M}$ with $\|K_{\mathcal M}-K\|_1<\zeta$.
For any constant $g_0\ge0$ and $\varepsilon>0$ one can thus choose
a machine and $\gamma,\eta>0$ such that
\[
 \left|c_Y(t)-g_0-\int_0^\infty K(s)v(t-s)\,ds\right|
 \le\varepsilon+\gamma e^{-\eta t}\quad(u\in\mathcal K,\ t\ge0).
\]
    \item[(c)] \emph{Routing.} For every machine in (i),
$c_Y(t)=g_{\mathcal M}(t)+\int_0^t K_{\mathcal M}(s)v(t-s)\,ds$.
The baseline $g_{\mathcal M}\ge0$ depends on the initial law and constitutive
births. For a common initial law the mean is nondecreasing in the input.
The kernel satisfies the first inequality in \eqref{SI-eq:capacitytest}
at $\delta_Y$. If $\delta_Y>0$ and no directed cycle of conversions
contains $\mathbf Y$, the area bound also holds.
    \item[(d)] \emph{Closure.} For fixed $\delta_Y>0$ the $L^1([0,\infty))$
closure of kernels of machines with no conversion cycle through $\mathbf Y$
consists exactly of the kernels passing the capacity test at $\delta_Y$.
  \end{enumerate}
\end{suppcorollary}

{
In (b), take $\mathcal X_0=\{\delta_0\}$ and
$F(u)(t)=g_0+\int_0^\infty K(s)v(t-s)\,ds$. By (a) the same estimate
holds for $\mathbb E[Y(t)/\Omega]$, so this is computation in mean
with an exponentially vanishing transient (Definition~\ref{SI-def:transient}).
}

\begin{proof}
{
(a) For a prescribed input, births form independent Poisson streams.
Mark every molecule, including each initially present one, by its
compartment at time $t$ or by loss. Independent marking and superposition
as in Lemma~\ref{SI-lem:relaybank}(a) give independent Poisson counts at
that time. Their means obey the linear routing equations, hence equal
$\Omega c(t)$. Substitution into the bias-variance identity gives (a).

(c) A single entrant follows a finite continuous-time Markov chain
with loss as an absorbing state. Let $K_{\mathcal M}(s)$ be its probability
of occupying $\mathbf Y$ at age $s$. Integrating against the entry flux and
adding the contributions of initial molecules and constitutive births gives
the stated convolution. This argument and the marking in (a) allow cycles.
Conditional on occupancy at $s$, the probability of no exit during the next
$h$ time units is $e^{-\delta_Y h}$, giving the first inequality.

For $\delta_Y>0$ let $N$ count all visits to $\mathbf Y$, including
an initial visit if the entry is $\mathbf Y$. The expected total time in
$\mathbf Y$ is $\int_0^\infty K_{\mathcal M}(s)\,ds$ by Tonelli's theorem.
Given that a visit begins, its mean duration is $1/\delta_Y$. Summing
over visits gives $\delta_Y\int_0^\infty K_{\mathcal M}(s)\,ds=\mathbb E N$,
possibly infinite. Write $\psi_{\mathcal M}$ for the first-arrival
measure, of mass equal to the probability of reaching $\mathbf Y$.
Without a return path, $N\le1$ and $\mathbb E N$ equals this probability.
Conditioning on first arrival then gives
$K_{\mathcal M}=e_{\delta_Y}*\psi_{\mathcal M}$.

(b) Write $K=e_{\delta_Y}*\psi$ as above. Choose $S>0$, partition
$[0,S]$ into finitely many disjoint intervals $I_j$ of length at most $h$
and choose $t_j>0$ in each interval, including the one containing zero.
Use weights $w_j=\psi(I_j)$, omitting zero weights. The entry species
has total exit rate $M>0$. It enters branch $j$ at rate $Mw_j$ per
molecule and degrades at rate $M(1-\sum_j w_j)$, omitting the loss
reaction if the sum is one. In branch $j$, use $\ell\ge1$ intermediate
species converting successively to the next and finally to $\mathbf Y$,
each at rate $\ell/t_j$. Only degradation removes $\mathbf Y$, at
rate $\delta_Y$. This uses one entry reaction, even for many branches.
With no positive weights the entry molecules simply degrade.

Conditional on taking branch $j$, the arrival delay $D_j$ is an
exponential time of rate $M$ plus an independent Erlang time of mean
$t_j$ and variance $t_j^2/\ell$. Thus for $r\in I_j$,
$\mathbb E|D_j-r|\le M^{-1}+S/\sqrt\ell+h$.
For $r,d\ge0$, direct integration on the intervals separated by $r,d$
gives
\[
 \|e_\delta(\cdot-r)-e_\delta(\cdot-d)\|_1
 =\frac{2}{\delta}(1-e^{-\delta|r-d|})\le2|r-d|.
\]
Since $K_{\mathcal M}=\sum_j w_j\mathbb E[e_{\delta_Y}(\cdot-D_j)]$,
integrating this inequality over the bins and bounding the omitted tail gives
\begin{equation}\label{SI-eq:routeerror}
 \|K_{\mathcal M}-K\|_1
 \le\frac{\psi((S,\infty))}{\delta_Y}
 +2\psi([0,S])\left(h+\frac{S}{\sqrt\ell}+\frac1M\right).
\end{equation}
First increase $S$, then reduce $h$ and increase $\ell,M$ to make
the error smaller than $\zeta$. This includes a point mass at zero
and total mass one.

For a constant offset use a constitutive birth of $\mathbf Y$ at rate
$\Omega\delta_Y g_0$ if $g_0>0$. We first compare the convolutions of $K$ and $K_{\mathcal M}$ with $v$ over
the entire past. Since the machine starts empty, we then subtract the contribution
of the input before time zero to the convolution with $K_{\mathcal M}$.
From the empty state the total error is bounded by
\[
 f_{\max}\|K_{\mathcal M}-K\|_1+
 g_0e^{-\delta_Y t}+f_{\max}\int_t^\infty K_{\mathcal M}(s)\,ds .
\]
Choose $\zeta$ with $f_{\max}\zeta\le\varepsilon$.
The last integral decays exponentially because each realized route has
a finite sum of exponential holding times. Indeed, for $\eta>0$ below all
these rates, $\int_0^\infty e^{\eta s}K_{\mathcal M}(s)\,ds$ is finite
by the product of the exponential moments of the delays and the integral
of $e^{-(\delta_Y-\eta)s}$. No tail assumption on the target beyond
integrability is needed.

(d) To prove closedness, take an $L^1$-convergent sequence of kernels
passing the test. Nonnegativity and the integral bound pass to the limit.
A subsequence converges pointwise on a full-measure set $E$ of positive
lags. On $E$ the limit multiplied by $e^{\delta_Y s}$ is nondecreasing,
and is locally bounded since each kernel is bounded by one.
Extend this weighted limit to $s\ge0$ by its right limits along $E$.
The extension agrees almost everywhere with the weighted limit since
a monotone function has at most countably many discontinuities.
Multiplication by $e^{-\delta_Y s}$ now gives the required representative.
Parts (b) and (c) finish the closure proof. Monotonicity follows from
$K_{\mathcal M}\ge0$ and the increasing activation $f$.
}
\end{proof}
{
A delayed response $e_\delta(s-1)$ passes both tests with equality
in the area bound. Its jump at lag one precludes exact realization by a
finite routing network, whose occupation probabilities are entries of
a matrix exponential and continuous for positive lags. Thus the closure
concerns kernel approximation. The Poisson law is exact for each
realized machine.
}

{
A regulated gene may express a dark precursor that matures into a fluorescent
reporter \cite{SI-Balleza2018}. In this model, successive first-order conversions can
supply all of $\mathbf Y$. An optional constitutive synthesis of $\mathbf Y$ also
preserves the Poisson law because each molecule follows its own route independently.
}

{
\paragraph{First arrival and phase-type delays.}
Briat and Khammash \cite{SI-BriatKhammash2020Delays} model phase-type
delays as absorption times of finite continuous-time Markov chains.
For first arrival, make $\mathbf Y$ absorbing. Write $h_i$ for the
probability of reaching $\mathbf Y$ from species $i$, with $h_Y=1$
and $h_{\emptyset}=0$. From any other state with $h_i>0$, conditioning
on arrival changes the transition rate $q_{ij}$ to $q_{ij}h_j/h_i$.
Indeed, the next destination probabilities are multiplied by $h_j/h_i$
by Bayes' rule, and the holding time is independent of that destination
and the subsequent path. The modified chain on states with $h_i>0$
reaches $\mathbf Y$ almost surely. Thus for a distinct entry with
$p=h_{\mathrm{in}}>0$, the conditional first-arrival law
$\psi_{\mathcal M}/p$ is phase-type, even with cycles before arrival.
Entry directly into $\mathbf Y$ gives arrival at zero. For $p=0$
there is no response to the entry flux.

If $\delta_Y>0$ and no conversion cycle contains $\mathbf Y$, then for
$p>0$ the elapsed time from entry to the first exit from $\mathbf Y$,
conditional on arrival, has density $\delta_Y K_{\mathcal M}/p$.
This follows by adding an
independent exponential residence time to the arrival time.
Returns change the area. For $\mathbf X_{\mathrm{in}}\rightleftarrows
\mathbf Y$ and $\mathbf Y\to\emptyset$ with unit rates, each exit
leads to another visit with probability $1/2$. Hence
$\delta_Y\int K_{\mathcal M}=\mathbb E N=2$. Removing the loss reaction
gives infinitely many visits almost surely.

Catalytic synthesis can change the count statistics even when it preserves
exactness of the mean. In the architecture of
Proposition~\ref{SI-prop:volumelimit}(f), a positive output mean from the
empty start implies a strictly overdispersed marginal. This conclusion
uses the autonomous upstream network and the specific output reactions.
}

\paragraph{The computational class.}
{
Theorem~\ref{SI-thm:singleoutput} gives a construction for positive targets
with fading memory. Its cost is discussed in Proposition~\ref{SI-prop:resources}.
Theorem~\ref{SI-thm:fading} concerns the complementary question of when the
dynamics enforce fading memory in the mean response from the remote past.
Its contraction and continuity assumptions must be checked for the machine
and metric in question. In particular a species count can be unbounded, so
the total variation result for bounded readouts alone does not apply to it.
Propositions~\ref{SI-prop:accumulator} and~\ref{SI-prop:mimogrammar} treat balanced
integrals separately. The linear machines of
}
Proposition~\ref{SI-prop:volumelimit}(c) compute the lag-filtered affine functionals of
the chain traces, exactly in mean at every volume, a finite-parameter family for each
{
chain. For monomolecular routing without a return path to the reporter,
Corollary~\ref{SI-cor:exactsingle}(d) characterizes the kernel closure
at fixed positive exit rate. The convolution
acts linearly on the transformed input $v=f(u)$, with an additional
baseline from initial molecules and constitutive births.
Approximation of autonomous dynamics by trained mass-action networks is
}
established in \cite{SI-DackQureshiOuldridgePlesa2026}. The present results differ in
target, input-output operators rather than trajectories, in readout, one output
species, and in semantics, stochastic exactness {classes} at finite volume.

\subsection{Resources consumed by the compilation}\label{SI-si:resources}

\begin{suppproposition}[{Resources of the construction}]
\label{SI-prop:resources}
{
Use the scalar construction of Theorem~\ref{SI-thm:singleoutput} from the
empty state. The bank has $m$ conversions and $m+1$ traces. The positive
polynomial $q$ and its homogenization $Q$ have degree $D_Q=2d$.
Take the smallest nonnegative integer $N$ giving nonnegative coefficients
in Step 2. Put $d_{\max}=N+D_Q$ and let $\Gamma$ be the union of the
monomials of $a$ and $b$. Then
$|\Gamma|\le\binom{m+1+d_{\max}}{m+1}$.
Take $\chi=\delta_f$, fix any $k_{\mathrm{on}}>0$ and $\delta_C>0$,
and choose $k_{\mathrm{off}}\ge\delta_C$ sufficiently large as specified below.
Write $\mathcal M$ for the deterministic machine and $\mathcal M_\Omega$
for its stochastic version. The volume comparisons hold at each fixed
$T>0$ for $\Omega\ge1$, with constants independent of input and volume.
}
  \begin{enumerate}
    \item[(a)] {\emph{SIZE}. At most $m+(d_{\max}+2)|\Gamma|+3$
species and $2m+(3d_{\max}+8)|\Gamma|+6$ reactions suffice.
The exponent satisfies
$N\le D_Q(D_Q-1)L(Q)/(2Q_{\min})$, where
$L(Q)=\max_{|\alpha|=D_Q}|Q_\alpha|\alpha!/D_Q!$
for ordinary monomial coefficients $Q_\alpha$ and
$\alpha!=\prod_i\alpha_i!$ \cite{SI-PowersReznick2001}.
The minimum $Q_{\min}$ on the unit simplex satisfies}
    $Q_{\min} \ge ( 1 + T_0 )^{-2d} \min ( F_{\min} / 8, \Lambda )$ with $T_0$ and $\Lambda$ as in
    Step 1.
    \item[(b)] {\emph{SPACE}. Set $\mu_i^-=\min(\mu_i,\delta_C)$,
$\tilde\rho_{\mathrm{in}}=f_{\max}/\mu_{\mathrm{in}}^-$ and
$\tilde\rho_i=k_i\tilde\rho_{i-1}/\mu_i^-$ for $1\le i\le m$, indexing the entry by zero.
The total number of copies of bank species $i$, free or bound, has
expectation at most $\Omega\tilde\rho_i$ at every positive volume and time.
For the collector bounds $B_j^+$ defined in the proof, with $B_Z^+=0$
for an absent denominator branch, put}
\[
 S=\sum_{i=0}^m\tilde\rho_i+\sum_j B_j^++B_W^+
   +\chi B_W^+B_Z^+/\delta_\star .
\]
{Here $j$ includes both roots when present and $\delta_\star>0$.
Then $\mathrm{SPACE}_{\mathcal M}(T)\le S$ and}
\[
 \left|\mathrm{SPACE}_{\mathcal M_\Omega}(T)
  -\Omega\,\mathrm{SPACE}_{\mathcal M}(T)\right|\le C_S(T).
\]
\item[(c)] {\emph{TIME, REACTS and ENERGY}. For the transient constants $\gamma,\eta$}
of the deterministic approximation,
$\mathrm{TIME}(2\varepsilon)\le\eta^{-1}\log\max\{1,\gamma/\varepsilon\}$.
{
At volume $\Omega$ the deterministic firing flux
$\Omega\sum_k\beta_k(c(t),u(t))$ is at most
}
    \[
      \begin{gathered}
      \Phi  =  \Omega \bigl( \Phi_0 + \delta_w \Phi_1 + \delta_f \Phi_2 \bigr) ,
      \\
      \Phi_0 = f_{\max} + \sum_i \mu_i \tilde\rho_i + 3  d_{\max}^2 R_*^2  k_{\mathrm{on}}  | \Gamma | ,
      \qquad
      \Phi_1 = 2 \sum_j B_j^+ ,
      \qquad
      \Phi_2 = 2 B_W^+ ( 1 + B_Z^+ ) ,
      \end{gathered}
    \]
{
uniformly in time and input. In particular
$\mathrm{REACTS}_{\mathcal M}(T)\le\Phi T$. For fixed bank, polynomial
coefficients, tree, $k_{\mathrm{on}}$ and $\delta_C$, the three $\Phi_i$
are independent of $k_{\mathrm{off}},\delta_w,\delta_f$ in the stated regime.
The deterministic flux is at least
$\Omega\delta_f F_{\min}/4$ for
$t\ge\eta^{-1}\log\max\{1,4\gamma/F_{\min}\}$.
For a fixed choice of all rates and fixed costs $e_k\ge0$,
\[
 \begin{aligned}
 |\mathrm{REACTS}_{\mathcal M_\Omega}(T)-\mathrm{REACTS}_{\mathcal M}(T)|
    &\le C_R(T)T,\\
 |\mathrm{ENERGY}_{\mathcal M_\Omega}(T)-\mathrm{ENERGY}_{\mathcal M}(T)|
    &\le C_E(T)T .
 \end{aligned}
\]
The deterministic quantities here already include the volume factor.
}
    \item[(d)] \emph{Special classes}: for the linear machines of
      Proposition~\ref{SI-prop:volumelimit}(c), $O(m)$ species and reactions suffice, and
      for the {monomolecular class} of Corollary~\ref{SI-cor:exactsingle} with $n$ Erlang routes of
{
depth $\ell$ from an empty start, the construction uses $n\ell+2$ species
and at most $n(\ell+1)+4$ reactions. With constitutive output birth rate
$\Omega g_c$, $\sup c_Y\le(f_{\max}+g_c)/\delta_Y$.
}
{
For the architecture of Proposition~\ref{SI-prop:mimogrammar} with $p$
inputs, $J$ accumulators and $q$ outputs, the banks and entry proxies
use $\sum_l(m_l+2)$ species and $\sum_l(2m_l+4)$ reactions.
Each accumulator can use four rail and proxy species and at most $p+6$
reactions, plus at most $\lfloor(p-1)/2\rfloor$ summing species with
at most four reactions each. For $\Gamma$ now the union over all
numerators and denominators, the shared ladders use
$L_{\mathrm{lad}}=\sum_{\alpha\in\Gamma}\max\{0,|\alpha|-1\}$ species and
$3L_{\mathrm{lad}}$ reactions. Each output adds at most $2|\Gamma|$
collector nodes with at most four reactions each, and at most two
output-stage species with at most four further reactions.
}
  \end{enumerate}
\end{suppproposition}

{
At fixed $d_{\max}$ the monomial bound is polynomial in the number
of traces. Lemma~\ref{SI-lem:cascadelength} gives a sufficient $m$ but
leaves the degree of the approximating polynomial unspecified. The
bound on $N$ in (a) uses the chosen polynomial $Q$. Thus we do not
derive an explicit SIZE bound from the regularity of $F$, the input class, the
entry response and the tolerance alone. The degree, bank and rates
can all change with the tolerance. The bounds imply no general scaling
of fitted lag or firing flux with accuracy.

For a fixed scalar design, Proposition~\ref{SI-prop:volumelimit}(a)
gives root-mean-square deviation from the deterministic output at most
$\varepsilon_{\mathrm{cell}}$ on $[0,T]$ if
$\Omega\ge\max\{1,C_T^2/\varepsilon_{\mathrm{cell}}^2\}$.
For a monomolecular design started empty the exact threshold for this
criterion at each individual time, uniformly in inputs and $t\le T$, is
$\Omega\ge\sup_{u,t\le T}c_Y(t)/\varepsilon_{\mathrm{cell}}^2$
by Corollary~\ref{SI-cor:exactsingle}(a). This bounds the cost of fluctuations
about the trace. Any error of the trace relative to the target enters
separately.
}

\begin{proof}
  (a) The species are the chain $\mathbf{X}_{\mathrm{in}}, \mathbf{X}_1, \ldots, \mathbf{X}_m$, at most $d_{\max} - 1$ ladder
  species per monomial of degree at least two, at most $2 | \Gamma |$ collector nodes
{
over the two trees because each binary tree with $n$ terms has at
most $\max(1,n-1)$ internal collectors when $n\ge1$, and none when
$n=0$. Add the output and at most one waste species.
The bank has $2m+2$ reactions. There are three per ladder species,
at most four per collector and at most four in \eqref{SI-eq:sooutput}.
These counts imply the stated upper bounds. The theorem of
}
  Powers and Reznick \cite{SI-PowersReznick2001} gives positive coefficients for every
  $N > D_Q ( D_Q - 1 ) L(Q) / ( 2 Q_{\min} ) - D_Q$, so the smallest admissible $N$ obeys
  the stated bound. For the minimum, take $( c, w )$ on the simplex. If
  $\sum_i c_i \le T_0 w$, then $w \ge 1 / ( 1 + T_0 )$ and $c / w \in \boldsymbol{\Delta}$, so
  $Q(c, w) = w^{2d} q( c/w ) \ge ( 1 + T_0 )^{-2d} F_{\min} / 8$ by Step 1. Otherwise
  $\sum_i c_i > T_0 / ( 1 + T_0 )$, and either $w = 0$, where $Q = 2 \Lambda \sigma(c)^{2d}$, or
  $w > 0$ and $\sigma( c/w ) > 1$, where $q( c/w ) \ge \Lambda \sigma( c/w )^{2d}$ by Step 1. In
  both cases $Q(c, w) \ge \Lambda ( \sum_i c_i / T_0 )^{2d} \ge \Lambda ( 1 + T_0 )^{-2d}$.

  (b) Write $\tilde c_i$ for the free traces of the full machine, as in Step 3, and
  $b_i$ for the concentration of copies of $\mathbf{X}_i$ held in complexes, each complex
  $\mathbf{C}_\alpha^{(j)}$ contributing the number of factors $\mathbf{X}_i$ among its first $j$.
  Binding and unbinding conserve $\tilde c_i + b_i$, conversion and degradation act on the
  free part only, at total rate $\mu_i \tilde c_i$, and turnover removes the bound part at
  rate $\delta_C b_i$. Hence
  $\tfrac{d}{dt} ( \tilde c_{\mathrm{in}} + b_{\mathrm{in}} ) \le f_{\max} - {\mu_{\mathrm{in}}^-} ( \tilde c_{\mathrm{in}} + b_{\mathrm{in}} )$
  and
  $\tfrac{d}{dt} ( \tilde c_i + b_i ) \le k_i \tilde c_{i-1} - {\mu_i^-} ( \tilde c_i + b_i )
  \le k_i ( \tilde c_{i-1} + b_{i-1} ) - {\mu_i^-} ( \tilde c_i + b_i )$, and from the empty
  initial condition an induction along the chain gives $\tilde c_i + b_i \le \tilde\rho_i$.
{
The same comparison applies in expectation. Entry has bounded
intensity at fixed volume, and conversions, free degradation and complex
turnover have intensities linear in the corresponding counts.
Binding and unbinding cancel in the material balance. Integrability
follows from the moment proof of Proposition~\ref{SI-prop:volumelimit}(a).
Summing over $i$ counts a complex once per constituent, so already
bounds the total concentration of free bank molecules and complexes.

To bound the collector inputs write the synthesis flux per unit volume
as $\delta_w\tau_j$, where $\tau_j=\beta_{j0}+\sum_l\beta_{jl}s_l$.
Here the weights multiply the \emph{rescaled} complex concentrations
when appropriate. Define recursively
\[
 B_j^+=\beta_{j0}+\sum_l\beta_{jl}H_l,\qquad
 H_l=\begin{cases}
 R_* &\text{for a free bank species},\\
 R_*^{|\alpha|}+1 &\text{for a rescaled top complex of term }\alpha,\\
 B_l^+ &\text{for a lower collector}.
 \end{cases}
\]
In addition to Step 4's conditions take
$k_{\mathrm{off}}\ge8(2R_*)^{d_{\max}}(A_2\delta_C+A_3 A_0)$,
with the common constants of that step and $R_*\ge1$.
Then $(2R_*)^{|\alpha|}Z(t)\le1$ in the ladder estimate.
Each collector follows its input by a first-order filter from zero,
so induction gives $\tau_j,c_{W_j}\le B_j^+$. The normalization
$\delta_f/\chi=1$ removes any dependence of the weights on $\delta_f$.
The output equation gives $c_Y\le B_W^+$ and the waste equation gives
$c_{Y^\star}\le\chi B_W^+ B_Z^+/\delta_\star$, proving the bound by $S$.

For $n$ species Proposition~\ref{SI-prop:volumelimit}(d) yields
\[
 \left|\mathbb E[\mathbf1^\top X_\Omega(t)]-\Omega\mathbf1^\top c(t)\right|
 \le\sqrt n\, B_T .
\]
The same uniform bound holds for the difference of the suprema over
inputs and times, so $C_S(T)=\sqrt n\,B_T$ suffices.
}

{
(c) At and beyond the stated time, $\gamma e^{-\eta t}\le\varepsilon$.
Adding the deterministic approximation error gives at most $2\varepsilon$
uniformly over inputs. The fitted lag in the numerical example measures a
different quantity. The firing flux is
}
{
$\Omega\sum_k\beta_k(c(t),u(t))$. First work per unit volume.
The entry contributes at most $f_{\max}$ and the conversions and losses of $\mathbf X_i$ contribute
}
  rate $\mu_i \tilde c_i \le \mu_i \tilde\rho_i$, by (b). In a ladder step
  $\mathbf{C}_\alpha^{(j)} + \mathbf{X}_{i_{j+1}} \rightleftharpoons \mathbf{C}_\alpha^{(j+1)}$, Step 3 of the
  proof of Theorem~\ref{SI-thm:singleoutput} bounds the association by $k_{\mathrm{on}} R_*^2$,
  the dissociation by
  $k_{\mathrm{off}} ( | \alpha | - j ) R_*^2  k_{\mathrm{on}} / k_{\mathrm{off}} \le d_{\max} R_*^2 k_{\mathrm{on}}$,
  and the turnover of $\mathbf{C}_\alpha^{(j+1)}$ by
  $\delta_C  d_{\max} R_*^2  k_{\mathrm{on}} / k_{\mathrm{off}} \le d_{\max} R_*^2 k_{\mathrm{on}}$, using
{
  $\delta_C\le k_{\mathrm{off}}$. There are at most $(d_{\max}-1)|\Gamma|$
}
  steps, and $( 2 d_{\max} + 1 ) ( d_{\max} - 1 ) \le 3 d_{\max}^2$, which gives the ladder
{
term of $\Phi_0$. Part (b) bounds production and loss at each
node by $\delta_w B_j^+$ each, giving $\delta_w\Phi_1$ in total.
Since $c_Y\le B_W^+$, the production and
}
  decay of $\mathbf{Y}$ fire at rates at most $\delta_f B_W^+$ each, the enzymatic removal at rate
  $\chi c_Y c_Z = \delta_f c_Y c_Z \le \delta_f B_W^+ B_Z^+$, and the decay of $\mathbf{Y}^\star$,
{
bounded by $\delta_\star c_{Y^\star}\le\delta_f B_W^+ B_Z^+$.
This gives $\delta_f\Phi_2$ for the output stage. Multiplying the
sum by $\Omega$ gives $\Phi$.}
For the lower bound, it suffices to consider the degradation reaction of
$\mathbf Y$, which contributes $\Omega\delta_f c_Y(t)$ to the total
deterministic firing flux. By Theorem~\ref{SI-thm:singleoutput},
\[
  c_Y(t)\ge F_{\min}-\varepsilon-\gamma e^{-\eta t}
  \ge F_{\min}/2-\gamma e^{-\eta t},
\]
which is at least $F_{\min}/4$ for
$t\ge\eta^{-1}\log\max\{1,4\gamma/F_{\min}\}$.

{
Write $x=X_\Omega/\Omega$, $\xi=x-c$, $r=\mathbb E\xi$. For reaction
$k$ with two reactants indexed by $i,j$, expanding the mass-action rate gives
\[
 \mathbb E\lambda_k(X_\Omega,u)-\Omega\beta_k(c,u)
 =\kappa_k(u)\left[\Omega(c_i r_j+c_j r_i+\mathbb E[\xi_i\xi_j])
 -\mathbf1_{\{i=j\}}\mathbb E x_i\right].
\]
Proposition~\ref{SI-prop:volumelimit}(a),(d) bounds the absolute value by
a constant $D_k(T)$, uniformly in the input and $t\le T$. Indeed
$\Omega|r|\le B_T$, $\Omega\mathbb E|\xi|^2\le C_T^2$ and $c$ is bounded.
A unimolecular channel has difference $\Omega\kappa_k r_i$ and a
birth has zero difference. Expected firings equal integrated expected
intensities by compensation. Summing, integrating and comparing suprema
gives $C_R(T)=\sum_k D_k(T)$ and $C_E(T)=\sum_k e_kD_k(T)$.
These estimates compare expectations. They give no bound independent
of volume on the absolute deviation of a random firing count and
no uniform long-time estimate.
}
{
  (d) With affine numerator and unit denominator, $m+1$ traces and
at most one constant feed a single collector tree, so both counts
are $O(m)$ for $m\ge1$. For the Erlang branches, count the entry and reporter species
and $n\ell$ intermediates. Each branch needs $\ell+1$ conversions.
Entry birth and loss, reporter degradation and constitutive birth add
at most four reactions. From an empty start, integrating the kernel
against $v\le f_{\max}$ and adding the basal contribution gives the
stated concentration bound.

For several inputs each bank has $m_l+1$ species and $2m_l+2$ reactions,
and its entry proxy adds one species and two reactions. Each accumulator
has two rails, up to $p$ external feeds, one offset and one annihilation.
Two rail proxies add two species and four reactions.
To meet the synthesis limit, group the feeds separately by sign. Whenever
a sign has more than two feeds, group disjoint triples into single feeds
and carry the remaining one or two, if any, forward unchanged. Each
triple adds one summing species, three catalytic inputs and one loss.
The final negative rail has space for the offset as well.
Every grouping reduces the feed count by two, giving the stated bound
on the number of groups (zero if all weights vanish). The depth is at
most $\lceil\log_3 p\rceil$ because a round takes any count at most
$3^h+1$ to at most $3^{h-1}+1$ for integer $h\ge1$.
Each term of degree at least two needs one ladder. If $r_\alpha$ outputs use
term $\alpha$, sharing its ladder saves $(r_\alpha-1)\max\{0,|\alpha|-1\}$
species over separate copies. Each output uses at most two trees
and one output stage as in (a).
}
\end{proof}

{
\paragraph{Population bounds from the implementation.}
\label{SI-si:implementationpop}
Consider independent copies of the fixed scalar construction without
accumulators, started empty and driven by the same prescribed input.
Let $\epsilon_p$ be the desired accuracy of the population average of
$Y/\Omega$ and $\delta$ the allowed failure probability at each time.

\emph{Finite observation interval.}
For $0\le T_0\le t\le T<\infty$, $T>0$ and $\Omega\ge1$,
Theorem~\ref{SI-thm:singleoutput} with design tolerance $\varepsilon$
and Proposition~\ref{SI-prop:volumelimit}(d) bound the absolute bias by
$\beta_T=\varepsilon+\gamma e^{-\eta T_0}+B_T/\Omega$.
The variance is at most the mean squared deviation from $c_Y(t)$,
hence at most $C_T^2/\Omega$ by Proposition~\ref{SI-prop:volumelimit}(a).
For $0<\delta<1$ and $\epsilon_p>\beta_T$, the argument of Proposition~\ref{SI-prop:samples}
bounds the error of the population average by $\epsilon_p$ with probability at least $1-\delta$
at each fixed time in this interval whenever
\[
 N\ge\max\left\{1,\left\lceil
 \frac{C_T^2}{\Omega\,\delta\,(\epsilon_p-\varepsilon
 -\gamma e^{-\eta T_0}-B_T/\Omega)^2}
 \right\rceil\right\}.
\]
The constants $B_T$ and $C_T$ can grow with $T$.

\emph{All observation times after $T_0$.}
At fixed $\Omega>0$, we first derive a uniform bound on the second moment
of the reporter count. To obtain the population bound at each observation
time $t\geq T_0$, we also need a separate uniform bound on the bias.
Assume every free bank species has a direct degradation rate at least
$d_0>0$ and each complex is degraded at rate at least $d_0$.
Let $M$ count bank molecules, counting a complex of size $j$ as $j$
and excluding collectors, output and waste. Put $D$ equal to the
largest such size, or one in the absence of complexes,
$A=\Omega f_{\max}$ and $B=A/d_0$. For the time-dependent generator,
\[
 \mathcal L_t M\le A-d_0M,\qquad
 \mathcal L_t M^2\le A(2M+1)-2d_0M^2+d_0DM .
\]
Binding, release and conversion conserve $M$. A loss of weight $j$
changes $M^2$ by $-2Mj+j^2\le0$ whenever possible. Thus replacing
each loss rate by its lower bound gives an upper bound before using
$j^2\le Dj$ and summing. On finite intervals $M$ is dominated by
the accumulated entry births at rate $A$ under thinning, so localization
justifies taking expectations. Scalar comparison from zero gives
$\mathbb EM\le B$ and $\mathbb EM^2\le B^2+(D+1)B/2$ uniformly in
time and input.

For each count $X$ of weight $j$, set
$H_X=\sqrt{B^2+(D+1)B/2}/j$ so that $\|X(t)\|_2\le H_X$.
Proceed through the collector trees in order. For a node $U$ with
birth intensity $\Omega a+\sum_i b_i X_i$ and per-molecule loss rate
$r>0$, use the actual catalytic rates $b_i$, including any rescaling.
Set
\[
 R_U=(\Omega a+\sum_i b_i H_{X_i})/r,\qquad H_U=\sqrt{R_U+R_U^2}.
\]
Given the autonomous upstream paths, $U(t)$ is Poisson with parameter
$\int_0^t e^{-r(t-s)}(\Omega a+\sum_i b_i X_i(s))\,ds$ by independent
survival of births. The integral triangle inequality bounds the
$L^2$ norm of the parameter by $R_U$. The conditional second moment
therefore yields $\|U(t)\|_2\le H_U$. The same argument for the output
uses birth intensity $\delta_f W$ and loss rate at least $\delta_f$
per molecule, giving $R_Y=H_W$ and $H_Y^2=H_W+H_W^2$.

If a separate bound $|\mathbb E[Y(t)/\Omega]-F(u)(t)|\le\beta<\epsilon_p$
holds uniformly for all $t\ge T_0$ and inputs, then
$\mathrm{Var}(Y/\Omega)\le H_Y^2/\Omega^2$ gives
\[
 \mathrm{POP}_{\mathcal M_\Omega}(\epsilon_p,\delta;T_0)
 \le\max\left\{1,\left\lceil
 \frac{H_Y^2}{\Omega^2\delta(\epsilon_p-\beta)^2}
 \right\rceil\right\}.
\]
This second-moment bound alone establishes neither a bias smaller than $\epsilon_p$ nor a variance decreasing as $1/\Omega$. Both population calculations
control each observation separately.
}
\subsection{Computation beyond fading memory within the class}\label{SI-si:beyondclass}

{
The construction now combines the traces of the input with the
sequestration-based integrator of Lemma~\ref{SI-lem:accumulator}.
Binding a rail or the entry species into a complex would introduce
an extra term in the balance for the corrected difference.
We therefore read these species through catalytic proxies. The proxies
can bind to the complexes used in Theorem~\ref{SI-thm:singleoutput}
without consuming the species that store the integral.
}

\begin{suppdefinition}[Accumulator extension of the bank]
\label{SI-def:accext}
  An \textbf{accumulator extension of the bank} with weights
  $\omega_1, \ldots, \omega_J > 0$ and offsets $\rho_1, \ldots, \rho_J \ge 0$ consists of
  \begin{enumerate}
    \item[(i)] a bank \eqref{SI-eq:sochain} with pairwise distinct exit rates and an
      activation function $f$,
    \item[(ii)] for each $j$, {a pair of rails} $\mathbf{Z}_j^{\pm}$ and a proxy pair
      $\mathbf{P}_j^{\pm}$, with the reactions
      \[
        \begin{gathered}
        \mathbf{X}_{\mathrm{in}} \xrightarrow{  \omega_j \mu_{\mathrm{in}}  } \mathbf{X}_{\mathrm{in}} + \mathbf{Z}_j^{+} , \qquad
        \emptyset \xrightarrow{  \rho_j  } \mathbf{Z}_j^{-} , \qquad
        \mathbf{Z}_j^{+} + \mathbf{Z}_j^{-} \xrightarrow{  \kappa_j  } \emptyset ,
        \\
        \mathbf{Z}_j^{\pm} \xrightarrow{  \delta_p  } \mathbf{Z}_j^{\pm} + \mathbf{P}_j^{\pm} , \qquad
        \mathbf{P}_j^{\pm} \xrightarrow{  \delta_p  } \emptyset ,
        \end{gathered}
      \]
      the annihilation propensity being $\kappa_j Z_j^{+} Z_j^{-} / \Omega$ in the
      stochastic semantics,
    \item[(iii)] one proxy $\mathbf{P}_{\mathrm{in}}$ for the entry species, with the reactions
      \[
        \mathbf{X}_{\mathrm{in}} \xrightarrow{  \delta_p  } \mathbf{X}_{\mathrm{in}} + \mathbf{P}_{\mathrm{in}} , \qquad
        \mathbf{P}_{\mathrm{in}} \xrightarrow{  \delta_p  } \emptyset .
      \]
  \end{enumerate}
{
Take $\kappa_j,\delta_p>0$ and omit births with zero rate.
We index the pairs for use with several inputs below. For a single drive,
any nonempty common balanced class forces all the integrals to be proportional
by Definition~\ref{SI-def:accumulator} and the argument following it.
}
\end{suppdefinition}

\begin{suppproposition}[Single-species readout beyond fading memory]
\label{SI-prop:accumulator}
{
Fix the isolated bank of Definition~\ref{SI-def:accext}(i), driven by $v=f(u)$.
Let $c=(c_{\mathrm{in}},c_1,\ldots,c_m)$ be its traces from zero before
attaching the readout. Its box is $\mathfrak B=\prod_{i=0}^m[0,H_i]$,
where $H_0=f_{\max}/\mu_{\mathrm{in}}$ and $H_i=k_i H_{i-1}/\mu_i$.
Take one integral $I$ on a nonempty $\mathcal K_B$ as in
Definition~\ref{SI-def:accumulator}, using the same $f$. Suppose
\[
 F(u)(t)=g(c(t),I(u)(t)),\qquad
 g:\mathfrak B\times[-B,B]\longrightarrow[g_{\min},g_{\max}]
\]
is specified by a continuous $g$ with $g_{\min}>0$.
For $0<\varepsilon<g_{\min}/2$ there is an extension with one pair,
started empty in both descriptions. The construction of
Theorem~\ref{SI-thm:singleoutput} reads the non-entry traces and three
proxies. It has the following properties.
}
  \begin{enumerate}
    \item[(a)] every reaction belongs to the admissible grammar, and the machine has one
      entry point and one expression reaction for the output species,
    \item[(b)] it computes $F$ on $\mathcal{K}_B$ in the deterministic semantics with
      accuracy $\varepsilon$ and exponentially vanishing transient
      (Definition~\ref{SI-def:transient}),
{
\item[(c)] for all $u\in\mathcal K$ and $\Omega>0$ the corrected count
$A=Z^+-Z^-+\omega X_{\mathrm{in}}$ has mean $\Omega I(u)(t)$ for all $t\ge0$,
\item[(d)] on $\mathcal K_B$ the bounds of
Proposition~\ref{SI-prop:volumelimit}(a), (b) and (d) hold on every fixed
$[0,T]$ for $\Omega\ge1$, with constants for this extension,
\item[(e)] for all $u\in\mathcal K$ and $\Omega>0$ the variance formula in
Lemma~\ref{SI-lem:accumulator}(c) holds, so $\mathrm{Var}(A(t)/\Omega)\ge\rho t/\Omega$.
On $\mathcal K_B$ it is $2(1+\omega)\rho t/\Omega+O(1/\Omega)$ uniformly in $t$.
}
  \end{enumerate}
\end{suppproposition}

\begin{proof}
{
\emph{Step R. Bounds on the rails.}
The entry and rails evolve independently of the readout. Fix the annihilation rate $\kappa_{\mathrm{ann}}=\kappa_1>0$
independently of the ladder ratio $k_{\mathrm{on}}/k_{\mathrm{off}}$.
Lemma~\ref{SI-lem:accumulator}(a) gives
$d=c_{Z^+}-c_{Z^-}=I-\omega c_{\mathrm{in}}$, hence $|d|\le B+\omega H_0$.
Write $\Phi=\max(\omega f_{\max},\rho)$ and $m_*=\min(c_{Z^+},c_{Z^-})$.
Each rail gains at most $\Phi$ and loses at least $\kappa_{\mathrm{ann}}m_*^2$
per unit time. Even at a tie, the upper right derivative of $m_*$ is at most
$\Phi-\kappa_{\mathrm{ann}}m_*^2$. Comparison from zero yields
\[
 m_*\le\sqrt{\Phi/\kappa_{\mathrm{ann}}},\qquad
 c_{Z^\pm}\le R=B+\omega H_0+\sqrt{\Phi/\kappa_{\mathrm{ann}}},\qquad
 |\dot c_{Z^\pm}|\le L=\Phi+\sqrt{\Phi\kappa_{\mathrm{ann}}}\,R .
\]
The last bound uses $c_{Z^+}c_{Z^-}\le m_* R$.

If a ladder instead withdrew free entry molecules at net flux $\phi$,
then $d+\omega c_{\mathrm{in}}=I-\omega\int_0^t\phi(s)\,ds$.
If $b$ counts bound entry copies in concentration units and bound complexes
turn over at rate $\delta_C$, then $\int_0^t\phi=b(t)+\delta_C\int_0^t b(s)\,ds$.
Even a small persistent loss can accumulate. Catalytic reads avoid this term.

\emph{Step P. Tracking before binding.}
For a source $s$ (entry or either rail) its unloaded proxy $p$ satisfies
$\dot p=\delta_p(s-p)$, $p(0)=s(0)=0$. It stays in the source box and
\[
 p(t)-s(t)=-\int_0^t e^{-\delta_p(t-r)}\dot s(r)\,dr,\qquad
 |p(t)-s(t)|\le L_P/\delta_p,\quad L_P=\max(L,f_{\max}+\mu_{\mathrm{in}}H_0).
\]
This estimate compares isolated traces. Binding can subsequently perturb the proxies.

\emph{Step C. Compiling the readout.}
Denote the isolated proxy concentrations by $p_0,p_+,p_-$ and set
\[
 x=(c_1,\ldots,c_m,p_0,p_+,p_-)\in
 \mathfrak B'=\prod_{i=1}^m[0,H_i]\times[0,H_0]\times[0,R]^2 .
\]
Let $\Pi$ clip to $[-B,B]$. Define on this box
\[
 G(x)=g\big((p_0,c_1,\ldots,c_m),\Pi(p_+-p_-+\omega p_0)\big).
\]
Since clipping cannot increase the error relative to $I$, the uniform error
of $G(x)$ relative to $F$ is at most
$\varpi((2+\omega)L_P/\delta_p)$ for the maximum-norm modulus of continuity
$\varpi$ of $g$. Fix $\delta_p$ large enough to make this at most $\varepsilon/8$.

Here are the adaptations to the proof of Theorem~\ref{SI-thm:singleoutput}.
Approximate $G$ on $\mathfrak B'$ by a polynomial within $\varepsilon/8$
by Stone--Weierstrass. Use this box for both trace sets in Steps 1 and 2,
$g_{\min},g_{\max}$ as range bounds, and $T_0$ the maximum of one and twice
the sum of the upper endpoints. This gives $q=a/b$ with
$|q-G|\le3\varepsilon/8$ on $\mathfrak B'$.

For Step 3 include the protected entry in $x_e=(c_{\mathrm{in}},x)$.
Before binding, $\dot x_e=M_e x_e+w$, where the diagonal blocks are the
stable chain and $-\delta_p$ times the identity. The only coupling between
blocks is production of $p_0$ by the entry. Thus $M_e$ is Metzler and Hurwitz.
The nonzero forcing terms $v,\delta_p c_{Z^+},\delta_p c_{Z^-}$ are bounded by
$f_{\max},\delta_p R,\delta_p R$, respectively. This same forcing acts
after binding because the entry and rails remain protected. With $\bar w$
the resulting vector bound, the weighted mass estimate uses
$\pi^\top\bar w$ in place of $\pi_{\mathrm{in}}f_{\max}$ and the bound-copy
vector has zero entry component. The same cancellation and stable linear
estimate therefore give
$\|\tilde x-x\|_\infty\le C_2 k_{\mathrm{on}}/k_{\mathrm{off}}$
for the free coordinates $\tilde x$. Use $m+3$ coordinates in the
simplex inclusion test. Step 4 uses these estimates and bounded forcing
to bound derivatives, and Step 5 uses the resulting ladder estimates.
In Step 6 compare $q(\tilde x)$ with $q(x)$ on the simplex and $q(x)$ with
$G(x)$ on $\mathfrak B'$. No extension of $G$ outside the box is required.
In the present case, the function $G$ is evaluated along the isolated
traces and proxy concentrations starting from zero. Hence, the comparison
with the traces over the entire past in Step 6 of the proof of
Theorem~\ref{SI-thm:singleoutput} is unnecessary. In particular, the proxy rate
$\delta_p$ need not differ from the exit rates of the conversion chain.
Choosing the remaining rates in that order gives
\[
 |c_Y(t)-G(x(t))|\le7\varepsilon/8+\gamma e^{-\eta t}.
\]
Adding the proxy error proves (b). Each new rail or proxy has at most one
synthesis reaction. These catalytic reads and the constitutive source add no
input channel, and the output retains one synthesis reaction, proving (a).

\emph{Stochastic bounds.}
The added reactions have order at most two. Each count increase is a unit
birth at a constant rate proportional to volume or at a rate linear in a
count. Annihilation only decreases the total. Thus the finite-horizon
domination and stopped error estimates in Proposition~\ref{SI-prop:volumelimit}
still apply. The drift is at most quadratic, so the same second-moment
estimate controls the covariance terms in the mean equation, giving the
bias bound as well. This proves (d) using (b) for the target error.
The protected marginal has precisely the dynamics of
Lemma~\ref{SI-lem:accumulator}, which proves (c) and (e). The lower bound
retains just the negative births in the sum of expected squared jumps.
}
\end{proof}

{
\begin{suppcorollary}[Fading memory after bounded integration]\label{SI-cor:afterint}
With $f,I,\mathcal K_B$ as in Proposition~\ref{SI-prop:accumulator}, set $I=0$ before
time zero. Take the closure of the pasts
$s\mapsto(u(t-s),I(u)(t-s))$, $s\ge0$, for $u\in\mathcal K_B$ and $t\ge0$,
under uniform convergence on compact intervals.
For any continuous functional on this closure taking values in
$[g_{\min},g_{\max}]$, $g_{\min}>0$, the conclusions of
Proposition~\ref{SI-prop:accumulator} hold with a suitably chosen bank
when the target at $t$ is this functional of the joint past.
\end{suppcorollary}
\begin{proof}
The closure is compact by common bounds and equicontinuity on every
finite interval, using $|\dot I|\le\omega f_{\max}+\rho$ after zero
and $I(0)=0$. Write $\mathcal H_n h=\int_0^\infty e^{-ns}h(t-s)\,ds$ and
$\mathcal H_n^0 h$ for the integral stopped at $s=t$. For positive integers $n$,
the traces $\mathcal H_n v,\mathcal H_n I$ are continuous on this closure by uniform tail
bounds. They separate pasts by the argument of Lemma~\ref{SI-lem:fmapprox}
applied to each component (substitute $z=e^{-s}$ and use polynomial
density), since $f$ is injective. A polynomial in finitely many of these
traces thus approximates the target within $\varepsilon/2$.

Choose the corresponding distinct exit rates in Lemma~\ref{SI-lem:relaybank},
adding rates if needed to have at least two. The same linear change of
basis on the truncated convolutions recovers $\mathcal H_n^0v$ from $c(t)$.
Integration by parts gives
\[
 n\mathcal H_n I=I(t)-\omega \mathcal H_n^0v+\rho(1-e^{-nt})/n .
\]
Replace $\mathcal H_n v$ by $\mathcal H_n^0v$ and $\mathcal H_n I$ by
$(I(t)-\omega \mathcal H_n^0v+\rho/n)/n$. The errors are bounded by
$f_{\max}e^{-nt}/n$ and $\rho e^{-nt}/n^2$, respectively.
The polynomial is Lipschitz on a common box containing both feature
vectors. Clipping its substituted value to $[g_{\min},g_{\max}]$ gives
a continuous $g$ on the entire trace and integral box, with error at most
$\varepsilon/2+C e^{-t}$ on the specified inputs. Apply
Proposition~\ref{SI-prop:accumulator} at tolerance $\varepsilon/2$ and combine
the transients, using the triangle inequality also for the stochastic output.
\end{proof}
Let $F(u)(t)=H(u,I(u))(t)$ with $H$ valued in $[F_{\min},F_{\max}]$, $F_{\min}>0$,
and having fading memory on the pairs and their shifts. Causality and time
invariance define a functional of the joint past. The maximum-norm window condition
after Definition~\ref{SI-def:fadingmemory} also covers bounded signed components.
Pasts converging uniformly on compact intervals give Cauchy values with a unique
limit by interleaving. Passing to limits with half the input tolerance gives
continuity on the closure. Resetting $I$ can break time invariance of $F$.

\emph{Composition within $H$.} Let one fading-memory operator feed another that
accepts its outputs. Fix an output tolerance for the second operator. Suppose it suffices that its
inputs differ by at most $\delta$ throughout the last $T_2$ units of time.
For the first operator, choose a window of length $T_1$ and an input tolerance
corresponding to the output tolerance $\delta$. Imposing this input tolerance
over the last $T_1+T_2$ units of time ensures that the two outputs of the first
operator differ by at most $\delta$ throughout the last $T_2$ units of time.
For finite sums on a common domain, split the tolerance equally and take the
longest window and smallest tolerance. Both preserve causality and time invariance.
Driving separate machines with $u$ can duplicate the input reaction.

\emph{Nonlinear processing before integration.}
Let $w=\omega f(u)-\rho$ from time zero onward and $w=0$ earlier.
For $a,\lambda>0$ put
\[
 x(t)=\int_0^\infty e^{-as}w(t-s)\,ds,\qquad
 G(w)(t)=w(t)+2\lambda x(t)(w(t)-a x(t)).
\]
This causal, time-invariant map of $w$ has fading memory on measurable
signals with $|w|\le M$. If two such signals differ by at most $\delta$
over the last $T$ time units, their current $x$ values differ by at most
$(\delta+2M e^{-aT})/a$ by splitting the integral at $T$.
The polynomial defining $G$ is Lipschitz on
$|w|\le M$, $|x|\le M/a$. For the specified input, $x(0)=0$ and
$\dot x=w-a x$ for $t>0$. Thus $G(w)=\dot I+\lambda (x^2)'$.
Integrating this identity and integrating by parts in the formula for $x$ give
\[
 \int_0^t G(w)(r)\,dr=I(u)(t)+\lambda x(t)^2,\qquad
 x(t)=I(u)(t)-a\int_0^\infty e^{-as}I(u)(t-s)\,ds .
\]
On the joint pasts and their closure, the second expression
gives $|x|\le 2B$ and is continuous since the weighted tail beyond $T$
is bounded by $B e^{-aT}$. Adding a
baseline $b>B$ to the integrated response gives a target in
$[b-B,b+B+4\lambda B^2]$ covered by Corollary~\ref{SI-cor:afterint}.
The construction approximates the final target directly.

\emph{Remark on pulse area and initialization.}
Starting from rest, the nonlinear filter $G$ above preserves the total
signed area of any finite pulse. Indeed, if $w$ vanishes after $t$,
then $x(t+s)=x(t)e^{-as}$ for $s\ge0$. The remaining response has area
$-\lambda x(t)^2$, which cancels the extra term in the integral up to $t$.
More generally, suppose a causal filter started at rest admits truncations
of $w$ and multiplies the signed area of every finite pulse by $k$.
Setting $w$ to zero strictly after $t$ preserves the response through $t$.
Its integral up to $t$ equals $kI(u)(t)$ minus the remaining response area.
If this area is continuous on the joint pasts and their closure,
Corollary~\ref{SI-cor:afterint} applies after adding a sufficiently large baseline.

Now start integration at zero but let $G$ retain its earlier state.
Take $w=u$ on $\mathbb R$ with $f(u)=u$, $\omega=1$ and $\rho=0$.
Compare the zero input with a nonzero, nonnegative pulse in $\mathcal K$
ending before zero, so $x(0)=q>0$ for the pulse. Both inputs vanish
from time zero onward, yet their integrated responses are $0$ and
$\lambda q^2(e^{-2at}-1)$. Adding the same baseline $b>\lambda q^2$
makes both targets positive. A machine started empty sees identical inputs.
Its deterministic or mean output has error at least
$\lambda q^2(1-e^{-2at})/2$ on one of the inputs at each time $t$.

For a general upstream response, an error $e$ in the integrand gives
an error $\int_0^t e(s)\,ds$ in the integral. A pointwise bound $|e|\le\xi$
gives at most $\xi T$ on $[0,T]$, attained at $T$ for $e\equiv\xi$.
Uniform accuracy for all time therefore requires control of the
accumulated error.

\begin{suppproposition}[Fluctuations in the total rail count]\label{SI-prop:railsum}
In Lemma~\ref{SI-lem:accumulator}, fix $\Omega>0$ and a deterministic balanced
input. For $S=Z^++Z^-$ and $\rho>0$,
\[
 \lim_{t\to\infty}\frac{\mathrm{Var}(S(t))}{t}
 =2\Omega(1+\omega)\rho(1-2/\pi).
\]
If $\rho=0$, the second moment of $S$ stays bounded.
\end{suppproposition}
\begin{proof}
Write $D=Z^+-Z^-$ and let $q=2\Omega(1+\omega)\rho$.
Give each entry molecule an independent lifetime $L$ of exponential rate
$\mu$ and a Poisson clock of rate $\omega\mu$ for positive births during
that lifetime. Its lifetime birth count $G$ has conditional mean and variance
$\omega\mu L$, hence $\mathbb E G=\omega$ and
$\mathbb E G^2=\omega+2\omega^2$.
Let $U$ sum the full lifetime counts for arrivals through $t$, less the
negative births through $t$. The two terms are independent, with Poisson
numbers of summands of means $\Omega\int_0^t v$ and $\Omega\rho t$.
If $\rho=0$, the total arrival intensity is finite by balance and $S$
is bounded by the corresponding lifetime sum in $L^2$.

For $\rho>0$, $\omega\int_0^t v=\rho t+O(1)$, so
$U/\sqrt t$ converges in law to $N\sim\mathcal N(0,q)$.
Indeed, in the log characteristic function
\[
 \Omega\left(\int_0^t v\right)(\mathbb E e^{ihG/\sqrt t}-1)
 +\Omega\rho t(e^{-ih/\sqrt t}-1)
\]
the linear terms sum to $ih\Omega I(t)/\sqrt t$ and the quadratic terms
tend to $-qh^2/2$, with remainder $o(1)$ by the finite second moment.
Given the observed history, $U-D$ consists of the future births of the
$X(t)$ surviving entries. These residual counts are independent copies of
$G$ by memorylessness. The entry count is Poisson by independent survival
of arrivals, with bounded mean $\Omega c_{\mathrm{in}}(t)$. Thus
$U-D$ is bounded in $L^2$, as is $A-D=\omega X$.

It remains to control $M=\min(Z^+,Z^-)$. The total birth rate is
$r=\omega\mu X+\Omega\rho$. Annihilation decreases $M$ by one at rate
at least $\kappa M^2/\Omega$ when $M\ge1$. Consequently
\[
 \mathcal L M^2\le(2M+1)r-\kappa M^2/\Omega
 \le-\kappa M^2/(2\Omega)+2\Omega r^2/\kappa+r .
\]
Finite-horizon moment domination in Lemma~\ref{SI-lem:accumulator} justifies
taking expectations. Since $\sup_t\mathbb E r^2<\infty$, scalar comparison
gives $\sup_t\mathbb E M^2<\infty$. Now $S=|D|+2M$ and
$|S-|A||\le2M+\omega X$. Since $U-D$ and $A-D$ are bounded in $L^2$, we have
\[
  \frac{A-U}{\sqrt t}\longrightarrow0\quad\text{in }L^2.
\]
Similarly, the preceding bounds on $M$ and $X$ imply that
\[
  \frac{S-|A|}{\sqrt t}\longrightarrow0\quad\text{in }L^2.
\]
Since $U/\sqrt t$ converges in distribution to $N$, Slutsky's theorem and
the continuity of the absolute value give
\[
  \frac{S}{\sqrt t}\xrightarrow{\mathcal D}|N|.
\]
Moreover, by the reverse triangle inequality,
\[
  \left|\frac{\|S\|_{L^2}}{\sqrt t}-\frac{\|A\|_{L^2}}{\sqrt t}\right|
  \leq\frac{\|S-|A|\|_{L^2}}{\sqrt t}\longrightarrow0.
\]
Since the input is balanced, $\mathbb E[A(t)]=\Omega I(u)(t)$ remains bounded.
Lemma~\ref{SI-lem:accumulator}(c) therefore yields
\[
  \lim_{t\to\infty}\frac{\mathbb E[S(t)^2]}{t}
  =\lim_{t\to\infty}\frac{\mathbb E[A(t)^2]}{t}=q.
\]
Bounded second moments for $t\ge1$ imply uniform integrability of the
first moments, so $\mathbb E S/\sqrt t\to\sqrt{2q/\pi}$.
Subtracting the squared mean gives the limit.
\end{proof}
This result uses the protected entry dynamics at fixed volume.
It gives no long-time noise guarantee for an output species or a feedback
interconnection. Section~\ref{SI-si:num:beyond} checks the deterministic balance and compares the
sample mean and variance of the corrected difference $A/\Omega$ with the
predictions of Lemma~\ref{SI-lem:accumulator}.
}

\subsection{Several inputs and several outputs within the class}\label{SI-si:mimoclass}

{
Each input drives one entry reaction. In the universal construction the
outputs can share complexes that bind molecules from different banks.
Each reporter has one synthesis reaction. A signed integral can also
combine signals from several banks. When too many feeds would enter
one rail, intermediate species group them. Molecules still in these
intermediates contribute to the integral. We account for them below.
The monomolecular class treated at the end of this section also allows
reporters formed solely by conversion.
}

\begin{suppdefinition}[Several-input accumulator extension]
\label{SI-def:mimoext}
  A \textbf{several-input accumulator extension} with a signed weight matrix
  $( \omega_{jl} )$ and offsets $\rho_j \ge 0$ consists of
  \begin{enumerate}
    \item[(i)] $p$ banks of the form \eqref{SI-eq:sochain}, the $l$th driven by its own entry
      reaction $\emptyset \to \mathbf{X}_{l,\mathrm{in}}$ at rate $\Omega f_l ( u^l(t) )$ and
{
having pairwise distinct exit rates within each bank, with entry exit rate
$\mu_{l,\mathrm{in}}$ in bank $l$,
}
    \item[(ii)] for each $j$, {a sequestration-based integrator with
positive weights feeding $\mathbf{Z}_j^{+}$ and negative weights feeding
$\mathbf{Z}_j^{-}$}, with the reactions
      \[
        \mathbf{X}_{l,\mathrm{in}} \xrightarrow{  | \omega_{jl} | \mu_{l,\mathrm{in}}  } \mathbf{X}_{l,\mathrm{in}} + \mathbf{Z}_j^{\pm} , \qquad
        \emptyset \xrightarrow{  \rho_j  } \mathbf{Z}_j^{-} , \qquad
        \mathbf{Z}_j^{+} + \mathbf{Z}_j^{-} \xrightarrow{  \kappa_j  } \emptyset ,
      \]
{
      the sign of $\omega_{jl}$ selecting the rail. Use $\kappa_j>0$ and
      omit zero weights and zero-rate births,
}
\item[(iii)] one proxy per rail and one per entry, all at rate $\delta_p>0$,
as in Definition~\ref{SI-def:accext}(ii)--(iii),
\item[(iv)] where needed, separate trees for each row and sign.
Each nonzero weight contributes exactly once, directly to its rail or
through a tree replacing that direct feed. Each summing species
$\mathbf S$ receives at most three catalytic feeds, has weight
$\omega_S>0$ and feeds exactly one parent or its rail catalytically.
All summing species decay at the same rate $\delta_S>0$.
The per-molecule production rates are
\[
\begin{array}{ll}
 \mathbf X_{l,\mathrm{in}}\text{ feeding }\mathbf S
   & |\omega_{jl}|\mu_{l,\mathrm{in}}/\omega_S,\\
 \mathbf S'\text{ feeding }\mathbf S &\delta_S\omega_{S'}/\omega_S,\\
 \mathbf S\text{ feeding its rail}&\delta_S\omega_S .
\end{array}
\]
Each rail receives at most three synthesis reactions including any offset.
No complex binds an entry, a summing species or a rail.
  \end{enumerate}
\end{suppdefinition}

\begin{suppproposition}[Several inputs and several outputs within the class]
\label{SI-prop:mimogrammar}
{
Fix $p$ isolated banks as in Definition~\ref{SI-def:mimoext}(i), started
empty. Write $c_{l,\mathrm{in}},c_{l,i}$ for their traces before binding
and $\rho_{l,\mathrm{in}},\rho_{l,i}$ for the corresponding box bounds
following \eqref{SI-eq:sochain}, $1\le i\le m_l$ in bank $l$.
Use the same admissible activations $f_l$ in
Definition~\ref{SI-def:mimoacc}, with weights $W$, offsets $\rho$ and
a nonempty balanced family $\mathcal K_B$. Assume that
}
  \begin{enumerate}
    \item[(i)] $F = ( F_1, \ldots, F_q )$ is given by
      \[
        F_k(u)(t)  =  g_k \bigl( ( c_{l,i}(t) )_{l \le p,  i \ge 1},
          ( c_{l,\mathrm{in}}(t) )_{l \le p}, I_1(u)(t), \ldots, I_J(u)(t) \bigr) ,
      \]
    \item[(ii)] each $g_k$ is continuous with values in $[ g_{\min}, g_{\max} ]$,
      $g_{\min} > 0$, on $\prod_{l \le p,  i \ge 1} [ 0, \rho_{l,i} ] \times
      \prod_{l \le p} [ 0, \rho_{l,\mathrm{in}} ] \times [ -B, B ]^J$,
    \item[(iii)] $0 < \varepsilon < g_{\min} / 2$.
  \end{enumerate}
{
There is a several-input extension started empty in both descriptions.
The construction of Theorem~\ref{SI-thm:singleoutput} reads the non-entry
traces and the entry and rail proxies. It uses at most two collector trees
and one output stage per reporter and satisfies the following properties.
}
  \begin{enumerate}
    \item[(a)] every reaction belongs to the admissible grammar, with exactly one entry
      reaction per input and exactly one expression reaction per output species,
\item[(b)] uniformly on $\mathcal K_B$ for $t\ge0$, the deterministic
reporter vector satisfies
$\max_k|c_{Y_k}(t)-F_k(u)(t)|\le\varepsilon+\gamma e^{-\eta t}$
for some $\gamma,\eta>0$,
    \item[(c)] {for each $j$, let $\mathcal S_j$ contain its
summing species, with sign $\sigma_S$ inherited from their rail.
The deterministic identity is}
\[
 \iota_j=c_{Z_j^+}-c_{Z_j^-}+\sum_l\omega_{jl}c_{l,\mathrm{in}}
       +\sum_{S\in\mathcal S_j}\sigma_S\omega_S c_S=I_j(u)(t).
\]
For every input in $\mathcal K^p$ the identity holds for all $t\ge0$,
and the same linear combination of counts divided by $\Omega$ has
expectation $I_j(u)(t)$ at every volume $\Omega>0$,
\item[(d)] for the fixed banks, summing and proxy rates and finite
set of ladders, the deterministic free traces differ from their
unloaded values by $O(k_{\mathrm{on}}/k_{\mathrm{off}})$ uniformly
in time on $\mathcal K_B$, including when a ladder crosses banks,
\item[(e)] one can choose trees with at most $h=\lceil\log_3 p\rceil$
summing nodes on any path. The deterministic correction omitted by
reading just the rails and entries before proxy substitution satisfies
\[
 \left|\sum_{S\in\mathcal S_j}\sigma_S\omega_S c_S\right|
 \le D_j=\frac{h}{\delta_S}\sum_l|\omega_{jl}| f_{\max}.
\]
Take $D_j=0$ for a row without summing species. The readout in (b)
allows this omission,
\item[(f)] on $\mathcal K_B$, for each fixed $T>0$ and $\Omega\ge1$,
the state, target and bias estimates of
Proposition~\ref{SI-prop:volumelimit}(a), (b) and (d) hold with
constants for this machine, using (b) of that proposition for each reporter.
  \end{enumerate}
\end{suppproposition}

{
\begin{proof}
\emph{Grouping and balance.}
Use the grouping in the proof of Proposition~\ref{SI-prop:resources}(d).
For each sign, replace disjoint triples by one node each, carrying
leftover feeds forward unchanged. Stop at two or fewer feeds, leaving room
for the offset. This gives the stated depth and synthesis limits.
Multiplying each summing equation by its signed weight shows that its
decay cancels its catalytic contribution to the next node or rail.
For example a child contributes $\sigma_S\delta_S\omega_{S'}c_{S'}$
to the weighted parent equation. The signed child equation contains
the opposite term. Direct and grouped entry feeds both
contribute $\omega_{jl}\mu_{l,\mathrm{in}}c_{l,\mathrm{in}}$, canceling
the corresponding loss from the entry correction. Annihilation preserves
the difference. Hence $\dot\iota_j=\sum_l\omega_{jl}v^l-\rho_j$,
giving (c) deterministically from zero. This holds for all inputs in
$\mathcal K^p$. The sum of the concentrations has derivative bounded
above by a constant plus a constant times that sum, since all production
and dissociation rates are at most linear. This gives global existence.

\emph{Bounds on intermediates and rails.}
Let $l\prec S$ mean that entry $l$ reaches node $S$ in row $j$.
From $\mu_{l,\mathrm{in}}c_{l,\mathrm{in}}\le f_{\max}$ and comparison
in the unloaded summing equations,
\[
 \delta_S\omega_S c_S(t)
 \le\sum_{l\prec S}|\omega_{jl}| f_{\max}.
\]
Indeed, after multiplication by $\omega_S$, each direct feed contributes
at most its term in the sum. Each child contributes
$\delta_S\omega_{S'}c_{S'}$, bounded by the terms below that child by
induction. These sets are disjoint at each parent. Summing over all
nodes counts a given entry at most $h$ times, proving (e).
The same induction bounds the production rate of each rail by
$\Phi_j=\rho_j+\sum_l|\omega_{jl}|f_{\max}$. By (c), (e) and the
minimum-rail comparison of Step R in Proposition~\ref{SI-prop:accumulator},
on $\mathcal K_B$ we have
\[
 c_{Z_j^\pm}\le R_j=B+\sum_l|\omega_{jl}|\rho_{l,\mathrm{in}}+
 D_j+\sqrt{\Phi_j/\kappa_j},\qquad
 |\dot c_{Z_j^\pm}|\le\Phi_j+\sqrt{\Phi_j\kappa_j}R_j .
\]

\emph{Proxy accuracy.}
Let $L$ be a common upper bound on the absolute values of the time
derivatives of the entry and rail concentrations, obtained from the
preceding estimates and the entry equations. By Step P of the proof of
Proposition~\ref{SI-prop:accumulator}, the absolute difference between each
unloaded proxy concentration and its source concentration is bounded by
\[
  r=\frac{L}{\delta_p}.
\] Replace entry arguments in each $g_k$
by their proxy values. Replace $I_j$ by the following expression,
clipped to $[-B,B]$,
\[
 c_{P_j^+}-c_{P_j^-}+\sum_l\omega_{jl}c_{P_{l,\mathrm{in}}}.
\]
The error in this coordinate is at most
$D_j+(2+\sum_l|\omega_{jl}|)r$. Choose a common input tolerance for
all $g_k$ in maximum norm giving output error at most $\varepsilon/8$.
First fix $\delta_S$ large enough to use at most half this tolerance
for $D_j$. Then fix $\delta_p$ for the remaining half. This defines
continuous positive readout functions on the product of the non-entry
trace boxes, the entry proxy boxes $[0,\rho_{l,\mathrm{in}}]$ and
the rail proxy boxes $[0,R_j]^2$.

\emph{Shared ladders.}
Apply Step C of Proposition~\ref{SI-prop:accumulator} to these functions
and take the union of their numerator and denominator monomials.
A mixed monomial uses one ladder with factors from the indicated banks.
Include all protected entries in the linear system. Its isolated matrix
is block triangular with stable bank and proxy blocks. Its bounded forcing
comes from the input births and catalytic rail feeds to the proxies and
is unchanged by binding. With $b$ the vector of copies held across
\emph{all} ladders and $M_e$ this matrix, the difference $e$ between
free plus bound and isolated concentrations satisfies
\[
 \dot e=M_e e-(M_e+\delta_C\mathrm{Id})b,\qquad e(0)=0 .
\]
Here $b$ has zero entry coordinates. The weighted mass and downward
ladder estimates of Step C apply to the finite union, since each binding
preserves the number of copies of every factor, irrespective of its bank.
They give $\|b\|_\infty=O(k_{\mathrm{on}}/k_{\mathrm{off}})$,
and stability gives (d). Use $\sum_l m_l+p+2J$ read coordinates for
the simplex inclusion. At fixed association rate choose the dissociation,
collector and output rates in that order, taking the largest required
threshold across the finitely many outputs at each step. Separate
collector trees and output stages preserve the synthesis limits in (a).
The remaining error for each unloaded readout function is bounded by
$7\varepsilon/8+\gamma_k e^{-\eta_k t}$ as in Step C. Taking
$\gamma=\max_k\gamma_k$ and $\eta=\min_k\eta_k$ proves (b).

\emph{Stochastic statements.}
Each reaction increasing the total count adds one molecule. The intensity of
each of the $p$ entry reactions is bounded by $\Omega f_{\max}$. The remaining
reactions increasing the total count have propensities that are constant or
linear in the molecule counts. Hence, their combined intensity, including
the entry reactions, is bounded by
\[
  \Omega C_0+C_1|X_\Omega|_1,
\]
for some constants $C_0,C_1\geq0$ independent of the input and the volume. The finite-horizon
domination of Proposition~\ref{SI-prop:volumelimit} supplies locally bounded
moments. All reactions of order two preserve every corrected linear
form $\iota_j$, and the total drift projected onto each form depends only on
the input. Apply Lemma~\ref{SI-lem:exactmean} to the span of these forms for
the mean identity in (c). The quadratic drift and the same domination
give (f) by the proof of Proposition~\ref{SI-prop:volumelimit}, using (b)
above for the target estimates.
\end{proof}

\paragraph{Several responses to the same signals.}
Use the admissible activations $f_l$, weights $W$ and offsets $\rho$ of
Proposition~\ref{SI-prop:mimogrammar} with nonempty $\mathcal K_B$.
Retain the full input histories and extend the integrals
$I=(I_1,\ldots,I_J)$ of Definition~\ref{SI-def:mimoacc} by zero before time zero.
For $q$ reporters let
\[
 F_k(u)(t)=H_k(u,I(u))(t),\qquad
 u\in\mathcal K_B,\quad t\ge0,\quad 1\le k\le q ,
\]
where each $H_k$ has fading memory on the pairs $(u,I(u))$ and their shifts,
with values in $[F_{\min},F_{\max}]$, $F_{\min}>0$.
For each $0<\varepsilon<F_{\min}/2$ one can choose the banks and construct
a single machine started empty satisfying Proposition~\ref{SI-prop:mimogrammar}(a)--(f).
The deterministic bound (b) controls the largest error across reporters
at every time. On each fixed horizon, (f) bounds the root mean square
error of each reporter for $\Omega\ge1$. The mean identity in (c) holds
for every $u\in\mathcal K^p$ and $\Omega>0$ and includes the signed
contributions of any intermediate summing species.

\begin{proof}
The input components share a Lipschitz bound, and each $I_j$ is
Lipschitz with constant $\rho_j+f_{\max}\sum_l|\omega_{jl}|$.
As in Corollary~\ref{SI-cor:afterint} and the argument following it, the joint
pasts have compact closure under uniform convergence on compact intervals
and each $H_k$ gives a continuous functional there. The construction
also applies directly to any such functionals with the stated range.
Exponential traces of the $v^l$ and $I_j$ separate joint pasts componentwise.
Approximate each functional within $\varepsilon/2$ by a
polynomial in finitely many traces. Use the union of all required rates
in every bank, adding distinct rates if needed to have at least two.
Integration by parts gives
\[
 n\mathcal H_n I_j=I_j(t)-\sum_l\omega_{jl}\mathcal H_n^0v^l+
 \rho_j(1-e^{-nt})/n .
\]
Replace $\mathcal H_n v^l$ by $\mathcal H_n^0v^l$ and omit the exponential
term on the right. The respective trace errors are at most
$f_{\max}e^{-nt}/n$ and $\rho_j e^{-nt}/n^2$.
Lemma~\ref{SI-lem:relaybank}(b) supplies the truncated input traces from the
isolated banks. The polynomials are Lipschitz on a common bounded box.
Clipping their values to $[F_{\min},F_{\max}]$ gives continuous functions
$g_k$ of the isolated traces and current integrals with error at most
$\varepsilon/2+C e^{-t}$ for a common $C$. Apply
Proposition~\ref{SI-prop:mimogrammar} once to all $g_k$ at tolerance $\varepsilon/2$.
The triangle inequality gives (b) and its $L^2$ form gives the target
estimate in (f), combining the transients as in Corollary~\ref{SI-cor:afterint}.
\end{proof}
For targets depending only on input histories, omit the integrals,
rails and rail proxies and all estimates indexed by $j$. The proof
then uses only entry proxies and the non-entry traces.
}

{
Section~\ref{SI-si:num:mimo} illustrates how binding molecules from two banks
into a complex affects the free concentrations and how the summing species
enter the balance in Proposition~\ref{SI-prop:mimogrammar}(c).
}

\begin{suppcorollary}[{The monomolecular class} with several inputs and outputs]
\label{SI-cor:mimoexact}
  Assume that
  \begin{enumerate}
    \item[(i)] the machine consists of $p$ entry reactions
{
      $\emptyset\to\mathbf X_{l,\mathrm{in}}$ at rates $\Omega f_l(u^l)$, a finite
}
{
routing network of conversions, losses and constitutive births
as in assumption (i) of Corollary~\ref{SI-cor:exactsingle}, and $q$ distinct reporters
}
{
$\mathbf Y_1,\ldots,\mathbf Y_q$ with total exit rates
$\delta_1,\ldots,\delta_q\ge0$ including any onward conversions,
}
    \item[(ii)] {every initial law in $\mathcal{X}_0$ is a product of independent
      Poisson laws, the empty start being the mean-zero case}.
  \end{enumerate}
{
Fix deterministic inputs. Use one product-Poisson initial law for all
input choices, independently of the reaction clocks. Set $v^l=f_l(u^l)$
and $c(0)=\mathbb E X(0)/\Omega$. Then
}
  \begin{enumerate}
    \item[(a)] {at each fixed time and volume the species counts are jointly independent}
      Poisson, the $Y_k$ among them, with means $\Omega c_{Y_k}(t)$, and each output
      species satisfies the mean-square identity of Corollary~\ref{SI-cor:exactsingle}(a),
    \item[(b)] {the output trace is
$c_{Y_k}(t)=g_k(t)+\sum_l\int_0^t K_{kl}(s)v^l(t-s)\,ds$.
Here $g_k(t)\ge0$ is the input-independent baseline. Each $K_{kl}$
satisfies the first inequality in \eqref{SI-eq:capacitytest} at $\delta_k$,
and both inequalities if $\delta_k>0$ and no conversion cycle contains
$\mathbf Y_k$,}
    \item[(c)] {if all $\delta_k>0$ and no nonempty directed path of
      conversions leads from a reporter to itself or another reporter,
      then for every input $l$}
      \[
        \sum_{k=1}^{q} \delta_k \int_0^\infty K_{kl}(s)  ds  \le  1 ,
      \]
\item[(d)] {at fixed positive exit rates, if each $\widehat K_{kl}$ passes the capacity
      test at $\delta_k$ and each column satisfies the bound in (c), networks with
      the path restriction in (c) approximate the matrix arbitrarily closely in
      $\sum_{kl}\|\cdot\|_{L^1}$,}
    \item[(e)] {these tests characterize the kernel closure at those
      rates under the path restriction in (c).}
  \end{enumerate}
\end{suppcorollary}

\begin{proof}
{
(a)--(b) Mark the independent initial and birth populations by
compartment at time $t$, as in Corollary~\ref{SI-cor:exactsingle}(a).

Superpose the entry streams. Each $K_{kl}$ is the probability that
a type-$l$ entrant occupies $\mathbf Y_k$ at the specified age.
Corollary~\ref{SI-cor:exactsingle}(c) applies to each entry separately.

(c) Under the path restriction each entrant visits at most one reporter
and can visit it only once. Thus $\delta_k\int K_{kl}$ is the probability
of reaching $\mathbf Y_k$ and these probabilities sum to at most one.

(d)--(e) For each input $l$ give its entry species one total exit rate
$M_l$. Apply the interval construction of \eqref{SI-eq:routeerror} to each
arrival measure $\psi_{kl}$ of the target matrix, using a separate
branch for each positive weight. A weight $w$ for reporter $k$ gives
a conversion of rate $M_l w$ into its branch. The weights for that
input sum to at most $\sum_k\delta_k\int \widehat K_{kl}\le1$. Allocate the
remainder to degradation. All routes terminate at their own reporter,
whose only exit is degradation. There are finitely many pairs, so
the error estimates can be made simultaneously as small as desired
with a common $M_l$ for each column. For an empty start, a constant
target offset $a_k\ge0$ is supplied by a constitutive reporter birth at
rate $\Omega\delta_k a_k$. Its startup error is $a_k e^{-\delta_k t}$.
For the full-history target with these offsets, the remaining error in
row $k$ is at most
\[
 \sum_l\|v^l\|_\infty\left(
 \|\widehat K_{kl}-K_{\mathcal M,kl}\|_1+\int_t^\infty K_{\mathcal M,kl}(s)\,ds\right).
\]
The tail term decays exponentially by the finite routes with positive
exit rates. Closedness follows
entry by entry from Corollary~\ref{SI-cor:exactsingle}(d) and continuity
of the column sums in this norm.
}
\end{proof}

{
\paragraph{Sequential reporters.}
Consider $\mathbf X_{\mathrm{in}}\to\mathbf Y_1\to\mathbf Y_2\to\emptyset$
with all three rates equal to one. A single entrant occupies the two
reporter states with probabilities $K_1(s)=se^{-s}$ and
$K_2(s)=s^2e^{-s}/2$, obtained by convolution with $e_1$ at each step.
Each reporter has unit exit rate and each kernel integrates to one.
Their sum in (c) is two because every entrant visits both states.
Although each molecule visits both reporters successively, it can occupy only
one of them at any given time. Under assumption (ii), the independent evolution
of the molecules therefore gives independent Poisson counts at each fixed time.
This independence need not hold for observations made at different times.
}

\begin{suppremark}[{Scope of the construction}]
\label{SI-rem:singleoutput}
{
A species concentration is nonnegative, so it cannot directly represent
negative target values. The strictly positive lower bound used in the
proof is stronger. For a nonnegative target satisfying the other hypotheses
of the relevant approximation result and a desired
absolute tolerance, add a positive constant smaller than half that
tolerance and choose an approximation error smaller than half the added
constant. The triangle inequality then gives the requested accuracy
with the same transient. A signed target bounded below by $-a$ can be
encoded by shifting it up by $a$, provided the observer subtracts the
known offset.

Each input modulates a single activating birth. The remaining reactions
use mass action. Sequestration removes both reactants from the rails.
In the enzymatic stage the catalyst survives and the substrate is converted.
This latter reaction supplies the denominator of the readout.
The volume needed to limit fluctuations about a deterministic trace depends
on the design and the observation horizon. For prescribed inputs and
matched initial means, affine rates give exact means, but
even affine catalytic synthesis can give reporter variance above the
mean (Proposition~\ref{SI-prop:volumelimit}(f)). For independent molecular
routing with product-Poisson initial counts the variance equals the mean
and, with a common initial law, increasing any input cannot decrease
the mean, by the nonnegative kernels.
}
\end{suppremark}

\begin{suppremark}[Productions with several catalysts]
\label{SI-rem:multicat}
{
Outside the grammar, suppose the bank starts empty, has no other
interactions, and $d\ge2$. Let $\mathbf W$ be produced by
$\mathbf{X}_{i_1} + \dots + \mathbf{X}_{i_d} \to \mathbf{X}_{i_1} + \dots + \mathbf{X}_{i_d}
  + \mathbf{W}$ with rate constant $\kappa$, its catalysts being species of the bank
  \eqref{SI-eq:sochain}, and removed by $\mathbf{W} \to \emptyset$ at rate $\delta_w$. With
}
  $k_i$ the number of copies of species $i$ among the catalysts and
  $(x)_k = x(x-1)\cdots(x-k+1)$, the propensity of the production is
  $\kappa \Omega^{1-d} \prod_i (X_i)_{k_i}$. Neither reaction changes the counts of the bank,
{
so Lemma~\ref{SI-lem:relaybank}(a) still applies. Independence across
bank species and the Poisson factorial moments
$\mathbb E[(X)_k]=\lambda^k$ for $X\sim\mathrm{Poi}(\lambda)$ give,
for the mean $m_W$ of $W$ started at zero,
}
  $\dot m_W = \kappa \Omega \prod_i c_i^{k_i} - \delta_w m_W$, and therefore
  $m_W(t) = \Omega c_W(t)$ at every volume and every time. The production is excluded from
  the admissible grammar, which rules out productions requiring two catalysts at once.
\end{suppremark}

\section{Numerical verification}\label{SI-si:numerics}

{
We report numerical illustrations of selected results. The examples below
specify the simulated designs and any departures from the proof construction.
}

\subsection{Method}

{
A reported maximum is the largest value on the stated grid.
For averages over time we give the window and weighting. When reporting
a standard error for a grid average, we first average within each path
and then divide the sample standard deviation across independent paths
by the square root of their number. Times on one path are correlated.
The same calculation at a single time uses one observation per path.
We identify standard errors obtained from an exact variance separately.
A sample mean can differ from a target through sampling error, numerical
error, finite-volume bias and deterministic tracking error.

In Figure~1 we used the analytic solution for the deterministic traces.
For each stochastic path we restarted Gillespie sampling at the input
switch at $t=12$ with the current count (\texttt{newfig1.py}).
For Figure~2B we started empty with $\Omega=30$ and $u(t)=1+0.8\sin(0.9t)$.
The propensities of $\emptyset\to\mathbf X$, $\mathbf X\to\mathbf Y$,
$\mathbf X\to\emptyset$ and $\mathbf Y\to\emptyset$ were $\Omega u(t)$,
$2X$, $X$ and $Y$, respectively.
In Figure~2B we used forward Euler with step $0.0005$, evaluating
the input at the midpoint of each step (\texttt{p1\_fig1.py}).

For continuously varying birth rates we use thinning.
Between events, replace each modulated birth rate by an upper bound
and leave the other rates unchanged. Draw a candidate waiting time
from the exponential law with this total rate and select a channel
in proportion to its contribution. Accept a candidate birth with
probability equal to its actual rate at the proposed time divided by
its bound. On rejection advance time with the state unchanged.
The complete simulation and figure sequence is in \texttt{reproduce.py}.
}

\subsection{Linear systems with dual rails}\label{SI-si:num:lti}

{
We started the four rails of Proposition~\ref{SI-prop:lti} empty at
$\Omega=1$, with annihilation coefficient $0.05$ for each pair.
The signed coordinates have drift $Ax+b$ with
\[
 A=\begin{pmatrix}-0.3&1\\-1&-0.3\end{pmatrix},\qquad b=(2,0)^\top .
\]
The Metzler majorant $P+N$ has largest eigenvalue $0.7$. At $t=6$, the two sample
means of the differences across $4000$ independent Gillespie runs were
$0.406$ and $-1.668$ (standard errors $0.092$ and $0.093$).
The linear prediction $A^{-1}(e^{6A}-\mathrm{Id})b$ gives $0.378$ and
$-1.569$. The four sample mean rail counts at this time ranged from
$10.16$ to $11.83$ (\texttt{rm\_figures.py}).
}

\subsection{Memory and ergodicity}\label{SI-si:num:memory}

\begin{figure}[!htbp]
  \centering
  \includegraphics[width=\textwidth]{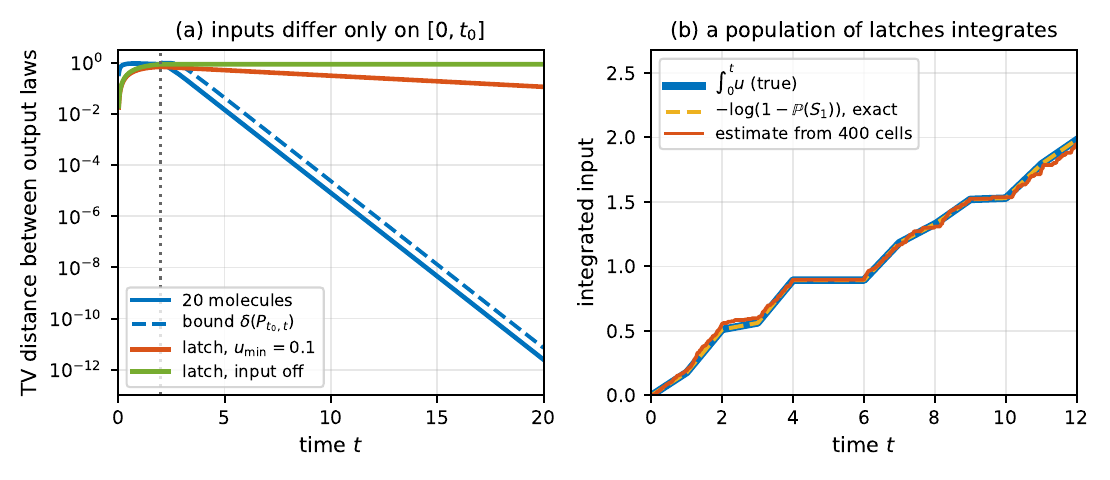}
  \caption{{Responses to a pulse and cumulative exposure. (a) Total
  variation distances for the conserved system and the two latches. The dotted
  line marks the end of the pulse. (b) The exact logarithmic transformation of
  the switching probability recovers the integral. The measured fraction from
  400 cells gives a fluctuating estimate.}}
  \label{SI-fig:memory}
\end{figure}

\begin{figure}[!htbp]
  \centering
  \includegraphics[width=\textwidth]{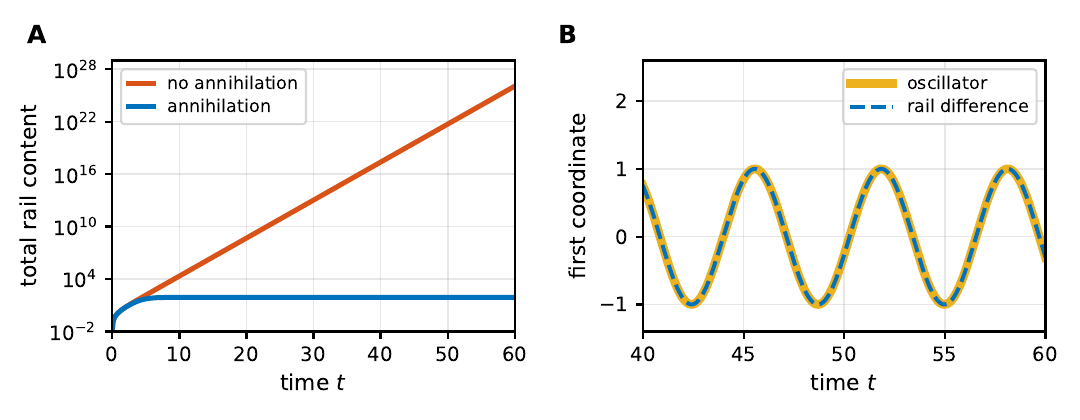}
  \caption{{Oscillations in a dual-rail realization.
  (A) Total concentration across four rails starting empty under constant unit input,
  with and without annihilation. (B) First rail difference with annihilation and
  the target $\sin t$ over the final $20$ time units.}}
  \label{SI-fig:main:boundary}
\end{figure}

{
\paragraph{Oscillator.}
For Figure~\ref{SI-fig:main:boundary}A--B we use adaptive Runge--Kutta
integration (\texttt{p1\_fig3.py}). Here the oscillator is undamped.
The deterministic realization of Proposition~\ref{SI-prop:lti} starts
empty. The constant source is $(1,0)^\top$ on
the positive rails. The matrix has rows $(0,1)$ and $(-1,0)$.
Thus the differences $D_i=x_i^+-x_i^-$ satisfy $\dot D_1=1+D_2$ and
$\dot D_2=-D_1$, giving $D=(\sin t,\cos t-1)^\top$ by substitution.
With $S_i=x_i^++x_i^-$ and annihilation coefficient $\kappa$ for each pair,
\[
 \dot S_1=1+S_2-\tfrac{\kappa}{2}(S_1^2-D_1^2),\qquad
 \dot S_2=S_1-\tfrac{\kappa}{2}(S_2^2-D_2^2).
\]
At $\kappa=0$, $S_1+S_2=e^t-1$, about $1.14\times10^{26}$ at $t=60$.
At $\kappa=0.05$, $S_i\ge0$ by nonnegative rails. At either upper face
of $[0,41.5]^2$ the outward derivative is at most
$42.5-0.025(41.5^2-4)<0$. The square is invariant, so each rail is at most
$(41.5+2)/2=21.75$. This bound is deterministic. For $\kappa=0$
the individual rails grow and their signed differences can oscillate,
consistently with Theorem~\ref{SI-thm:affine}(d). We use the analytic
difference in this case because subtracting large rail values can
lose precision.

\paragraph{Pulse and latch.}
Figure~\ref{SI-fig:memory}(a) uses the class $X+Z=20$, initially $X=0$,
with $\mathbf Z\to\mathbf X$ at rate $u$ per molecule and the reverse at
rate one. Compare $u=0.5$ throughout with $u=2$ until $t_0=2$ then $0.5$.
When $X=x$ and $0\leq u\leq2$, the total firing rate is $u(20-x)+x\leq40$.
Each reverse conversion decreases $X$ by one and has propensity $x\geq1$
while $x>0$. Thus Proposition~\ref{SI-prop:doeblin} applies with $x_*=0$,
$R=40$, $\ell=1$ and $D=20$.

Let $p(t)$ denote the probability that a given molecule is in state $\mathbf X$
at time $t$. Since the transition rates from $\mathbf Z$ to $\mathbf X$ and
from $\mathbf X$ to $\mathbf Z$ are $u(t)$ and one, respectively, we have
\[
  \dot p(t)=u(t)(1-p(t))-p(t)=u(t)-(1+u(t))p(t).
\]
The twenty molecules evolve independently. At $t_0$ the count laws are
binomial with parameters $20$ and $p=(1-e^{-3})/3$ or $2(1-e^{-6})/3$.
Half the sum of the absolute differences of the 21 masses is about
$0.8934864$. The distance for $t\ge t_0$ is therefore bounded by
$0.894\,\delta(P_{t_0,t})$ by Corollary~\ref{SI-cor:tail}.
The dashed curve shows the looser bound $\delta(P_{t_0,t})$ itself.
We compute the laws and the coefficient by matrix exponentials on
successive constant-input intervals.
At $u=0.5$ the generator sends the monomial $x^j$ to
$-1.5j x^j$ plus lower powers by expanding the two jump differences
with rates $0.5(20-x)$ and $x$. Degrees zero through twenty span the
functions on these states by interpolation, so the gap is $1.5$.
For the common input $u=0.5$ after the pulse, Proposition~\ref{SI-prop:gap} gives
\[
  \delta(P_{t_0,t})\geq e^{-1.5(t-t_0)}.
\]
This bounds the dashed curve in Figure~\ref{SI-fig:memory}(a) from below.
The distance between the two populations in the pulse experiment can be smaller.

For the irreversible latch from $\mathbf S_0$, compare a constant
baseline $b\in\{0,0.1\}$ with a unit pulse until time two followed by
$b$. For $t\ge2$ the distance is $(e^{-2b}-e^{-2})e^{-b(t-2)}$.
It remains $1-e^{-2}$ for $b=0$
and decays for $b=0.1$. For panel (b) we generated twelve successive
one-unit input levels uniformly on $[0,0.35)$ and set the levels on
$[4,6)$ to zero. We integrated this signal using the value at the left
endpoint of each grid interval (\texttt{rm\_figures.py}).
Each of 400 independent latches switches when the integral first reaches
its own unit exponential threshold. The finite-population estimate
$-\log(1-\hat p)$ uses the switched fraction $\hat p$ and is finite
throughout this realization. It would diverge if all cells switched.
}

\subsection{Single-species readouts under the admissible grammar}\label{SI-si:num:single}

\begin{figure}[!htbp]
\centering
\includegraphics[width=\textwidth]{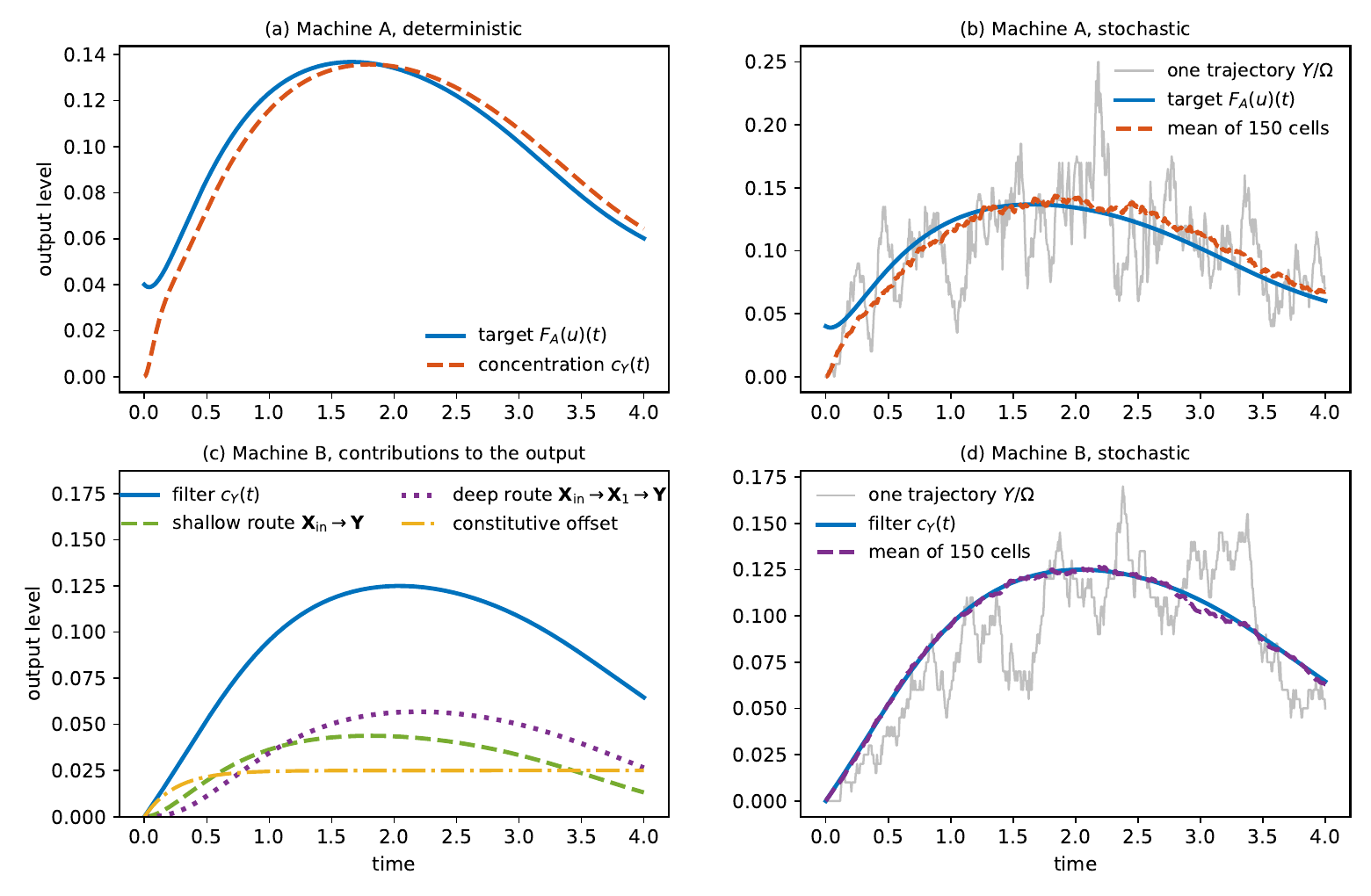}
  \caption{{Single-reporter examples at $\Omega=200$ on a common
input. (a) Machine A tracks the quotient $F_A$ using a reversible
homodimer and enzymatic conversion. (b) One cell and the mean of
$150$ cells. (c) The deterministic output of machine B is the sum
of the shallow route, the deep route and the constitutive contribution.
(d) One cell and the mean of $150$ cells for B. The largest discrepancy
between this mean and the deterministic trace on the grid in $[1,4]$
is $0.0068$. The count is Poisson at each fixed time
(Corollary~\ref{SI-cor:exactsingle}). Script \texttt{single\_output\_check.py}.}}
\label{SI-fig:singleoutput}
\end{figure}

{
Three examples use the same Hill entry $f(u)=u^2/(u^2+0.25)$.
A and C illustrate the construction with reversible binding and no complex
turnover. In A the inactive product is inert and has no sink. These variants
illustrate tracking over a finite interval. The proof uses positive turnover.
Figure~\ref{SI-fig:singleoutput} shows A and B.

Machine A (six dynamic species plus the inert product, fifteen reactions) targets
}
{
$F_A=(0.04+c_{\mathrm{in}}^2+0.6c_1)/(1+2c_{\mathrm{in}})$.
Here $c_{\mathrm{in}}$ and $c_1$ are the isolated chain traces,
with exit rates $(2,3)$ and conversion rate $k_1=1$.
A reversible homodimer of the entry species supplies the quadratic
term, with $k_{\mathrm{off}}/k_{\mathrm{on}}=15$ and
$k_{\mathrm{off}}=60$. Let $c_C$ be the homodimer concentration and
$\tilde c_1$ the free concentration of $\mathbf X_1$ in machine A.
The collector satisfies
\[
 \dot c_W=20(0.04+15c_C+0.6\tilde c_1-c_W).
\]
}
{
The enzyme synthesis rate per unit volume is $30$
times the free entry concentration after binding. Each enzyme molecule
decays at rate $15$. Machine A uses \eqref{SI-eq:sooutput} with
$\delta_f=\chi=15$ and omits the inactive-product sink.

Machine C targets $F_C=0.02+8c_{\mathrm{in}}^2c_1$ through the ladder
$\mathbf X_{\mathrm{in}}+\mathbf X_{\mathrm{in}}\rightleftharpoons\mathbf C_2$,
$\mathbf C_2+\mathbf X_1\rightleftharpoons\mathbf C_3$.
Both steps use $k_{\mathrm{on}}=12$ and $k_{\mathrm{off}}=60$.
The collector tracks $0.02+200c_{C_3}$ and the output tracks the
collector at rate $15$. At $\Omega=200$ the maximum sampled value
of the deterministic quantity $\Omega c_{C_3}$ on $[1,4]$ was $0.106$.
This quantity alone does not determine the mean trimer count.
}
{
\par Machine B is the monomolecular machine of
Corollary~\ref{SI-cor:exactsingle}, with the single
}
entry $\emptyset \to \mathbf{X}_{\mathrm{in}}$ at $\Omega f(u)$, and computes the monotone
filter $c_Y$ with
$\dot c_Y = 0.5  c_{\mathrm{in}} + 2 c_1 + 0.1 - 4 c_Y$: a shallow route
$\mathbf{X}_{\mathrm{in}} \to \mathbf{Y}$, a deep route $\mathbf{X}_{\mathrm{in}} \to \mathbf{X}_1 \to \mathbf{Y}$ and a
{
constitutive offset. The kernel is
$K_B(s)=5e^{-2s}/4-2e^{-3s}+3e^{-4s}/4$, of mass $7/48$.
Thus $\delta_Y\int K_B=7/12$, the probability of reaching $\mathbf Y$.
}

{
All three machines start empty. We sampled a sum of four sinusoids
at $801$ equally spaced times on $[0,4]$, rescaled the samples to
$[0.05,0.95]$ and interpolated linearly before applying $f$
(\texttt{single\_output\_check.py}, seed $11$).
We used fourth-order Runge--Kutta integration with step $0.0005$.
When we halved the step, the largest absolute change across the
$16$ integrated variables and $801$ sample times was
$2.25\times10^{-12}$ (\texttt{checks.py}).
Both collectors use $\delta_w=20$. On the $601$ reporting times
in $[1,4]$, the largest absolute discrepancies for A and C were
$0.00743$ and $0.02612$. The peak fractions of entry molecules in complexes
were $4.49\%$ and $12.40\%$, counting two entry molecules per complex in both
examples and including bound molecules in the total.

For each machine we simulated 150 paths at $\Omega=200$, thinning candidate
entry events at rate $\Omega\max f(u)$ using the input at each candidate time.
At each reporting time, bars denote averages over the $150$ paths.
For reporter concentration $X$ and target $G$, the table gives
arithmetic averages over the $601$ times in $[1,4]$.
\[
\begin{array}{c|ccc}
 & \overline{(X-G)^2} & (\bar X-G)^2 & \overline{(X-\bar X)^2}\\ \hline
 A&1.34\,10^{-3}&5.44\,10^{-5}&1.28\,10^{-3}\\
 B&5.46\,10^{-4}&3.84\,10^{-6}&5.42\,10^{-4}\\
 C&9.99\,10^{-3}&2.29\,10^{-4}&9.76\,10^{-3}
\end{array}
\]
The first column is the sum of the other two before rounding.
Sampling contributes to the middle column even for an exact mean.
For B the largest sample-mean discrepancy on this grid was $0.0068$,
the final count Fano factor (variance with divisor $150$, divided
by sample mean) was $1.024$ and the average of $c_Y/\Omega$
was approximately $5.38\,10^{-4}$. The empirical error divided by this
prediction was $1.015$ using unrounded values. These comparisons include
grid error and sampling uncertainty.
For the Poisson mean in Figure~5D we integrated the input contribution
using eight-point Gauss--Legendre quadrature on each sampling interval
and added the analytic basal response (\texttt{p1\_fig5.py}).
}

{
We also varied the collector, enzyme turnover and output rates together
($\delta_w=\delta_Z=\delta_f=\chi=s$, enzyme synthesis coefficient $2s$),
keeping the bank and dimer fixed. We used adaptive Runge--Kutta
integration for the isolated bank and LSODA for machine A.
We sampled every $0.0005$ on $[1.5,4]$. From $s=5$ to $320$, the maximum grid error
fell from $0.0178$ to $0.0022$. The fitted lag minimizes the grid
mean of $|c_Y(t)-F_A(t-\tau)|^2$ over $\tau=0,0.0005,\ldots,0.6$.
It fell from $0.3785$ to $0.0425$. The grid mean of the firing flux
per unit volume rose from $10.43$ to $535.23$. This finite-window
example omits complex turnover and waste loss. The all-time material
estimate above assumes positive degradation.
Figure~6C compares the grid mean of the firing flux per unit volume with
$sF_{\mathrm{grid}}/4$, where $F_{\mathrm{grid}}$ is the smallest target
value on the observation grid. This minimum depends on the signal and window.
Script \texttt{cost\_sweep\_check.py}.
}

\begin{figure}[!htbp]
  \centering
  \includegraphics[width=\textwidth]{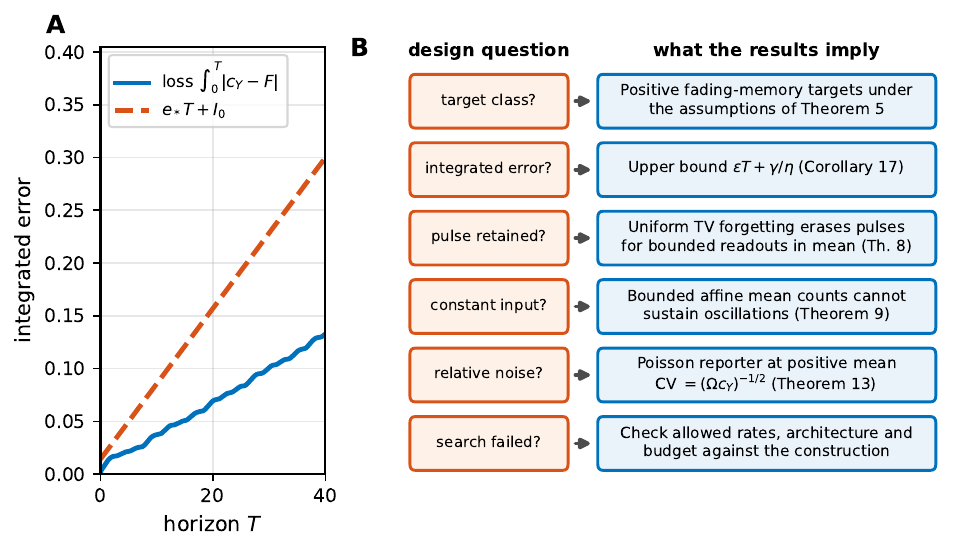}
  \caption{{Consequences for automated design. (A) Trapezoidal
estimate of the integrated absolute error for the machine of Figure~3B
on one input. The dashed line uses the largest sampled error $e_*$
from $t=1.5$ onward and the preceding cumulative error $I_0$
(Section~\ref{SI-si:num:single}). (B) Questions to check when interpreting
a search. TV denotes total variation.}}
  \label{SI-fig:main:design}
\end{figure}

{
Integrating the deterministic estimate of Theorem~\ref{SI-thm:singleoutput}
bounds the absolute loss by $\varepsilon T+\gamma/\eta$. Figure~\ref{SI-fig:main:design}A
illustrates a separate grid calculation for machine A at the original
rates. We generated a fresh signal by the same four-sinusoid recipe
(seed $5$), sampled every $0.005$ on $[0,40]$. Here we interpolate
the activated values $f(u)$ linearly and integrate with LSODA.
Write $I_0$ for the trapezoidal integral of absolute error through $1.5$ and
$e_*$ for the largest sampled error from $1.5$ onward. The trapezoidal sum
through any grid time $T$ is at most $I_0+Te_*$, since each later interval
contributes at most its length times $e_*$. Here $I_0\simeq0.0141$ and
$e_*\simeq0.0071$. At $40$ the sum is $0.1327$ versus $0.2999$ using
unrounded inputs. This comparison applies to the sampled trace
(\texttt{p1\_fig7.py}).
}

{\paragraph{Two restrictions on a reporter response.}
Figure~\ref{SI-fig:capacity} compares three candidates at $\delta_Y=1$,
using the mean reporter lifetime as the time unit.
The route $\mathbf X_{\mathrm{in}}\to\mathbf Y\to\emptyset$ with unit
rates gives $K(s)=se^{-s}$. The candidate $4se^{-2s}$ has the same area
but requires incoming flux $4(1-s)e^{-2s}$, which is negative for $s>1$.
The candidate $2se^{-s}$ requires nonnegative flux $2e^{-s}$, whose
integral is two. This exceeds the single visit available to each entrant
when there is no return path to the reporter.

\begin{figure}[!htbp]
\centering
\includegraphics[width=\textwidth]{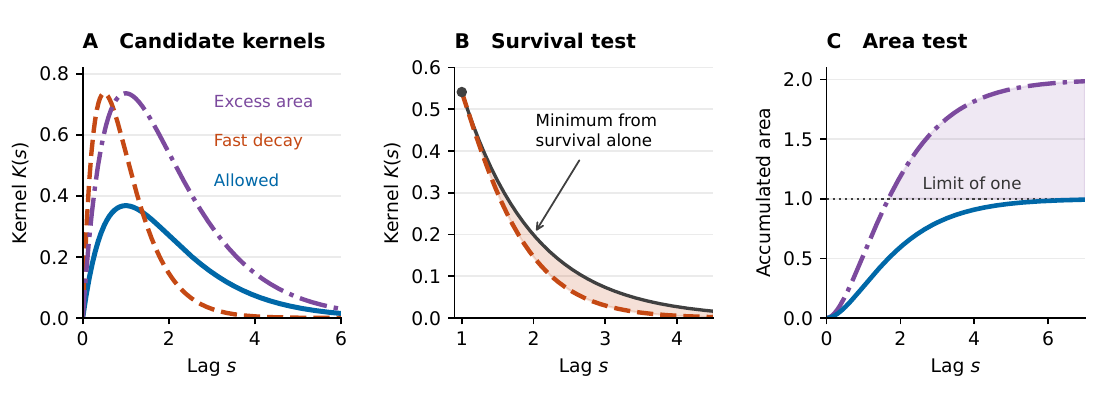}
\caption{{Capacity of a single maturation reporter.
(A) The same three kernels as Figure~5A in the main text.
(B) At lag one the orange response contains $4e^{-2}$ in the reporter
state. Survival alone requires at least $4e^{-2}e^{-(s-1)}$ thereafter
(black). The shaded gap would require additional loss.
(C) Accumulated area $\int_0^s K(r)\,dr$ for the blue and purple
responses. Only the purple curve crosses one.
Script \texttt{capacity.py}.}}
\label{SI-fig:capacity}
\end{figure}}
\clearpage
\subsection{Computation beyond fading memory}\label{SI-si:num:beyond}

{
Figure~4 uses $v(t)=0.5+0.3\sin(1.3t)+0.1\sin(0.45t+1)$,
$\mu=2$, $\omega=1$, $\rho=0.5$ and $\kappa=5$. Since $\rho=0.5$ and $\omega=1$, only the two sinusoids contribute to $I$
for this input, and their integrals remain bounded. We also considered
$v(t)=0.65+0.1\sin(1.1t)$, for which $I$ has a linear drift. On $[0,6]$ with grid spacing $0.0025$, the
maximum residual in Lemma~\ref{SI-lem:accumulator}(a) was below $10^{-14}$
for both inputs when the same solver integrated the rails and $I$.
This tests preservation of a linear identity. Using the analytic
primitives independently gave discrepancies below $10^{-13}$.
We used DOP853 with relative and absolute tolerances $10^{-11}$
and $10^{-13}$ throughout this subsection.

For the balanced input, the sample mean of $A/\Omega$ over $400$ independent
paths at $\Omega=200$ was $0.55455$ at $t=6$, compared with $I(6)=0.52685$.
The unbiased sample variance was $0.06338$ against $0.06455$ from
Lemma~\ref{SI-lem:accumulator}(c), giving a theoretical standard error
of $0.01270$ for the mean. The observed difference is $2.18$ standard
errors. The simulation thins proposed entry arrivals at rate $0.9\Omega$
with acceptance probability $v(t)/0.9$ at the proposed time.
Annihilation leaves both the entry and the difference unchanged and can
be omitted when simulating just these observables.

Figure~4D uses the jointly integrated reference and adds
$2\mathbf X\rightleftharpoons\mathbf C$ with $k_{\mathrm{off}}=60$
and complex turnover at rate $12$.
For $k_{\mathrm{off}}/k_{\mathrm{on}}=5$ the maximum absolute identity
errors on a grid of spacing $0.0025$ through times $6$ and $18$ were $0.988$ and $2.78$. For a ratio
of $20$ they were $0.384$ and $1.10$. In the absence of dimerization, the maximum absolute error remained below
$10^{-14}$. As shown in Step R of the proof of Proposition~\ref{SI-prop:accumulator},
degradation of the complexes removes bound entry molecules. The resulting
error in the integral accumulates over time.

A separate example with ten species (including inert waste) and twenty reactions tests catalytic copying
and a single reporter. Its reference
$(0.04+0.3c_{Z^+}+0.2c_1)/(1+0.8c_{Z^-})$ uses the individual rails.
This illustrates the readout architecture, since the integral alone
specifies only their corrected difference. On $[0,6]$ the smaller rail
peaked at $0.338$ against the bound $\sqrt{0.9/5}=0.424$ (rounded).
The maximum proxy errors were $0.0214$ and $0.0319$.
After the first time unit the maximum sampled reporter error was $0.0113$.
At $\Omega=200$ the average of $Y/\Omega-c_Y$ over the grid on $[1,6]$
had mean $-0.00136$ and standard error $0.00249$ across $200$ independent
paths. Scripts \texttt{accumulator\_check.py}, \texttt{p1\_fig4.py},
\texttt{grammar\_accumulator\_check.py} and \texttt{check\_s7.py}
reproduce these tests.
}

\subsection{Several inputs and several outputs}\label{SI-si:num:mimo}

{
Take $u^1(t)=0.6+0.3\sin(1.1t)$ and
$u^2(t)=0.6+0.3\sin(1.1t+0.4)$, identity activations, unit weights
of opposite sign and zero offset. The difference has zero mean per
period, so its integral $I$ stays bounded. Its sampled range on
$[0,6]$ was $[-0.0868,0.1299]$. We started empty, used entry exit rates
of $2$ and annihilation rate constant $5$, and compared the corrected
difference with the analytic integral. Both two-input scripts use
adaptive integration (DOP853) on a reporting grid of spacing $0.0025$.
In these two examples we simulated at $\Omega=200$, thinning each
modulated birth from rate $0.9\Omega$ at the proposed event time.
All reported stochastic discrepancies for these examples are signed
grid averages on $[1,6]$ followed by averages across independent paths.

In \texttt{mimo\_check.py} each input also drives a separate trace
for an external readout. The deterministic identity residual was below
$10^{-14}$. Across $600$ paths the mean discrepancy of the scaled
accumulator from $I$ was $-0.00586$ (standard error $0.00888$).

The machine in \texttt{mimo\_grammar\_check.py} has one entry per input,
two reporters, $19$ species including two inert products, and $40$
reactions. The simulation omits only the two inert products. It tracks
both entry proxies although only one feeds a reporter. One complex binds the two downstream cascade species.
The deterministic balance residual stayed below $10^{-14}$ at both
$K=k_{\mathrm{off}}/k_{\mathrm{on}}=5$ and $20$. We held
$k_{\mathrm{off}}=60$ and the complex turnover rate $\delta_C=12$
fixed and reduced
$k_{\mathrm{on}}$ from $12$ to $3$. The maximum absolute perturbation
of either free trace on the grid in $[1,6]$ fell from $0.01025$ to
$0.00286$. The proof of Proposition~\ref{SI-prop:mimogrammar}(d) reduces
the ratio $k_{\mathrm{on}}/k_{\mathrm{off}}$ by increasing
$k_{\mathrm{off}}$ at fixed $k_{\mathrm{on}}$.

The reporter references use individual rail concentrations as well as
the isolated bank traces. They illustrate the architecture, while
part (b) specifies functions of the traces and corrected integrals.
At $K=20$ the maximum sampled tracking errors on $[1,6]$ were $0.01105$
and $0.01200$. These include filtering and binding errors. For fixed free
concentrations, the steady concentration of the complex multiplied by $K$
equals $k_{\mathrm{off}}/(k_{\mathrm{off}}+\delta_C)=5/6$ times their
product at both association rates. Across $200$ paths the scaled accumulator
differed from $I$ by $-0.01485$ (standard error $0.01590$).
The two scaled outputs differed from their deterministic trajectories
by $0.00313$ and $-0.00102$ (standard errors $0.00233$ and $0.00091$).
Taking the difference of these two errors within each path gives
a mean of $0.00415$ for the first minus the second (paired standard
error $0.00177$). This comparison concerns this input, volume and
time window. It does not isolate the effect of binding.
}

{
For part (c), \texttt{fanin\_check.py} uses four inputs, two per
sign, and two optional summing species. Direct feeds would also fit.
This example tests the corrected identity over a finite interval
without assuming balanced input. The maximum grid discrepancy was
$6.44\times10^{-15}$ with the summing terms and $5.29\times10^{-2}$
without them. We used forward Euler through time $8$ with step
$0.0025$ and the average of the two endpoint inputs in each step,
using the same discretization for the reference integral.
For (c) and (e), \texttt{check\_s6f.py} uses seven positive feeds,
three negative feeds and a positive offset. Both rails require grouping.
The longest path contains two summing species. On $[0,10]$ the maximum
grid error against the analytic integral was below $10^{-13}$ with
the correction. Omitting it gave errors $0.450$, $0.113$ and $0.0281$
at common decay rates $10$, $40$ and $160$, respectively.
}

Corollary~\ref{SI-cor:mimoexact} was checked on a monomolecular machine with one entry reaction
$\emptyset \to \mathbf{X}_{\mathrm{in}}$ at rate $\Omega f(u)$, $f(u) = u^2/(u^2 + 0.25)$, routed to
two output species through $\mathbf{X}_{\mathrm{in}} \to \mathbf{Y}_1$ at rate $1.5$ and
$\mathbf{X}_{\mathrm{in}} \to \mathbf{B} \to \mathbf{Y}_2$ at rates $1.0$ and $2.0$, with
$\mathbf{X}_{\mathrm{in}} \to \emptyset$ at rate $0.1$ and exit rates $\delta_1 = 1$ and
{
$\delta_2=2$. The probabilities of reaching the reporters are $15/26$
and $10/26$, with sum $25/26$. From an empty start we linearly
interpolated samples of $u(t)=0.5+0.4\sin(1.3t)+0.1\sin(0.5t+1)$
at spacing $0.005$ on $[0,4]$ before applying $f$. For the deterministic
reference we propagated the previous state by the matrix exponential
and used eight-point Gauss--Legendre quadrature for the input contribution
on each interval. Doubling the quadrature order changed all concentrations
by less than $10^{-13}$ on this grid.

Across $1000$ paths at $\Omega=200$ simulated by thinning, the mean
signed discrepancies for the two scaled counts on the grid in $[0.5,4]$
were $-0.000124$ and $0.000417$ (standard errors $0.000756$ and
$0.000350$). At $t=4$ the Fano factors using divisor $1000$ were
$1.005$ and $0.940$. The sample correlation was $-0.0075$ at $t=4$
and had absolute value below $0.072$ at the $36$ times from $0.5$ to
$4$ in steps of $0.1$. These observations are consistent with fixed-time
independence. Script \texttt{exact\_two\_output\_check.py}.
}

\subsection{Summary}

{
\noindent The table lists observations for the specified inputs and designs.
MSE denotes mean-square error and SE the standard error of a sample mean.
\begin{center}
\small
\begin{tabular}{@{}lll@{}}
\toprule
Example & Quantity & Result \\
\midrule
Damped oscillator & mean differences at $t=6$ & $0.406$, $-1.668$ \\
Reversible switch & total variation at $t=2$ & $0.89349$ \\
Latch, input off & persistent distance & $1-e^{-2}$ \\
\midrule
A and C & maximum tracking errors & $0.00743$, $0.02612$ \\
A, B and C & largest term in sample MSE & variation across cells \\
A, rate sweep & fitted lag & $0.3785$ to $0.0425$ \\
A, long signal & integrated error to $40$ & $0.1327$ (grid estimate) \\
B & final count Fano factor & $1.024$ \\
B & empirical to predicted MSE & $1.015$ \\
\midrule
Protected integrator & analytic integral check & error below $10^{-13}$ \\
Protected integrator & sample mean at $t=6$ & $2.18$ SE above prediction \\
Protected integrator & scaled variance at $t=6$ & $0.06338$ vs.\ $0.06455$ \\
Entry binding with loss & error through $18$, ratio $5$ & $2.78$ \\
\midrule
Two inputs, external readout & mean integral error & $-0.00586$ (SE $0.00888$) \\
Two banks & corrected balance residual & below $10^{-14}$ \\
Two banks & free trace perturbation & $0.01025$ to $0.00286$ \\
Ten inputs & corrected balance residual & below $10^{-13}$ \\
Branching reporters & count correlation at $t=4$ & $-0.0075$ \\
\bottomrule
\end{tabular}
\end{center}
}

\pdfbookmark[1]{Supplemental references}{si-references}


\begin{thebibliography}{99}

\bibitem{BoydChua1985}
S.~Boyd and L.~O. Chua.
\newblock Fading memory and the problem of approximating nonlinear operators with Volterra series.
\newblock \emph{IEEE Transactions on Circuits and Systems}, 32(11):1150--1161, 1985.

\bibitem{Polya1928}
G.~P\'olya.
\newblock \"Uber positive Darstellung von Polynomen.
\newblock \emph{Vierteljahrsschrift der Naturforschenden Gesellschaft in Z\"urich},
73:141--145, 1928.

\bibitem{BriatGuptaKhammash2016}
C.~Briat, A.~Gupta, and M.~Khammash.
\newblock Antithetic integral feedback ensures robust perfect adaptation in noisy biomolecular networks.
\newblock \emph{Cell Systems}, 2(1):15--26, 2016.

\bibitem{GuptaBriatKhammash2014}
A.~Gupta, C.~Briat, and M.~Khammash.
\newblock A scalable computational framework for establishing long-term behavior of stochastic reaction networks.
\newblock \emph{PLoS Computational Biology}, 10(6):e1003669, 2014.

\bibitem{BriatKhammash2023}
C.~Briat and M.~Khammash.
\newblock Noise in biomolecular systems: modeling, analysis, and control implications.
\newblock \emph{Annual Review of Control, Robotics, and Autonomous Systems}, 6:283--311, 2023.

\bibitem{HartmanisStearns1965}
J.~Hartmanis and R.~E. Stearns.
\newblock On the computational complexity of algorithms.
\newblock \emph{Transactions of the American Mathematical Society}, 117:285--306, 1965.

\bibitem{Sipser2013}
M.~Sipser.
\newblock \emph{Introduction to the Theory of Computation}.
\newblock Cengage Learning, Boston, 3rd edition, 2013.

\bibitem{AroraBarak2009}
S.~Arora and B.~Barak.
\newblock \emph{Computational Complexity: A Modern Approach}.
\newblock Cambridge University Press, Cambridge, 2009.

\bibitem{Cook1971}
S.~A. Cook.
\newblock The complexity of theorem-proving procedures.
\newblock In \emph{Proceedings of the Third Annual ACM Symposium on Theory of Computing}, pages 151--158, 1971.

\bibitem{CormenEtAl2022}
T.~H. Cormen, C.~E. Leiserson, R.~L. Rivest, and C.~Stein.
\newblock \emph{Introduction to Algorithms}.
\newblock MIT Press, Cambridge, MA, 4th edition, 2022.

\bibitem{LynchMarinov2015}
M.~Lynch and G.~K. Marinov.
\newblock The bioenergetic costs of a gene.
\newblock \emph{Proceedings of the National Academy of Sciences of the USA}, 112(51):15690--15695, 2015.

\bibitem{GuptaHeppKhammash2016}
A.~Gupta, B.~Hepp, and M.~Khammash.
\newblock Noise induces the population-level entrainment of incoherent, uncoupled intracellular oscillators.
\newblock \emph{Cell Systems}, 3(6):521--531, 2016.

\bibitem{MiliasArgeitis2016}
A.~Milias-Argeitis, M.~Rullan, S.~K. Aoki, P.~Buchmann, and M.~Khammash.
\newblock Automated optogenetic feedback control for precise and robust regulation of gene expression and cell growth.
\newblock \emph{Nature Communications}, 7:12546, 2016.

\bibitem{Zhao2018}
E.~M. Zhao, Y.~Zhang, J.~Mehl, H.~Park, M.~A. Lalwani, J.~E. Toettcher, and J.~L. Avalos.
\newblock Optogenetic regulation of engineered cellular metabolism for microbial chemical production.
\newblock \emph{Nature}, 555:683--687, 2018.

\bibitem{Uhlendorf2012}
J.~Uhlendorf, A.~Miermont, T.~Delaveau, G.~Charvin, F.~Fages, S.~Bottani, G.~Batt, and P.~Hersen.
\newblock Long-term model predictive control of gene expression at the population and single-cell levels.
\newblock \emph{Proceedings of the National Academy of Sciences USA}, 109(35):14271--14276, 2012.

\bibitem{Lugagne2017}
J.-B. Lugagne, S.~Sosa~Carrillo, M.~Kirch, A.~K\"ohler, G.~Batt, and P.~Hersen.
\newblock Balancing a genetic toggle switch by real-time feedback control and periodic forcing.
\newblock \emph{Nature Communications}, 8:1671, 2017.

\bibitem{PowersReznick2001}
V.~Powers and B.~Reznick.
\newblock A new bound for P\'olya's theorem with applications to polynomials positive on polyhedra.
\newblock \emph{Journal of Pure and Applied Algebra}, 164(1):221--229, 2001.

\bibitem{FiloRossiFangKhammash2026}
M.~Filo, N.~Rossi, Z.~Fang, and M.~Khammash.
\newblock {GenAI-Net}: a generative {AI} framework for automated biomolecular network design.
\newblock arXiv:2601.17582, 2026.

\bibitem{GuptaKhammash2022}
A.~Gupta and M.~Khammash.
\newblock Universal structural requirements for maximal robust perfect adaptation in biomolecular networks.
\newblock \emph{Proceedings of the National Academy of Sciences}, 119:e2207802119, 2022.

\bibitem{SoloveichikCookWinfree2008}
D.~Soloveichik, M.~Cook, E.~Winfree, and J.~Bruck.
\newblock Computation with finite stochastic chemical reaction networks.
\newblock \emph{Natural Computing}, 7(4):615--633, 2008.

\bibitem{ChenDotySoloveichik2014}
H.-L. Chen, D.~Doty, and D.~Soloveichik.
\newblock Deterministic function computation with chemical reaction networks.
\newblock \emph{Natural Computing}, 13(4):517--534, 2014.

\bibitem{Fages2017}
F.~Fages, G.~Le~Guludec, O.~Bournez, and A.~Pouly.
\newblock Strong Turing completeness of continuous chemical reaction networks and compilation of mixed analog-digital programs.
\newblock In \emph{Computational Methods in Systems Biology (CMSB 2017)}, LNCS 10545, pages 108--127. Springer, 2017.

\bibitem{Hjelmfelt1991}
A.~Hjelmfelt, E.~D. Weinberger, and J.~Ross.
\newblock Chemical implementation of neural networks and Turing machines.
\newblock \emph{Proceedings of the National Academy of Sciences}, 88(24):10983--10987, 1991.

\bibitem{CookSoloveichikWinfree2009}
M.~Cook, D.~Soloveichik, E.~Winfree, and J.~Bruck.
\newblock Programmability of chemical reaction networks.
\newblock In A.~Condon, D.~Harel, J.~N. Kok, A.~Salomaa, and E.~Winfree,
  editors, \emph{Algorithmic Bioprocesses}, pages 543--584. Springer, Berlin
  Heidelberg, 2009.

\bibitem{AngluinAspnesEisenstat2008}
D.~Angluin, J.~Aspnes, and D.~Eisenstat.
\newblock A simple population protocol for fast robust approximate majority.
\newblock \emph{Distributed Computing}, 21(2):87--102, 2008.

\bibitem{ChenDotyReevesSoloveichik2023}
H.-L. Chen, D.~Doty, W.~Reeves, and D.~Soloveichik.
\newblock Rate-independent computation in continuous chemical reaction networks.
\newblock \emph{Journal of the ACM}, 70(3):1--61, 2023.

\bibitem{Bournez2007}
O.~Bournez, M.~L. Campagnolo, D.~S. Gra\c{c}a, and E.~Hainry.
\newblock Polynomial differential equations compute all real computable functions on computable compact intervals.
\newblock \emph{Journal of Complexity}, 23(3):317--335, 2007.

\bibitem{BournezGracaPouly2017}
O.~Bournez, D.~S. Gra\c{c}a, and A.~Pouly.
\newblock Polynomial time corresponds to solutions of polynomial ordinary differential equations of polynomial length.
\newblock \emph{Journal of the ACM}, 64(6):1--76, 2017.

\bibitem{HemeryFages2022}
M.~Hemery and F.~Fages.
\newblock Algebraic biochemistry: a framework for analog online computation in cells.
\newblock In \emph{Computational Methods in Systems Biology (CMSB 2022)}, LNCS 13447, pages 3--20. Springer, 2022.

\bibitem{HemeryFages2024}
M.~Hemery and F.~Fages.
\newblock On a model of online analog computation in the cell with absolute functional robustness: algebraic characterization, function compiler and error control.
\newblock \emph{Theoretical Computer Science}, 991:114432, 2024.

\bibitem{Jaeger2001}
H.~Jaeger.
\newblock The ``echo state'' approach to analysing and training recurrent neural networks.
\newblock GMD Report 148, German National Research Center for Information Technology, 2001.

\bibitem{Maass2002}
W.~Maass, T.~Natschl\"ager, and H.~Markram.
\newblock Real-time computing without stable states: a new framework for neural computation based on perturbations.
\newblock \emph{Neural Computation}, 14(11):2531--2560, 2002.

\bibitem{GrigoryevaOrtega2018}
L.~Grigoryeva and J.-P. Ortega.
\newblock Universal discrete-time reservoir computers with stochastic inputs and linear readouts using non-homogeneous state-affine systems.
\newblock \emph{Journal of Machine Learning Research}, 19(24):1--40, 2018.

\bibitem{GononOrtega2020}
L.~Gonon and J.-P. Ortega.
\newblock Reservoir computing universality with stochastic inputs.
\newblock \emph{IEEE Transactions on Neural Networks and Learning Systems}, 31(1):100--112, 2020.

\bibitem{Bray1995}
D.~Bray.
\newblock Protein molecules as computational elements in living cells.
\newblock \emph{Nature}, 376:307--312, 1995.

\bibitem{TkacikBialek2016}
G.~Tka\v{c}ik and W.~Bialek.
\newblock Information processing in living systems.
\newblock \emph{Annual Review of Condensed Matter Physics}, 7:89--117, 2016.

\bibitem{Elowitz2002}
M.~B. Elowitz, A.~J. Levine, E.~D. Siggia, and P.~S. Swain.
\newblock Stochastic gene expression in a single cell.
\newblock \emph{Science}, 297(5584):{1183--1186}, 2002.

\bibitem{LestasVinnicombePaulsson2010}
I.~Lestas, G.~Vinnicombe, and J.~Paulsson.
\newblock Fundamental limits on the suppression of molecular fluctuations.
\newblock \emph{Nature}, 467:174--178, 2010.

\bibitem{GardnerCantorCollins2000}
T.~S. Gardner, C.~R. Cantor, and J.~J. Collins.
\newblock Construction of a genetic toggle switch in \emph{Escherichia coli}.
\newblock \emph{Nature}, 403:339--342, 2000.

\bibitem{ElowitzLeibler2000}
M.~B. Elowitz and S.~Leibler.
\newblock A synthetic oscillatory network of transcriptional regulators.
\newblock \emph{Nature}, 403:335--338, 2000.

\bibitem{Nielsen2016}
A.~A.~K. Nielsen, B.~S. Der, J.~Shin, P.~Vaidyanathan, et~al.
\newblock Genetic circuit design automation.
\newblock \emph{Science}, 352:aac7341, 2016.

\bibitem{Daniel2013}
R.~Daniel, J.~R. Rubens, R.~Sarpeshkar, and T.~K. Lu.
\newblock Synthetic analog computation in living cells.
\newblock \emph{Nature}, 497:619--623, 2013.

\bibitem{Aoki2019}
S.~K. Aoki, G.~Lillacci, A.~Gupta, A.~Baumschlager, D.~Schweingruber, and M.~Khammash.
\newblock A universal biomolecular integral feedback controller for robust perfect adaptation.
\newblock \emph{Nature}, 570:533--537, 2019.

\bibitem{Khammash2022}
M.~H. Khammash.
\newblock Cybergenetics: theory and applications of genetic control systems.
\newblock \emph{Proceedings of the IEEE}, 110(5):631--658, 2022.

\bibitem{DelVecchioDyQian2016}
D.~Del~Vecchio, A.~J. Dy, and Y.~Qian.
\newblock Control theory meets synthetic biology.
\newblock \emph{Journal of the Royal Society Interface}, 13:20160380, 2016.

\bibitem{QianWinfree2011}
L.~Qian and E.~Winfree.
\newblock Scaling up digital circuit computation with {DNA} strand displacement cascades.
\newblock \emph{Science}, 332:1196--1201, 2011.

\bibitem{HemeryFagesSoliman2021}
M.~Hemery, F.~Fages, and S.~Soliman.
\newblock Compiling elementary mathematical functions into finite chemical reaction networks via a polynomialization algorithm for {ODE}s.
\newblock In \emph{Computational Methods in Systems Biology (CMSB 2021)}, LNCS 12881, pages 74--90. Springer, 2021.

\bibitem{AndersonJoshi2025}
D.~F. Anderson and B.~Joshi.
\newblock Chemical mass-action systems as analog computers: implementing arithmetic computations at specified speed.
\newblock \emph{Theoretical Computer Science}, 1025:114983, 2025.

\bibitem{Tanaka2019}
G.~Tanaka, T.~Yamane, J.~B. H\'eroux, R.~Nakane, N.~Kanazawa, S.~Takeda, H.~Numata, D.~Nakano, and A.~Hirose.
\newblock Recent advances in physical reservoir computing: a review.
\newblock \emph{Neural Networks}, 115:100--123, 2019.

\bibitem{Goudarzi2013}
A.~Goudarzi, M.~R. Lakin, and D.~Stefanovic.
\newblock {DNA} reservoir computing: a novel molecular computing approach.
\newblock In \emph{DNA Computing and Molecular Programming (DNA 19)}, LNCS 8141, pages 76--89. Springer, 2013.

\bibitem{Baltussen2024}
M.~G. Baltussen, T.~J. de~Jong, Q.~Duez, W.~E. Robinson, and W.~T.~S. Huck.
\newblock Chemical reservoir computation in a self-organizing reaction network.
\newblock \emph{Nature}, 631:549--555, 2024.

\bibitem{AndersonSchnoerrYuan2020}
D.~F. Anderson, D.~Schnoerr, and C.~Yuan.
\newblock Time-dependent product-form {P}oisson distributions for reaction networks with higher order complexes.
\newblock \emph{Journal of Mathematical Biology}, 80(6):1919--1951, 2020.

\bibitem{PurvisLahav2013}
J.~E. Purvis and G.~Lahav.
\newblock Encoding and decoding cellular information through signaling dynamics.
\newblock \emph{Cell}, 152:945--956, 2013.

\bibitem{LevineLinElowitz2013}
J.~H. Levine, Y.~Lin, and M.~B. Elowitz.
\newblock Functional roles of pulsing in genetic circuits.
\newblock \emph{Science}, 342(6163):1193--1200, 2013.

\bibitem{YiHuangSimonDoyle2000}
T.-M. Yi, Y.~Huang, M.~I. Simon, and J.~Doyle.
\newblock Robust perfect adaptation in bacterial chemotaxis through integral feedback control.
\newblock \emph{Proceedings of the National Academy of Sciences USA}, 97(9):4649--4653, 2000.

\bibitem{BenzingerOvinnikovKhammash2022}
D.~Benzinger, S.~Ovinnikov, and M.~Khammash.
\newblock Synthetic gene networks recapitulate dynamic signal decoding and differential gene expression.
\newblock \emph{Cell Systems}, 13:353--364, 2022.

\bibitem{ManganZaslaverAlon2003}
S.~Mangan, A.~Zaslaver, and U.~Alon.
\newblock The coherent feedforward loop serves as a sign-sensitive delay element in transcription networks.
\newblock \emph{Journal of Molecular Biology}, 334(2):197--204, 2003.

\bibitem{ManganAlon2003}
S.~Mangan and U.~Alon.
\newblock Structure and function of the feed-forward loop network motif.
\newblock \emph{Proceedings of the National Academy of Sciences USA}, 100(21):11980--11985, 2003.

\bibitem{GilliesEtAl2017}
T.~E. Gillies, M.~Pargett, M.~Minguet, A.~E. Davies, and J.~G. Albeck.
\newblock Linear integration of ERK activity predominates over persistence detection in Fra-1 regulation.
\newblock \emph{Cell Systems}, 5(6):549--563, 2017.

\bibitem{Balaban2004}
N.~Q. Balaban, J.~Merrin, R.~Chait, L.~Kowalik, and S.~Leibler.
\newblock Bacterial persistence as a phenotypic switch.
\newblock \emph{Science}, 305(5690):1622--1625, 2004.

\bibitem{Suel2006}
G.~M. S\"uel, J.~Garcia-Ojalvo, L.~M. Liberman, and M.~B. Elowitz.
\newblock An excitable gene regulatory circuit induces transient cellular differentiation.
\newblock \emph{Nature}, 440(7083):545--550, 2006.

\bibitem{EldarElowitz2010}
A.~Eldar and M.~B. Elowitz.
\newblock Functional roles for noise in genetic circuits.
\newblock \emph{Nature}, 467(7312):167--173, 2010.

\bibitem{PlesaZygalakisAndersonErban2018}
T.~Plesa, K.~C. Zygalakis, D.~F. Anderson, and R.~Erban.
\newblock Noise control for molecular computing.
\newblock \emph{Journal of the Royal Society Interface}, 15(144):20180199, 2018.

\bibitem{FrancoisHakim2004}
P.~Fran\c{c}ois and V.~Hakim.
\newblock Design of genetic networks with specified functions by evolution in silico.
\newblock \emph{Proceedings of the National Academy of Sciences USA}, 101(2):580--585, 2004.

\bibitem{MaEtAl2009}
W.~Ma, A.~Trusina, H.~El-Samad, W.~A. Lim, and C.~Tang.
\newblock Defining network topologies that can achieve biochemical adaptation.
\newblock \emph{Cell}, 138(4):760--773, 2009.

\bibitem{DasikaMaranas2008}
M.~S. Dasika and C.~D. Maranas.
\newblock OptCircuit: an optimization based method for computational design of genetic circuits.
\newblock \emph{BMC Systems Biology}, 2:24, 2008.

\bibitem{OishiKlavins2011}
K.~Oishi and E.~Klavins.
\newblock Biomolecular implementation of linear I/O systems.
\newblock \emph{IET Systems Biology}, 5(4):252--260, 2011.

\bibitem{Kurtz1972}
T.~G. Kurtz.
\newblock The relationship between stochastic and deterministic models for chemical reactions.
\newblock \emph{The Journal of Chemical Physics}, 57(7):2976--2978, 1972.

\bibitem{AndersonKurtz2011}
D.~F. Anderson and T.~G. Kurtz.
\newblock Continuous time Markov chain models for chemical reaction networks.
\newblock In H.~Koeppl, G.~Setti, M.~di~Bernardo, and D.~Densmore, editors,
  \emph{Design and Analysis of Biomolecular Circuits}, pages 3--42. Springer,
  New York, 2011.

\bibitem{Minsky1967}
M.~L. Minsky.
\newblock \emph{Computation: Finite and Infinite Machines}.
\newblock Prentice-Hall, Englewood Cliffs, NJ, 1967.

\bibitem{Gillespie1977}
D.~T. Gillespie.
\newblock Exact stochastic simulation of coupled chemical reactions.
\newblock \emph{The Journal of Physical Chemistry}, 81(25):2340--2361, 1977.

\bibitem{BriatKhammash2020Delays}
C.~Briat and M.~Khammash.
\newblock Ergodicity analysis and antithetic integral control of a class of stochastic reaction networks with delays.
\newblock \emph{SIAM Journal on Applied Dynamical Systems}, 19(3):1575--1608, 2020.

\bibitem{AngluinAspnesEisenstatRuppert2007}
D.~Angluin, J.~Aspnes, D.~Eisenstat, and E.~Ruppert.
\newblock The computational power of population protocols.
\newblock \emph{Distributed Computing}, 20(4):279--304, 2007.

\bibitem{Cummings2016}
R.~Cummings, D.~Doty, and D.~Soloveichik.
\newblock Probability 1 computation with chemical reaction networks.
\newblock \emph{Natural Computing}, 15(2):245--261, 2016.

\bibitem{SoloveichikSeeligWinfree2010}
D.~Soloveichik, G.~Seelig, and E.~Winfree.
\newblock {DNA} as a universal substrate for chemical kinetics.
\newblock \emph{Proceedings of the National Academy of Sciences}, 107(12):5393--5398, 2010.

\bibitem{DotyLatifiSoloveichikCMSB}
D.~Doty, M.~Latifi, and D.~Soloveichik.
\newblock Analog computation with transcriptional networks.
\newblock In P.~T. Monteiro, editor, \emph{Computational Methods in Systems Biology
(CMSB 2026)}, LNCS 16678, pages 201--233. Springer, 2027.

\end{thebibliography}

\begin{thebibliography}{99}

\bibitem{SI-AndersonKurtz2011}
D.~F. Anderson and T.~G. Kurtz.
\newblock Continuous time Markov chain models for chemical reaction networks.
\newblock In H.~Koeppl, G.~Setti, M.~di~Bernardo, and D.~Densmore, editors,
  \emph{Design and Analysis of Biomolecular Circuits}, pages 3--42. Springer,
  New York, 2011.

\bibitem{SI-AndersonSchnoerrYuan2020}
D.~F. Anderson, D.~Schnoerr, and C.~Yuan.
\newblock Time-dependent product-form {P}oisson distributions for reaction networks with higher order complexes.
\newblock \emph{Journal of Mathematical Biology}, 80(6):1919--1951, 2020.

\bibitem{SI-Balleza2018}
E.~Balleza, J.~M. Kim, and P.~Cluzel.
\newblock Systematic characterization of maturation time of fluorescent proteins in living cells.
\newblock \emph{Nature Methods}, 15(1):47--51, 2018.

\bibitem{SI-BenHur2004}
A.~Ben-Hur, A.~Roitershtein, and H.~T. Siegelmann.
\newblock On probabilistic analog automata.
\newblock \emph{Theoretical Computer Science}, 320(2--3):449--464, 2004.

\bibitem{SI-BenvenutiFarina2004}
L.~Benvenuti and L.~Farina.
\newblock A tutorial on the positive realization problem.
\newblock \emph{IEEE Transactions on Automatic Control}, 49(5):651--664, 2004.

\bibitem{SI-Bowsher2013}
C.~G. Bowsher, M.~Voliotis, and P.~S. Swain.
\newblock The fidelity of dynamic signaling by noisy biomolecular networks.
\newblock \emph{PLoS Computational Biology}, 9(3):e1002965, 2013.

\bibitem{SI-BoydChua1985}
S.~Boyd and L.~O. Chua.
\newblock Fading memory and the problem of approximating nonlinear operators with Volterra series.
\newblock \emph{IEEE Transactions on Circuits and Systems}, 32(11):1150--1161, 1985.

\bibitem{SI-BriatGuptaKhammash2016}
C.~Briat, A.~Gupta, and M.~Khammash.
\newblock Antithetic integral feedback ensures robust perfect adaptation in noisy biomolecular networks.
\newblock \emph{Cell Systems}, 2(1):15--26, 2016.

\bibitem{SI-Calzone2006}
L.~Calzone, F.~Fages, and S.~Soliman.
\newblock BIOCHAM: an environment for modeling biological systems and formalizing experimental knowledge.
\newblock \emph{Bioinformatics}, 22(14):1805--1807, 2006.

\bibitem{SI-ChenDotySoloveichik2014}
H.-L. Chen, D.~Doty, and D.~Soloveichik.
\newblock Deterministic function computation with chemical reaction networks.
\newblock \emph{Natural Computing}, 13(4):517--534, 2014.

\bibitem{SI-ChenLimmer2026}
S.~W. Chen and D.~T. Limmer.
\newblock Entropy production bounds the accuracy of computation in Markov networks.
\newblock arXiv:2608.23764, 2026.

\bibitem{SI-Cinquemani2019}
E.~Cinquemani.
\newblock Stochastic reaction networks with input processes: analysis and application to gene expression inference.
\newblock \emph{Automatica}, 101:150--156, 2019.

\bibitem{SI-CookSoloveichikWinfree2009}
M.~Cook, D.~Soloveichik, E.~Winfree, and J.~Bruck.
\newblock Programmability of chemical reaction networks.
\newblock In A.~Condon, D.~Harel, J.~N. Kok, A.~Salomaa, and E.~Winfree,
  editors, \emph{Algorithmic Bioprocesses}, pages 543--584. Springer, Berlin
  Heidelberg, 2009.

\bibitem{SI-Cummings2016}
R.~Cummings, D.~Doty, and D.~Soloveichik.
\newblock Probability 1 computation with chemical reaction networks.
\newblock \emph{Natural Computing}, 15(2):245--261, 2016.

\bibitem{SI-DackQureshiOuldridgePlesa2026}
A.~Dack, B.~Qureshi, T.~E. Ouldridge, and T.~Plesa.
\newblock Recurrent neural chemical reaction networks that approximate arbitrary dynamics.
\newblock \emph{Cell Systems}, 101572, 2026.

\bibitem{SI-Diaz2026}
L.~Diaz, S.~T. Vittadello, and M.~P.~H. Stumpf.
\newblock Abstract relational structures in models of biology.
\newblock arXiv:2605.23161, 2026.

\bibitem{SI-Fages2017}
F.~Fages, G.~Le~Guludec, O.~Bournez, and A.~Pouly.
\newblock Strong Turing completeness of continuous chemical reaction networks and compilation of mixed analog-digital programs.
\newblock In \emph{Computational Methods in Systems Biology (CMSB 2017)}, LNCS 10545, pages 108--127. Springer, 2017.

\bibitem{SI-Farina1996}
L.~Farina.
\newblock On the existence of a positive realization.
\newblock \emph{Systems \& Control Letters}, 28(4):219--226, 1996.

\bibitem{SI-GardnerCantorCollins2000}
T.~S. Gardner, C.~R. Cantor, and J.~J. Collins.
\newblock Construction of a genetic toggle switch in \emph{Escherichia coli}.
\newblock \emph{Nature}, 403(6767):339--342, 2000.

\bibitem{SI-Gillespie1977}
D.~T. Gillespie.
\newblock Exact stochastic simulation of coupled chemical reactions.
\newblock \emph{The Journal of Physical Chemistry}, 81(25):2340--2361, 1977.

\bibitem{SI-GononGrigoryevaOrtega2022}
L.~Gonon, L.~Grigoryeva, and J.-P. Ortega.
\newblock Reservoir kernels and Volterra series.
\newblock \emph{IEEE Transactions on Neural Networks and Learning Systems}, 2025.
doi:10.1109/TNNLS.2025.3630143.

\bibitem{SI-GononOrtega2020}
L.~Gonon and J.-P. Ortega.
\newblock Reservoir computing universality with stochastic inputs.
\newblock \emph{IEEE Transactions on Neural Networks and Learning Systems}, 31(1):100--112, 2020.

\bibitem{SI-GrigoryevaOrtega2018}
L.~Grigoryeva and J.-P. Ortega.
\newblock Universal discrete-time reservoir computers with stochastic inputs and linear readouts using non-homogeneous state-affine systems.
\newblock \emph{Journal of Machine Learning Research}, 19(24):1--40, 2018.

\bibitem{SI-GuptaKhammash2025}
A.~Gupta and M.~Khammash.
\newblock {A spectral framework for revealing the hidden low-dimensional structure in stochastic reaction networks.}
\newblock {\emph{Nature Communications}, in press, 2026. doi:10.1038/s41467-026-79229-7.}

\bibitem{SI-Ham2022}
L.~Ham, M.~A. Coomer, and M.~P.~H. Stumpf.
\newblock The chemical Langevin equation for biochemical systems in dynamic environments.
\newblock \emph{The Journal of Chemical Physics}, 157(9):094105, 2022.

\bibitem{SI-HemeryFages2022}
M.~Hemery and F.~Fages.
\newblock Algebraic biochemistry: a framework for analog online computation in cells.
\newblock In \emph{Computational Methods in Systems Biology (CMSB 2022)}, LNCS 13447, pages 3--20. Springer, 2022.

\bibitem{SI-HemeryFages2024}
M.~Hemery and F.~Fages.
\newblock On a model of online analog computation in the cell with absolute functional robustness: algebraic characterization, function compiler and error control.
\newblock \emph{Theoretical Computer Science}, 991:114432, 2024.

\bibitem{SI-JahnkeHuisinga2007}
T.~Jahnke and W.~Huisinga.
\newblock Solving the chemical master equation for monomolecular reaction systems analytically.
\newblock \emph{Journal of Mathematical Biology}, 54(1):1--26, 2007.

\bibitem{SI-KeplerElston2001}
T.~B. Kepler and T.~C. Elston.
\newblock Stochasticity in transcriptional regulation: origins, consequences, and mathematical representations.
\newblock \emph{Biophysical Journal}, 81(6):3116--3136, 2001.

\bibitem{SI-Maass2002}
W.~Maass, T.~Natschl\"ager, and H.~Markram.
\newblock Real-time computing without stable states: a new framework for neural computation based on perturbations.
\newblock \emph{Neural Computation}, 14(11):2531--2560, 2002.

\bibitem{SI-MaassJoshiSontag2007}
W.~Maass, P.~Joshi, and E.~D. Sontag.
\newblock Computational aspects of feedback in neural circuits.
\newblock \emph{PLoS Computational Biology}, 3(1):e165, 2007.

\bibitem{SI-MaassOrponen1998}
W.~Maass and P.~Orponen.
\newblock On the effect of analog noise in discrete-time analog computations.
\newblock \emph{Neural Computation}, 10(5):1071--1095, 1998.

\bibitem{SI-Morris1978}
R.~Morris.
\newblock Counting large numbers of events in small registers.
\newblock \emph{Communications of the ACM}, 21(10):840--842, 1978.

\bibitem{SI-OishiKlavins2011}
K.~Oishi and E.~Klavins.
\newblock Biomolecular implementation of linear I/O systems.
\newblock \emph{IET Systems Biology}, 5(4):252--260, 2011.

\bibitem{SI-OrtegaRossmannek2026}
J.-P. Ortega and F.~Rossmannek.
\newblock Echoes of the past: a unified perspective on fading memory and echo states.
\newblock \emph{Neural Computation}, 2026. doi:10.1162/NECO.a.1510. arXiv:2508.19145.

\bibitem{SI-Polya1928}
G.~P\'olya.
\newblock \"Uber positive Darstellung von Polynomen.
\newblock \emph{Vierteljahrsschrift der Naturforschenden Gesellschaft in Z\"urich},
73:141--145, 1928.

\bibitem{SI-PowersReznick2001}
V.~Powers and B.~Reznick.
\newblock A new bound for P\'olya's theorem with applications to polynomials positive on polyhedra.
\newblock \emph{Journal of Pure and Applied Algebra}, 164(1):221--229, 2001.

\bibitem{SI-Rabin1963}
M.~O. Rabin.
\newblock Probabilistic automata.
\newblock \emph{Information and Control}, 6(3):230--245, 1963.

\bibitem{SI-Samardzija1989}
N.~Samardzija, L.~D. Greller, and E.~Wasserman.
\newblock Nonlinear chemical kinetic schemes derived from mechanical and electrical dynamical systems.
\newblock \emph{The Journal of Chemical Physics}, 90(4):2296--2304, 1989.

\bibitem{SI-ShaywitzGreenberg1999}
A.~J. Shaywitz and M.~E. Greenberg.
\newblock {CREB}: a stimulus-induced transcription factor activated by a diverse array of extracellular signals.
\newblock \emph{Annual Review of Biochemistry}, 68:821--861, 1999.

\bibitem{SI-SoloveichikCookWinfree2008}
D.~Soloveichik, M.~Cook, E.~Winfree, and J.~Bruck.
\newblock Computation with finite stochastic chemical reaction networks.
\newblock \emph{Natural Computing}, 7(4):615--633, 2008.

\bibitem{SI-Sugiura2024}
S.~Sugiura, R.~Ariizumi, T.~Asai, and S.-i. Azuma.
\newblock Nonessentiality of reservoir's fading memory for universality of reservoir
  computing.
\newblock \emph{IEEE Transactions on Neural Networks and Learning Systems},
  35(11):16801--16815, 2024.

\bibitem{SI-Udgaonkar2008}
J.~B. Udgaonkar.
\newblock Multiple routes and structural heterogeneity in protein folding.
\newblock \emph{Annual Review of Biophysics}, 37:489--510, 2008.

\bibitem{SI-WarrenTenWolde2004}
P.~B. Warren and P.~R. ten~Wolde.
\newblock Enhancement of the stability of genetic switches by overlapping upstream regulatory domains.
\newblock \emph{Physical Review Letters}, 92(12):128101, 2004.

\bibitem{SI-Willems1991}
J.~C. Willems.
\newblock Paradigms and puzzles in the theory of dynamical systems.
\newblock \emph{IEEE Transactions on Automatic Control}, 36(3):259--294, 1991.

\bibitem{SI-Willems2007}
J.~C. Willems.
\newblock The behavioral approach to open and interconnected systems.
\newblock \emph{IEEE Control Systems Magazine}, 27(6):46--99, 2007.

\bibitem{SI-Zechner2016}
C.~Zechner, G.~Seelig, M.~Rullan, and M.~Khammash.
\newblock Molecular circuits for dynamic noise filtering.
\newblock \emph{Proceedings of the National Academy of Sciences}, 113(17):4729--4734, 2016.

\bibitem{SI-BriatKhammash2020Delays}
C.~Briat and M.~Khammash.
\newblock Ergodicity analysis and antithetic integral control of a class of stochastic reaction networks with delays.
\newblock \emph{SIAM Journal on Applied Dynamical Systems}, 19(3):1575--1608, 2020.

\end{thebibliography}
\end{document}